\documentclass[10pt,a4paper]{article}
\usepackage[T1]{fontenc}
\usepackage[a4paper,left=15mm,right=15mm,top=18mm,bottom=19mm]{geometry}
\usepackage{amsmath,amsthm,amssymb,mathtools}
\usepackage{newtxtext,newtxmath}
\usepackage[scaled=.94]{helvet}
\usepackage{microtype}
\usepackage{graphicx,booktabs,tabularx}
\usepackage{titlesec,titletoc,caption,fancyhdr}
\usepackage{flushend}
\usepackage{xcolor}
\usepackage{tikz}

\usepackage[super,sort&compress]{natbib}
\setcitestyle{citesep={,}}
\usepackage[hyphens]{url}
\usepackage[hidelinks,hypertexnames=false]{hyperref}
\usepackage[noabbrev]{cleveref}
\crefname{equation}{equation}{equations}
\Crefname{equation}{Equation}{Equations}
\creflabelformat{equation}{#2(#1)#3}
\crefrangelabelformat{equation}{#3(#1)#4--#5(#2)#6}
\crefname{section}{Section}{Sections}
\Crefname{section}{Section}{Sections}
\crefname{subsection}{Section}{Sections}
\Crefname{subsection}{Section}{Sections}
\crefname{appendix}{Section}{Sections}
\Crefname{appendix}{Section}{Sections}
\crefname{subappendix}{Section}{Sections}
\Crefname{subappendix}{Section}{Sections}
\crefname{theorem}{Theorem}{Theorems}
\Crefname{theorem}{Theorem}{Theorems}
\crefname{lemma}{Lemma}{Lemmas}
\Crefname{lemma}{Lemma}{Lemmas}
\crefname{proposition}{Proposition}{Propositions}
\Crefname{proposition}{Proposition}{Propositions}
\crefname{corollary}{Corollary}{Corollaries}
\Crefname{corollary}{Corollary}{Corollaries}
\crefname{definition}{Definition}{Definitions}
\Crefname{definition}{Definition}{Definitions}
\crefname{remark}{Remark}{Remarks}
\Crefname{remark}{Remark}{Remarks}
\crefname{figure}{Fig.}{Figs.}
\Crefname{figure}{Fig.}{Figs.}
\crefname{table}{Table}{Tables}
\Crefname{table}{Table}{Tables}

\titleformat{\section}{\sffamily\bfseries\fontsize{11}{13}\selectfont}{}{0pt}{}
\titlespacing*{\section}{0pt}{11pt plus 2pt minus 1pt}{4pt}
\titleformat{\subsection}{\sffamily\bfseries\fontsize{10}{12}\selectfont}{}{0pt}{}
\titlespacing*{\subsection}{0pt}{9pt plus 2pt minus 1pt}{3pt}
\titlecontents{section}[2.2em]{\addvspace{0.55em plus 1pt}\bfseries}{\contentslabel{2.2em}}{}{\hfill\contentspage}
\titlecontents{subsection}[4.6em]{}{\contentslabel{3.1em}}{}{\titlerule*[.75em]{.}\contentspage}
\DeclareCaptionFont{articlecaption}{\sffamily\fontsize{8.5}{10.5}\selectfont}
\makeatletter
\newcommand*{\articletitle}{\@title}
\makeatother
\newtheorem{theorem}{Theorem}
\newtheorem{lemma}[theorem]{Lemma}
\newtheorem{proposition}[theorem]{Proposition}
\newtheorem{corollary}[theorem]{Corollary}
\theoremstyle{definition}
\newtheorem{definition}[theorem]{Definition}
\theoremstyle{remark}

\AddToHook{env/lemma/begin}{\crefalias{theorem}{lemma}}
\AddToHook{env/proposition/begin}{\crefalias{theorem}{proposition}}
\AddToHook{env/corollary/begin}{\crefalias{theorem}{corollary}}
\AddToHook{env/definition/begin}{\crefalias{theorem}{definition}}
\AddToHook{env/remark/begin}{\crefalias{theorem}{remark}}

\newcommand{\bbE}{\mathbb{E}}
\newcommand{\bbF}{\mathbb{F}}

\DeclareMathOperator{\Tr}{Tr}
\DeclareMathOperator{\poly}{poly}
\DeclareMathOperator{\supp}{supp}
\DeclareMathOperator{\sgn}{sgn}
\DeclareMathOperator{\Real}{Re}
\DeclareMathOperator{\Imag}{Im}
\def\QMA{\textsc{QMA}}
\def\NP{\textsc{NP}}
\def\sharpP{\textsc{\#P}}

\title{Classical algorithms for quantum many-body systems in equilibrium}
\author{Naixu Guo, Bin Cheng, Patrick Rebentrost, and Feng Pan}
\date{}

\begin{document}
\fontsize{9.5}{11.5}\selectfont
\twocolumn[{
\begin{minipage}{\textwidth}
\raggedright
{\sffamily\bfseries\fontsize{24}{27}\selectfont
\articletitle\par}
\vspace{8pt}
{\sffamily\fontsize{10.5}{13}\selectfont
Naixu Guo$^{1,\ast,\dagger}$, Bin Cheng$^{1,\ast,\dagger}$, Patrick Rebentrost$^{1,2}$, and Feng Pan$^{1,3,\dagger}$\par}
\vspace{4pt}
{\sffamily\fontsize{8.5}{10.5}\selectfont
$^{1}$Centre for Quantum Technologies, National University of Singapore, 117543, Singapore\\
$^{2}$School of Computing, National University of Singapore, 117417, Singapore\\
$^{3}$Science, Mathematics and Technology Cluster, Singapore University of Technology and Design, 487372, Singapore\\
$^{\ast}$These authors contributed equally to this work.\\
$^{\dagger}$e-mail: \href{mailto:naixug@u.nus.edu}{naixug@u.nus.edu}; \href{mailto:bincheng@nus.edu.sg}{bincheng@nus.edu.sg}; \href{mailto:feng_pan@sutd.edu.sg}{feng\_pan@sutd.edu.sg}\par}
\vspace{12pt}
{\sffamily\bfseries\fontsize{10}{12.2}\selectfont
Predicting the equilibrium properties of quantum many-body systems from its microscopic interactions is a fundamental problem.
However, the best previous classical algorithms for general local Hamiltonians took exponential time to estimate the ground-state energy or the partition function.
Here, we introduce a unified algorithm framework that can solve both problems in sub-exponential time and polynomial space.
Our method tanslates them to trace of paired operators, which can be computed via linear-size tensor network contractions.
For systems with extensive interaction strength, we estimate the partition function to inverse-polynomial relative error and provide a compact approximation to the Gibbs state at any fixed positive temperature.
At zero temperature, we estimate the ground-state energy to within an arbitrarily small constant fraction of the total interaction strength and provide a compact description of a low-energy pure state, which refutes the quantum gap exponential-time hypothesis.
Our framework also extends to a wide range of other physical tasks.
Together, these results reshape our understanding of the classical simulability of quantum many-body systems.
\par}
\end{minipage}
\vspace{14pt}
}]

\phantomsection\label{sec:intro}
Quantum mechanics governs how matter holds together and organizes itself~\cite{Anderson72}, for example how electrons form high-temperature superconductors~\cite{BM86,SunEtAl23,XuEtAl24} and fractional quantum Hall fluids~\cite{TSG82,Wen90,CaiEtAl23,LuEtAl24}.
Once the Hamiltonian of a quantum many-body system is given, all of its equilibrium behavior follows in principle from the partition function and the Gibbs and ground states~\cite{YL52,LY52}.
However, since Hilbert space grows exponentially with system size, recording a general state of a few hundred particles is impossible for any classical computer.
Drawing a clear boundary of where classical algorithms can still succeed defines a central frontier of both condensed-matter physics and quantum computing.
Previously, classical methods could not avoid this exponential cost other than under special conditions on signs or entanglement.
Quantum Monte Carlo samples configurations in polynomial memory when weights are positive, but breaks down when frustrated couplings or fermions cause signs of different paths to cancel each other~\cite{TroyerWiese05}.
Tensor networks avoid the sign problem, but their contraction takes exponential time once strong entanglement spreads across a graph~\cite{MS08,HLW06}.

Known polynomial-time classical algorithms can also succeed only in restricted settings, for example at high temperatures where thermal correlations decay rapidly~\cite{MannHelmuth21,BakshiEtAl24,PuttermanZlokapaCotler26}, in gapped spin chains~\cite{LVV15}, and on special interaction graphs~\cite{BH14,BCGW22,Bergamaschi22,FawziFawziScalet25}.
Outside these regimes, every known classical algorithm on general interaction graphs requires exponential time to estimate the ground-state energy to within a constant fraction of the total interaction strength~\cite{LeGall25,BGLGST25} or the partition function to inverse-polynomial relative error~\cite{BCGW22}.
This exponential barrier has long been viewed as fundamental, mirroring the classical Exponential Time Hypothesis (ETH), as determining the ground-state energy and density of states are the quantum analogues of deciding satisfiability and counting solutions, respectively~\cite{BFS11}.
Recently, however, the ETH was refuted by subexponential-time, polynomial-space algorithms for \#3-SAT~\cite{OpenAI26,Crossing26}.
Yet this classical breakthrough does not readily carry over to the quantum setting.
Unlike classical constraints, general local Hamiltonians consist of non-commuting terms whose low-energy and thermal properties cannot be reduced to discrete variable assignments.
This raises the central question of this work: \emph{Can classical algorithms predict equilibrium properties of general local Hamiltonians in subexponential time and polynomial space?}

Here we answer this question in an affirmative way.
Without storing the state, we approximate thermal operators and low-energy filters by products of single interaction terms.
Pairing two such products in a trace gives a linear-size tensor network that signed tensor crossing~\cite{OpenAI26,Crossing26,WuWang26} contracts without positive weights or spatial cuts.
For spin and parity-conserving fermionic models with extensive interaction strength, a randomized algorithm approximates the partition function and Gibbs state at any fixed positive temperature to inverse-polynomial accuracy and predicts local observables and correlations from a compact description.
At zero temperature, a deterministic algorithm returns a compact low-energy pure state and estimates the ground-state energy within any constant fraction of the total interaction strength, refuting the quantum gap exponential-time hypothesis~\cite{BGLGST25}.
The framework further gives deterministic all-temperature spin free energies and microcanonical entropies, and bounds field responses across level crossings for interactions of bounded degree and strength.
At high temperature or under spatial and symmetry constraints, these algorithms simplify to deterministic polynomial time.

\begin{figure*}[!t]
\centering
\includegraphics[width=\linewidth]{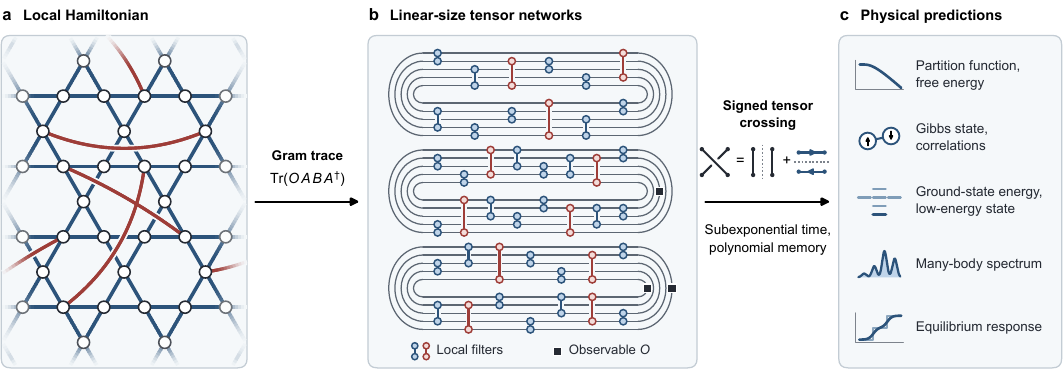}
\caption{\textbf{Ground-state and thermal calculations with linear-size tensor networks.}
\textbf{a}, A local Hamiltonian on an arbitrary interaction graph, drawn here as a kagome lattice (blue) with additional long-range interactions (red).
\textbf{b}, In the randomized algorithms, $A$ is a single product of local filters for ground-state estimation and an average of sampled products for Gibbs-state estimation.
Each pair of products contributing to the Gram trace $G(A,B;O)=\Tr(OABA^\dagger)$ gives one tensor network, with one product on the upper branch and the adjoint of the other on the lower branch.
The horizontal lines stand for the spins, and each filter has the color of its interaction in \textbf{a}.
The input is $B=I$, and the squares mark the observable $O$, which is the identity, a one-site operator and a two-site operator in the three networks shown.
At fixed locality, a pair of combined length $\ell$ gives a network with $O(\ell)$ binary wires, even when its filters span the entire interaction graph.
For $n$ spins with total interaction strength $M=\sum_j\|h_j\|$, estimating the ground-state energy to within $\varepsilon M$ at fixed $\varepsilon>0$ takes only $O(n)$ wires per network.
For the Gibbs state at $\beta M=O(n)$, the network size is nearly linear in $n$.
The signed crossing identity above the second arrow is used to contract the networks.
Its two terms factor across the dashed cuts, and a wire directed from binary index $u$ to $v$ carries weight $v-u$.
\textbf{c}, Quantities obtained from the contracted networks, with applications including spin correlations, the many-body spectrum and the equilibrium response to an applied field.}
\label{fig:framework-overview}
\end{figure*}

\section{Results}

\paragraph{Thermal states.}
We first consider thermal states and quantities.
At inverse temperature $\beta>0$, the partition function $Z=\Tr(e^{-\beta H})$ determines the equilibrium thermodynamic properties of the system.
We aim to estimate $Z$ and construct a compact classical description of the Gibbs state $\rho_\beta=e^{-\beta H}/Z$.
These problems have been studied extensively in the literature.
For example, at sufficiently high temperatures on bounded-degree graphs, an efficient classical algorithm can sample product states whose mixture approximates $\rho_\beta$~\cite{BakshiEtAl24}.
For general $k$-local Hamiltonians $H=\sum_j h_j$ with $k\ge 2$ and total interaction strength $M=\sum_j\|h_j\|$, estimating $Z$ to inverse-polynomial relative error is \QMA-hard even when $\beta M=O(n)$, and the stochastic trace estimator of Bravyi et~al.\ achieves this accuracy in exponential time and space~\cite{BCGW22}.

Our algorithm estimates the partition function $Z$ and constructs a compact description of the thermal state for $\beta M=O(n)$ on arbitrary interaction graphs.
For systems with extensive interaction strength, $M=\Theta(n)$, this range includes every fixed positive temperature.
Specifically, for an inverse-polynomial relative error $\varepsilon$, the algorithm uses $2^{O(n/(\log n)^{1/4})}$ time and polynomial space.
This is the first classical algorithm that improves upon both the exponential time and space complexity on arbitrary interaction graphs.
With the compact state description, one can also estimate any local observable such as correlation functions.
The same time and space bounds hold for all parity-conserving fermionic Hamiltonians on arbitrary orbital graphs, including pairing interactions without particle-number conservation.

The partition function also determines the free energy $F_\beta(H)=-\beta^{-1}\ln Z$, which we seek to estimate to additive error $\varepsilon M$.
This tolerance allows a multiplicative uncertainty of $e^{\beta\varepsilon M}$ in $Z$.
For sufficiently small fixed $\varepsilon>0$, this free-energy approximation is \NP-hard at low temperature on general interaction graphs, while the algorithm of Bravyi et~al.\ achieves the same accuracy in polynomial time for dense two-local Hamiltonians at every positive temperature~\cite{BCGW22}.
On arbitrary interaction graphs, our deterministic algorithm achieves the same additive accuracy at every positive temperature.
For nonzero total interaction strength, it returns a compact description of a variational state and an interval of width at most $\varepsilon M$ containing both the state's free energy and the equilibrium value.
For fixed $k$ and $\varepsilon$, the algorithm runs in $2^{O(n/\sqrt{\log n})}$ time and polynomial space uniformly in temperature.

At sufficiently high temperature, one can approximate the Gibbs state and its partition function in polynomial time on an arbitrary interaction graph.
When $\beta M=O(\log n)$, a separate deterministic algorithm uses a sparse Pauli expansion to achieve inverse-polynomial trace distance for the state and inverse-polynomial relative error for the partition function.
For extensive interaction strength, this condition requires the temperature to rise with system size.
At fixed positive temperature, we can estimate the free energy per spin to fixed accuracy and construct a variational state in deterministic polynomial time on graphs of treewidth $O(\log n)$ with bounded interaction degree and strength.
The same holds for bounded-range interactions on a fixed-dimensional lattice with given coordinates and bounded total interaction strength per spin.

\begin{figure*}[!t]
\centering
\includegraphics[width=0.9\linewidth]{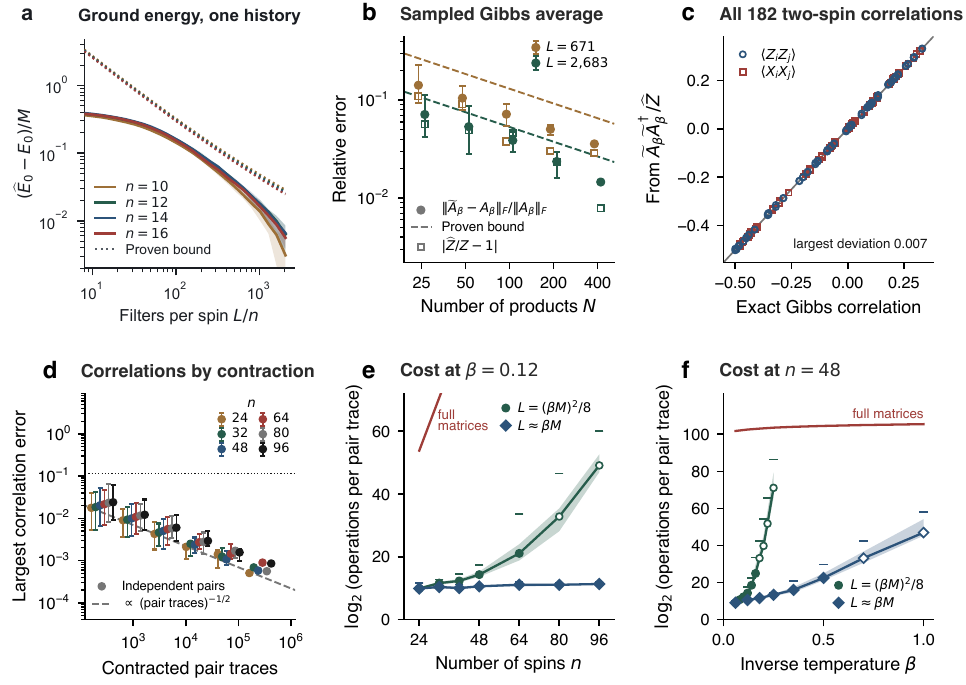}
\caption{\textbf{Randomized estimators of the ground-state energy and the Gibbs state on random cubic graphs.}
The Hamiltonian is $H_G(h)$ in equation~\eqref{eq:main-expander} at $h=0.7$ on random $3$-regular graphs with $n$ spins.
\textbf{a}, Error of the geometric-cutoff estimate of the ground-state energy from one filter history, in units of $M$, against the number of filters per spin.
Lines show the median over eight histories, bands the range and dotted lines the upper bound for an exact trace.
\textbf{b}, Gibbs estimate at $\beta=1$ for $n=14$, where $\beta M=51.8$.
Filled circles show the root-mean-square relative error of the average $\widetilde{A}_\beta$ of $N$ independent products of mean length $L$, with bars for the range over disjoint sets of products.
Dashed lines show the population root-mean-square bound implied by the second-moment inequality, and open squares the mean relative error of the partition function.
\textbf{c}, All $182$ correlations $\langle Z_iZ_j\rangle$ and $\langle X_iX_j\rangle$ computed from one average $\widetilde{A}_\beta$ with $N=400$ and $L=2{,}683$, against their exact Gibbs values.
\textbf{d}, Largest error among $16$ nearest-neighbor correlations at $\beta=0.12$ for $n=24$ to $96$, from contracted traces $\Tr(O\,W_1W_2^\dagger)$ of pairs of independent products with the mean length used by the Gibbs-state algorithm, measured against a linked-cluster series.
Symbols show the median over disjoint sets of pairs and bars the range, and the dotted line marks the magnitude of the correlations.
\textbf{e}, Number of multiplications for one trace without $O$ at $\beta=0.12$ against $n$, for the length of panel~d (diamonds) and for $L=(\beta M)^2/8$ (circles).
Lines show the median over $24$ pairs, bands the quartiles and horizontal marks the largest value.
Open symbols are operation counts of contraction orders that were not executed.
Red lines show the count for the same trace with stored $2^n\times 2^n$ matrices, $2\cdot 4^n$ multiplications per factor.
\textbf{f}, The same at $n=48$ against $\beta$.
Panels~a to~c use dense vectors and matrices.
Panels~d to~f eliminate the indices of each network in a greedy order, so the costs in panels~e and~f are those of ordinary contraction, and one level of the recursion of signed tensor crossing is checked on a network of panel~d (Supplementary Section~\ref{sec:numerical-examples}).}
\label{fig:randomized-estimators}
\end{figure*}

\paragraph{Ground states.}
At zero temperature, the equilibrium energy of $n$ interacting spins is the ground-state energy $E_0(H)$ of their Hamiltonian $H$.
For sufficiently small constant $\varepsilon>0$, estimating $E_0(H)$ to additive error $\varepsilon M$ is \NP-hard~\cite{BCGW22}, and proving \QMA-hardness at this accuracy would establish the quantum PCP conjecture~\cite{QPCP13,LeGall25}.
When $M$ grows in proportion to $n$, the error in the energy per spin is $O(\varepsilon)$.
Dense Hamiltonians admit a polynomial-time approximation based on product states~\cite{BH14}.
On arbitrary interaction graphs, Le Gall's algorithm uses only polynomial space but takes $2^{O(n)}$ time~\cite{LeGall25}.
Buhrman et~al.\ improved the running time by removing a fraction of the most weakly coupled spins before estimating the energy~\cite{BGLGST25}.
Their quantum gap exponential-time (GAP-ETH) hypothesis asserts that for $k=3$ and some fixed $\varepsilon>0$, even a quantum computer needs exponential time in the worst case.

Here, for arbitrary interaction graphs, we obtain a deterministic algorithm with subexponential running time $2^{O(n/\sqrt{\log n})}$ and polynomial memory at fixed $k$ and $\varepsilon$.
To the best of our knowledge, this is the first classical algorithm that breaks the exponential barrier for the ground-state energy of general $k$-local Hamiltonians.
It computes a lower bound on the ground-state energy $E_0(H)$ and finds a pure state $|\phi\rangle$ whose energy lies within $\varepsilon M$ of that bound.
The variational principle places the ground-state energy between these two values.
The algorithm also outputs a compact description of the state $|\phi\rangle$ using polynomially many bits, so the state remains available for further calculations.
For example, one can recover its reduced density matrix on any set of at most $k$ spins or sample its spin configurations to any fixed total variation error.

In particular, for $3$-local Hamiltonians, our algorithm estimates the ground-state energy to within $\varepsilon M$ in time $2^{o(n)}$ for every fixed $\varepsilon>0$.
Reversible simulation incurs only polynomial overhead, so the quantum running time is also $2^{o(n)}$.
This refutes the quantum GAP-ETH hypothesis of Buhrman et~al.~\cite{BGLGST25}.

The subexponential bound applies to general $k$-local Hamiltonians.
For interactions of bounded degree and strength, the time to estimate the ground-state energy per spin $E_0(H)/n$ to fixed additive error $\varepsilon$ is $\poly(n)2^{O(w)}$, where $w$ is the treewidth of the interaction graph.
Thus, for $w=O(\log n)$, both the energy estimate and a description of a pure state attaining the upper bound can be obtained in deterministic polynomial time, including finite-range spin chains with bounded couplings irrespective of their spectral gap.
When bounded-range interactions lie on a fixed-dimensional lattice with given coordinates, shifting cubical cuts decouples the Hamiltonian into small blocks and gives deterministic polynomial time for ground and free energies, variational states, and spectral counts up to inverse-polylogarithmic energy resolution.
Even when the graph has large treewidth and no geometric structure, minimization can be much easier inside a symmetry sector.
Examples include sectors with a constant number of particles in number-conserving systems and sectors with total spin $n/2-O(1)$ in $SU(2)$-invariant systems.
For these symmetries, if a sector has dimension $d_P$ satisfying $\log d_P = O(\log n\sqrt{\log\log n})$, a deterministic polynomial-time algorithm brackets its lowest energy within $\varepsilon M$ and returns a compact description of a pure state in the sector attaining the upper endpoint.
Proofs for general graphs, structured interaction graphs and symmetry sectors are given in Supplementary Sections~\ref{subsec:cyclic-selection}, \ref{sec:thermal-proof} and~\ref{sec:symmetry-sector-proof}, respectively.

\begin{figure*}[!t]
\centering
\includegraphics[width=\linewidth]{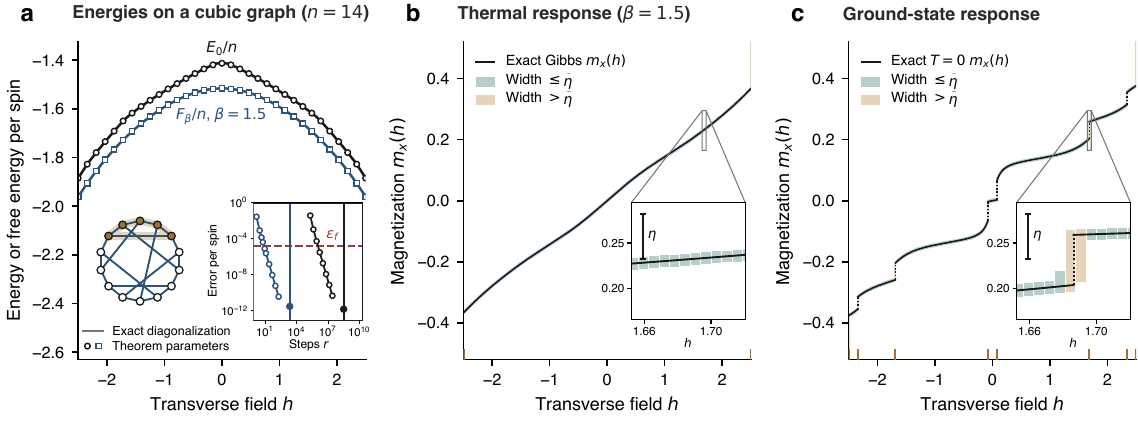}
\caption{\textbf{Energy estimates and response enclosures on a random cubic graph, with the parameters of the theorems.}
\textbf{a}, Ground-energy density $E_0/n$ and free-energy density $F_\beta/n$ at $\beta = 1.5$ of $H_G(h)$ in equation~\eqref{eq:main-expander} on the $14$-spin graph $G_{14}$ (left inset, with one frustrated five-cycle highlighted).
Lines show exact diagonalization, and markers at every 25th field grid point show the estimates from four-layer fourth-order imaginary-time products with a target error of $\varepsilon_f = 1/51{,}200$ per spin.
Right inset, largest error of the two estimates at four fields against the number of steps $r$, with $\varepsilon_f$ (dashed line) and the values of $r$ set by the theorem (vertical lines).
\textbf{b}, Enclosures of the thermal magnetization $m_x(h) = n^{-1}\sum_i \langle X_i \rangle$ at $\beta = 1.5$ on the $800$ field cells prescribed for $\eta = 1/20$ and $\ell_{\mathrm{exc}} = 1$.
Ticks on the field axis mark the cells wider than $\eta$, here the two end cells.
\textbf{c}, The same at zero temperature, where each of the six level crossings lies in cells wider than $\eta$.
The insets in \textbf{b} and \textbf{c} magnify the fields around the level crossing at $h \approx 1.686$.
Methods and Supplementary Section~\ref{subsec:numerical-response} give the parameters and numerical checks.}
\label{fig:validation}
\end{figure*}

\paragraph{A unified algorithmic framework.}
Estimating the ground-state energy or the partition function reduces to contracting a collection of small tensor networks (Fig.~\ref{fig:framework-overview}).
Depending on the task, the operator $A$ is a short product of local Hamiltonian factors or a linear combination of such products.
To describe a low-energy pure state, we select a column of $A$.
For Gibbs-state estimation, $A$ approximates $A_\beta=e^{-\beta H/2}$, whose squared Frobenius norm is the partition function $Z$.
For a positive product input operator $B=\bigotimes_i B_i$ and an observable $O$, we define the \emph{Gram trace}
\begin{align}
    G(A, B; O) &= \Tr(O A B A^\dagger).
    \label{eq:unified-framework-gram}
\end{align}
A single product $A$ gives one tensor network for this trace.
For a linear combination, expansion gives one network per pair of products, with the same $B$ and $O$ in every term.
With $B=I$, the thermal algorithm gives an approximate Gibbs state proportional to $AA^\dagger$, and its normalizer $G(A,I;I)$ estimates $Z$.
Taking $B=|y\rangle\langle y|$ selects the column $A|y\rangle$.
In either case, dividing $G(A,B;O)$ by its nonzero normalizer $G(A,B;I)$ gives the expectation of $O$.

At fixed locality, the network size grows only linearly with the combined product length, even when the factors span all $n$ spins.
For a local observable, a pair with $\ell$ factors gives $s=O(k\ell)$ binary wires because each factor contributes at most $2k$ indices.
Signed tensor crossing contracts this network in $2^{O(s/\sqrt{\log s})}$ time up to polynomial factors, using polynomial memory~\cite{Crossing26,OpenAI26,WuWang26}.
For the Gram traces and their contraction, we refer to Supplementary Section~\ref{sec:unified-framework}.

The randomized ground-state algorithm estimates the energy from the Gram trace $G(W,I;I)$ of a single sampled product $W$ of exponential filters and obtains a low-energy pure state from a random prefix (Methods).
For a deterministic bracket, we use linear filters and carry a price for each Hamiltonian term across blocks to penalize terms used more frequently than their target weights.
Choosing at each step the term with the largest difference between its penalty expectation in the current filtered state and its price balances the interaction weights.
We reset the filter operator to the identity at the start of each block, and its trace is nonincreasing within the block.
For fixed $\varepsilon>0$, blocks of length $L=O(n)$ suffice, giving short products of linear length and a lower bound on the ground-state energy.
To select a pure state, we take $A$ to be a cumulative cutoff component of the chosen filter polynomial.
Exact bivariate interpolation evaluates its Gram traces with polynomially many short-product contractions and lets us fix one input bit at a time to isolate a pure column whose energy lies within $\varepsilon M$ of the lower bound.
The resulting ground-state algorithm contracts polynomially many networks with $O(n)$ edges each in total time $2^{O(n/\sqrt{\log n})}$.

To approximate the Boltzmann operator, we express its square root $A_\beta$ as the mean of random products of local factors.
If the sampled length exceeds the cutoff, we take the sample to be the zero operator without drawing any filters.
We use the sample average $\widetilde{A}_\beta$ in place of $A_\beta$.
Forming $G(\widetilde{A}_\beta, B; O)$ includes the cross terms between distinct samples.
We bound the mean squared Frobenius norm of a sampled product by a multiple of $Z$ that decreases with the mean product length $L$.
Since $Z$ is the squared norm of the target, this controls the sample count even when $Z/2^n$ is exponentially small.
Longer products give larger tensor networks, but fewer pairs suffice for the same relative accuracy in $Z$ and trace-distance accuracy in the Gibbs state.
At $\beta M=O(n)$ and inverse-polynomial error, balancing these costs gives $O(n(\log n)^{1/4})$ edges per network and a total running time of $2^{O(n/(\log n)^{1/4})}$.
Regenerating each pair as needed keeps the memory polynomial.

We first compare the randomized estimators with exact results on small random cubic graphs.
For the ground-state energy, we test the estimator based on linear filters (Fig.~\ref{fig:randomized-estimators}a).
Across the four sizes from $10$ to $16$ spins, the median errors in units of $M$ show a similar dependence on the number of filters per spin.
To estimate the Gibbs state on $14$ spins at $\beta M=51.8$, we sample products with uncapped Poisson lengths.
At both mean lengths tested, the empirical root-mean-square relative Frobenius error of the sample average stays below the second-moment bound (Fig.~\ref{fig:randomized-estimators}b).
One average of $400$ products reproduces all $182$ two-spin $XX$ and $ZZ$ correlations of the Gibbs state to within $0.007$ (Fig.~\ref{fig:randomized-estimators}c).

For larger graphs, we estimate thermal correlations by contracting independent pairs of filter products directly.
We test random cubic graphs with up to $96$ spins at $\beta=0.12$, a high temperature at which a linked-cluster series supplies reference values.
With $262{,}144$ pairs per size, all $16$ nearest-neighbor correlations agree with these values to within $10^{-3}$ (Fig.~\ref{fig:randomized-estimators}d).
These contractions eliminate the indices in a greedy order in place of signed tensor crossing.
For the length schedule used in panel d, the median cost of a trace with $O=I$ is about $2^{11}$ multiplications per network at this temperature (Fig.~\ref{fig:randomized-estimators}e).
At $\beta=1$ on $48$ spins, we predict a median cost of $2^{47}$ multiplications from the greedy orders without executing the contractions (Fig.~\ref{fig:randomized-estimators}f).
These examples test the accuracy of the estimators and leave the subexponential running time to the proofs.

\paragraph{Other physical quantities.}
Our ground-state and thermal-state algorithms can also compute many other physical quantities.
We illustrate this with two examples, the many-body spectrum and the equilibrium response to an applied field.
We use the relation between energy-window counts and partition functions~\cite{BCGW22} to probe the spectrum.
Lowering the selected levels in an auxiliary Hamiltonian increases their Boltzmann weight, so our thermal algorithms can count levels even in exponentially sparse windows.
Our deterministic estimate lies between the true count and the count after widening each edge by the prescribed energy tolerance.
For a window containing at least one eigenvalue, the logarithm of its level count with multiplicities is the microcanonical entropy.
We also construct a mixed state concentrated in the widened window.
Its min-entropy can fall short of the original window's microcanonical entropy by at most the chosen tolerance.
Its compact description lets us evaluate local observables.

Counts below successive energy thresholds give a compact description of the entire ordered spectrum.
At fractional resolution $\Delta$, the deterministic algorithm for spins returns $O(1/\Delta)$ representative energies with integer multiplicities.
The multiplicities specify which ranks each energy represents, locating all $2^n$ ordered levels to within $\Delta M$.
For fixed locality and resolution, this construction uses subexponential time and polynomial space (Table~\ref{tab:comparison}).
A randomized algorithm estimates window counts to relative accuracy with the same allowance at the window edges.
Combining these estimates with cumulative counts gives the same simultaneous guarantee with high probability for spin systems and for fermions on the full Fock space.
The running time stays subexponential as $\Delta$ shrinks provided $1/\Delta=o((\log n)^{1/4})$.
When the local terms commute, the same shrinking resolution is available deterministically.

We bound the equilibrium response to an applied field using energy-density estimates at neighboring field strengths.
When the field enters the Hamiltonian linearly, the slope of the free energy per spin gives the thermal expectation per spin of the operator multiplying the field.
At zero temperature, the one-sided slopes of the ground-state energy per spin bound the response of every ground state, including at a level crossing.
For interactions of uniformly bounded degree and strength, we estimate the energy density deterministically on a field grid.
By concavity, the slopes between neighboring grid points and the errors in their energies give upper and lower response bounds throughout each cell~\cite{Shashiashvili05}.
The algorithm reports the cells whose response intervals are wider than requested and bounds their total length along the field axis by a prescribed tolerance.
For the spectral and response bounds, we refer to Supplementary Sections~\ref{sec:spectral-proof} and~\ref{subsec:response-proof}, respectively.

Figure~\ref{fig:validation} tests the response bounds on a random cubic graph with 14 spins.
On a nonbipartite expander graph $G=(V,E)$~\cite{HLW06} in a transverse field $h$, the Hamiltonian is
\begin{align}
    H_G(h) &= \sum_{(i, j) \in E} \left(X_i X_j + Z_i Z_j\right) - h \sum_{i \in V} X_i.
    \label{eq:main-expander}
\end{align}
Odd cycles frustrate the antiferromagnetic bonds.
Because the field enters with a minus sign, we negate the slope interval to bound the transverse magnetization per spin.
Using the energy estimates illustrated in Fig.~\ref{fig:validation}a, we obtain intervals that enclose the magnetization from exact diagonalization throughout the field range.
At inverse temperature 1.5, the magnetization interval has width at most 0.015 on every interior field cell (Fig.~\ref{fig:validation}b).
At zero temperature, all six level crossings fall in cells flagged by the algorithm (Fig.~\ref{fig:validation}c).

\section{Discussion}
\label{sec:main-outlook}
In this work, we show that classical computers can predict equilibrium properties of general local Hamiltonians in subexponential time and polynomial memory.
Breaking this exponential barrier changes how worst-case hardness results should be interpreted in many-body physics.
Our ground-state algorithm directly refutes the quantum gap exponential-time hypothesis~\cite{BGLGST25}, showing that constant-fraction ground-state energy estimation never requires exponential time at fixed locality.
Fixed-temperature \QMA-hardness reductions building on Bravyi et~al.~\cite{BCGW22} pad the problem with polynomially many auxiliary spins, so exponential hardness in the input size coexists with subexponential runtime in the spin count $n$.
Similarly, any polynomial-time reduction for the quantum PCP conjecture~\cite{QPCP13} from exponentially hard sparse Hamiltonians would have to expand the spin count superlinearly.
Beyond Hamiltonians, the same contraction routine approximates outputs of sparse quantum circuits with general few-qubit gates in subexponential time~\cite{Tulsyan26,GheorghiuGupte26,MeichanetzidisEtAl26}.

Our results also distinguish certifying global thermodynamics from predicting local correlations.
On arbitrary spin graphs, deterministic brackets certify ground and free energies without gapped paths from reference states~\cite{LiuPreskillHuang26} or lattice geometry~\cite{FawziFawziScalet25}, providing rigorous baselines for programmable quantum simulators.
A free-energy interval alone does not fix individual correlations, whereas our randomized thermal description approximates the Gibbs state itself and predicts local correlations on demand.

For future directions, lowering the finite-size crossover of Boolean crossing schemes~\cite{WuWang26} is a practical goal that could extend these contractions to lower temperatures in frustrated magnets and correlated fermions.
Theoretically, it remains open whether deterministic subexponential algorithms can match our randomized guarantee for fixed-temperature Gibbs states and partition functions of extensive models on arbitrary graphs.
More broadly, our crossing bounds rely on capturing physical properties through operator products whose length grows linearly or nearly linearly with $n$.
For general noncommuting Hamiltonians, resolving ground-state energies to high precision without a gap and following real-time dynamics to polynomial times appear to demand polynomially longer local products, where signed crossing no longer beats exponential Hilbert-space scaling.
Whether new classical representations can compress those regimes, central to quantum chemistry and far-from-equilibrium physics, or whether they mark the true onset of exponential quantum advantage remains open.

\setcitestyle{numbers,square,citesep={,}}
\bibliographystyle{naturemag}
\bibliography{references}

\section*{Data and Code availability}
The data and code used for this work will be available upon reasonable request.

\section*{Acknowledgements}
B.C. acknowledges the support by the CQT Young Researcher Career Development Grant (26-YRCDG-BC).
P.R. acknowledges support from the National Research Foundation, Singapore and A*STAR under its CQT Bridging Grant and its Quantum Engineering Programme under Grant No.~NRF2021-QEP2-02-P05, and from the National Research Foundation, Singapore through the National Quantum Office, hosted in A*STAR, under its Centre for Quantum Technologies Funding Initiative (S24Q2D0009).
F.P. acknowledges support from the Ministry of Education Singapore under Grant No.~SKI~2021\_07\_03, A*STAR under its MTC Young Individual Research Grant No.~H25-MRG3466 and the National Research Foundation, Singapore through the National Quantum Office, hosted in A*STAR, under its Advanced Quantum Algorithms and Solutions Funding Initiative (S25Q9DA001 and S25Q9DA002).

\section*{Author contributions}
N.G. conceived and led the project.
B.C. and N.G. developed the theory and the algorithms.
F.P. conducted numerical experiments.
All authors discussed the results and contributed to writing and revising the manuscript.

\section*{Competing interests}
The authors declare no competing interests.

\section*{AI usage declaration}
The authors independently originated the Gram trace approach and conceived the key intuition to combine it with tensor crossing. Gemini Carbon and OpenAI Astra were subsequently used only to assist with the theorem proofs. The authors thoroughly reviewed and independently verified all AI-assisted derivations and take full responsibility for the final manuscript.

\flushcolsend
\clearpage
\section{Methods}
\label{sec:methods}

\paragraph{Signed tensor crossing.}
Here, we review how tensor crossing~\cite{Crossing26,OpenAI26} contracts the bounded-degree networks for Gram traces exactly in $2^{o(s)}$ time and polynomial space, where $s$ is the number of binary wires.
Fixing the indices on a cut lets us contract the two sides independently.
If the cut crosses $w$ binary wires, we sum the product of the two contractions over $2^w$ assignments.
Consider the two crossed wires on the left of the signed crossing identity in Fig.~\ref{fig:framework-overview} as the diagonals of a square.
Place a subnetwork at each corner and add one wire along each side of the square (Supplementary Fig.~\ref{fig:crossing-identity}).
Every pair of corners is now connected, so a split into two pairs cuts four wires.
Label the four binary indices at the ends of the diagonals $a,b,c,d$ clockwise from the top left.
The diagonal wires enforce $a=c$ and $b=d$, and their combined weight satisfies the signed identity~\cite{Crossing26}
\begin{align}
    \delta_{ac}\delta_{bd} &= \delta_{ad}\delta_{bc} + (b-a)(d-c).
    \label{eq:methods-signed-crossing}
\end{align}
For example, when $a=d=0$ and $b=c=1$, the two terms on the right cancel, giving the zero weight required by the diagonal wires.
Inserting this identity gives a sum of two contractions, each with the same four perimeter wires.
In the first term, the vertical wires pair $a$ with $d$ and $b$ with $c$, so only the top and bottom perimeter wires cross the vertical cut.
In the second term, the arrows carry the signed weights $b-a$ along the top and $d-c$ along the bottom, so only the left and right perimeter wires cross the horizontal cut.

The full algorithm processes wires in batches to control the number of contractions.
Splitting $r$ crossings separately would generate $2^r$ terms, which is already exponential in $s$ when $r$ is proportional to $s$.
Polynomial interpolation modulo powers of two gives a decomposition into subexponentially many terms, each of which separates into smaller networks along its own balanced cut~\cite{OpenAI26,WuWang26}.
Chinese remaindering over small odd primes lifts these modular contractions to exact complex rational entries on bounded-degree networks with $s$ binary wires in deterministic $2^{O(s/\sqrt{\log s})}$ time up to polynomial factors.
Evaluating one branch of the recursion at a time keeps the space polynomial.
Table~\ref{tab:comparison} summarizes the resulting complexity bounds across the tasks and regimes described below.

\begin{table*}[!t]
\centering
\small
\renewcommand{\arraystretch}{1.24}
\caption{\textbf{Classical algorithms for local quantum Hamiltonians.}
All algorithms run in polynomial space for Hamiltonians of fixed locality on $n$ spins or fermionic modes, and $\Delta$ is the fractional spectral resolution.
On arbitrary interaction graphs of total interaction strength $M$, the first two rows give inverse-polynomial relative error in the partition function and inverse-polynomial trace distance to the Gibbs state.
The small-sector bound holds at fixed accuracy for particle-number, fermion-parity and total-spin sectors of dimension $d_P$ satisfying $\log d_P=O(\log n\sqrt{\log\log n})$.
Type denotes randomized (R) or deterministic (D).}
\label{tab:comparison}
\begin{tabular*}{\textwidth}{@{\extracolsep{\fill}}llllc@{}}
\toprule
\textbf{Task} & \textbf{Regime} & \textbf{System} & \textbf{Classical time} & \textbf{Type} \\
\midrule
Partition function and Gibbs state & $\beta M=O(n)$ & Spins or fermions & $2^{O(n/(\log n)^{1/4})}$ & R \\
 & $\beta M=O(\log n)$ & Spins & $\poly(n)$ & D \\
\addlinespace[3pt]
Ground state & Arbitrary interaction graph & Spins or fermions & $2^{O(n/\sqrt{\log n})}$ & D \\
 & Small symmetry sector & Spins or fermions & $\poly(n)$ & D \\
\addlinespace[3pt]
Free energy & Arbitrary interaction graph & Spins & $2^{O(n/\sqrt{\log n})}$ & D \\
\addlinespace[3pt]
Many-body spectrum & Fixed energy resolution & Spins & $2^{O(n/\sqrt{\log n})}$ & D \\
 & Shrinking energy resolution & Spins or fermions & $2^{O(n/(\Delta(\log n)^{1/4}))}$ & R \\
\addlinespace[3pt]
Equilibrium response & Bounded degree and strength & Spins or fermions & $2^{O(n/\sqrt{\log n})}$ & D \\
 & Logarithmic treewidth & Spins & $\poly(n)$ & D \\
\addlinespace[3pt]
Equilibrium and spectrum & Bounded-range spatial lattice & Spins & $\poly(n)$ & D \\
\bottomrule
\end{tabular*}
\end{table*}

\paragraph{Estimating the partition function.}
Now, we explain our central algorithmic idea by giving a randomized algorithm to estimate the partition function.
The key is to form a tensor network whose size is linear in the combined length of two sampled products and contract it by tensor crossing~\cite{Crossing26,OpenAI26}.
Recall that $H=\sum_j h_j$ is a $k$-local Hamiltonian on $n$ spins, and consider the regime $\beta\sum_j\|h_j\| = \Theta(n)$.
The goal is to estimate the partition function $Z=\Tr(e^{-\beta H})$ to inverse-polynomial relative error $\varepsilon$ with probability at least $1-\delta$, where $\log(1/\delta)=\poly(n)$.
Let $A_\beta=e^{-\beta H/2}$ and then $Z = \Tr(A_{\beta} A_{\beta}^{\dagger})$.
We are going to sample a product of local operators called \emph{filters} whose mean is $A_\beta$.

The sequence of local filters is sampled as follows.
For exact arithmetic, we bound each nonzero term norm $\|h_j\|$ within a factor of three by a positive rational weight.
We write $M$ for the sum of these weights and set each sampling probability $p_j$ to the $j$th weight divided by $M$, so $\|h_j\|\le p_j M$ and $M=\Theta(\sum_j\|h_j\|)$.
Let $L$ be the mean sequence length and define the local filter $C_j:=I-\beta h_j/(2Lp_j)$ from Hamiltonian terms for each $j$.
Then, sample $j$ with probability $p_j$.
The mean of the filter is $\bbE_j C_j=I-\beta H/(2L)$.
The length $\ell$ of the sequence is drawn from a Poisson distribution with mean $L$.
Perform the sampling independently for $\ell$ times and the product is given by $W=C_{j_\ell}\cdots C_{j_1}$.
At fixed $\ell$, independence gives $\bbE[W\mid\ell]=(I-\beta H/(2L))^\ell$.
Taking a further expectation over the Poisson length gives $\bbE W=A_\beta$, even for noncommuting terms.

Next, we define an estimator of $Z$ by $X = \Tr(W_1 W_2^{\dagger})$, where $W_1$ and $W_2$ are independent products sampled as above.
This estimator is unbiased since $\bbE X=\Tr(A_\beta A_\beta^\dagger)=Z$.
To analyze its variance, we prove a second-moment bound $\bbE\|W\|_F^2\le e^\nu Z$, where $\nu:=(\beta M)^2/(4L)$.
Then, by the Cauchy--Schwarz inequality, we have $\bbE|X|^2\le e^{2\nu} Z^2$, which bounds the variance of $\Real X$.
By Chebyshev's inequality, taking the real part of the mean over $O(e^{2\nu}/\varepsilon^2)$ independent pairs gives relative error at most $\varepsilon/2$ with probability at least $7/8$.
Taking the median of these real batch means across $O(\log(1/\delta))$ independent batches boosts the success probability to $1-\delta$.
Since we take $\beta M = \Theta(n)$, the sample complexity is exponential in $O(n^2/L)$.

Each estimator $X$ is computed by contracting a tensor network.
Since each local filter is $k$-local and untouched spins factor out as scalar traces, the trace $\Tr(W_1 W_2^{\dagger})$ of two products of combined length $\ell$ forms a Boolean tensor network with $O(k\ell)$ binary wires.
To estimate $Z$, we set $O=I$ in the layout of Fig.~\ref{fig:framework-overview}b.
The upper branch carries $W_1$ and the lower branch carries the adjoint of the independent sample $W_2$.
Using tensor crossing, the network can be contracted in $2^{O(\ell/\sqrt{\log\ell})}$ time up to polynomial factors and in polynomial space at fixed $k$.

The total time complexity is determined by the sequence length.
Increasing the length reduces the number of pairs needed but increases the cost of each contraction.
To balance the two costs, we take the mean length $L$ to be $\Theta(n(\log n)^{1/4})$.
To sample with finite binary coins, we truncate the Poisson distribution at length $O(L)$ and round the sampling probabilities downward to dyadic rationals, sending the leftover probability mass to the zero operator.
This shifts $\bbE X$ by at most $\varepsilon Z/16$, and discarding batches that exceed a contraction budget guarantees worst-case total time $2^{O(n/(\log n)^{1/4})}$.

\paragraph{Approximating the Gibbs states.}
The same filter products give a polynomial-size classical description of the Gibbs state $\rho_\beta=A_\beta A_\beta^\dagger/Z$, which can then be used to compute expectations of local observables.
We sample $N$ pairwise independent filter sequences as above and estimate $A_\beta$ by the average of their products, $\bar W=N^{-1}\sum_{i=1}^N W_i$.
For the ideal Poisson sampler, $\bbE\bar W=A_\beta$ and the second-moment bound gives $\bbE\|\bar W-A_\beta\|_F^2\le e^\nu Z/N$.
Discretization shifts the mean product by at most $(\varepsilon/32)\|A_\beta\|_F$ in Frobenius norm and preserves the second-moment bound $e^\nu Z$.
For $N$ at least a sufficiently large constant multiple of $e^\nu/\varepsilon^2$, a batch meets the length budget and its average lies within $(\varepsilon/16)\|A_\beta\|_F$ of the finite-bit mean with probability at least $7/8$.
To boost the success probability to $1-\delta$, we draw $O(\log(1/\delta))$ independent batches and set the averages of batches exceeding the budget to zero.
Among the batches that meet the budget, we select the average $\widetilde A_\beta$ with the smallest median Frobenius distance across the batches.
When a strict majority meet both bounds, the selected average has relative Frobenius error at most $3\varepsilon/16+\varepsilon/32<\varepsilon/4$.
Then, normalizing $\widetilde A_\beta\widetilde A_\beta^\dagger$ by its trace $\widehat{Z}=\Tr(\widetilde A_\beta\widetilde A_\beta^\dagger)$ estimates $Z$ to relative error $\varepsilon$ and gives a state within trace distance $\varepsilon/4$ of $\rho_\beta$.
Constructing this description uses the same tensor-network contractions as in the partition-function estimation.
Inserting a local observable into the networks for $\Tr(\widetilde A_\beta\widetilde A_\beta^\dagger)$ and dividing by $\widehat{Z}$ gives its expectation value.
Conditioning one spin at a time uses $n+1$ Gram traces to sample the constructed state's computational-basis distribution to any prescribed total variation error.
Regenerating the filter products from short pairwise-independent seeds keeps the space polynomial, and the same choice of $L$ gives $2^{O(n/(\log n)^{1/4})}$ time.
Placing a two-dimensional Majorana sign grid on the active modes gives the same runtime for parity-conserving fermions.
At high temperatures with $\beta M=o(n)$ or under weak noncommutativity, deterministic Pauli and Suzuki expansions eliminate random sampling altogether.
See Supplementary Sections~\ref{sec:gibbs-history-proof} and~\ref{sec:fermion-sign-proof} for the thermal constructions and error bounds.

\paragraph{Estimating the ground-state energy.}
This filter-network framework also gives a randomized algorithm to estimate the ground-state energy $E_0(H)$.
Our goal here is to estimate $E_0(H)$ to additive error $\varepsilon M$ with probability at least $1-\delta$.
We first shift and rescale the Hamiltonian so that the energy interval lies in $[0, 1]$.
Write $H_+=(I+H/M)/2$ and $\lambda=E_0(H_+)$, so that $E_0(H)=M(2\lambda-1)$.
It therefore suffices to estimate $\lambda$ to additive error $\varepsilon/2$.
Now, look at the partition function $Z_b=\Tr(e^{-bH_+})$ for the new Hamiltonian $H_+$, where $b>0$ is the inverse temperature.
Since $e^{-b\lambda} \le Z_b \le 2^n e^{-b\lambda}$, the ratio $\ln(2^n/Z_b)/b$ lies in the interval $[\lambda, \lambda+n\ln 2/b]$.
Thus, computing $Z_b$ gives an estimate of $\lambda$ to within $n\ln 2/b$.
This reduces the ground-state energy estimation to estimating the partition function.
To estimate $\ln Z_b$, we again factor $e^{-bH_+}=e^{-bH_+/2}e^{-bH_+/2}$ and sample a product of local filters.

The sampling process is as follows.
Let $u$ be a random variable drawn from the logistic distribution with probability density $\pi/[2(1+\cosh(\pi u))]$.
For each term $h_j$ in the Hamiltonian $H$, define the local penalty $q_j:=(I+h_j/(p_j M))/2$ using the same sampling probabilities $p_j$ as above.
These penalties satisfy $0\preceq q_j\preceq I$ with mean $\bbE_j q_j=H_+$.
Define the exponential filter $J_j:=e^{-\eta(1+iu)q_j}$ for each $j$, where $0<\eta\le 1/4$.
Each filter combines imaginary-time and real-time evolution, both generated by the local Hamiltonian terms.
The sequence length $L$ is fixed and we draw $j_1,\ldots,j_L$ independently from the distribution $p$.
This gives a product $W=J_{j_L}\cdots J_{j_1}$ for each sequence. 

Next, define an estimator of $Z_b$ by $Y=\Tr(WW^\dagger)$, which also gives an estimator for the ground-state energy $\widehat{\lambda} = \ln(2^n/Y)/b$.
The inverse temperature $b$ is set to $2\eta L$.
We will bound the error by bounding $|\ln Y-\ln Z_b|$.
For fixed $u$, the sampled filters are independent.
Applying the second-moment bound to $W$ and then averaging over $u$ gives the upper bound $\bbE Y\le e^{2L\eta^2}Z_b$.
For the lower bound, we use the multivariate Golden--Thompson inequality~\cite{SBT17} and Jensen's inequality to get $\bbE[\ln Y]\ge\ln Z_b$.
Altogether, we have $\bbE|\ln Y-\ln Z_b| \le 4L\eta^2+2\ln 2$.
Since exactly computing $\ln Z_b$ introduces an additive error $n \ln 2/b$ to $\lambda$, we have $\bbE|\widehat{\lambda}-\lambda|\le 2\eta+(n+2)\ln 2/(2\eta L)$ by the triangle inequality.

Each estimator $Y$ can be computed by contracting a tensor network.
Here, we again use the layout of Fig.~\ref{fig:framework-overview}b with $O=I$, pairing $W$ on the upper branch with its own adjoint $W^\dagger$ on the lower branch.
Since each of the $2L$ filters is $k$-local, the active network has $O(kL)$ binary wires.
Tensor crossing contracts the resulting network in polynomial space and $2^{O(L/\sqrt{\log L})}$ time up to polynomial factors at fixed $k$.

The total running time depends on the sample complexity and the contraction time complexity.
We choose the step size $\eta=\Theta(\varepsilon)$ and the sequence length $L=\Theta(n/\varepsilon^2)$ so that $\bbE|\widehat{\lambda}-\lambda|\le\varepsilon/6$.
By Markov's inequality, one sampled sequence then gives $|\widehat{\lambda}-\lambda|\le\varepsilon/2$ with probability at least $2/3$.
We take the median of $O(\log(1/\delta))$ independent estimates as the final $\widehat{\lambda}$, giving the same accuracy with probability at least $1-\delta$.
Returning to the energy units of $H$, the rescaled estimate $M(2\widehat{\lambda}-1)$ lies within $2M|\widehat{\lambda}-\lambda|\le\varepsilon M$ of $E_0(H)$ on the same event.
For fixed $k$ and $\varepsilon$, the sequence length is $O(n)$, so the total running time on polynomial-size inputs is $2^{O(n/\sqrt{\log n})}\log(1/\delta)$.
Contracting the networks one at a time uses polynomial space.

We can also estimate $E_0(H)$ deterministically and certify an energy interval using linear filters built from the same local penalties $q_j$.
The product of $t$ linear phase filters is a polynomial, and $B_{t,j}$ denotes the sum of its coefficients through degree $j$.
Averaging the product times its adjoint against the Poisson kernel gives a sum of $B_{t,j}B_{t,j}^\dagger$ with geometric weights.
To keep the network length at $L=\Theta(n/\varepsilon^2)$ even when $H$ has $m\gg n$ terms, we reset the filter operator after each block of $L$ steps.
Across $\Theta(L+m/\varepsilon^2)$ total steps, a persistent rational price vector tracks how often each term has been chosen relative to $p_j$.
At each step, we select the term maximizing its penalty expectation in the current filtered state minus its price.
The best intermediate filtered state gives an upper bound on $E_0(H)$, and the block trace drops together with the price updates certify a lower bound within $\varepsilon M$ of it.
For fixed $k$ and $\varepsilon$, this deterministic algorithm runs in $2^{O(n/\sqrt{\log n})}$ time and polynomial space for spins and parity-conserving fermions.
For a sector of dimension $d_P$ defined by particle-number conservation, fermion parity or global $SU(2)$ symmetry, local symmetry twirling and fugacity or character interpolation reduce the filter length to $\Theta(\varepsilon^{-2}\log(2d_P))$, giving polynomial time at fixed accuracy when $d_P=\poly(n)$.

\paragraph{Approximating the ground states.}
The same sequence of exponential filters gives a polynomial-size classical description of a low-energy pure state.
Independently of the sequence, we draw $t$ uniformly from $\{0,\ldots,L-1\}$ and take the product $A=J_{j_t}\cdots J_{j_1}$ of the first $t$ filters, with $A=I$ for $t=0$.
At each step, the decrease in log trace controls the expectation of the sampled penalty in the preceding state.
For the ideal filters, averaging over the sequence and the stopping point $t$ gives $\bbE\Tr(H\rho_t)\le E_0(H)+\varepsilon M/3$ for the mixed state $\rho_t=AA^\dagger/\Tr(AA^\dagger)$.
We sample a computational-basis string $x$ with probability $\|A|x\rangle\|_2^2/\Tr(AA^\dagger)$ and return the normalized column $|\phi\rangle=A|x\rangle/\|A|x\rangle\|_2$.
Since $AA^\dagger=\sum_x A|x\rangle\langle x|A^\dagger$, the mean energy of the sampled column at fixed $A$ is $\Tr(H\rho_t)$.
By Markov's inequality, $\langle\phi|H|\phi\rangle\le E_0(H)+\varepsilon M$ with probability at least $2/3$.
Rounding the sampled shift and local exponentials to polynomial precision and sampling the column index $x$ to total variation error at most $1/32$ preserve the $2/3$ success probability.
Sampling one spin at a time uses $n+1$ tensor-network contractions.
Storing the filters in $A$ together with the string $x$ and the squared column norm specifies $|\phi\rangle$ and lets one further contraction evaluate any local expectation.
Selecting the lowest-energy state among $O(\log(1/\delta))$ independently generated candidates raises the success probability to at least $1-\delta$ within the same time and space bounds as the ground-state energy estimate.

In the deterministic algorithm, the selected filtered state is a convex mixture of states obtained by normalizing the nonzero operators $B_{t,j}B_{t,j}^\dagger$ at the selected step $t<L$.
Bivariate polynomial interpolation evaluates all cutoff energies simultaneously from polynomially many contractions and picks a cutoff state of no higher energy.
Conditioning one input spin at a time and keeping the lower-energy branch then deterministically extracts a pure column $|\phi\rangle$ within the certified ground-state interval.

\paragraph{Estimating the free energy.}
At any inverse temperature $\beta>0$, our goal is to estimate the free energy $F_\beta(H)=-\ln Z_\beta(H)/\beta$ to additive error $\varepsilon M$ with probability at least $1-\delta$.
Here, $Z_\beta(H)=\Tr(e^{-\beta H})$ is the partition function, and an additive error of $\beta\varepsilon M$ in $\ln Z_\beta(H)$ gives an additive error of $\varepsilon M$ in $F_\beta(H)$.
This allows a multiplicative factor of $e^{\beta\varepsilon M}$ in the partition-function estimate and lets us use shorter filter sequences.

Depending on the error $\beta\varepsilon M$, we sample a product $W$ of either the partition-function filters $C_j$ or the ground-state energy filters $J_j$.
In either case, one tensor-network contraction gives $Y=\Tr(WW^\dagger)$ for the sampled product.
When the allowed error $\beta\varepsilon M$ is small, we use the Poisson-length sequence from the partition-function algorithm.
Since $Y=\|W\|_F^2$ and $Z_\beta(H)=\|A_\beta\|_F^2$, the relative Frobenius error of $W$ with respect to $A_\beta$ controls $|\ln Y-\ln Z_\beta(H)|$.
By the second-moment bound, a mean length of $O(\varepsilon^{-2})$ makes this log error at most $\beta\varepsilon M/2$ with constant probability.
We return $-\ln Y/\beta$ for $Y>0$ and zero for a discarded sequence.
When the allowed error $\beta\varepsilon M$ is large, we use the exponential filters from the ground-state energy algorithm with the shared logistic variable $u$ and $b=2\eta L=2\beta M$.
Then, $\ln Y$ estimates $\ln Z_b$ for $H_+$, and $H=M(2H_+-I)$ gives $Z_\beta(H)=e^{\beta M}Z_b$.
We therefore return $-(\ln Y+\beta M)/\beta$.
In this regime, the constant $2\ln 2$ in the bound on $\bbE|\ln Y-\ln Z_b|$ is already small compared with $\beta\varepsilon M$.
We choose $L=\Theta(\beta M/\varepsilon)$ to make the remaining term $4(\beta M)^2/L$ small on the same scale.

We cap the inverse temperature before sampling so that a sequence of length $O(n)$ suffices at fixed $\varepsilon$.
The entropy of $n$ spins is at most $n\ln 2$, which gives $E_0(H)-n\ln 2/\beta\le F_\beta(H)\le E_0(H)$.
Once $\beta$ exceeds $\Theta(n/(\varepsilon M))$, capping $\beta$ at that scale in both the filter selection and the estimator shifts $F_\beta(H)$ by only a small fraction of $\varepsilon M$.
A sequence of length $O(\varepsilon^{-2}+\beta M/\varepsilon)$, capped at $O(n/\varepsilon^2)$, therefore estimates $F_\beta(H)$ to error at most $\varepsilon M$ with probability at least $3/4$.
Taking the median of $O(\log(1/\delta))$ independent estimates raises the success probability to at least $1-\delta$.
For fixed $k$ and $\varepsilon$, the total running time on polynomial-size inputs is $2^{O(n/\sqrt{\log n})}\log(1/\delta)$ and the space is polynomial, uniformly in $\beta$.

For spin Hamiltonians, we can also compute a deterministic free-energy interval and a variational state on the original spins.
At sufficiently low temperature, the entropy bound converts the deterministic ground-state energy interval into a free-energy interval, and the same pure state supplies a variational upper bound.
At higher temperatures, we group spins into bands of comparable incident interaction strength separated by small deleted weight gaps.
For strongly coupled bands, we distribute the interactions among copies to bound the total strength acting on each copy while keeping the added replica entropy small.
Deterministic sparsification in a single-spin Pauli frame then approximates the replicated Hamiltonian by $O(n)$ local terms.
Across $O(1)$ imaginary-time slices, a rounded symmetric Suzuki product forms the exact Boltzmann operator of a nearby effective Hamiltonian.
We compute the effective free energy from its trace and map the corresponding Gibbs state back to a state $\sigma$ on the original spins by uniform replica selection.
Bounding the free-energy shift at each step certifies a lower bound on $F_\beta(H)$ within $\varepsilon M$ of the variational free energy $\Tr(H\sigma)-S(\sigma)/\beta\ge F_\beta(H)$.
For fixed $k$ and $\varepsilon$, this deterministic algorithm runs in $2^{O(n/\sqrt{\log n})}$ time and polynomial space at every positive temperature.
When the interactions commute or have small noncommuting weight, the same sparsification applies directly on the original spins without replication.
The ground-state and free-energy bounds are proved in Supplementary Section~\ref{sec:uniform-classical}.

\paragraph{Resolving the many-body spectrum.}
To count eigenstates in a target energy interval at fractional resolution $\Delta$, we widen each endpoint by $\Delta M$ and form a polynomial penalty in $H/M$ that is small on the interval and near one outside its widening.
At fixed $\Delta$, this penalty has constant degree and fixed locality, so running the deterministic free-energy algorithm across $O(\log n)$ inverse temperatures produces candidate low-penalty states.
In a sparse spectral tail, an additive free-energy error could exceed the microcanonical entropy unless widening increases the level count.
Weak single-spin depolarization shifts local energies only slightly, and hypercontractivity shows that widening a band reduces its entropy deficit by a fixed fraction when the initial deficit is sufficiently large.
Filtering the best accepted candidate with a sharper passband polynomial gives a rough count between the true count and $1+\varepsilon$ times the widened count.
Whenever the target interval contains at least one eigenvalue, the filtered state puts weight at least $1-\varepsilon$ in the widened interval and has largest eigenvalue at most $1+\varepsilon$ divided by the true count.

Locating all $2^n$ ordered levels simultaneously also requires cumulative counts that stay consistent across bulk thresholds where level counts reach order $2^n$.
We smooth each spectral step on scale $\Theta(\Delta)$ so that the counting error scales with the local level density near the threshold.
Sequentially depolarizing all but the $O(1/\Delta^2)$ most strongly coupled spins leaves an operator on those spins.
We approximate this operator by a constant-size matrix and use exact Gaussian elimination to count its eigenvalues at or above $1/2$.
The resulting fraction estimates the cumulative density of states.
Combining these cumulative estimates with two rough window probes per cell locates every ordered eigenvalue within $\Delta M$ in deterministic $2^{O(n/\sqrt{\log n})}$ time at fixed $k$ and $\Delta$.
For shrinking resolution $1/\Delta=o((\log n)^{1/4})$, tiling the target interval with a positive lifted Fej\'er kernel and averaging short Poisson stages over frequency gives randomized counts between $1-\varepsilon$ times the true count and $1+\varepsilon$ times the widened count.
At inverse-polynomial $\varepsilon$ and $\log(1/\delta)=\poly(n)$, this takes $2^{O(n/(\Delta(\log n)^{1/4}))}$ time.
Combining constant-accuracy probes with smoothed cumulative counts resolves all $2^n$ ordered levels in the same time for spins and across the full fermionic Fock space.
For commuting spin interactions, deterministic generating polynomials resolve the spectrum in $2^{o(n)}$ time across the same shrinking-width regime.

\paragraph{Equilibrium response and numerical calculations.}
A field derivative is sensitive to small errors in the energy at either end of a field interval.
Concavity lets us turn these errors into bounds on the response.
For a Hamiltonian $H(h)=H_0-h\sum_i X_i$ in a transverse field $h$, write $f(h)$ for the ground-energy density at zero temperature or the free-energy density at positive temperature.
The transverse magnetization per spin is $-f'(h)$ wherever the derivative exists.
At a zero-temperature level crossing, the one-sided slopes bound the full range of ground-state magnetizations after the sign change.

We estimate $f$ on a uniform field grid.
For bounded interaction degree and strength, symmetric local products yield the energy density of a nearby effective Hamiltonian with a controlled error per site for spins and parity-conserving fermions.
If each grid value has error at most $\varepsilon_f$, a secant over one field step $\Delta h$ has error at most $2\varepsilon_f/\Delta h$.
On each interior cell concavity places every supporting slope between the preceding and following exact secant slopes.
We subtract the secant error from the estimated lower bound and add it to the estimated upper bound.
Negating the resulting interval encloses the magnetization.
The exact secant slopes are nonincreasing across the grid and have bounded total variation.
This limits the total length of cells wider than $\eta$ to at most $\ell_{\mathrm{exc}}$.
For spin graphs of treewidth $O(\log n)$, variable elimination contracts these local products in deterministic polynomial time at fixed accuracy.
On $\mathbb{Z}^\nu$ lattices with fixed-range spin interactions, shifted cubical cuts compute equilibrium energies up to $1/\varepsilon=O((\log n)^{1/\nu})$ and ordered levels up to $1/\Delta=O((\log n)^{1/\nu})$ in deterministic polynomial time.

Supplementary Fig.~\ref{fig:single-spin-secants} illustrates the construction by rounding the exactly known energy of a single spin before taking secants.
Figure~\ref{fig:validation} uses 14 interacting spins on a random cubic graph of girth five whose adjacency spectrum satisfies the Ramanujan bound.
Both the field grid at tolerance $\varepsilon_f = 1/51{,}200$ and the Suzuki product parameters follow the theoretical prescription for $\eta = 1/20$ and $\ell_{\mathrm{exc}} = 1$ on $h \in [-2.5, 2.5]$.
Exact diagonalization enters only as the reference curve and in the checks.
We evaluate the products by dense matrix arithmetic in double precision in place of rational gate synthesis and exact network contraction.
Extended-precision checks at $h = 3/4$ confirm floating-point rounding below $10^{-11}$ per spin, well below $\varepsilon_f \approx 2 \times 10^{-5}$.
At $\beta=1.5$ the magnetization is confined to an interval of width at most $0.015$ on every interior field cell.
At zero temperature the reported wide cells contain all six level crossings.
Supplementary Section~\ref{sec:numerical-examples} gives the graph definitions and numerical checks for all benchmark figures.

\flushcolsend
\onecolumn
\normalsize
\appendix
\pagenumbering{arabic}
\titleformat{\section}{\sffamily\bfseries\fontsize{16}{19}\selectfont}{}{0pt}{}
\titleformat{\subsection}{\sffamily\bfseries}{\thesubsection}{.6em}{}
\section*{Supplementary Information}
\phantomsection
\label{sec:supplement}\label{sec:methods-roadmap}
\renewcommand{\thesection}{S\arabic{section}}
\titleformat{\section}{\sffamily\bfseries\large}{\thesection}{.6em}{}
\setcounter{figure}{0}
\setcounter{table}{0}
\setcounter{equation}{0}
\renewcommand{\theequation}{S\arabic{equation}}
\renewcommand{\theHequation}{S\arabic{equation}}
\captionsetup[figure]{name=Supplementary Fig.}
\captionsetup[table]{name=Supplementary Table}

\startcontents[supplement]
\printcontents[supplement]{}{1}[2]{}
\medskip
\clearpage

\section{Problem setup and preliminaries}
\label{sec:prelim}

\paragraph{Local Hamiltonians.}
We consider a system of $n \ge 1$ spin-$1/2$ particles, referred to as spins and indexed by $[n]$, where $[r] = \{1, \dots, r\}$ for integers $r \ge 1$.
The support $\supp(h) \subseteq [n]$ of an operator $h$ is the smallest subset of spins outside which $h$ acts as the identity.
For a fixed integer locality $k \ge 1$, a $k$-local Hamiltonian $H$ on $[n]$ is a sum of $m \ge 1$ Hermitian terms
\begin{align}
H &= \sum_{j=1}^m h_j, \qquad \supp(h_j) \subseteq V_j \subseteq [n], \qquad |V_j| \le k.
\label{eq:k-local-ham}
\end{align}
No spatial geometry, degree bound, commutation condition, spectral gap or guiding state is assumed beyond the hypotheses stated in each result.
A scalar multiple $cI$ has empty support $V_j = \varnothing$ and shifts all eigenvalues and the free energy by $c$ without changing any eigenstate or Gibbs state.
Scalar offsets may therefore either be separated out beforehand, leaving traceless or nonempty-support interaction terms with $1 \le |V_j| \le k$, or kept as an empty-support term when sampling a shifted operator.

Input parameters and the real and imaginary parts of local operator tables in the computational basis are given in binary as ratios of integers with positive denominators.
We write $\ell_{\mathrm{in}}$ for the total bit length of the Hamiltonian and input parameters.
Time and space bounds count bit operations and working bits, and all rational tensor-network contractions are evaluated exactly without rounding error.

\paragraph{Operators and norms.}
We write $\ln$ for the natural logarithm and $\log$ for the base-$2$ logarithm.
For an operator $A$, $\|A\| = \|A\|_\infty$ is the operator norm and $\|A\|_p = (\Tr[(A^\dagger A)^{p/2}])^{1/p}$ is the Schatten $p$-norm for $1 \le p < \infty$, including the trace norm $\|A\|_1$ and the Frobenius norm $\|A\|_F = \|A\|_2$.
For vectors, $\|\cdot\|_2$ denotes the Euclidean norm.
On $n$ spins, $\mathrm{tr}_n A = 2^{-n}\Tr A$ is the normalized trace and $I$ is the identity operator.
For Hermitian operators $A$ and $B$ on the same space, $A \preceq B$ means that $B - A$ is positive semidefinite.
Throughout the Supplementary Information, implicit constants in asymptotic notation and degrees of polynomial factors may depend on the fixed locality $k$ together with any additional fixed parameters specified in a given result.
In complexity bounds, logarithms and size or interaction scales are taken to be at least one.

\paragraph{Equilibrium quantities.}
For a Hermitian operator $A$ on a $d$-dimensional space, $E_0(A) \le \dots \le E_{d - 1}(A)$ list its eigenvalues in nondecreasing order, so $E_0(H)$ is the ground-state energy of $H$.
At inverse temperature $\beta > 0$, the partition function is $Z = Z_\beta(H) = \Tr(e^{-\beta H})$, the free energy is $F_\beta(H) = -\beta^{-1}\ln Z$ and the Gibbs state is $\rho_\beta = \rho_\beta(H) = e^{-\beta H}/Z$.
For density matrices $\sigma$ and $\rho$ on the same space, $S(\sigma) = -\Tr(\sigma\ln\sigma)$ is the von Neumann entropy and $\tfrac{1}{2}\|\sigma - \rho\|_1$ is the trace distance.
When $\rho$ is positive definite, $D(\sigma\,\|\,\rho) = \Tr(\sigma(\ln\sigma - \ln\rho))$ denotes the relative entropy.
For probability distributions $p$ and $q$ on a finite set, $\tfrac{1}{2}\sum_x |p(x) - q(x)|$ is the total variation distance.
We reserve $\varepsilon$ for target accuracy and $\delta$ for the failure probability of randomized algorithms.

\paragraph{Normalized Hamiltonian.}\label{subsec:thermal-scope}
After dropping any zero terms, we assume $h_j \ne 0$ for all $j \in [m]$, as $H = 0$ is immediate.
An exact operator norm $\|h_j\|$ need not be rational, so we compute a rational weight $w_j \in [\|h_j\|, 3\|h_j\|)$ in polynomial time.
Whenever a rational bound in this range is not already supplied, we evaluate the local trace $\Tr_{V_j}(h_j^{2k})$ on $V_j$.
Because $|V_j| \le k$, this trace satisfies $\|h_j\|^{2k} \le \Tr_{V_j}(h_j^{2k}) \le 2^k \|h_j\|^{2k}$, so $[\Tr_{V_j}(h_j^{2k})]^{1/(2k)}$ lies in $[\|h_j\|, \sqrt{2}\|h_j\|]$ and the least power of two whose $2k$th power is at least $\Tr_{V_j}(h_j^{2k})$ lies in $[\|h_j\|, 2\sqrt{2}\|h_j\|] \subset [\|h_j\|, 3\|h_j\|)$.
As noted in Methods, we keep the symbol $M = \sum_{j=1}^m w_j > 0$ throughout the Supplementary Information for the total interaction strength, defined as the sum of these rational weights, and set $p_j = w_j/M$.
Then $p_1, \dots, p_m$ form a rational probability distribution with $p_j M \in [\|h_j\|, 3\|h_j\|)$, and $\bar{h}_j = h_j/(p_j M)$ writes the normalized Hamiltonian as
\begin{align}
\bar{H} &= \frac{H}{M} = \sum_{j=1}^m p_j\bar{h}_j, \qquad -I \preceq \bar{h}_j \preceq I.
\label{eq:norm-proxy}
\end{align}
Since $\sum_{j=1}^m \|h_j\| \le M < 3\sum_{j=1}^m \|h_j\|$, dividing a target tolerance by $3$ converts any additive guarantee stated in units of $M$ into the same guarantee in units of $\sum_{j=1}^m \|h_j\|$.

\paragraph{Thermodynamic and matrix inequalities.}
The next two lemmas record standard free-energy and operator inequalities used across the proofs.

\begin{lemma}[Thermodynamic bounds]
\label{lem:shared-thermo}
Let $H$ and $H'$ be Hamiltonians on $n$ spins and let $\beta > 0$.
\begin{enumerate}
\item[(a)] Every density matrix $\sigma$ on $n$ spins satisfies
\begin{align}
\Tr(H\sigma) - \frac{S(\sigma)}{\beta} &= F_\beta(H) + \frac{D(\sigma\,\|\,\rho_\beta(H))}{\beta} \ge F_\beta(H), \nonumber\\
E_0(H) - \frac{n\ln 2}{\beta} &\le F_\beta(H) \le E_0(H),
\label{eq:shared-thermo-gibbs}
\end{align}
with equality $D(\sigma\,\|\,\rho_\beta(H)) = 0$ if and only if $\sigma = \rho_\beta(H)$.
\item[(b)] For $\zeta = \|H - H'\|$, the ground-state and free energies obey $|E_0(H) - E_0(H')| \le \zeta$ and $|F_\beta(H) - F_\beta(H')| \le \zeta$, and the state $\sigma = \rho_\beta(H')$ satisfies
\begin{align}
F_\beta(H) \le \Tr(H\sigma) - \frac{S(\sigma)}{\beta} &\le F_\beta(H') + \zeta \le F_\beta(H) + 2\zeta, \qquad
\ln\|\sigma\| \le \beta(F_\beta(H') + \zeta - E_0(H)).
\end{align}
\item[(c)] For any orthogonal projector $P$ of rank $d_P \ge 1$ commuting with $H$, let $E_{0,P}(H)$ be the smallest eigenvalue of $H$ on the range of $P$.
The projected thermal state $\rho_{\beta,P} = Pe^{-\beta H}P/\Tr(Pe^{-\beta H})$ satisfies
\begin{align}
\Tr(H\rho_{\beta,P}) &\le E_{0,P}(H) + \frac{\ln d_P}{\beta}.
\label{eq:sector-cooling-bound}
\end{align}
\end{enumerate}
\end{lemma}

\begin{proof}
Because $\ln\rho_\beta(H) = -\beta H - (\ln Z_\beta(H))I$, the definition $D(\sigma\,\|\,\rho_\beta(H)) = -S(\sigma) - \Tr(\sigma\ln\rho_\beta(H))$ gives the variational identity in \cref{eq:shared-thermo-gibbs}, where $D(\sigma\,\|\,\rho_\beta(H)) \ge 0$ vanishes if and only if $\sigma = \rho_\beta(H)$~\cite{BCGW22}.
On a ground state this inequality gives $F_\beta(H) \le E_0(H)$, while at $\sigma = \rho_\beta(H)$ the bounds $\Tr(H\rho_\beta(H)) \ge E_0(H)$ and $S(\rho_\beta(H)) \le n\ln 2$ give the lower bound in \cref{eq:shared-thermo-gibbs}.
In part~(b), $|\Tr(H\omega) - \Tr(H'\omega)| \le \zeta$ holds for every density matrix $\omega$.
Minimizing $\Tr(H\omega)$ and $\Tr(H\omega) - \beta^{-1}S(\omega)$ over $\omega$ bounds $|E_0(H) - E_0(H')|$ and $|F_\beta(H) - F_\beta(H')|$ by $\zeta$.
At $\sigma = \rho_\beta(H')$, we have $\Tr(H'\sigma) - \beta^{-1}S(\sigma) = F_\beta(H')$ and $\ln\|\sigma\| = \beta(F_\beta(H') - E_0(H')) \le \beta(F_\beta(H') + \zeta - E_0(H))$.
Part~(c) follows from part~(a) applied to $H$ on the $d_P$-dimensional range of $P$, where $S(\rho_{\beta,P}) \le \ln d_P$.
\end{proof}

\begin{lemma}[Matrix inequalities]
\label{lem:shared-matrix-ineq}
For operators on a $d$-dimensional space, the following hold.
\begin{enumerate}
\item[(a)] If $A$ and $B$ are Hermitian, then $|E_j(A) - E_j(B)| \le \|A - B\|$ for every $0 \le j < d$, and $A \preceq B$ implies $E_j(A) \le E_j(B)$.
\item[(b)] If $A$ and $B$ are positive definite, then $A \preceq B$ implies $\ln A \preceq \ln B$, and $e^{-\zeta} A \preceq B \preceq e^{\zeta} A$ for $\zeta \ge 0$ implies $\|\ln B - \ln A\| \le \zeta$.
\item[(c)] For $r \ge 1$ operators $A_1, \dots, A_r$ and exponents $p, p_1, \dots, p_r \in [1, \infty]$ satisfying $\sum_{j=1}^r p_j^{-1} = p^{-1}$,
\begin{align}
\|A_1\cdots A_r\|_p &\le \prod_{j=1}^r \|A_j\|_{p_j}.
\label{eq:schatten-holder}
\end{align}
\end{enumerate}
\end{lemma}

\begin{proof}
Part~(a) records Weyl's perturbation and monotonicity theorems~\cite[Corollaries~III.2.6 and~III.2.3]{Bhatia97}.
For positive definite $A \preceq B$ and $0 < s \le 1$, operator monotonicity of matrix powers gives $(A^s - I)/s \preceq (B^s - I)/s$~\cite[Theorem~V.1.9]{Bhatia97}.
The limit $s \to 0^+$ gives $\ln A \preceq \ln B$ and turns $e^{-\zeta} A \preceq B \preceq e^{\zeta} A$ into $-\zeta I \preceq \ln B - \ln A \preceq \zeta I$.
Repeated two-factor Schatten--H\"older bounds~\cite[Corollary~IV.2.6]{Bhatia97} prove part~(c), with infinite exponents obtained by continuity.
\end{proof}

\section{Gram traces and signed tensor crossing}
\label{sec:unified-framework}\label{sec:crossing-proof}

Every equilibrium algorithm in this work represents an unnormalized quantum state in the factored form $A B A^\dagger$, where $B \succeq 0$ is a product input operator and $A$ is a short product of local operators or a linear combination of such products.
This factorization plays two distinct roles.
First, $A B A^\dagger$ is automatically positive semidefinite, which lets us in \cref{subsec:gram-interface} evaluate expectations, sample computational-basis strings and isolate a single low-energy pure column $A|y\rangle$ spin by spin from trace ratios alone.
Second, when $A$ is built from products of $\ell$ local operators, expanding $\Tr(O A B A^\dagger)$ pairs two short sequences at a time into closed tensor networks of $O(\ell)$ binary wires whose size is governed by the operator length $\ell$ independently of $n$ and the treewidth of the interaction graph.
\Cref{subsec:tensor-crossing} contracts these networks deterministically in subexponential time and polynomial space by signed tensor crossing, and \cref{subsec:sparsification} applies this contraction engine to construct a deterministic sparse proxy for any $k$-local Hamiltonian.

\subsection{Gram trace framework}
\label{subsec:gram-interface}

At inverse temperature $\beta > 0$, setting $A_\beta = e^{-\beta H/2}$ writes the partition function as $Z = \|A_\beta\|_F^2$ and the Gibbs state as $\rho_\beta = A_\beta A_\beta^\dagger / Z$.
Replacing $A_\beta$ by a low-energy or spectral-window filter $A$ prepares ground-state or microcanonical approximations in the same positive form.
Given an operator $A$ on $n$ spins alongside an input operator $B$ and an observable $O$ of encoding bit lengths $\ell_B$ and $\ell_O$, we define the \emph{Gram trace}
\begin{align}
G(A, B; O) &= \Tr(O A B A^\dagger).
\label{eq:paired-trace-def}
\end{align}
Whenever $B \succeq 0$ and $G(A, B; I) > 0$, the operator $A B A^\dagger = (A B^{1/2})(A B^{1/2})^\dagger$ is nonzero and positive semidefinite.
Normalizing by $G(A, B; I)$ defines a density matrix $\rho = A B A^\dagger / G(A, B; I)$ whose expectations are ratios of two Gram traces, $\Tr(O\rho) = G(A, B; O)/G(A, B; I)$.

For $u \in \{0, 1\}^r$ with $1 \le r \le n$, let $\Pi_u$ project the first $r$ spins onto $|u\rangle$.
At $B = I$, the trace sums over all $2^n$ columns of $A$ to form $\rho = A A^\dagger / \|A\|_F^2$.
Setting $B = \Pi_u$ restricts this sum to computational-basis inputs starting with $u$, and at $r = n$ any $y \in \{0, 1\}^n$ with $A|y\rangle \ne 0$ yields $B = \Pi_y = |y\rangle\langle y|$ and represents the normalized pure state $|\phi\rangle = A|y\rangle / \|A|y\rangle\|_2$ implicitly by $(A, y)$.
Placing $\Pi_u$ in the observable slot $O$ instead gives the computational-basis marginal $\Tr(\Pi_u\rho) = G(A, B; \Pi_u)/G(A, B; I)$.
Supplementary~\cref{tab:framework-tasks} lists the choices of $A$ and $B$ used across the following sections.

\begin{table}[!htbp]
\centering
\small
\setlength{\tabcolsep}{4pt}
\renewcommand{\arraystretch}{1.22}
\begin{tabularx}{\linewidth}{@{}>{\raggedright\arraybackslash}p{.248\linewidth}>{\raggedright\arraybackslash}p{.22\linewidth}>{\raggedright\arraybackslash}p{.188\linewidth}>{\raggedright\arraybackslash}Xl@{}}
\toprule
\textbf{Task or setting} & \textbf{Operator $A$} & \textbf{Input $B$} & \textbf{Output} & \textbf{Section} \\
\midrule
Partition function and Gibbs state & Approximation to $e^{-\beta H/2}$ & $I$ & $Z$ and state $\rho_\beta$ & \ref{sec:gibbs-history-proof} \\
Ground state & Thermal or low-energy filter & $I$ and $\Pi_u$ & $E_0$ and pure state & \ref{sec:gibbs-history-proof}, \ref{sec:uniform-classical} \\
Free energy & Suzuki or low-energy filter & $I$ on spins or replicas & $F_\beta$ and response bounds & \ref{sec:uniform-classical}, \ref{sec:thermal-proof} \\
Many-body spectrum & Energy-window filter & Variational $\sigma$ or $I/2^n$ & Window state and level counts & \ref{sec:spectral-proof} \\
Fermionic systems & Parity-even local operators & Occupation-basis product & Equilibrium states and spectrum & \ref{sec:fermion-sign-proof} \\
Symmetry sector $P$ & Symmetric $A$ with $AP = PA$ & Projected input $PBP$ & Equilibrium states in sector $P$ & \ref{sec:symmetry-sector-proof} \\
\bottomrule
\end{tabularx}
\caption{\textbf{Gram traces across tasks and settings.}
For each pair $(A, B)$, the trace $G(A, B; I)$ gives the partition-function or filter weight, and $G(A, B; O)/G(A, B; I)$ yields expectations and basis marginals of $\rho = A B A^\dagger / G(A, B; I)$.}
\label{tab:framework-tasks}
\end{table}

Once $G(A, B; I)$ is known, the reduced density matrix $\rho_K$ on any subset $K \subseteq [n]$ of spins follows from its Pauli expectations,
\begin{align}
\rho_K &= \frac{1}{2^{|K|}} \sum_{Q \in \{I, X, Y, Z\}^{\otimes |K|}} \frac{G(A, B; Q \otimes I_{K^c})}{G(A, B; I)}\,Q,
\label{eq:pauli-reduced-state}
\end{align}
where $I_{K^c}$ is the identity outside $K$.
Computational-basis sampling avoids tabulating all $2^n$ probabilities by conditioning one spin at a time through $\Pi_u$ across $n + 1$ Gram traces.

For ground-state problems, any fixed basis vector $|y\rangle$ may have exponentially small overlap with the ground-state subspace.
Starting from $B = I$ averages over all $2^n$ columns at once so that a low-energy filter $A$ prepares a mixed state $\rho = A A^\dagger / \Tr(A A^\dagger)$ of low mean energy $\Tr(H\rho)$.
Because $\rho = A A^\dagger / \Tr(A A^\dagger) = \sum_{y \in \{0, 1\}^n} (\|A|y\rangle\|_2^2/\Tr(A A^\dagger))\,|\phi_y\rangle\langle\phi_y|$ is a convex combination of the normalized nonzero columns $|\phi_y\rangle = A|y\rangle/\|A|y\rangle\|_2$, conditioning the input register one spin at a time through $B = \Pi_u$ and always keeping the child branch of lower conditional energy deterministically isolates a pure column $|\phi\rangle = A|y\rangle / \|A|y\rangle\|_2$ of energy at most $\Tr(H\rho)$.

\begin{proposition}[Reduction to Gram traces]
\label{prop:readout-guarantees}
Let $A$ and $B$ be operators on $n$ spins with $B \succeq 0$ and $G(A, B; I) > 0$, and put $\rho = A B A^\dagger / G(A, B; I)$.
\begin{enumerate}
\item[(a)] Evaluating $\Tr(O\rho)$ for an observable $O$ requires at most two Gram traces, and reconstructing $\rho_K$ on $K \subseteq [n]$ requires at most $4^{|K|}$ Pauli Gram traces sharing $G(A, B; I)$.
\item[(b)] For any integer $b \ge 1$, sequential marginal sampling uses $n + 1$ Gram traces and $n + b - 1$ fair coins to output $y \in \{0, 1\}^n$ within total variation distance $2^{-b}$ of the computational-basis distribution of $\rho$, in $O(n^3(b + \ell_{\mathrm{tr}})^2)$ arithmetic bit operations when each of those traces has bit length at most $\ell_{\mathrm{tr}} \ge 1$.
\item[(c)] Suppose $A \ne 0$.
Sequential column selection starting from $B = I$ uses $(n + 1)(m + 1)$ Gram traces and deterministically finds $y \in \{0, 1\}^n$ with $A|y\rangle \ne 0$ such that $|\phi\rangle = A|y\rangle/\|A|y\rangle\|_2$ satisfies
\begin{align}
E_0(H) &\le \langle\phi|H|\phi\rangle \le \frac{\Tr(HAA^\dagger)}{\Tr(AA^\dagger)}.
\label{eq:column-selection-bound}
\end{align}
If in addition $PA = A$ for an orthogonal projector $P$ commuting with $H$, then $P|\phi\rangle = |\phi\rangle$ and $\langle\phi|H|\phi\rangle \ge E_{0,P}(H)$.
\end{enumerate}
\end{proposition}

\begin{proof}
Part~(a) follows from $\Tr(O\rho) = G(A, B; O)/G(A, B; I)$ and trace orthogonality $\mathrm{tr}_{|K|}(Q Q') = \delta_{Q, Q'}$ in \cref{eq:pauli-reduced-state}.

In part~(b), the identities $I = \Pi_0 + \Pi_1$ and $\Pi_u = \Pi_{u0} + \Pi_{u1}$ partition $[0, G(A, B; I))$ spin by spin into disjoint half-open intervals $J_y$ of lengths $G(A, B; \Pi_y)$ for $y \in \{0, 1\}^n$.
Draw $r \in \{0, \dots, 2^q - 1\}$ uniformly from $q = n + b - 1$ fair coins to form the grid point $r\,G(A, B; I)/2^q$.
At each spin, evaluating only the $0$-branch trace determines whether the grid point lies in the left or right subinterval and locates the unique interval $J_y$ in $n + 1$ Gram traces.
The number of grid points in $J_y$ differs from $2^q G(A, B; \Pi_y)/G(A, B; I)$ by less than $1$, so each outcome probability errs by less than $2^{-q}$ and the total variation distance is below $\tfrac{1}{2}\cdot 2^n \cdot 2^{-q} = 2^{-b}$.
Exact fraction arithmetic across the $n$ interval updates keeps bit lengths $O(n\ell_{\mathrm{tr}} + b)$ and uses $O(n^3(b + \ell_{\mathrm{tr}})^2)$ bit operations.

In part~(c), write $G_I(u) = G(A, \Pi_u; I) = \|A\Pi_u\|_F^2$ and $G_H(u) = \sum_{j=1}^m G(A, \Pi_u; h_j) = \Tr(H A\Pi_u A^\dagger)$ for $u \in \{0, 1\}^r$.
Because $\Pi_u = \Pi_{u0} + \Pi_{u1}$, the two child weights sum to $G_I(u)$ and their energy traces sum to $G_H(u)$.
Any branch with $G_I(u) = 0$ has $A\Pi_u = 0$ and $G_H(u) = 0$, so $G_H(u)/G_I(u)$ is a convex average over child branches of positive weight and at least one child satisfies $G_H(ua)/G_I(ua) \le G_H(u)/G_I(u)$ with $G_I(ua) > 0$.
We evaluate $\Tr(A A^\dagger)$ and $\Tr(H A A^\dagger)$ at the root and only the $0$-branch traces at each step, obtain the $1$-branch by subtraction in $(n + 1)(m + 1)$ Gram traces and arrive at $y \in \{0, 1\}^n$ obeying \cref{eq:column-selection-bound}.
When $PA = A$, every column of $A$ lies in the range of $P$, so $P|\phi\rangle = |\phi\rangle$ and $\langle\phi|H|\phi\rangle \ge E_{0,P}(H)$.
\end{proof}

Whenever $\rho = A B A^\dagger / G(A, B; I)$ lies within trace distance $\varepsilon$ of a target state $\sigma$, \cref{lem:shared-matrix-ineq}(c) bounds $|\Tr(O\rho) - \Tr(O\sigma)| \le 2\varepsilon\|O\|$ for every observable $O$, and \cref{prop:readout-guarantees}(b) samples the computational-basis distribution of $\sigma$ within total variation distance $\varepsilon + 2^{-b}$.

\subsection{Signed tensor crossing}
\label{subsec:tensor-crossing}

\paragraph{From paired local products to Boolean tensor networks.}
Write $A = \sum_i c_i W_i$, where each $W_i$ is a product of at most $\ell$ operators of locality at most $k$.
Expanding $G(A, B; O) = \sum_{i, j} c_i \overline{c_j}\Tr(O W_i B W_j^\dagger)$ reduces the Gram trace to individual product pairs evaluated sequentially without storing $2^n \times 2^n$ matrices.
Consider one pair $\Tr(O W_i B W_j^\dagger)$ with a product input $B = \bigotimes_{v=1}^n B_v$ and an observable $O = O_K \otimes \bigotimes_{v \notin K} O_v$ for some $K \subseteq [n]$ of size $|K| \le k$.
This form covers both $k$-local observables, where $O_v = I$ outside $K$, and full product observables $\bigotimes_{v=1}^n O_v$.
Let $S \subseteq [n]$ collect $K$ together with all spins in the supports of the local factors of $W_i$ and $W_j$, so $|S| \le 2k\ell + k$.
Every spin $v \notin S$ is untouched by $W_i$ and $W_j$ and factors out as a $2 \times 2$ scalar trace,
\begin{align}
\Tr(O W_i B W_j^\dagger) &= \Tr_S(O_S W_i B_S W_j^\dagger)\prod_{v \notin S} \Tr(O_v B_v),
\label{eq:proof-active-trace}
\end{align}
where $O_S$ and $B_S$ denote the factors of $O$ and $B$ on $S$.
In the computational basis on $S$, each local gate in $\Tr_S(O_S W_i B_S W_j^\dagger)$ is a tensor carrying one incoming and one outgoing binary index on each spin it touches.
Joining consecutive gates along each spin $v \in S$ around the trace loop forms a Boolean tensor network of $O(k\ell)$ binary wires and maximum vertex degree at most $2k$, independently of $n$ and of the interaction graph.

On a sparse expander graph, ordinary contraction across balanced cuts severs a constant fraction of the wires and takes time exponential in the wire count.
Signed tensor crossing breaks this barrier by rewriting crossed wires as signed sums that decouple along different cuts~\cite{Crossing26}.

\begin{figure}[!htbp]
\centering
\begin{tikzpicture}[
    x=1cm, y=1cm,
    blk/.style={draw={rgb,255:red,43;green,87;blue,131}, fill={rgb,255:red,225;green,236;blue,247}, rounded corners=4pt, line width=0.8pt, minimum width=24pt, minimum height=22pt},
    perim/.style={draw=black!50, line width=0.95pt},
    port/.style={circle, fill={rgb,255:red,176;green,92;blue,32}, draw={rgb,255:red,120;green,58;blue,12}, line width=0.5pt, inner sep=1.35pt},
    diagw/.style={draw={rgb,255:red,176;green,92;blue,32}, line width=1.3pt},
    fac/.style={draw={rgb,255:red,165;green,88;blue,30}, fill={rgb,255:red,250;green,241;blue,228}, rounded corners=2.5pt, line width=0.75pt, inner xsep=4pt, inner ysep=1.7pt, font=\footnotesize},
    cutline/.style={draw={rgb,255:red,35;green,98;blue,155}, densely dashed, line width=1.05pt},
    cutlbl/.style={font=\sffamily\fontsize{7.8}{9.2}\selectfont, text={rgb,255:red,35;green,98;blue,155}},
    sublbl/.style={font=\sffamily\fontsize{8.3}{10}\selectfont, text=black!80, align=center}
]
\begin{scope}[shift={(0,0)}]
    \node[blk] (TL1) at (-1.16,  1.00) {};
    \node[blk] (TR1) at ( 1.16,  1.00) {};
    \node[blk] (BL1) at (-1.16, -1.00) {};
    \node[blk] (BR1) at ( 1.16, -1.00) {};
    \draw[perim] (TL1.east) -- (TR1.west);
    \draw[perim] (BL1.east) -- (BR1.west);
    \draw[perim] (TL1.south) -- (BL1.north);
    \draw[perim] (TR1.south) -- (BR1.north);
    \coordinate (a1) at (-0.82,  0.72);
    \coordinate (b1) at ( 0.82,  0.72);
    \coordinate (d1) at (-0.82, -0.72);
    \coordinate (c1) at ( 0.82, -0.72);
    \draw[diagw] (b1) -- (d1);
    \draw[white, line width=3.8pt] (-0.18, 0.16) -- (0.18, -0.16);
    \draw[diagw] (a1) -- (c1);
    \node[port] at (a1) {}; \node[font=\small] at (-1.24,  1.05) {$a$};
    \node[port] at (b1) {}; \node[font=\small] at ( 1.24,  1.05) {$b$};
    \node[port] at (d1) {}; \node[font=\small] at (-1.24, -1.05) {$d$};
    \node[port] at (c1) {}; \node[font=\small] at ( 1.24, -1.05) {$c$};
    \node[font=\normalsize] at (0, -1.96) {$\delta_{ac}\delta_{bd}$};
    \node[sublbl] at (0, -2.40) {any balanced cut severs $4$ wires};
\end{scope}
\node[font=\Large] at (2.52, 0) {$=$};
\begin{scope}[shift={(5.04,0)}]
    \node[blk] (TL2) at (-1.16,  1.00) {};
    \node[blk] (TR2) at ( 1.16,  1.00) {};
    \node[blk] (BL2) at (-1.16, -1.00) {};
    \node[blk] (BR2) at ( 1.16, -1.00) {};
    \draw[perim] (TL2.east) -- (TR2.west);
    \draw[perim] (BL2.east) -- (BR2.west);
    \draw[perim] (TL2.south) -- (BL2.north);
    \draw[perim] (TR2.south) -- (BR2.north);
    \coordinate (a2) at (-0.82,  0.72);
    \coordinate (b2) at ( 0.82,  0.72);
    \coordinate (d2) at (-0.82, -0.72);
    \coordinate (c2) at ( 0.82, -0.72);
    \node[fac] (Ftop) at (0,  0.46) {$b - a$};
    \draw[diagw, line width=1.05pt] (a2) to[out=-22, in=180] (Ftop.west);
    \draw[diagw, line width=1.05pt] (b2) to[out=-158, in=0]  (Ftop.east);
    \node[fac] (Fbot) at (0, -0.46) {$d - c$};
    \draw[diagw, line width=1.05pt] (d2) to[out=22, in=180]  (Fbot.west);
    \draw[diagw, line width=1.05pt] (c2) to[out=158, in=0]   (Fbot.east);
    \draw[cutline] (-1.78, 0) -- (1.78, 0);
    \node[cutlbl, fill=white, inner sep=1.6pt] at (0, 0) {horizontal cut};
    \node[port] at (a2) {}; \node[font=\small] at (-1.24,  1.05) {$a$};
    \node[port] at (b2) {}; \node[font=\small] at ( 1.24,  1.05) {$b$};
    \node[port] at (d2) {}; \node[font=\small] at (-1.24, -1.05) {$d$};
    \node[port] at (c2) {}; \node[font=\small] at ( 1.24, -1.05) {$c$};
    \node[font=\normalsize] at (0, -1.96) {$(b - a)(d - c)$};
    \node[sublbl] at (0, -2.40) {horizontal cut severs $2$ wires};
\end{scope}
\node[font=\Large] at (7.56, 0) {$+$};
\begin{scope}[shift={(10.08,0)}]
    \node[blk] (TL3) at (-1.16,  1.00) {};
    \node[blk] (TR3) at ( 1.16,  1.00) {};
    \node[blk] (BL3) at (-1.16, -1.00) {};
    \node[blk] (BR3) at ( 1.16, -1.00) {};
    \draw[perim] (TL3.east) -- (TR3.west);
    \draw[perim] (BL3.east) -- (BR3.west);
    \draw[perim] (TL3.south) -- (BL3.north);
    \draw[perim] (TR3.south) -- (BR3.north);
    \coordinate (a3) at (-0.82,  0.72);
    \coordinate (b3) at ( 0.82,  0.72);
    \coordinate (d3) at (-0.82, -0.72);
    \coordinate (c3) at ( 0.82, -0.72);
    \draw[diagw] (a3) -- (d3);
    \draw[diagw] (b3) -- (c3);
    \draw[cutline] (0, -1.55) -- (0, 1.55);
    \node[cutlbl, fill=white, inner sep=1.6pt, rotate=90] at (0, 0) {vertical cut};
    \node[port] at (a3) {}; \node[font=\small] at (-1.24,  1.05) {$a$};
    \node[port] at (b3) {}; \node[font=\small] at ( 1.24,  1.05) {$b$};
    \node[port] at (d3) {}; \node[font=\small] at (-1.24, -1.05) {$d$};
    \node[port] at (c3) {}; \node[font=\small] at ( 1.24, -1.05) {$c$};
    \node[font=\normalsize] at (0, -1.96) {$\delta_{ad}\delta_{bc}$};
    \node[sublbl] at (0, -2.40) {vertical cut severs $2$ wires};
\end{scope}
\end{tikzpicture}
\caption{\textbf{Eliminating a wire crossing by a signed split.}
Four corner subnetworks, shown as blue boxes, are linked around a square by grey perimeter wires and across the diagonals by brown wires enforcing $a = c$ and $b = d$ on binary ports $a, b, c, d \in \{0, 1\}$.
In the left network, every balanced two-corner partition severs four wires.
Applying \cref{eq:elementary-crossing} decomposes the contraction into two networks evaluated along different blue dashed cuts.
In the middle network, $(b - a)$ and $(d - c)$ act separately within the top and bottom halves across the horizontal cut, while in the right network $\delta_{ad}$ and $\delta_{bc}$ connect ports on the same side of the vertical cut, leaving only two severed perimeter wires in each term.}
\label{fig:crossing-identity}
\end{figure}
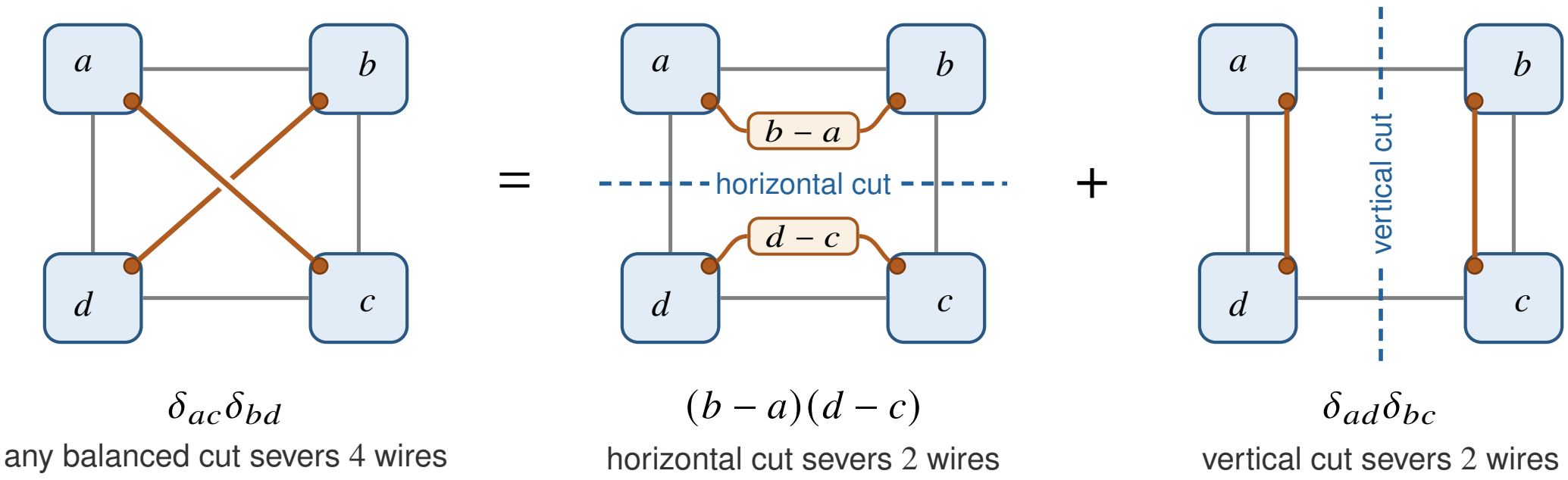

\paragraph{Elementary crossing identity.}
Supplementary~\cref{fig:crossing-identity} shows how a signed decomposition removes a two-wire crossing between four corner subnetworks around a square.
In the left panel, diagonal wires enforce $a = c$ and $b = d$ on binary ports $a, b, c, d \in \{0, 1\}$, forcing every balanced two-corner cut to sever four wires.
The diagonals uncross via the identity
\begin{align}
\delta_{ac}\delta_{bd} &= (b - a)(d - c) + \delta_{ad}\delta_{bc}.
\label{eq:elementary-crossing}
\end{align}
If $a = b$ or $c = d$, then $(b - a)(d - c) = 0$ and $\delta_{ad}\delta_{bc} = \delta_{ac}\delta_{bd}$.
If $a \ne b$ and $c \ne d$, the binary pairs $(a, b)$ and $(c, d)$ are either identical, where the two terms give $1 + 0 = 1$, or opposite, where they cancel as $-1 + 1 = 0$.
Inserting \cref{eq:elementary-crossing} splits the network into the middle and right panels of Supplementary~\cref{fig:crossing-identity}, which contract across the horizontal cut $\{a, b\} \mid \{c, d\}$ and the vertical cut $\{a, d\} \mid \{b, c\}$ while severing only two perimeter wires each.

Applying a two-wire split to $r$ crossings independently would produce $2^r$ subproblems, no faster than summing over $r$ cut wires directly.
To beat $2^{\Theta(s)}$ on a network of $s$ binary wires, refs.~\cite{OpenAI26,WuWang26} group wires into packets and deform the packet wiring into a low-degree polynomial family modulo $2^p$ for $p = O(s)$.
High-order cross-packet terms carry large powers of $2$ and vanish modulo $2^p$, so interpolation across shifts decomposes a balanced cut into $2^{O(s/\sqrt{\log s})}$ smaller child networks, and depth-first traversal of the recursion tree uses polynomial space.

\paragraph{Boolean tensor networks and exact arithmetic.}
For a multigraph $\mathcal{G} = (V, E)$, write $\partial u$ for the incident edge endpoints of $u \in V$ and $\deg(u) = |\partial u|$ for its degree.
A Boolean tensor network $(\mathcal{G}, T)$ over a commutative ring $\mathcal{R}$ assigns a tensor $T_u : \{0, 1\}^{\deg(u)} \to \mathcal{R}$ to each $u \in V$ and contracts to
\begin{align}
Z(\mathcal{G}, T) &= \sum_{x \in \{0, 1\}^E} \prod_{u \in V} T_u(x|_{\partial u}).
\label{eq:btn-contraction}
\end{align}
For a wire scale $s \ge 2$, we consider networks obeying
\begin{align}
|E| = O(s), \qquad \deg_{\max}(\mathcal{G}) = \max_{u \in V}\deg(u) \le \lceil s^{9/10}\rceil,
\label{eq:btn-access-bounds}
\end{align}
where $\mathcal{G}$ and each local entry $T_u(y)$ are computable deterministically in time and space polynomial in the stated parameters.
Here $\deg_{\max}(\mathcal{G}) \le \lceil s^{9/10}\rceil$ is the mild degree condition required by refs.~\cite{OpenAI26,WuWang26}, which holds automatically for our spin networks of degree $O(k)$ and fermionic sign networks of degree $O(\sqrt{s})$.

\begin{theorem}[Contraction over a binary extension ring~\cite{OpenAI26,WuWang26}]
\label{thm:wuwang-contraction}
Let $(\mathcal{G}, T)$ be a bipartite network satisfying \cref{eq:btn-access-bounds}, and set $\mathcal{R}_p = (\mathbb{Z}/2^p\mathbb{Z})[U]/(f)$ for integers $1 \le p = O(s)$ and $d \ge 1$, where $f \in \{0, 1\}[U]$ is monic of degree $d$ and irreducible modulo $2$.
If all entries of $T$ lie in $\mathcal{R}_p$, then $Z(\mathcal{G}, T) \in \mathcal{R}_p$ can be computed deterministically in $\poly(|V|, s, 2^d)\,2^{O(s/\sqrt{\log s})}$ time and $\poly(|V|, s, 2^d)$ space.
\end{theorem}

Theorem~D.1 of ref.~\cite{OpenAI26} gives the polynomial-space recursion modulo $2^p$, and Theorem~4 of ref.~\cite{WuWang26} extends it to $\mathcal{R}_p$.
In our Gram-trace networks, cleared numerators can have polynomially many bits and far exceed the $O(s)$-bit modulus $2^p$ of \cref{thm:wuwang-contraction}.
The next lemma lifts \cref{thm:wuwang-contraction} to exact rational complex and polynomial contractions.

\begin{lemma}[Exact complex and polynomial contraction]
\label{prop:arith-exact}
Let $(\mathcal{G}, T)$ satisfy \cref{eq:btn-access-bounds} with entries $T_u(y) = N_u(y)/d_u$ for $r_0$-bit positive integers $d_u$.
If every $N_u(y)$ has $r_0$-bit integer real and imaginary parts, then $Z(\mathcal{G}, T)$ can be computed deterministically in $\poly(|V|, s, r_0)\,2^{O(s/\sqrt{\log s})}$ time and $\poly(|V|, s, r_0)$ space.
More generally, if every $N_u(y)$ is a polynomial of degree at most $D_0$ in $O(1)$ variables with such coefficients, then all coefficients of $Z(\mathcal{G}, T)$ can be computed deterministically in $\poly(|V|, s, r_0, D_0)\,2^{O(s/\sqrt{\log s})}$ time and $\poly(|V|, s, r_0, D_0)$ space.
\end{lemma}

\begin{proof}
With vertex denominators cleared, $Z(\mathcal{G}, T) = (\prod_{u \in V} d_u)^{-1} Z(\mathcal{G}, N)$, where $\prod_{u \in V} d_u$ has at most $|V|r_0$ bits.
If $i$ is replaced by an extra formal variable $z_0$ at each vertex, $Z(\mathcal{G}, N)$ becomes an integer polynomial of degree at most $|V|$ in $z_0$ and at most $|V|D_0$ in each input variable.
Sequential evaluation on an integer product grid followed by Lagrange interpolation reduces the contraction to polynomially many integer networks whose entries have bit length $R_0 = \poly(|V|, r_0)$ in the scalar case and $R_0 = \poly(|V|, r_0, D_0)$ in the polynomial case.
One subdivision of each edge with the equality tensor $\delta_{ab}$ makes $\mathcal{G}$ bipartite with $2|E|$ edges without altering $Z(\mathcal{G}, N)$ or \cref{eq:btn-access-bounds}.

On a bipartite network with $R_0$-bit integer entries, $|Z(\mathcal{G}, N)| \le 2^{|E| + |V|R_0}$ may exceed $2^p$ for $p = O(s)$.
We therefore recover $Z(\mathcal{G}, N)$ by the Chinese remainder theorem across the first $|E| + |V|R_0 + 1$ odd primes $q$, each of size $\poly(|V|, s, R_0)$.
To compute $Z(\mathcal{G}, N) \bmod q$ for a fixed odd prime $q$ via the mod-$2^p$ contraction of \cref{thm:wuwang-contraction}, find a generator $g$ of $(\mathbb{Z}/q\mathbb{Z})^\times$ and a table of discrete logarithms modulo $q$ by exhaustive search.
At each original vertex $u$, define $M_u(y) \in \mathbb{Z}[t]$ by mapping multiples of $q$ to $0$ and nonzero residues $N_u(y) \equiv g^e \pmod q$ to $t^e$ for $e \in \{0, \dots, q - 2\}$, while keeping $\delta_{ab} \in \{0, 1\}$ on subdivision vertices.
The resulting polynomial contraction $R_q(t) \in \mathbb{Z}[t]$ has degree at most $D_q = |V|(q - 2)$ and satisfies $R_q(g) \equiv Z(\mathcal{G}, N) \pmod q$.
Because every wire assignment $x \in \{0, 1\}^{2|E|}$ contributes either $0$ or a single monic power of $t$, each coefficient of $R_q(t)$ lies in $\{0, \dots, 2^{|E|}\}$ and is uniquely determined modulo $2^p$ at $p = |E| + 1 = O(s)$.
Set $d = \lceil\log(D_q + 2)\rceil$ and find an irreducible monic degree-$d$ polynomial $f \in \{0, 1\}[U]$ modulo $2$ by exhaustive search, then pick $D_q + 1$ distinct $\{0, 1\}$-polynomials of degree less than $d$ in $\mathcal{R}_p = (\mathbb{Z}/2^p\mathbb{Z})[U]/(f)$.
Their pairwise differences are nonzero modulo $2$ and invertible in $\mathcal{R}_p$ via Newton iteration, so $D_q + 1$ sequential calls to \cref{thm:wuwang-contraction} and Lagrange interpolation over $\mathcal{R}_p$ recover $R_q(t)$ over $\mathbb{Z}$ and give $Z(\mathcal{G}, N) \equiv R_q(g) \pmod q$.
\end{proof}

Together with \cref{eq:proof-active-trace}, \cref{prop:arith-exact} gives the contraction primitive used throughout the paper.

\begin{corollary}[Contraction of local-product Gram traces]
\label{cor:product-gram-contraction}
Let $W_1$ and $W_2$ be products of at most $\ell \ge 1$ operators of locality at most $k$ on $n$ spins.
Let $B = \bigotimes_{v=1}^n B_v$ be a product input and let $O = O_K \otimes \bigotimes_{v \notin K} O_v$ with $|K| \le k$.
If the local factors of $W_1$ and $W_2$ have $r_0$-bit rational real and imaginary parts, or are polynomials of degree at most $D_0$ in $O(1)$ variables with such coefficients, then $\Tr(O W_1 B W_2^\dagger)$ or all of its polynomial coefficients can be computed deterministically in $\poly(n, \ell, r_0, D_0, \ell_B, \ell_O)\,2^{O(\ell/\sqrt{\log\ell})}$ time and $\poly(n, \ell, r_0, D_0, \ell_B, \ell_O)$ space.
\end{corollary}

\subsection{Pauli measurement frame and deterministic Hamiltonian sparsification}
\label{subsec:sparsification}

Several deterministic algorithms below replace a dense $m$-term Hamiltonian $\bar{H} = \sum_{j=1}^m p_j \bar{h}_j$ by an equally weighted sum of $L = O(n/\zeta^2)$ local terms within operator error $\zeta$, while preventing the chosen terms from concentrating on noncommuting or overlapping supports.
Derandomizing an $L$-term sample directly via matrix multiplicative weights would exponentiate $2^n \times 2^n$ matrices.
Instead, we bound the operator norm through a single-spin Pauli measurement frame so that every discrepancy test factors across spins, and then control a scalar potential by exact tensor-network contraction.
Basu et~al.~\cite{BasuBrakensiekPutterman26} give a randomized algorithm for multiplicative sparsification of sums of local Pauli terms shifted by the identity.

\begin{lemma}[Single-spin Pauli frame and dual operators]
\label{lem:pauli-dual-frame}
Label each spin by the six outcomes $\alpha = (P, s) \in \{X, Y, Z\} \times \{-1, +1\}$ with measurement operators $E_{P, s} = (I + sP)/6 \succeq 0$ and dual operators $D_{P, s} = (I + 3sP)/2$.
Then $\sum_\alpha E_\alpha = I$ and every single-spin operator $O$ obeys $O = \sum_\alpha E_\alpha \Tr(D_\alpha O)$ with $\|D_\alpha\|_1 = 3$.
Consequently, for any $k$-local terms $a_1, \dots, a_r$ supported on $V_1, \dots, V_r \subseteq [n]$ and $g_t(x) = 3^{-|V_t|}\Tr_{V_t}(a_t \bigotimes_{v \in V_t} D_{x_v})$ across $x \in (\{X, Y, Z\} \times \{-1, +1\})^n$, every Hermitian combination $X = \sum_{t=1}^r c_t a_t$ satisfies
\begin{align}
\|X\| &\le 3^k \max_x \left|\sum_{t=1}^r c_t\,3^{|V_t| - k} g_t(x)\right|.
\label{eq:pauli-frame-discrepancy}
\end{align}
\end{lemma}

\begin{proof}
Direct expansion verifies $\sum_{P, s} E_{P, s} = I$, $\|D_{P, s}\|_1 = 3$ and $\sum_{P, s} E_{P, s}\Tr(D_{P, s}\sigma) = \sigma$ on $\{I, X, Y, Z\}$.
Tensoring across $[n]$ writes $X = \sum_x (\bigotimes_{v=1}^n E_{x_v})\sum_{t=1}^r c_t\,3^{|V_t|} g_t(x)$ because $\Tr(D_{x_v}) = 1$ outside $V_t$.
Since $\bigotimes_{v=1}^n E_{x_v} \succeq 0$ sum to $I$ and $|V_t| \le k$, the triangle inequality gives \cref{eq:pauli-frame-discrepancy}.
\end{proof}

\begin{lemma}[Deterministic Hamiltonian sparsification]
\label{lem:reference-tests}
Let $\bar{H} = \sum_{j=1}^m p_j \bar{h}_j$ be a normalized $k$-local Hamiltonian as in \cref{eq:norm-proxy}, and fix $\zeta \in (0, 1]$.
\begin{enumerate}
\item[(a)] Set $L = \lceil 128\cdot 9^k(n + 1)/\zeta^2\rceil = \Theta(n/\zeta^2)$.
A deterministic algorithm running in $\poly(\ell_{\mathrm{in}}, n, L)\,2^{O(L/\sqrt{\log L})}$ time and $\poly(\ell_{\mathrm{in}}, n, L)$ space selects $j_1, \dots, j_L \in [m]$ satisfying
\begin{align}
\left\|\frac{1}{L}\sum_{t=1}^L \bar{h}_{j_t} - \bar{H}\right\| &\le \zeta.
\end{align}
\item[(b)] Let $\chi : [m] \times [m] \to \{0, 1\}$ be a symmetric conflict indicator obeying $\max_{j \in [m]} \sum_{i : \chi(i, j) = 1} p_i \le u_{\max}$, and set $L = \lceil 512\cdot 9^k(n + 1)/\zeta^2\rceil = \Theta(n/\zeta^2)$ and $d_c = \lceil 2 u_{\max} L\rceil + \lceil\log(8/\zeta)\rceil$.
Within the same time and space bounds, a deterministic algorithm selects a multiset of at most $L$ indices $S \subseteq [m]$, with $|S| = L$ when $\chi \equiv 0$, such that $\bar{K} = L^{-1}\sum_{j \in S} \bar{h}_j$ satisfies $\|\bar{K} - \bar{H}\| \le \zeta$ and $\sum_{i \in S \setminus \{j\}} \chi(i, j) \le d_c$ for every $j \in S$.
\end{enumerate}
\end{lemma}

\begin{proof}
Set $g_j(x) = 3^{-k}\Tr_{V_j}(\bar{h}_j \bigotimes_{v \in V_j} D_{x_v}) \in [-1, 1]$ and $\bar{g}(x) = \sum_{j=1}^m p_j g_j(x)$.
Including $\bar{g}(x)$ directly in each multiplicative-weight step would couple all $n$ spins at once, so we distribute $\bar{g}$ around a single-term reference cycle.
Assign each $j \in [m]$ a block of $c_j = \lceil m p_j\rceil$ consecutive slots on a cycle of length $R = \sum_{j=1}^m c_j < 2m$, and put $f_i = (R p_j/c_j) g_j$ on every slot $0 \le i < R$ of block $j$, so $|f_i(x)| < 2$ and $R^{-1}\sum_{i=0}^{R-1} f_i(x) = \bar{g}(x)$.
For target scalar accuracy $\xi \in (0, 1]$, set $\theta = \xi/8$ and initialize $w_0(q, s, x) = 1$ for $0 \le q < R$, $s \in \{-1, +1\}$ and all $6^n$ outcomes $x$.
In round $t \in [L]$, a candidate pair $(j_t, b_t) \in [m] \times \{0, \dots, R - 1\}$ updates $w_t = w_{t - 1}(1 + y_t)$ with slot addition modulo $R$, where
\begin{align}
1 + y_t(q, s, x) &= 1 + \frac{\theta s}{2}(g_{j_t}(x) - f_{q + b_t}(x)), \qquad
\Phi_t = \frac{1}{R}\sum_{q=0}^{R-1}\sum_{s = \pm 1}\sum_x w_t(q, s, x),
\end{align}
so $\Phi_0 = 2\cdot 6^n$.
Since $|y_t| \le 3\theta/2 < 1/2$, every weight remains positive with $\ln(1 + y_t) \ge y_t - y_t^2$.
Whenever $\Phi_L \le 4\cdot 6^n$ and $L \ge 128(n + 1)/\xi^2$, Jensen's inequality over $q \in \{0, \dots, R - 1\}$ yields
\begin{align}
2(n + 1) > \ln(4\cdot 6^n) &\ge \frac{1}{R}\sum_{q=0}^{R-1}\sum_{t=1}^L (y_t(q, s, x) - y_t(q, s, x)^2) \ge \frac{\theta s}{2}\sum_{t=1}^L (g_{j_t}(x) - \bar{g}(x)) - \frac{9}{4}\theta^2 L,
\end{align}
and dividing by $\theta L/2$ at $s = \pm 1$ gives $|L^{-1}\sum_{t=1}^L g_{j_t}(x) - \bar{g}(x)| \le \xi$, hence $\|L^{-1}\sum_{t=1}^L \bar{h}_{j_t} - \bar{H}\| \le 3^k\xi$ by \cref{lem:pauli-dual-frame}.

To evaluate $\sum_x w_t(q, s, x)$ for fixed $(q, s)$, note first that every spin untouched by the $2t$ local terms in rounds $1, \dots, t$ contributes a scalar factor of $6$.
On an active spin $v$, the outcome $x_v \in \{X, Y, Z\} \times \{-1, +1\}$ is a classical label shared across every round $r \le t$ whose term or reference slot touches $v$.
Encoding $x_v$ on three binary wires with zero weight on the two unused bit triples and passing those three bits from one visit of $v$ to the next through degree-$3$ equality tensors leaves one six-outcome sum per active spin and creates a Boolean tensor network of $O(kt)$ binary wires and maximum degree $O(k)$.
By \cref{prop:arith-exact}, each candidate value of $\Phi_t$ is computed deterministically in $\poly(\ell_{\mathrm{in}}, n, L)\,2^{O(L/\sqrt{\log L})}$ time and polynomial space.

Under independent random $j_t \sim p$ and uniform $b_t \in \{0, \dots, R - 1\}$, we have $\bbE[y_t \mid w_{t-1}] = 0$, so $\Phi_t$ is a martingale.
In part~(a), setting $\xi = \zeta/3^k$ and choosing $(j_t, b_t)$ greedily to minimize $\Phi_t$ maintains $\Phi_L \le \Phi_0 < 4\cdot 6^n$.
In part~(b), track the running conflict counts $d_j(t) = \sum_{v=1}^t \chi(j, j_v)$ and conflict weights $u_j = \sum_{i : \chi(i, j) = 1} p_i \le u_{\max}$, and define the conditional expectation of $\Xi_L = L^{-1}\sum_{v=1}^L 2^{d_{j_v}(L)}$ under remaining independent draws from $p$,
\begin{align}
L \Xi_t &= \sum_{v=1}^t 2^{d_{j_v}(t)}(1 + u_{j_v})^{L - t} + (L - t)\sum_{j=1}^m p_j\,2^{d_j(t) + \chi(j, j)}(1 + u_j)^{L - t - 1},
\end{align}
omitting the second sum at $t = L$.
At $\xi = \zeta/(2\cdot 3^k)$, minimizing $\Phi_t/\Phi_0 + \Xi_t/\Xi_0$ greedily keeps $\Phi_L \le 2\Phi_0 = 4\cdot 6^n$ and $\Xi_L \le 2\Xi_0 \le 4 e^{u_{\max} L}$.
The unpruned average therefore approximates $\bar{H}$ within $3^k\xi = \zeta/2$, while deleting every step $v \in [L]$ with $d_{j_v}(L) > d_c$ removes at most a fraction $2^{-d_c}\Xi_L \le \zeta/2$ of the $L$ unit-norm terms and leaves internal conflict degree at most $d_c$.
\end{proof}

\section{Partition functions and Gibbs states}
\label{sec:gibbs-history-proof}

At inverse temperature $\beta > 0$, both the partition function $Z = \|A_\beta\|_F^2$ and the Gibbs state $\rho_\beta = A_\beta A_\beta^\dagger / Z$ reduce in \cref{sec:unified-framework} to Gram traces of $A_\beta = e^{-\beta H/2}$ at $B = I$.
In the extensive regime $\beta M = \Theta(n)$, a deterministic Taylor series contains exponentially many term sequences, while a Trotter product touches all $m$ interactions in every slice.
To keep individual operator sequences short on arbitrary graphs, we draw one normalized term $\bar{h}_j$ per step from $p_1, \dots, p_m$ in \cref{eq:norm-proxy} for a Poisson number of steps of mean $L$.
This produces a single random product $W$ of expected length $L$ whose expectation equals $A_\beta$ without any commutation hypothesis.

The main statistical difficulty is that $Z$ can be exponentially smaller than $2^n$, so an operator-norm variance bound scaling with $\|I\|_F^2 = 2^n$ would require exponentially many samples.
\Cref{lem:product-trace-moment} tracks the second-moment matrix across the entire spectrum and bounds $\bbE\|W\|_F^2 \le e^{(\beta M)^2/(4L)} Z$, proportional to $Z$ itself.
Larger $L$ suppresses the variance factor $e^{O((\beta M)^2/L)}$ at the cost of contracting larger $O(L)$-wire networks in $2^{O(L/\sqrt{\log L})}$ time via \cref{cor:product-gram-contraction}.
At $L = \Theta(\beta M (\log(\beta M))^{1/4})$ these two exponents match and give $2^{O(n/(\log n)^{1/4})}$ runtime in polynomial memory throughout $\beta M = O(n)$ at inverse-polynomial accuracy.

\begin{theorem}[Randomized Gibbs-state and partition-function estimation]
\label{thm:gibbs-readout}
Let $\beta > 0$ and $\varepsilon, \delta \in (0, 1/2)$.
A randomized algorithm outputs a compact classical description of an operator $\widetilde{A}_\beta$ and its normalizer $\widehat{Z} = \|\widetilde{A}_\beta\|_F^2 > 0$ such that, with probability at least $1 - \delta$, the density matrix $\widetilde{\rho}_\beta = \widetilde{A}_\beta\widetilde{A}_\beta^\dagger/\widehat{Z}$ satisfies
\begin{align}
\|\widetilde{A}_\beta - A_\beta\|_F &\le \frac{\varepsilon}{4}\|A_\beta\|_F, \qquad \left|\frac{\widehat{Z}}{Z} - 1\right| \le \varepsilon, \qquad \tfrac{1}{2}\|\widetilde{\rho}_\beta - \rho_\beta\|_1 \le \frac{\varepsilon}{4}.
\label{eq:thm-gibbs-accuracy}
\end{align}
For any product input $B$ and any $k$-local or product observable $O$, evaluating $G(\widetilde{A}_\beta, B; O)$ uses space polynomial in $\ell_{\mathrm{in}}$, $\ell_B$, $\ell_O$, $n$, $\beta M$, $\log(1/\varepsilon)$ and $\log(1/\delta)$, and worst-case time
\begin{align}
\poly(\ell_{\mathrm{in}}, \ell_B, \ell_O, n, \beta M, \log(1/\varepsilon), \log(1/\delta))\,\varepsilon^{-4}\,2^{O(\beta M/(\log(\beta M))^{1/4})}.
\label{eq:thm-gibbs-resources}
\end{align}
On the success event, expectations and precision-$b$ computational-basis samples computed from \cref{prop:readout-guarantees} at $B = I$ approximate those of $\rho_\beta$ within $(\varepsilon/2)\|O\|$ and total variation distance $\varepsilon/4 + 2^{-b}$, with $\poly(b)$ overhead.
\end{theorem}

\subsection{Randomized product expansion}
\label{subsec:gibbs-product}

Put $\gamma = \beta M/2$, so $A_\beta = e^{-\gamma\bar{H}}$.
For an integer mean length $L \ge 1$, define the Hermitian local filters $C_j = I - (\gamma/L)\bar{h}_j$ for $j \in [m]$, which satisfy $\bbE_j C_j = I - (\gamma/L)\bar{H}$ under $p_1, \dots, p_m$.
Draw $\ell \sim \mathrm{Poi}(L)$ and independent indices $j_1, \dots, j_\ell \in [m]$ from $p_1, \dots, p_m$, and form $W = C_{j_\ell}\cdots C_{j_1}$, taking the empty product to be $I$.
Because the draws are independent across steps, $\bbE[W \mid \ell = t] = (I - (\gamma/L)\bar{H})^t$ holds regardless of noncommutation, and averaging over $\ell$ recovers $A_\beta$,
\begin{align}
\bbE W &= e^{-L}\sum_{t=0}^\infty \frac{L^t}{t!}\left(I - \frac{\gamma}{L}\bar{H}\right)^t = e^{-\gamma\bar{H}} = A_\beta.
\end{align}
Related Poisson product formulas have been used in real-time evolution~\cite{GranetDreyer24}.
Imaginary-time methods also use products with a fixed number of randomly sampled factors~\cite{PocrnicEtAl23,MartynEtAl26}.

To bound $\bbE\|W\|_F^2 = \Tr(\bbE[W W^\dagger])$ in units of $Z$, we control $t$-fold products of independent random matrices by stepping through Schatten norms from $\|\cdot\|_\infty$ to $\|\cdot\|_1$.

\begin{lemma}[Product trace moments]
\label{lem:product-trace-moment}
Fix an integer $t \ge 1$ and a positive semidefinite matrix $D$.
Let $R_1, \dots, R_t$ be independent random matrices of the same dimension satisfying $\bbE[R_i^\dagger R_i] \preceq D$ and $\bbE[R_i R_i^\dagger] \preceq D$ for all $i \in [t]$.
Then
\begin{align}
\bbE\|R_t \cdots R_1\|_F^2 &\le \Tr(D^t).
\label{eq:product-trace-moment}
\end{align}
\end{lemma}

\begin{proof}
At $t = 1$, we have $\bbE\|R_1\|_F^2 = \Tr(\bbE[R_1^\dagger R_1]) \le \Tr(D)$.
For $t \ge 2$, define the positive map $\Psi_i(S) = \bbE[R_i S R_i^\dagger]$, so independence gives $\bbE\|R_t\cdots R_1\|_F^2 = \|\Psi_t\cdots\Psi_1(I)\|_1$.
Expand $S = \sum_a x_a |u_a\rangle\langle u_a| \succeq 0$ and $T = \sum_b y_b |v_b\rangle\langle v_b| \succeq 0$ in orthonormal eigenbases, and put $w_{ba} = \bbE|\langle v_b|R_i|u_a\rangle|^2$.
The hypotheses on $R_i$ imply $\sum_b w_{ba} \le \langle u_a|D|u_a\rangle$ and $\sum_a w_{ba} \le \langle v_b|D|v_b\rangle$.
For $0 \le j \le t - 1$, set $\theta = j/(t - 1) \in [0, 1]$ with convention $t/0 = \infty$.
By scalar H\"older's inequality with exponents $1/\theta$ and $1/(1 - \theta)$, using $x_a \le \|S\|_\infty$ at $\theta = 0$ and $y_b \le \|T\|_\infty$ at $\theta = 1$, together with \cref{lem:shared-matrix-ineq}(c),
\begin{align}
\Tr(T\Psi_i(S)) &= \sum_{a, b} w_{ba} x_a y_b \le \|D\|_t \|S\|_{t/j} \|T\|_{t/(t - 1 - j)}.
\end{align}
Taking the supremum over $T \succeq 0$ with $\|T\|_{t/(t - 1 - j)} \le 1$ gives $\|\Psi_i(S)\|_{t/(j + 1)} \le \|D\|_t \|S\|_{t/j}$ by Schatten duality, and iterating from $j = 0$ to $t - 1$ starting at $S = I$ yields \cref{eq:product-trace-moment}.
\end{proof}

For the Hermitian filters $C_j$, both single-step second moments equal $\Sigma = \bbE_j C_j^2 \succeq 0$.
Because $\bar{h}_j^2 \preceq I$,
\begin{align}
\Sigma &= I - \frac{2\gamma}{L}\bar{H} + \frac{\gamma^2}{L^2}\bbE_j\bar{h}_j^2, \qquad L(\Sigma - I) \preceq -2\gamma\bar{H} + \frac{\gamma^2}{L}I.
\end{align}
From \cref{lem:product-trace-moment} with $D = \Sigma$ at each fixed $\ell = t$ and \cref{lem:shared-matrix-ineq}(a) applied to $L(\Sigma - I)$, we obtain
\begin{align}
\bbE\|W\|_F^2 &\le e^{-L}\sum_{t=0}^\infty \frac{L^t}{t!}\Tr(\Sigma^t) = \Tr(e^{L(\Sigma - I)}) \le e^{\gamma^2/L}\Tr(e^{-2\gamma\bar{H}}) = e^{\gamma^2/L}Z.
\label{eq:proof-second-moment}
\end{align}
For two independent draws $W_1$ and $W_2$, Cauchy--Schwarz shows that $\Real\Tr(W_1 W_2^\dagger)$ is an unbiased estimator of $Z$ with second moment at most $e^{2\gamma^2/L}Z^2$, and the sample mean $\bar{W} = N^{-1}\sum_{i=1}^N W_i$ satisfies $\bbE\|\bar{W} - A_\beta\|_F^2 = (\bbE\|W\|_F^2 - Z)/N \le (e^{\gamma^2/L} - 1)Z/N$.

A purification of $A$ and $\widetilde{A}$ on $2n$ spins converts relative Frobenius accuracy into partition-function and trace-distance bounds.

\begin{lemma}[Gibbs-state error from Frobenius approximation]
\label{lem:amp-to-gibbs}
Let $\varepsilon \in [0, 1)$, and let $A \ne 0$ and $\widetilde{A}$ be $n$-spin operators satisfying $\|\widetilde{A} - A\|_F \le \varepsilon \|A\|_F$.
Put $Z = \|A\|_F^2$ and $\widehat{Z} = \|\widetilde{A}\|_F^2$.
Then $\widehat{Z} > 0$, and the states $\rho = A A^\dagger/Z$ and $\widetilde{\rho} = \widetilde{A}\widetilde{A}^\dagger/\widehat{Z}$ obey
\begin{align}
(1 - \varepsilon)^2 &\le \frac{\widehat{Z}}{Z} \le (1 + \varepsilon)^2, \qquad \tfrac{1}{2}\|\widetilde{\rho} - \rho\|_1 \le \varepsilon,
\end{align}
so $|\Tr(O\widetilde{\rho}) - \Tr(O\rho)| \le 2\varepsilon\|O\|$ for every observable $O$.
\end{lemma}

\begin{proof}
The triangle inequality gives $1 - \varepsilon \le \|\widetilde{A}\|_F / \|A\|_F \le 1 + \varepsilon$, whose square bounds $\widehat{Z}/Z$.
On $2n$ spins, the vector $|A\rangle = \sum_{y \in \{0, 1\}^n} (A|y\rangle) \otimes |y\rangle$ has Euclidean norm $\|A\|_F$ and partial trace $A A^\dagger$ over the second register.
Hence $|v\rangle = |A\rangle/\|A\|_F$ and $|\widetilde{v}\rangle = |\widetilde{A}\rangle/\|\widetilde{A}\|_F$ purify $\rho$ and $\widetilde{\rho}$.
Because partial trace is contractive in trace norm and the Euclidean distance from $|v\rangle$ to the ray through $|\widetilde{v}\rangle$ is at most $\||v\rangle - |\widetilde{A}\rangle/\|A\|_F\|_2$,
\begin{align}
\tfrac{1}{2}\|\widetilde{\rho} - \rho\|_1 &\le \tfrac{1}{2}\||\widetilde{v}\rangle\langle\widetilde{v}| - |v\rangle\langle v|\|_1 = \sqrt{1 - |\langle\widetilde{v}|v\rangle|^2} \le \frac{\|A - \widetilde{A}\|_F}{\|A\|_F} \le \varepsilon,
\end{align}
and \cref{lem:shared-matrix-ineq}(c) yields $|\Tr(O\widetilde{\rho}) - \Tr(O\rho)| \le 2\varepsilon\|O\|$.
\end{proof}

\subsection{Polynomial-space state construction}
\label{subsec:gibbs-finite}

Averaging $N = \Theta(e^{\gamma^2/L}/\varepsilon^2)$ independent copies of $W$ brings the expected Frobenius error below $(\varepsilon/4)\|A_\beta\|_F$.
Storing $N$ sampled products explicitly would use $\Omega(N)$ memory when $\beta M$ grows with $n$.
To represent the batch in polynomial space, we first discretize $W$ onto finitely many random bits by capping the Poisson length and rounding sampling probabilities downward, and then generate each batch on demand from a short pairwise-independent Toeplitz seed selected by streaming inner products across $O(\log(1/\delta))$ candidate seeds.

\paragraph{Discretizing Poisson products.}\phantomsection\label{eq:poisson-geom-cap}
Suppose $W$ draws $\ell \sim \mathrm{Poi}(L)$ of integer mean $L \ge 1$ followed by $\ell$ independent draws from an $m$-outcome distribution.
For a power-of-two tolerance $u \in (0, 1/4]$, cap the length at $L_{\max} = \lceil 2L + \log(1/u)\rceil$.
Since $2^{L_{\max}} \ge 4^L/u$ and $e < 4$, the upper tail obeys $\sum_{t > L_{\max}} L^t/t! < 2^{-L_{\max}} e^{2L} < u e^L$ and $\sum_{r=0}^{L_{\max}} L^r/r! > (1 - u)e^L$.
Normalizing the kept weights to sum to $1 - u$ yields exact rational length probabilities without computing $e^{-L}$,
\begin{align}
q_t &= \frac{(1 - u)\,L^t/t!}{\sum_{r=0}^{L_{\max}} L^r/r!} < e^{-L}\frac{L^t}{t!} \qquad \text{for } 0 \le t \le L_{\max}.
\label{eq:thinned-poisson}
\end{align}
Rounding each $q_t$ downward to a dyadic step at most $u/(L_{\max} + 1)$ and each step probability downward to a dyadic step at most $u/(m L_{\max})$, while assigning the leftover probability mass to the zero operator, defines a finite-bit sampler $\widetilde{W}$ using $s = O(L_{\max}\log(m L_{\max}/u))$ random bits.
Every nonzero outcome satisfies $\Pr[\widetilde{W} = w] \le \Pr[W = w]$ and at most $3u$ total probability mass is shifted to $0$, while the sampled length $t \in \{0, \dots, L_{\max}\}$ obeys
\begin{align}
\bbE[2^{t - 3L}] &\le 2^{-3L} e^{-L}\sum_{t=0}^\infty \frac{(2L)^t}{t!} = \left(\frac{e}{8}\right)^L < \frac{1}{2}.
\label{eq:excess-length-moment}
\end{align}

\begin{lemma}[Polynomial-space batch selection]
\label{lem:finite-amplitude-estimator}
Let $W$ be a discrete random operator of nonzero mean $A = \bbE W$ obeying $\bbE\|W\|_F^2 \le V\|A\|_F^2$ for some $V \ge 1$, and fix $\varepsilon_0, \delta \in (0, 1/2)$.
Let $\widetilde{W}$ be the $s$-bit discretization of \cref{eq:thinned-poisson} at mean $L \ge 1$ and tolerance $u \in (0, \varepsilon_0^2/(256 V)]$, which satisfies
\begin{align}
\|\bbE\widetilde{W} - A\|_F &\le \frac{\varepsilon_0}{8}\|A\|_F, \qquad \bbE\|\widetilde{W}\|_F^2 \le V\|A\|_F^2.
\label{eq:thinned-bias-moment}
\end{align}
Assume that all inner products $\Real\Tr(\widetilde{W}_1^\dagger \widetilde{W}_2)$ share a known $r_0$-bit positive integer denominator with cleared numerators of bit length at most $r_0$.
For $N = \lceil 256 V/\varepsilon_0^2\rceil$, a randomized algorithm evaluates $O(N^2\log^2(1/\delta))$ pairwise inner products using $\poly(s, r_0, \log(N/\delta))$ working space beyond single-trace evaluation and outputs an $O(s + \log N)$-bit seed whose batch average $\widetilde{A} = N^{-1}\sum_{i=0}^{N-1} \widetilde{W}_i$ satisfies, with probability at least $1 - \delta$,
\begin{align}
\widetilde{A} \ne 0, \qquad \sum_{i=0}^{N-1} 2^{t_i - 3L} \le 8 N, \qquad \|\widetilde{A} - A\|_F \le \varepsilon_0\|A\|_F.
\label{eq:proof-medoid}
\end{align}
\end{lemma}

\begin{proof}
Couple $\widetilde{W} = (1 - E)W$ via an indicator $E \in \{0, 1\}$ with $\Pr[E = 1 \mid W = w] = 1 - \Pr[\widetilde{W} = w]/\Pr[W = w]$ for $w \ne 0$ in the support of $W$ and $E = 0$ at $w = 0$.
Then $\bbE E \le 3u$ and $\bbE\|\widetilde{W}\|_F^2 \le \bbE\|W\|_F^2 \le V\|A\|_F^2$.
By Cauchy--Schwarz, $\|\bbE\widetilde{W} - A\|_F = \|\bbE[EW]\|_F \le \sqrt{3u V}\,\|A\|_F < (\varepsilon_0/8)\|A\|_F$, proving \cref{eq:thinned-bias-moment}.

Put $d = \lceil\log(N + 1)\rceil$ and view each $i \in \{0, \dots, N - 1\}$ as a vector in $\bbF_2^d$.
A $(2s + d - 1)$-bit seed specifies an $s \times d$ binary Toeplitz matrix $T$ and shift $v \in \bbF_2^s$, generating pairwise-independent uniform bit strings $h(i) = T i + v \in \bbF_2^s$.
Draw $g = 2\lceil\log(1/\delta)\rceil + 1$ independent seeds.
For each $a \in [g]$, check $\sum_{i=0}^{N-1} 2^{t_i - 3L} \le 8 N$ from the sampled lengths alone.
Define $\widetilde{A}^{(a)} = N^{-1}\sum_{i=0}^{N-1} \widetilde{W}(h^{(a)}(i))$ when this budget holds, and otherwise mark batch $a$ as discarded with $\widetilde{A}^{(a)} = 0$.
By pairwise independence, the unguarded batch average has mean-square error at most $(V/N)\|A\|_F^2 \le (\varepsilon_0/16)^2\|A\|_F^2$ around $\bbE\widetilde{W}$.
With $r = (\varepsilon_0/4)\|A\|_F$, Markov's inequality bounds both the Frobenius deviation above $r$ and the length-budget overflow in \cref{eq:excess-length-moment} by $1/16$, so each $\widetilde{A}^{(a)}$ is undiscarded and within $r$ of $\bbE\widetilde{W}$ except with probability below $1/8$.
The probability that at least $(g + 1)/2$ batches fail is at most
\begin{align}
\sum_{j = (g + 1)/2}^{g} \binom{g}{j}\left(\frac{1}{8}\right)^j &\le 2^{g - 1}\left(\frac{1}{8}\right)^{(g + 1)/2} = 2^{-(g + 5)/2} < \delta.
\label{eq:majority-tail}
\end{align}
We stream cleared numerators over the common denominator to compute $\|\widetilde{A}^{(a)} - \widetilde{A}^{(c)}\|_F^2$ for all $a, c \in [g]$ in polynomial space, and select an undiscarded batch $a_*$ minimizing the median squared distance over $c \in [g]$, defaulting to seed $1$ if every batch was discarded.
Whenever a strict majority of batches succeed, their pairwise distances are at most $2r$, so $\widetilde{A}^{(a_*)}$ is undiscarded and lies within $2r$ of at least one successful batch, hence within $3r + (\varepsilon_0/8)\|A\|_F < \varepsilon_0\|A\|_F$ of $A$.
Since $\varepsilon_0 < 1/2$ and $A \ne 0$, this also guarantees $\widetilde{A}^{(a_*)} \ne 0$.
\end{proof}

\begin{proof}[Proof of \cref{thm:gibbs-readout}]
Choose the least integer $d_L \ge 1$ satisfying $2^{d_L^4} \ge 4 + \beta M$.
Set $L = d_L\lceil 1 + \gamma\rceil$ and $\nu = \gamma^2/L$, and define
\begin{align}
V &= \begin{cases} 1 + 2\nu, & \nu \le 1,\\ 2^{\lceil 3\nu/2\rceil}, & \nu > 1, \end{cases}
\qquad \varepsilon_0 = \frac{\varepsilon}{4}, \qquad u = 2^{\lfloor\log(\varepsilon_0^2/(256 V))\rfloor}.
\label{eq:gibbs-params}
\end{align}
Because $e^\nu \le 1 + 2\nu$ on $[0, 1]$ and $e < 2^{3/2}$, we have $V \ge e^\nu$ and $u \le \varepsilon_0^2/(256 V)$, with $L_{\max} = \lceil 2L + \log(1/u)\rceil = O(L + \log(1/\varepsilon))$.

If positive integers $Q, D_B, D_O$ clear the local filters $C_1, \dots, C_m$ and $B, O$, then $Q^{2 L_{\max}} D_B D_O$ clears every trace $\Tr(O \widetilde{W}_i B \widetilde{W}_{i'}^\dagger)$ of lengths $t_i, t_{i'} \le L_{\max}$, with both denominator and cleared numerator of bit length $\poly(\ell_{\mathrm{in}}, \ell_B, \ell_O, n, L_{\max})$ because $\|C_j\| \le 2$.
By \cref{cor:product-gram-contraction}, contracting one pair uses polynomial space and time $\poly(\ell_{\mathrm{in}}, \ell_B, \ell_O, n, L_{\max})\,2^{c_2(t_i + t_{i'})/\sqrt{\log(t_i + t_{i'})}}$ for a constant $c_2 > 0$.
Subadditivity gives $(t_i + t_{i'})/\sqrt{\log(t_i + t_{i'})} \le t_i/\sqrt{\log t_i} + t_{i'}/\sqrt{\log t_{i'}}$, and for $t > 6L$ with $\log t > 4 c_2^2$ we have $c_2 t/\sqrt{\log t} < t/2 < t - 3L$, so
\begin{align}
2^{c_2(t_i + t_{i'})/\sqrt{\log(t_i + t_{i'})}} &\le 2^{O(L/\sqrt{\log L})}(1 + 2^{t_i - 3L})(1 + 2^{t_{i'} - 3L}).
\label{eq:tail-contraction-bound}
\end{align}

By \cref{lem:finite-amplitude-estimator} applied to $\widetilde{W}$, the selected batch average $\widetilde{A}$ is undiscarded and nonzero, satisfying $\|\widetilde{A} - A_\beta\|_F \le (\varepsilon/4)\|A_\beta\|_F$ with probability at least $1 - \delta$.
When $\widetilde{A} = 0$, we set $\widetilde{A}_\beta = I$ and return $\widehat{Z} = 2^n$ with $G(I, B; O) = \Tr(O B)$ directly.
Otherwise $\widetilde{A}_\beta = \widetilde{A}$ satisfies \cref{eq:thm-gibbs-accuracy} on the $1 - \delta$ event by \cref{lem:amp-to-gibbs}, and streaming pairs from the selected seed over the common denominator evaluates
\begin{align}
G(\widetilde{A}_\beta, B; O) &= \frac{1}{N^2}\sum_{i, i' = 0}^{N - 1} \Tr(O \widetilde{W}_i B \widetilde{W}_{i'}^\dagger)
\label{eq:proof-bilinear}
\end{align}
in polynomial space.
Under the budget $\sum_{i=0}^{N-1}(1 + 2^{t_i - 3L}) \le 9 N$, summing \cref{eq:tail-contraction-bound} over all $N^2$ pairs with $N = O(V/\varepsilon^2)$ and $\log V + L/\sqrt{\log L} = O(\beta M/(\log(\beta M))^{1/4})$ establishes \cref{eq:thm-gibbs-resources}.
\end{proof}

\subsection{Direct observable estimation and cooling}
\label{subsec:thermal-observables}

When one needs only $Z$ and a fixed list of observables $O_1, \dots, O_q$ without building a reusable state description, averaging independent pairs $(\widetilde{W}_1, \widetilde{W}_2)$ directly avoids pairwise batch comparisons and lowers the accuracy dependence from $\varepsilon^{-4}$ to $\varepsilon^{-2}$.

\begin{proposition}[Partition function and expectations from independent pairs]
\label{prop:direct-pair-readout}
Let $\beta > 0$ and $\varepsilon, \delta \in (0, 1/2)$, and let $O_1, \dots, O_q$ be $q \ge 1$ Hermitian $k$-local or product observables of maximum encoding bit length $\ell_O$.
A randomized algorithm outputs $\widehat{Z} > 0$ and $\widehat{e}_1, \dots, \widehat{e}_q$ such that, with probability at least $1 - \delta$,
\begin{align}
\left|\frac{\widehat{Z}}{Z} - 1\right| &\le \varepsilon, \qquad \left|\widehat{e}_s - \Tr(O_s\rho_\beta)\right| \le \varepsilon\|O_s\| \quad \text{for all } s \in [q],
\end{align}
using space $\poly(\ell_{\mathrm{in}}, \ell_O, n, \beta M, q, \log(1/\varepsilon), \log(1/\delta))$ and worst-case time
\begin{align}
\poly(\ell_{\mathrm{in}}, \ell_O, n, \beta M, q, \log(1/\varepsilon), \log(1/\delta))\,\varepsilon^{-2}\,2^{O(\beta M/(\log(\beta M))^{1/4})}.
\end{align}
\end{proposition}

\begin{proof}
Set $\varepsilon_0 = \varepsilon/8$ in \cref{eq:gibbs-params}, so \cref{eq:thinned-bias-moment} gives $\|\bbE\widetilde{W} - A_\beta\|_F \le (\varepsilon/64)\sqrt{Z}$ and $\bbE\|\widetilde{W}\|_F^2 \le V Z$.
For any Hermitian observable $O$ and independent draws $\widetilde{W}_1, \widetilde{W}_2$ of lengths $t_1, t_2$, the real part $\Real\Tr(O \widetilde{W}_1 \widetilde{W}_2^\dagger)$ has expectation $\Tr(O(\bbE\widetilde{W})(\bbE\widetilde{W})^\dagger)$ within $(\varepsilon/16)\|O\|Z$ of $\Tr(O e^{-\beta H})$ and second moment at most $\|O\|^2 V^2 Z^2$.

Draw $g = 2\lceil\log((q + 1)/\delta)\rceil + 1$ independent batches of $N = \Theta((V/\varepsilon)^2)$ pairs each.
In each batch, verify $\sum(1 + 2^{t_1 - 3L})(1 + 2^{t_2 - 3L}) \le 64 N$ before contracting, and set the batch averages to zero if this budget fails.
By \cref{eq:excess-length-moment}, each pair factor has mean $(1 + \bbE[2^{t - 3L}])^2 < 9/4$, so $N = \Theta((V/\varepsilon)^2)$ keeps both budget overflow and Chebyshev deviation above $(\varepsilon/16)\|O\|Z$ below $1/16$.
Each batch average for $I$ or $O_s$ therefore lies within $(\varepsilon/8)\|O\|Z$ of $\Tr(O e^{-\beta H})$ with probability at least $7/8$.
By \cref{eq:majority-tail} and a union bound across $I$ and $O_1, \dots, O_q$, the batch medians $\widehat{Z}$ and $\widehat{G}_s$ satisfy $|\widehat{Z} - Z| \le (\varepsilon/8)Z$ and $|\widehat{G}_s - \Tr(O_s e^{-\beta H})| \le (\varepsilon/8)\|O_s\|Z$ simultaneously with probability at least $1 - \delta$.
Output $\widehat{e}_s = \widehat{G}_s/\widehat{Z}$ when $\widehat{Z} > 0$, defaulting to $\widehat{Z} = 1$ and $\widehat{e}_s = 0$ otherwise.
On the success event, $\widehat{Z} \ge (1 - \varepsilon/8)Z > 0$ and $|\widehat{e}_s - \Tr(O_s\rho_\beta)| \le \frac{\varepsilon/4}{1 - \varepsilon/8}\|O_s\| \le \varepsilon\|O_s\|$, and summing \cref{eq:tail-contraction-bound} under the $64 N$ cap gives the runtime bound.
\end{proof}

A symmetrized pair $\tfrac{1}{2}(\widetilde{W}_1\widetilde{W}_2^\dagger + \widetilde{W}_2\widetilde{W}_1^\dagger)$ need not be positive semidefinite.
By contrast, $\widetilde{\rho}_\beta = \widetilde{A}_\beta\widetilde{A}_\beta^\dagger/\widehat{Z}$ in \cref{thm:gibbs-readout} is a density matrix, so at $\beta = 2n/(\varepsilon M)$ column selection in \cref{prop:readout-guarantees}(c) isolates a low-energy pure state.

\begin{corollary}[Ground-state estimation by cooling]
\label{cor:thermal-ground-column}
Let $\varepsilon, \delta \in (0, 1/2)$.
With probability at least $1 - \delta$, a randomized algorithm outputs an upper bound $U$ and a compact description $(\widetilde{A}_\beta, y)$ with $y \in \{0, 1\}^n$ and $\widetilde{A}_\beta|y\rangle \ne 0$ such that $|\phi\rangle = \widetilde{A}_\beta|y\rangle / \|\widetilde{A}_\beta|y\rangle\|_2$ satisfies
\begin{align}
U - \varepsilon M &\le E_0(H) \le U = \langle\phi|H|\phi\rangle,
\label{eq:thermal-column-bracket}
\end{align}
with observable readout and sampling via \cref{prop:readout-guarantees} at polynomial overhead, in space $\poly(\ell_{\mathrm{in}}, n, \varepsilon^{-1}, \log(1/\delta))$ and time
\begin{align}
\poly(\ell_{\mathrm{in}}, n, \varepsilon^{-1}, \log(1/\delta))\,2^{O((n/\varepsilon)/(\log(n/\varepsilon))^{1/4})}.
\end{align}
\end{corollary}

\begin{proof}
Apply \cref{thm:gibbs-readout} at $\beta = 2n/(\varepsilon M)$ and accuracy $\varepsilon$.
By \cref{lem:shared-thermo}(c) at $P = I$, the exact Gibbs energy obeys $\Tr(H\rho_\beta) \le E_0(H) + \frac{\ln 2}{2}\varepsilon M$.
On the success event, $\tfrac{1}{2}\|\widetilde{\rho}_\beta - \rho_\beta\|_1 \le \varepsilon/4$ and $\|H\| \le M$ give $|\Tr(H\widetilde{\rho}_\beta) - \Tr(H\rho_\beta)| \le \varepsilon M/2$, hence $\Tr(H\widetilde{\rho}_\beta) < E_0(H) + \varepsilon M$.
Column selection in \cref{prop:readout-guarantees}(c) then finds $y \in \{0, 1\}^n$ satisfying \cref{eq:thermal-column-bracket} within the resources of \cref{eq:thm-gibbs-resources} at $\beta M = 2n/\varepsilon$.
\end{proof}

\subsection{Deterministic high-temperature expansions}
\label{sec:deterministic-gibbs-proofs}

At subextensive strength $\beta M = o(n)$, expanding $A_\beta = e^{-\gamma\bar{H}}$ in the $n$-spin Pauli basis requires neither randomness nor signed tensor crossing.
For $\beta M = O(\log n)$ and inverse-polynomial $\varepsilon$, keeping only the largest Pauli coefficients after each multiplication prevents $n^{\Theta(\log n)}$ blowup even on dense graphs.
Throughout the wider regime $\beta M = o(n)$, recursive degree halving evaluates individual Pauli coefficients depth-first in polynomial space.

\begin{theorem}[Deterministic high-temperature Gibbs approximation]
\label{thm:deterministic-gibbs}
Let $\beta > 0$ and $\varepsilon \in (0, 1/2)$.
In both parts below, a deterministic algorithm outputs an implicit description of $\widetilde{A}_\beta$ and $\widehat{Z} = \|\widetilde{A}_\beta\|_F^2 > 0$ whose normalized state $\widetilde{\rho}_\beta = \widetilde{A}_\beta\widetilde{A}_\beta^\dagger/\widehat{Z}$ satisfies
\begin{align}
\left|\frac{\widehat{Z}}{Z} - 1\right| \le \varepsilon, \qquad \tfrac{1}{2}\|\widetilde{\rho}_\beta - \rho_\beta\|_1 \le \frac{\varepsilon}{4},
\end{align}
with Gram-trace evaluation and sampling via \cref{prop:readout-guarantees} incurring polynomial overhead in $\ell_B + \ell_O + b$.
\begin{enumerate}
\item[(a)] Iterative Pauli pruning runs in time and space $\poly(\ell_{\mathrm{in}}, n, \beta M)\,\varepsilon^{-O(1)} e^{O(\beta M)}$, which is polynomial on polynomial-size inputs when $\beta M = O(\log n)$ and $\varepsilon = 1/\poly(n)$.
\item[(b)] A Taylor expansion of degree $d_T = O(\beta M + \log(1/\varepsilon)/\log(\log(1/\varepsilon)/(\beta M)))$ runs in space $\poly(\ell_{\mathrm{in}}, n, d_T)$ and time
\begin{align}
\poly(\ell_{\mathrm{in}}, n, d_T)\,2^{O(\min\{d_T, n\}\log(e\max\{d_T/n,\, n/d_T\}))},
\end{align}
which is $2^{o(n)}$ in polynomial space on polynomial-size inputs whenever $\beta M = o(n)$ and $\log(1/\varepsilon) = o(n\log(n/(\beta M)))$.
\end{enumerate}
\end{theorem}

\begin{proof}[Proof of \cref{thm:deterministic-gibbs}(a)]
Set $d_T = \lceil 8\gamma\rceil + \lceil\log(8/\varepsilon)\rceil$.
For any $n$-spin operator $W$ and Pauli string $P \in \{I, X, Y, Z\}^{\otimes n}$, put $[P]W = \mathrm{tr}_n(PW)$ and $\|W\|_{\mathrm{P}, 1} = \sum_P |[P]W|$, so $2^{-n}\|W\|_F^2 = \sum_P |[P]W|^2$.
Each $k$-local term $\bar{h}_j$ satisfies $\|\bar{h}_j\| \le 1$ and spans at most $4^k$ Pauli strings, giving $\|\bar{h}_j\|_{\mathrm{P}, 1} \le 2^k$ by Cauchy--Schwarz and $\|\bar{H}\|_{\mathrm{P}, 1} \le 2^k$.

For an integer $s \ge 1$, let $\mathcal{T}_s(W)$ keep up to $s$ Pauli terms of $W$ of largest magnitude.
If $x$ is the largest discarded coefficient magnitude, the discarded $\ell_1$ weight is at most $\|W\|_{\mathrm{P}, 1} - s x$, and therefore
\begin{align}
2^{-n}\|W - \mathcal{T}_s(W)\|_F^2 &\le x(\|W\|_{\mathrm{P}, 1} - s x) \le \frac{\|W\|_{\mathrm{P}, 1}^2}{4s}.
\end{align}
Initialize $D_0 = I$ and iterate $D_j = \mathcal{T}_s(\bar{H} D_{j - 1})$ for $j = 1, \dots, d_T$.
Submultiplicativity of $\|\cdot\|_{\mathrm{P}, 1}$ gives $\|\bar{H} D_{j - 1}\|_{\mathrm{P}, 1} \le 2^{kj}$, and $\|\bar{H}\| \le 1$ yields $2^{-n/2}\|D_j - \bar{H}^j\|_F \le 2^{kj}/\sqrt{s}$ by induction.

Form $\widetilde{A}_\beta = \sum_{j=0}^{d_T} ((-\gamma)^j/j!) D_j$ and $\widehat{Z} = 2^n\sum_P |[P]\widetilde{A}_\beta|^2$.
Every eigenvalue $E$ of $H$ obeys $|\beta E/2| \le \gamma$, and since $2\gamma \le (d_T + 1)/4$, the relative Taylor remainder satisfies
\begin{align}
\frac{\left|e^{-\beta E/2} - \sum_{j=0}^{d_T} \frac{(-\beta E/2)^j}{j!}\right|}{e^{-\beta E/2}} &\le e^{2\gamma}\frac{\gamma^{d_T + 1}}{(d_T + 1)!} \le e^{2\gamma}\left(\frac{e\gamma}{d_T + 1}\right)^{d_T + 1} \le 2^{-(d_T + 1)} \le \frac{\varepsilon}{8}.
\label{eq:taylor-relative-rem}
\end{align}
Taking $s = 2^{2\lceil 3(2^k + 1)\gamma/2\rceil + 2\lceil\log(8/\varepsilon)\rceil}$ bounds $2^{-n/2}\|\widetilde{A}_\beta - \sum_{j=0}^{d_T}((-\gamma)^j/j!)\bar{H}^j\|_F \le e^{2^k\gamma}/\sqrt{s} \le (\varepsilon/8)e^{-\gamma} \le (\varepsilon/8)2^{-n/2}\|A_\beta\|_F$.
Hence $\|\widetilde{A}_\beta - A_\beta\|_F \le (\varepsilon/4)\|A_\beta\|_F$, and \cref{lem:amp-to-gibbs} gives the accuracy guarantees.
Because $\widetilde{A}_\beta$ stores at most $(d_T + 1)s$ Pauli strings and each trace $\Tr(O P B Q)$ factors across single spins outside at most $k$ spins of $O$, readout runs within the stated bounds.
\end{proof}

\begin{proposition}[Balanced recursion for Pauli coefficients]
\label{prop:pauli-recursion}
Let $H = \sum_{j=1}^m h_j$ be a $k$-local Hamiltonian on $n$ spins, and let $P \in \{I, X, Y, Z\}^{\otimes n}$ be a Pauli string of nonidentity weight $\operatorname{wt}(P)$.
For every integer $\ell \ge 1$, the Pauli coefficient $[P]H^\ell = \mathrm{tr}_n(P H^\ell)$ vanishes when $\operatorname{wt}(P) > k\ell$ and can be computed deterministically in space $\poly(\ell_{\mathrm{in}}, n, \ell)$ and time
\begin{align}
\poly(\ell_{\mathrm{in}}, n, \ell)\,2^{O(\min\{\ell, n\}\log(e\max\{\ell/n,\, n/\ell\}))}.
\end{align}
\end{proposition}

\begin{proof}
Expanding each $h_j$ in the Pauli basis on $V_j$ expresses $H$ as at most $4^k m$ Pauli terms cleared by $q = 2^k q_0$, where $q_0$ is the product of input denominators, so $q^\ell [P]H^\ell$ is a Gaussian integer of bit length $\poly(\ell_{\mathrm{in}}, \ell)$.
The claim is immediate for $\ell = 1$ or $\operatorname{wt}(P) > k\ell$.
For $\ell \ge 2$ and $\ell_1 = \lfloor\ell/2\rfloor$, each Pauli string $Q$ of weight at most $k\ell_1$ determines a unique string $Q'$ and phase $\omega \in \{\pm 1, \pm i\}$ with $Q Q' = \omega P$, so
\begin{align}
[P]H^\ell &= \sum_{\operatorname{wt}(Q) \le k\ell_1} \omega\,([Q]H^{\ell_1})([Q']H^{\ell - \ell_1}),
\end{align}
omitting terms with $\operatorname{wt}(Q') > k(\ell - \ell_1)$.
Depth-first recursion maintains $O(\log\ell)$ stack frames of bit size $\poly(\ell_{\mathrm{in}}, \ell)$.
At recursion depth $d \ge 0$, the smaller exponent is $\ell_d \le \ell/2^d$ and the number of $n$-spin Pauli strings of weight at most $k\ell_d$ is $\sum_{j=0}^{\min\{n, k\ell_d\}} 3^j\binom{n}{j}$, whose logarithm is bounded both by $2n$ and by $O(\ell_d\log(e n/\ell_d))$ when $\ell_d \le n$.
Summing over $d \ge 0$ yields $O(\ell\log(e n/\ell))$ for $\ell \le n$, and bounding the top $\lceil\log(k\ell/n)\rceil$ levels by $2n$ per level yields $O(n\log(e\ell/n))$ for $\ell > n$.
\end{proof}

\begin{proof}[Proof of \cref{thm:deterministic-gibbs}(b)]
Take the least integer $d_T \ge 1$ obeying $2^{\lceil 3\gamma\rceil}\gamma^{d_T + 1}/(d_T + 1)! \le \varepsilon/8$, so \cref{eq:taylor-relative-rem} bounds the relative Frobenius error of the degree-$d_T$ Taylor polynomial $\widetilde{A}_\beta$ of $e^{-\beta H/2}$ by $\varepsilon/8$.
Put $r = (3\gamma + \log(16/\varepsilon))\ln 2 > 2\gamma$.
Since $\ln(r/\gamma) \le (2/e)\sqrt{r/\gamma}$, any integer $d \ge 2r/\ln(r/\gamma)$ satisfies $d/(e\gamma) \ge \sqrt{r/\gamma}$ and $\ln(d!/\gamma^d) \ge d\ln(d/(e\gamma)) \ge r$, giving $d_T = O(\beta M + \log(1/\varepsilon)/\log(\log(1/\varepsilon)/(\beta M)))$.

Evaluating $y_P = [P]\widetilde{A}_\beta = \sum_{j=0}^{d_T} ((-\beta/2)^j/j!)[P]H^j$ on demand via \cref{prop:pauli-recursion} for every Pauli string $P$ of weight at most $k d_T$ computes
\begin{align}
\widehat{Z} &= 2^n\sum_{\operatorname{wt}(P) \le k d_T}|y_P|^2, \qquad
G(\widetilde{A}_\beta, B; O) = \sum_{\operatorname{wt}(P),\, \operatorname{wt}(Q) \le k d_T} y_P\overline{y_Q}\,\Tr(O P B Q)
\end{align}
in polynomial space within the stated runtime, and \cref{lem:amp-to-gibbs} gives the accuracy bounds.
Whenever $\beta M = o(n)$ and $\log(1/\varepsilon) = o(n\log(n/(\beta M)))$, we have $d_T = o(n)$ and $d_T\log(e n/d_T) = o(n)$.
\end{proof}

\subsection{Weakly noncommuting Hamiltonians}
\label{sec:noncommuting-gibbs-proof}

Even at extensive strength $\beta M = O(n)$ on graphs of unbounded degree, deterministic subexponential Gibbs approximation remains possible when each interaction fails to commute with only a small fraction of the total interaction weight.
With $p_i$ from \cref{eq:norm-proxy}, define the \emph{maximum noncommuting weight}
\begin{align}
C &= n\max_{j \in [m]} \sum_{i : [h_i, h_j] \ne 0} p_i.
\label{eq:noncommuting-weight}
\end{align}
Pairwise commuting Hamiltonians satisfy $C = 0$, and general graphs of unbounded vertex degree can still have bounded or polylogarithmic $C$.

\begin{theorem}[Deterministic Gibbs approximation at bounded noncommutation]
\label{thm:noncommuting-gibbs}
Let $\beta > 0$ with $\beta M = O(n)$ and $\varepsilon \in (0, 1/2)$.
In both parts below, a deterministic algorithm returns $\widetilde{A}_\beta$ and $\widehat{Z} = \|\widetilde{A}_\beta\|_F^2 > 0$ satisfying $|\widehat{Z}/Z - 1| \le \varepsilon$ and $\tfrac{1}{2}\|\widetilde{\rho}_\beta - \rho_\beta\|_1 \le \varepsilon/4$ in space $\poly(\ell_{\mathrm{in}}, \ell_B, \ell_O, n, \log(1/\varepsilon))$, with polynomial overhead in $b$ during sampling.
\begin{enumerate}
\item[(a)] If $C = 0$, the runtime on polynomial-size inputs and observables is $2^{o(n)}$ throughout $\log(1/\varepsilon) = o(n\log\log n)$, and $\poly(\ell_{\mathrm{in}}, \ell_B, \ell_O, n)\,2^{O(n(\log\log n)^{2/3}/(\log n)^{1/6})}$ in general for $\varepsilon = 1/\poly(n)$.
\item[(b)] If $C = O((\log n)^\sigma)$ for fixed $0 \le \sigma < 1/2$, the runtime on polynomial-size inputs and observables is $2^{o(n)}$ throughout $\log(1/\varepsilon) = o(n)$, and in general for $\varepsilon = 1/\poly(n)$ it is
\begin{align}
\poly(\ell_{\mathrm{in}}, \ell_B, \ell_O, n)\,2^{O(n(\log n)^{-(1 - 2\sigma)/6} 2^{c\sqrt{\log\log n}})}
\label{eq:noncommuting-gibbs-time}
\end{align}
where the constant $c > 0$ depends only on $k$.
\end{enumerate}
\end{theorem}

Put $H' = n\bar{H}$ and $\tau = \beta M/(2n) = O(1)$, so $A_\beta = e^{-\tau H'}$.
Running \cref{lem:reference-tests}(b) on $\bar{H}$ with conflict indicator $\chi(i, j) = \mathbf{1}_{[h_i, h_j] \ne 0}$ and $u_{\max} = C/n$ at a dyadic tolerance $\zeta \in (0, 1/4]$ and rescaling by $n$ gives a sparse sum $K = \sum_{v \in S} a_v$ of $|S| \le L = \Theta(n/\zeta^2)$ local terms $a_v = (n/L)\bar{h}_v$ of norm at most $J_a = n/L$.
This sparse proxy obeys $\|K - H'\| \le \zeta n$ and has internal noncommuting degree at most $d_c$, where $d_c = 0$ when $C = 0$ and $d_c J_a \le 2C + O(\zeta^2\log(1/\zeta))$ when $C > 0$.
Although $\|K - H'\| \le \zeta n$ already suffices for additive free-energy accuracy $\zeta n$, relative accuracy in $Z$ cannot ignore $H' - K$ because an operator error of $\zeta n$ can distort $e^{-\tau H'}$ by $e^{\Theta(\zeta n)}$.
When $C = 0$, $e^{-\tau H'}$ factors directly into $e^{-\tau K} e^{-\tau(H' - K)}$, so we contract $e^{-\tau K}$ as a tensor network of $L$ gates and expand only the small residual $e^{-\tau(H' - K)}$ in the Pauli basis.
When $C > 0$, we split $[0, \tau]$ into $r$ slices of width $t = \tau/r$, synthesize $e^{-tK}$ on each slice by a symmetric Suzuki product and expand the low-degree slice residuals $W_p(t)^{-1} e^{-tH'}$.

\paragraph{Symmetric Suzuki recursion and slice remainders.}
For any ordered list of Hermitian terms $K_1, \dots, K_N$ with sum $K = \sum_{v=1}^N K_v$, define the second-order symmetric product $W_1(z)$ and, for integers $s \ge 2$, the order-$2s$ symmetric Suzuki product~\cite{ChildsEtAl21}
\begin{align}
W_1(z) &= e^{-z K_1/2}\cdots e^{-z K_N/2} e^{-z K_N/2}\cdots e^{-z K_1/2}, \nonumber\\
W_s(z) &= W_{s - 1}(z_s z)^2 W_{s - 1}(b_s z) W_{s - 1}(z_s z)^2, \qquad z_s = \frac{1}{4 - 4^{1/(2s - 1)}}, \qquad b_s = 1 - 4z_s.
\label{eq:sh-def}
\end{align}
At order $2p$ for $p \ge 1$, unrolling \cref{eq:sh-def} writes $W_p(z) = e^{-z\Gamma_1}\cdots e^{-z\Gamma_{N\mu_p}}$ as a palindrome of $N\mu_p$ term exponentials $\Gamma_\nu = a_\nu K_{v(\nu)}$ with $\mu_p = 2\cdot 5^{p - 1}$ and $|a_\nu| \le 1/2$, satisfying $W_p(-z) = W_p(z)^{-1}$ and $W_p(z) = e^{-zK} + O(z^{2p + 1})$.
Each recursion stage $s$ multiplies the sum of absolute step weights on every term $K_v$ by $4|z_s| + |b_s| = (4 + 4^{1/(2s - 1)})/(4 - 4^{1/(2s - 1)}) < 3$, giving total absolute weight per term
\begin{align}
\Lambda_p &= \prod_{s=2}^p \frac{4 + 4^{1/(2s - 1)}}{4 - 4^{1/(2s - 1)}} \le 3^{p - 1}, \qquad \Lambda_1 = 1,
\label{eq:suzuki-lambda-def}
\end{align}
with $\Lambda_p = (5/3)^p p^{O(1)}$.
For an entire matrix power series $D(z) = \sum_{\ell \ge 0} D_\ell z^\ell$ and radius $x \ge 0$, write $\mathcal{M}_x(D) = \sum_{\ell \ge 0} \|D_\ell\| x^\ell$, which is submultiplicative and upper-bounds $\|D(z)\|$ on $|z| \le x$.

\begin{lemma}[Product-formula and sparsification remainders]
\label{lem:slice-remainders}
Let $K = \sum_{v=1}^N a_v$ be a Hermitian sum with $\sum_{v=1}^N \|a_v\| \le M_K$ and $\|a_v\| \le J_a$ in which each term fails to commute with at most $d_c$ other terms of $K$, and set $A(z) = W_p(z)^{-1} e^{-zK}$ for the order-$2p$ Suzuki product $W_p$ of $K$.
Then $A(z) = I$ when $d_c = 0$, while for $d_c \ge 1$ and $R = [8\Lambda_p d_c J_a]^{-1}$,
\begin{align}
\mathcal{M}_x(A^{\pm 1}) &\le \exp\left(\frac{2 M_K x(1 + \Lambda_p)}{2p + 1}(x/R)^{2p}\right) \qquad \text{for } 0 \le x \le R.
\label{eq:slice-suzuki-majorant}
\end{align}
If in addition $H' = n\bar{H}$ has noncommuting weight $C$ and $K$ is formed from at most $L$ terms $(n/L)\bar{h}_j$ satisfying $\|K - H'\| \le \zeta n$ for $0 < \zeta \le 1/4$, then $\sum_{v=1}^N \|a_v\| \le n$, allowing $M_K = n$, and we define
\begin{align}
B(z) &= e^{zK} e^{-zH'}, \qquad
W_p(z)^{-1} e^{-zH'} = A(z) B(z) = \sum_{\ell \ge 0} T_\ell z^\ell.
\label{eq:two-factor-decomp}
\end{align}
With $R_0 = [4(1 + C)]^{-1}$ and $\rho = R_0/\ln(4/\zeta)$, we have $\mathcal{M}_x(B^{\pm 1}) \le e^{2e\zeta n x}$ for $0 \le x \le \rho/2$.
\end{lemma}

\begin{proof}
Whenever entire matrix series satisfy $Y' = MY$ or $Y' = YM$ with $Y(0) = I$, comparing coefficients gives $(\mathcal{M}_x(Y))' \le \mathcal{M}_x(M)\,\mathcal{M}_x(Y)$ and
\begin{align}
\ln\mathcal{M}_x(Y) &\le \int_0^x \mathcal{M}_s(M)\,ds.
\label{eq:ode-majorant}
\end{align}

If $d_c = 0$, all terms of $K$ commute and $W_p(z) = e^{-zK}$, so $A(z) = I$.
For $d_c \ge 1$, write $W_p(z) = e^{-z\Gamma_1}\cdots e^{-z\Gamma_{N\mu_p}}$ and $U_\nu(z) = e^{-z\Gamma_{\nu + 1}}\cdots e^{-z\Gamma_{N\mu_p}}$ for $0 \le \nu \le N\mu_p$.
Differentiating $A$ and $A^{-1}$ gives $A' = FA$ and $(A^{-1})' = -A^{-1}F$ with $F(z) = \sum_{\nu=1}^{N\mu_p} U_\nu(z)^{-1}\Gamma_\nu U_\nu(z) - U_0(z)^{-1} K U_0(z)$.
Each operator $O \in \{\Gamma_1, \dots, \Gamma_{N\mu_p}, a_1, \dots, a_N\}$ fails to commute with factors $\Gamma_{\nu'}$ of total norm at most $\Lambda_p d_c J_a = (8R)^{-1}$.
Because $U_\nu^{-1} O U_\nu = U_{\nu + 1}^{-1}(e^{z\Gamma_{\nu + 1}} O e^{-z\Gamma_{\nu + 1}})U_{\nu + 1}$ simplifies to $U_{\nu + 1}^{-1} O U_{\nu + 1}$ whenever $[\Gamma_{\nu + 1}, O] = 0$, unrolling across noncommuting indices $\nu' > \nu$ yields
\begin{align}
\mathcal{M}_R(U_\nu^{-1} O U_\nu) &\le \|O\|\exp\left(2R \sum_{\substack{\nu' > \nu \\ [\Gamma_{\nu'}, O] \ne 0}} \mathcal{M}_R(U_{\nu'}^{-1}\Gamma_{\nu'} U_{\nu'})\right).
\label{eq:homomorphism-unroll}
\end{align}
Since $4(8R)^{-1} R = 1/2 < \ln 2$, backward induction from $\nu = N\mu_p$ down to $1$ gives $\mathcal{M}_R(U_\nu^{-1}\Gamma_\nu U_\nu) \le 2\|\Gamma_\nu\|$, so $\mathcal{M}_R(U_0^{-1} a_v U_0) \le 2\|a_v\|$ and $\mathcal{M}_R(F) \le 2 M_K(1 + \Lambda_p)$.
Because $A(z) = I + O(z^{2p + 1})$, the series $F = A' A^{-1}$ starts at degree $2p$, so $\mathcal{M}_s(F) \le (s/R)^{2p}\mathcal{M}_R(F)$ on $[0, R]$ and \cref{eq:ode-majorant} proves \cref{eq:slice-suzuki-majorant}.

For $B(z)$, we have $B' = BG$ and $(B^{-1})' = -G B^{-1}$ with $G(z) = e^{zH'}(K - H')e^{-zH'}$.
Unitary conjugation on the imaginary axis gives $\|G(iy)\| \le \zeta n$.
When $K - H'$ is written in normalized terms of total norm at most $2n$, the $j$th commutator in $e^{xH'}(K - H')e^{-xH'}$ hits one of $j + 1$ factors and adds weight at most $2(j + 1)C$, so $\|G(z)\| \le 2n/(1 - 2C|\Real z|) \le 4n$ on $|\Real z| \le R_0$.
Hadamard's three-lines theorem bounds $\|G(z)\| \le \zeta n(4/\zeta)^{|\Real z|/R_0} \le e\zeta n$ on $|z| \le \rho$, Cauchy's estimate gives $\mathcal{M}_x(G) \le 2e\zeta n$ on $[0, \rho/2]$ and \cref{eq:ode-majorant} bounds $\mathcal{M}_x(B^{\pm 1})$.
\end{proof}

\begin{proof}[Proof of \cref{thm:noncommuting-gibbs}]
Construct $K$ via \cref{lem:reference-tests}(b) at a dyadic tolerance $\zeta \in (0, 1/4]$ selected below.

\smallskip\noindent\textit{Commuting terms.}
When $C = 0$, every $a_v$ commutes with $H' - K$, so $A_\beta = e^{-\tau K} e^{-\tau(H' - K)}$ on a shared eigenbasis.
By \cref{eq:taylor-relative-rem}, truncating each local gate $e^{-\tau a_v}$ at degree $O(\log(L/\varepsilon))$ keeps its eigenvalue-wise relative error below $\varepsilon/(64 L)$, and truncating $e^{-\tau(H' - K)}$ at the least degree $d \ge 1$ with $2^{\lceil 3\tau\zeta n\rceil}(\tau\zeta n)^{d + 1}/(d + 1)! \le \varepsilon/16$ brings the combined relative Frobenius error below $\varepsilon/8$ for \cref{lem:amp-to-gibbs}.
As in \cref{thm:deterministic-gibbs}(b), $d = O(\zeta n + \log(1/\varepsilon)/\log(\log(1/\varepsilon)/(\zeta n)))$.
In the Pauli expansion of the truncated residual via \cref{prop:pauli-recursion}, each Pauli pair $(P, Q)$ merges into the product input $P B Q$, and \cref{cor:product-gram-contraction} contracts the $L$ local gates in polynomial space and time $\poly(\ell_{\mathrm{in}}, \ell_B, \ell_O, n, \log(1/\varepsilon))\,2^{O(L/\sqrt{\log L} + d\log(e n/d))}$.
Taking dyadic $\zeta = \Theta((\log n)^{-1/6}(\log\log n)^{-1/3})$ when $\log(1/\varepsilon) = O(\log n)$ and $\zeta = \Theta((\log n)^{-1/8})$ when $\log(1/\varepsilon) = o(n\log\log n)$ proves part~(a).

\smallskip\noindent\textit{Weakly noncommuting terms.}
For $C > 0$, run \cref{thm:deterministic-gibbs}(b) directly when $\log(1/\varepsilon) > n/2$, and assume $\log(1/\varepsilon) \le n/2$ with $d_c \ge 1$ below.
For a power-of-two radius multiplier $\alpha \ge 2$ chosen below, double the slice count $r \ge 1$ until $t = \tau/r$ obeys $2\alpha t\lceil\log(8/\zeta)\rceil \le R_0$ and $2(1 + \Lambda_p)(\alpha t/R)^{2p} \le \zeta$.
At this step size, \cref{lem:slice-remainders} gives $\sum_{\ell \ge 0} \|T_\ell\| (\alpha t)^\ell \le e^{8\zeta n\alpha t}$ and $\|(A(t)B(t))^{-1}\| \le e^{8\zeta n t}$, so $W_p(t) = e^{-tH'}(A(t)B(t))^{-1}$ satisfies $\|W_p(t)\|_{2r}^r \le e^{8\tau\zeta n}\|A_\beta\|_F$.

To interpolate from the $r$-slice Suzuki product $W_p(t)^r$ to $A_\beta = e^{-rtH'}$ through a rapidly decaying power series, introduce the formal operator family
\begin{align}
D(z) &= \bigl(W_p(t)\,W_p(tz)^{-1}\,e^{-tzH'}\bigr)^r = \bigl(W_p(t)(A(tz)B(tz))\bigr)^r.
\end{align}
At $z = 0$ this equals $W_p(t)^r$, while at $z = 1$ the factors $W_p(t) W_p(t)^{-1}$ cancel on every slice and telescope to $D(1) = e^{-rtH'} = A_\beta$, with all $z$-dependence confined to the small slice residual $A(tz)B(tz)$.
Truncating $D(z)$ at the least degree $h \ge 1$ with $\alpha^h \ge (16/\varepsilon)\,2^{\lceil 16\tau\zeta n(1 + \alpha)\rceil}$ defines $\bar{A}_\beta = \sum_{j=0}^h [z^j]D(z)$.
Applying \cref{lem:shared-matrix-ineq}(c) to all slice-degree tuples of total degree above $h$ gives
\begin{align}
\|\bar{A}_\beta - A_\beta\|_F &\le \alpha^{-h}\|W_p(t)\|_{2r}^r\left(\sum_{\ell \ge 0}\|T_\ell\|(\alpha t)^\ell\right)^r \le \alpha^{-h} e^{8\tau\zeta n(1 + \alpha)}\|A_\beta\|_F \le \frac{\varepsilon}{16}\|A_\beta\|_F.
\end{align}

Next, round the gates in $D(z)$ to polynomial-bit rational polynomials.
Put $v_* = (\varepsilon/256)2^{-\lceil 4\tau n(1 + \Lambda_p)\rceil}$, round each Suzuki stage weight toward zero to a dyadic rational within $v_*/(4\tau n\mu_p)$ and replace each forward gate in $W_p(t)$ by a Taylor polynomial of degree $O(\log(r L\mu_p/v_*))$ within operator error $v_*/(2r L\mu_p)$.
Also truncate each reverse gate in $W_p(tz)^{-1}$ together with $e^{-tzH'}$ at degree $h$ in $z$.
Let $\widetilde{D}(z)$ be the resulting matrix polynomial and $\widetilde{A}_\beta = \sum_{j=0}^h [z^j]\widetilde{D}(z)$.
Because degree-$h$ truncation does not alter coefficients of degree at most $h$, telescoping in $\mathcal{M}_1$ bounds $\|\widetilde{A}_\beta - \bar{A}_\beta\| \le v_* e^{\tau n(1 + 2\Lambda_p) + v_*}$.
Together with $\|A_\beta\|_F \ge 2^{n/2} e^{-\tau n}$, this yields $\|\widetilde{A}_\beta - \bar{A}_\beta\|_F \le (\varepsilon/16)\|A_\beta\|_F$ and total error $\|\widetilde{A}_\beta - A_\beta\|_F \le (\varepsilon/8)\|A_\beta\|_F$.

Expanding $\sum_{j=0}^h ((-tz)^j/j!)(H')^j$ in the Pauli basis via \cref{prop:pauli-recursion} contributes a Pauli string $P$ only at degrees $j \ge \operatorname{wt}(P)/k$.
Across all $r$ slices, only Pauli $r$-tuples $(P_1, \dots, P_r)$ of total weight at most $kh$ appear at total degree at most $h$, numbering at most $\sum_{w=0}^{kh} 3^w\binom{nr}{w} = 2^{O(h\log(e nr/h))}$.
For each pair of such $r$-tuples, evaluating $\widetilde{D}(z_1)$ and $\widetilde{D}(z_2)^\dagger$ in two formal variables $z_1, z_2$ produces a two-variable polynomial trace network of $O(n + r L\mu_p + h)$ binary wires.
Contracting these pairs sequentially over a common polynomial-bit denominator via \cref{cor:product-gram-contraction} takes polynomial space and time $\poly(\ell_{\mathrm{in}}, \ell_B, \ell_O, n, \log(1/\varepsilon))$ times two raised to
\begin{align}
O\left(\frac{n + r L\mu_p + h}{\sqrt{\log(n + r L\mu_p + h)}} + h\log\frac{e nr}{h}\right).
\label{eq:noncommuting-general-cost}
\end{align}

To balance the two terms of \cref{eq:noncommuting-general-cost}, set $\zeta = 2^{-j}$ for the least integer $j \ge 2$ with $\lceil\log n\rceil \le 2^{6j}(1 + C)^2$, and choose $p = \lceil\sqrt{j}\rceil$.
Then $\zeta = O((\log n)^{-(1 - 2\sigma)/6})$, while $\mu_p$ and $\zeta^{-1/(2p)}$ are both $2^{O(\sqrt{j})} = 2^{O(\sqrt{\log\log n})}$.
For $\log(1/\varepsilon) \le n/\log n$, taking $\alpha = 2$ gives $h = O(n\zeta)$ and bounds \cref{eq:noncommuting-general-cost} by $O(n(\log n)^{-(1 - 2\sigma)/6} 2^{c\sqrt{\log\log n}})$, proving \cref{eq:noncommuting-gibbs-time}.
For $n/\log n < \log(1/\varepsilon) = o(n)$, the choice $\alpha = 2^{\lfloor j/2\rfloor} = \Theta(\zeta^{-1/2})$ gives $r = o(\log n)$, $r L\mu_p = o(n\sqrt{\log n})$ and $h = O((n\zeta^{1/2} + \log(1/\varepsilon))/j)$ with $\log(e nr/h) = O(\log\log n)$ and $j = \Theta(\log\log n)$, so \cref{eq:noncommuting-general-cost} remains $o(n)$.
\end{proof}

\section{Ground-state energy and free energy}
\label{sec:uniform-classical}

Relative accuracy for $Z = \Tr(e^{-\beta H})$ in \cref{sec:gibbs-history-proof} required controlling the variance factor $e^{(\beta M)^2/(2L)}$, which forced superlinear product lengths and $2^{O(n/(\log n)^{1/4})}$ runtime upon cooling to $\beta M = \Theta(n/\varepsilon)$ in \cref{cor:thermal-ground-column}.
Approximating $E_0(H)$ or $F_\beta(H)$ within additive error $\varepsilon M$ requires only additive accuracy $O(\beta\varepsilon M)$ in $\ln Z$.
A multiplicative distortion $e^{O((\beta M)^2/L)}$ on the trace then shifts the energy estimate by $O(M\cdot\beta M/L)$ and allows linear filter lengths $L = O(n/\varepsilon^2)$, improving the runtime at fixed $k$ and $\varepsilon$ to $2^{O(n/\sqrt{\log n})}$.

The five subsections below develop randomized and deterministic algorithms at this linear length scale, with distinct roles for each filter construction.
\Cref{subsec:single-trace-ground} uses a single product of exponential filters sharing one random imaginary-time shift to concentrate $\ln\|W\|_F^2$ around $\ln Z_b$ at effective inverse temperature $b = 2\eta L$ without polynomial interpolation, yielding both a single-trace ground-state estimator and, in \cref{subsec:random-free-energy}, an all-temperature randomized free-energy estimator.
To derandomize ground-state estimation, \cref{subsec:phase-filters} moves a Poisson-kernel phase average inside the trace so that linear penalty filters define a single positive operator $\Omega_t$ free of $\ln L$ loss, providing the single-history randomized test plotted in Fig.~2a.
\Cref{subsec:cyclic-selection} replaces random filter draws in $\Omega_t$ by deterministic price updates across blocks of length $L = O(n/\varepsilon^2)$ to certify a narrow bracket around $E_0(H)$ and extract a low-energy pure state.
Finally, because ground-state filtering collapses thermal entropy, \cref{subsec:spin-replication} certifies $F_\beta(H)$ deterministically at all positive temperatures by replicating heavy spin bands to cap per-spin interaction weight before applying a rounded Suzuki product.

\subsection{Single-sequence randomized ground-state estimation}
\label{subsec:single-trace-ground}

From the normalized interactions $\bar{h}_j$ and probabilities $p_j$ of \cref{eq:norm-proxy}, define the local penalty operators $q_j = (I + \bar{h}_j)/2$.
Each penalty obeys $0 \preceq q_j \preceq I$, and their $p_j$-weighted average rescales $H$ affinely into $[0, I]$,
\begin{align}
H_+ &= \frac{I + \bar{H}}{2} = \sum_{j=1}^m p_j q_j, \qquad \lambda = E_0(H_+), \qquad E_0(H) = M(2\lambda - 1).
\label{eq:normalized-H}
\end{align}

Fix a step size $\eta \in (0, 1/4]$ and sequence length $L \ge 1$, and set $b = 2\eta L$ and $Z_b = \Tr(e^{-b H_+})$.
Draw a real shift $u$ from the logistic density $w(u) = \pi/[2(1 + \cosh(\pi u))]$ together with independent indices $j_1, \dots, j_L \in [m]$ from $p_1, \dots, p_m$.
Form the local exponential filters $J_j = e^{-\eta(1 + i u) q_j}$, their product $W = J_{j_L}\cdots J_{j_1}$ and the single Gram trace $Y = G(W, I; I) = \|W\|_F^2$, which estimates $\lambda$ and $E_0(H)$ by
\begin{align}
\widehat{\lambda} &= \frac{\ln(2^n/Y)}{b}, \qquad \widehat{E}_0 = M(2\widehat{\lambda} - 1).
\label{eq:single-trace-estimator}
\end{align}
Together with the rotated multivariate Golden--Thompson inequality~\cite{SBT17}, \cref{lem:product-trace-moment} sandwiches $\bbE\ln Y$ tightly above $\ln Z_b$ and bounds the mean energy along partial products of $W$.

\begin{lemma}[Moment and partial-product bounds]
\label{lem:single-trace-moments}
Let $\eta \in (0, 1/4]$ and $L \ge 1$, and set $b = 2\eta L$, $Z_b = \Tr(e^{-b H_+})$ and $s = 1 - e^{-2\eta}$.
\begin{enumerate}
\item[(a)] Expectations over $(j_1, \dots, j_L, u)$ satisfy
\begin{align}
\ln Z_b \le \bbE\ln Y \le \ln\bbE Y &\le \ln Z_b + 2L\eta^2, \qquad \bbE|\ln Y - \ln Z_b| \le 4L\eta^2 + 2\ln 2,
\label{eq:single-trace-sandwich}
\end{align}
and consequently
\begin{align}
\bbE|\widehat{\lambda} - \lambda| &\le 2\eta + \frac{(n + 2)\ln 2}{2\eta L}.
\label{eq:single-trace-mae}
\end{align}
\item[(b)] Put $W_0 = I$ and $W_t = J_{j_t}\cdots J_{j_1}$ for $1 \le t \le L$, with $Y_t = \|W_t\|_F^2$ and $\rho_t = W_t W_t^\dagger / Y_t$.
When $t$ is drawn independently and uniformly from $\{0, \dots, L - 1\}$,
\begin{align}
0 \le \bbE\Tr(H_+ \rho_t) - \lambda &\le \left(\frac{2\eta}{s} - 1\right)\lambda + \frac{n\ln 2}{s L}.
\label{eq:single-trace-partial}
\end{align}
\end{enumerate}
\end{lemma}

\begin{proof}
For any fixed shift $u$, the step operators are independent and satisfy $J_j^\dagger J_j = J_j J_j^\dagger = e^{-2\eta q_j} \preceq I - s q_j$ because $e^{-2\eta x} \le 1 - s x$ on $[0, 1]$.
Hence $\bbE_j[J_j^\dagger J_j] = \bbE_j[J_j J_j^\dagger] \preceq I - s H_+$.
By \cref{lem:product-trace-moment} together with $1 - s x \le e^{-s x}$ and $2\eta - s \le 2\eta^2$,
\begin{align}
\bbE_{j_1, \dots, j_L} Y &\le \Tr((I - s H_+)^L) \le \Tr(e^{-s L H_+}) \le e^{(2\eta - s)L} Z_b \le e^{2L\eta^2} Z_b.
\end{align}
Averaging over $u$ and applying Jensen's inequality gives $\bbE\ln Y \le \ln\bbE Y \le \ln Z_b + 2L\eta^2$.
For fixed indices $j_1, \dots, j_L$, the rotated multivariate Golden--Thompson inequality~\cite[Corollary~3.3]{SBT17} at Schatten index $2$ yields $\int_{\mathbb{R}} w(u)\ln Y(u)\,du \ge \ln\Tr(e^{-2\eta\sum_{r=1}^L q_{j_r}})$.
By \cref{lem:shared-thermo}(a), $\ln\Tr(e^K) = \max_\sigma[\Tr(K\sigma) + S(\sigma)]$ is a pointwise maximum of affine functions of $K$ and is therefore convex on Hermitian matrices, so Jensen's inequality over $j_1, \dots, j_L$ gives $\bbE\ln Y \ge \ln Z_b$.
Because $(|x| + x)/2 \le \ln(1 + e^x)$ for all $x \in \mathbb{R}$ and $y \mapsto \ln(1 + y)$ is concave on $(0, \infty)$, setting $x = \ln(Y/Z_b)$ with $\bbE x \ge 0$ gives $\bbE|\ln(Y/Z_b)| \le 2\ln(1 + \bbE[Y/Z_b]) - \bbE x \le 2\ln(1 + e^{2L\eta^2}) \le 4L\eta^2 + 2\ln 2$, establishing \cref{eq:single-trace-sandwich}.
Combining \cref{eq:single-trace-sandwich} with $e^{-b\lambda} \le Z_b \le 2^n e^{-b\lambda}$ proves \cref{eq:single-trace-mae}.

In part~(b), $J_{j_r}^\dagger J_{j_r} \preceq I - s q_{j_r}$ implies $Y_r / Y_{r - 1} = \Tr(e^{-2\eta q_{j_r}}\rho_{r - 1}) \le 1 - s\Tr(q_{j_r}\rho_{r - 1})$ for every $r \in [L]$.
Taking logarithms and summing over $r \in [L]$ bounds $s\sum_{r=1}^L \Tr(q_{j_r}\rho_{r - 1}) \le \ln(2^n/Y_L)$.
Conditioned on $(u, j_1, \dots, j_{r - 1})$, the state $\rho_{r - 1}$ is deterministic and $q_{j_r}$ has expectation $H_+$, so taking full expectations and using $\bbE\ln Y_L \ge \ln Z_b \ge -b\lambda$ gives $s L\,\bbE\Tr(H_+ \rho_t) \le n\ln 2 + 2\eta L\lambda$, which is \cref{eq:single-trace-partial}.
\end{proof}

For any partial product $A = W_t$, drawing $x \in \{0, 1\}^n$ with probability $\pi(x) = \|A|x\rangle\|_2^2 / \|A\|_F^2$ decomposes $\rho_t = \sum_x \pi(x) |\phi_x\rangle\langle\phi_x|$ into normalized columns $|\phi_x\rangle = A|x\rangle / \|A|x\rangle\|_2$ of mean energy $\Tr(H_+ \rho_t)$.
Since $\pi(x) = \langle x|A^\dagger A|x\rangle / \Tr(A^\dagger A)$ has computational-basis marginals $G(A^\dagger, I; \Pi_w)/\|A\|_F^2 = G(A, \Pi_w; I)/\|A\|_F^2$, \cref{prop:readout-guarantees}(b) samples $x$ using $n + 1$ Gram traces without evaluating any term of $H$.

\begin{proposition}[Randomized ground-state estimation]
\label{prop:random-filter-energy}
Let $\varepsilon \in (0, 1)$, and set $L = \Theta(\varepsilon^{-2} n)$.
\begin{enumerate}
\item[(a)] A randomized algorithm estimates $E_0(H)$ within $\varepsilon M$ with probability at least $2/3$ from one Gram trace of a length-$L$ filter product in $\poly(\ell_{\mathrm{in}}, L)\,2^{O(L/\sqrt{\log L})}$ time and $\poly(\ell_{\mathrm{in}}, L)$ space.
\item[(b)] Within the same asymptotic time and space, a randomized algorithm draws $t \in \{0, \dots, L - 1\}$ uniformly, evaluates $n + 1$ Gram traces and outputs a compact product-column description of a normalized pure state $|\phi\rangle$ satisfying $E_0(H) \le \langle\phi|H|\phi\rangle \le E_0(H) + \varepsilon M$ with probability at least $2/3$.
For any $k$-local or product observable $O$, evaluating $\langle\phi|O|\phi\rangle$ takes $\poly(\ell_{\mathrm{in}}, \ell_O, L)\,2^{O(L/\sqrt{\log L})}$ time and $\poly(\ell_{\mathrm{in}}, \ell_O, L)$ space, and computational-basis sampling within total variation distance $2^{-r}$ via \cref{prop:readout-guarantees}(b) adds a factor $\poly(r)$.
If $H$ has spectral gap $\Delta > 0$ above its ground-space projector $P_0$, the success event implies $1 - \langle\phi|P_0|\phi\rangle \le \varepsilon M/\Delta$.
\end{enumerate}
For any $\delta \in (0, 1/2)$, $O(\log(1/\delta))$ independent runs boost the success probability to at least $1 - \delta$ via the median in part~(a) or the lowest-energy candidate $U = \langle\phi|H|\phi\rangle$ with bracket $[U - \varepsilon M, U]$ in part~(b).
\end{proposition}

\begin{proof}
Set $\varepsilon_0 = \varepsilon/4$, $\eta = 2^{-\lceil\log(64/\varepsilon_0)\rceil} \in (\varepsilon_0/128, \varepsilon_0/64]$ and $L = 2^{\lceil\log(16(n + 2)/(\eta\varepsilon_0))\rceil} = \Theta(\varepsilon^{-2} n)$.
By \cref{eq:single-trace-mae}, $\bbE|\widehat{\lambda} - \lambda| < \varepsilon_0/16$, so $|\widehat{\lambda} - \lambda| > \varepsilon_0/2$ occurs with probability below $1/8$.
Likewise, $2\eta/s \le 1 + 2\eta$ and $\lambda \le 1$ in \cref{eq:single-trace-partial} give $\bbE[\Tr(H_+ \rho_t) - \lambda] < \varepsilon_0/16$ and $\bbE\Tr(H\rho_t) \le E_0(H) + \varepsilon M/3$.

To discretize $(j_1, \dots, j_L, u)$ onto polynomial-bit rationals, round the cumulative distribution of $p_1, \dots, p_m$ to a dyadic step at most $1/(32 m L)$, which couples all $L$ indices with the exact draw except on an event of probability at most $1/32$.
For $v$ uniform on $(0, 1)$, the transform $u(v) = \pi^{-1}\ln(v/(1 - v))$ has logistic density $w(u)$.
Set $\zeta = 2^{-L - 7}/L$ and $h = \lceil\log(128/\zeta)\rceil = O(L)$, draw a uniform midpoint $\hat{v}$ of the $2^h$-cell dyadic partition of $(0, 1)$ and couple $v$ uniformly inside the cell of $\hat{v}$.
Put $\tilde{u} = 0$ if $\hat{v} \notin (1/64, 63/64)$, and otherwise approximate $u(\hat{v})$ within $\zeta/4$ by a dyadic rational $\tilde{u}$~\cite{Brent76}.
On the probability-$31/32$ event $v \in (1/64, 63/64)$, we have $|u'(v)| = [\pi v(1 - v)]^{-1} < 32$ and $|\tilde{u}| \le 2$, so truncating $e^{-\eta(1 + i\tilde{u}) q_{j_\ell}}$ at Taylor degree $\lceil\log(4/\zeta)\rceil = O(L)$ builds rational $k$-local gates $\widetilde{F}_\ell$ within operator error $\zeta$ of $J_{j_\ell}$.
On the combined coupling event of probability at least $15/16$, every partial product $\widetilde{W}_t = \widetilde{F}_t\cdots\widetilde{F}_1$ obeys $\|\widetilde{W}_t - W_t\|_F \le 2^{n/2 - L - 6}$ while $\|W_t\|_F \ge 2^{n/2} e^{-\eta t}$.

In part~(a), $\|\widetilde{W}_L - W_L\|_F / \|W_L\|_F \le 1/64$ on the coupled event, so contracting $\widetilde{Y} = \|\widetilde{W}_L\|_F^2$ via \cref{cor:product-gram-contraction} and rounding $\ln(2^n/\widetilde{Y})$ within $1/16$~\cite{Brent76} shifts $\widehat{\lambda}$ by less than $\varepsilon_0/2$, giving $|\widehat{E}_0 - E_0(H)| < \varepsilon M$ with probability at least $13/16 > 2/3$.
In part~(b), drawing $t \in \{0, \dots, L - 1\}$ uniformly gives $\|\widetilde{W}_t - W_t\|_F / \|W_t\|_F \le \varepsilon_0/64$ on the coupled event, so \cref{lem:amp-to-gibbs} shifts $\Tr(H_+\rho_t)$ by at most $\varepsilon_0/32$.
By Markov's inequality on the coupled event, an exact column draw from $\pi(x) = \|\widetilde{W}_t|x\rangle\|_2^2/\|\widetilde{W}_t\|_F^2$ exceeds $\lambda + \varepsilon_0$ with probability below $3/32$.
Sampling $x$ via \cref{prop:readout-guarantees}(b) at bit precision $r = 5$ adds total variation error at most $1/32$, so $|\phi\rangle = \widetilde{W}_t|x\rangle/\|\widetilde{W}_t|x\rangle\|_2$ satisfies $\langle\phi|H|\phi\rangle \le E_0(H) + \varepsilon M$ with probability at least $13/16 > 2/3$.
When $H - E_0(H)I \succeq \Delta(I - P_0)$, this energy bound immediately implies $1 - \langle\phi|P_0|\phi\rangle \le \varepsilon M/\Delta$.
\end{proof}

\subsection{Geometric-cutoff local filters}
\label{subsec:phase-filters}

In \cref{subsec:single-trace-ground}, Golden--Thompson applies only after taking the expectation of $\ln\|W(u)\|_F^2$ over the random shift $u$.
To obtain a single positive operator suitable for deterministic step-by-step updates, we replace exponential gates by the linear penalty filters $F_i(x) = I - Q^{(i)} + x Q^{(i)}$ for $0 \preceq Q^{(i)} \preceq I$ and move a phase average inside the trace by integrating $K_t(x) K_t(x)^\dagger$ over the circle $x = \tau e^{i\varphi}$ with $0 < \tau < 1$ against the Poisson kernel $(1 - \tau^2)/|1 - x|^2$.
Because the Fourier modes of the Poisson kernel satisfy
\begin{align}
\int_0^{2\pi} \frac{1 - \tau^2}{|1 - \tau e^{i\varphi}|^2} (\tau e^{i\varphi})^i (\tau e^{-i\varphi})^{i'}\,\frac{d\varphi}{2\pi} &= (\tau^2)^{\max\{i, i'\}},
\end{align}
this phase average collapses to a finite convex combination of cumulative penalty cutoffs without any $\ln L$ normalization loss.

Fix local penalties $0 \preceq Q^{(1)}, \dots, Q^{(L)} \preceq I$ on $n$ spins.
For $0 < \tau < 1$, put $q = \tau^2 \in (0, 1)$, $s = 1 - q$ and geometric weights $w_j = s q^j$ for $j \ge 0$.
With $K_0(x) = I$, define the degree-$t$ filter polynomial and its cumulative cutoff operators for $j \ge 0$ by
\begin{align}
K_t(x) &= F_t(x)\cdots F_1(x) = \sum_{i=0}^t x^i A_{t,i}, \qquad B_{t,j} = \sum_{i=0}^{\min\{j, t\}} A_{t,i}.
\label{eq:def-Ut}
\end{align}
Since $K_t(1) = I$, every index $j \ge t$ satisfies $B_{t, j} = I$.
When the penalties are commuting projectors, $A_{t, i}$ projects onto eigenstates violated by exactly $i$ of the first $t$ penalties and $B_{t, j}$ keeps states with at most $j$ violations.
Using $\sum_{j \ge \max\{i, i'\}} s q^j = q^{\max\{i, i'\}}$, the \emph{geometric-cutoff filter operator} is
\begin{align}
\Omega_t &= \sum_{j=0}^\infty w_j B_{t,j} B_{t,j}^\dagger = \sum_{j=0}^{t-1} s q^j B_{t,j} B_{t,j}^\dagger + q^t I = \sum_{i, i' = 0}^t q^{\max\{i, i'\}} A_{t,i} A_{t,i'}^\dagger,
\label{eq:parseval-Omega}
\end{align}
with trace $\mathcal{N}_t$ and normalized density matrix $\sigma_t$ given by
\begin{align}
\mathcal{N}_t &= \Tr(\Omega_t) \ge 2^n q^t > 0, \qquad \sigma_t = \frac{\Omega_t}{\mathcal{N}_t},
\label{eq:def-Omega}
\end{align}
starting from $\Omega_0 = I$, $\mathcal{N}_0 = 2^n$ and $\sigma_0 = I/2^n$.
For commuting projectors, an eigenstate penalized $\mu$ times survives in $\Omega_L$ with weight $q^\mu$.
The next lemma shows that at least a constant fraction of this weight survives without any commutation assumption.

\begin{lemma}[Geometric-cutoff trace comparison]
\label{lem:row-ineq}
Let $0 \preceq Q^{(1)}, \dots, Q^{(L)} \preceq I$ on $n$ spins and $0 < \tau < 1$, with $q = \tau^2$ and $s = 1 - q$.
For every $1 \le t \le L$,
\begin{align}
\frac{\mathcal{N}_t}{\mathcal{N}_{t-1}} &\le 1 - s\Tr(Q^{(t)}\sigma_{t-1}).
\label{eq:ground-step-trace}
\end{align}
Moreover, every unit vector $|u\rangle$ with total penalty $\mu = \sum_{t=1}^L \langle u|Q^{(t)}|u\rangle$ satisfies
\begin{align}
\mathcal{N}_L &\ge \sum_{j=0}^\infty w_j\|B_{L,j}|u\rangle\|_2^2 \ge \frac{s}{e\ln(1/q)}\,q^\mu,
\label{eq:ground-terminal-trace}
\end{align}
where $\frac{s}{e\ln(1/q)} \ge 1/4$ whenever $\tau \ge 7/8$, and therefore
\begin{align}
\frac{1}{L}\sum_{t=1}^L \Tr(Q^{(t)}\sigma_{t-1}) &\le \frac{\ln(1/q)}{s L}\sum_{t=1}^L \langle u|Q^{(t)}|u\rangle + \frac{n\ln 2 + \ln\bigl(\frac{e\ln(1/q)}{s}\bigr)}{s L}.
\label{eq:row-ineq}
\end{align}
\end{lemma}

\begin{proof}
Two-point operator convexity of $X \mapsto X^\dagger X$ under $0 \preceq Q \preceq I$ gives, for any operators $A$ and $C$ of the same dimension,
\begin{align}
A^\dagger(I - Q)A + C^\dagger Q C - [(I - Q)A + Q C]^\dagger[(I - Q)A + Q C] &= (A - C)^\dagger Q(I - Q)(A - C) \succeq 0.
\label{eq:core-cutoff-ineq}
\end{align}
Multiplication of $K_{t - 1}(x)$ by $F_t(x)$ gives the cutoff recurrence $B_{t, j} = (I - Q^{(t)})B_{t - 1, j} + Q^{(t)}B_{t - 1, j - 1}$ for $j \ge 0$, with $B_{t - 1, -1} = 0$.
In \cref{eq:core-cutoff-ineq} with $A = B_{t - 1, j}$, $C = B_{t - 1, j - 1}$ and $Q = Q^{(t)}$, taking traces and summing against $w_j$ shifts the second sum via $w_{j + 1} = q w_j$ to give $\mathcal{N}_t \le \mathcal{N}_{t - 1} - s\Tr(Q^{(t)}\Omega_{t - 1})$, which proves \cref{eq:ground-step-trace}.

The complements $I - B_{t, j}$ obey the same linear recurrence with boundary $I$ at $j = -1$ and $0$ for $j \ge t$.
Summing \cref{eq:core-cutoff-ineq} over $j \ge 0$ without weights telescopes to the boundary term $Q^{(t)}$, so induction from $t = 0$ gives $\sum_{j \ge 0}(I - B_{L, j})^\dagger(I - B_{L, j}) \preceq \sum_{t = 1}^L Q^{(t)}$ and hence $\sum_{j \ge 0}\|(I - B_{L, j})|u\rangle\|_2^2 \le \mu$.
For each $j \ge 0$, the triangle inequality gives $\|B_{L, j}|u\rangle\|_2 + \|(I - B_{L, j})|u\rangle\|_2 \ge \||u\rangle\|_2 = 1$, so Cauchy--Schwarz yields $w_j\|B_{L, j}|u\rangle\|_2^2 + v\|(I - B_{L, j})|u\rangle\|_2^2 \ge w_j v/(w_j + v)$ for every $v > 0$.
Summing over $j \ge 0$ and lower-bounding the decreasing series by its integral gives
\begin{align}
\sum_{j=0}^\infty w_j\|B_{L, j}|u\rangle\|_2^2 &\ge v\left(\sum_{j=0}^\infty \frac{1}{1 + (v/s)q^{-j}} - \mu\right) \ge v\left(\frac{\ln(1 + s/v)}{\ln(1/q)} - \mu\right).
\end{align}
With $v = s q^\mu / e$ and $\mathcal{N}_L = \sum_{j=0}^{L - 1} w_j\|B_{L, j}\|_F^2 + q^L d \ge \sum_{j=0}^\infty w_j\|B_{L, j}|u\rangle\|_2^2$, this gives \cref{eq:ground-terminal-trace}.
When $\tau \ge 7/8$, the inequality $\ln(1/q) \le (1 - q)/q = s/q$ gives $\frac{s}{e\ln(1/q)} \ge q/e \ge 49/(64e) > 1/4$.
Finally, applying $\ln(1 - x) \le -x$ to \cref{eq:ground-step-trace} across $t = 1, \dots, L$ and combining $\mathcal{N}_0 = 2^n$ with \cref{eq:ground-terminal-trace} gives \cref{eq:row-ineq}.
\end{proof}

\paragraph{Filter traces.}
Because every $Q^{(i)}$ is Hermitian, $K_t(w)^\dagger = \sum_{i' = 0}^t w^{i'} A_{t, i'}^\dagger$ for real $w$, so both mixture expectations $\Tr(O\Omega_t)$ and cutoff Gram traces $G(B_{t, j}, B; O)$ are linear combinations of coefficients of the bivariate polynomial
\begin{align}
G_t(z, w; B, O) &= \sum_{i, i' = 0}^t z^i w^{i'}\Tr(O A_{t,i} B A_{t,i'}^\dagger),
\label{eq:two-var-extraction}
\end{align}
which equals $\Tr(O K_t(z) B K_t(w)^\dagger)$ on every real grid point $(z, w) \in \{0, \dots, t\}^2$.

\begin{lemma}[Contraction of filter traces]
\label{lem:filter-contraction}
Let $0 \preceq Q^{(1)}, \dots, Q^{(t)} \preceq I$ be $k$-local Hermitian operators counted in $\ell_{\mathrm{in}}$, with $0 \le t \le L$ and $L \ge 2$, and take rational $q = \tau^2 \in (0, 1)$ of bit length $\poly(\ell_{\mathrm{in}}, L)$.
Let $O$ be a product operator or an operator $R O_0 R'$ for Pauli strings $R, R'$ and a $k$-local operator $O_0$.
\begin{enumerate}
\item[(a)] Bivariate interpolation of $G_t(z, w; I, O)$ evaluates
\begin{align}
\Tr(O\Omega_t) &= \sum_{i, i' = 0}^t q^{\max\{i, i'\}}\,[z^i w^{i'}] G_t(z, w; I, O).
\label{eq:filter-explain-omega-coeff}
\end{align}
\item[(b)] For $0 \le j \le t$ and any product input $B$, summing $[z^i w^{i'}]G_t(z, w; B, O)$ over $0 \le i, i' \le j$ evaluates $G(B_{t, j}, B; O)$, and for $x, y \in \{0, 1\}^n$ we have $\langle x|B_{t, j}|y\rangle = \sum_{i = 0}^j[z^i]G_t(z, 1; |y\rangle\langle x|, I)$.
\end{enumerate}
Each evaluation runs in deterministic time $\poly(\ell_{\mathrm{in}}, \ell_O, \ell_B, n, L)\,2^{O(L/\sqrt{\log L})}$ and space $\poly(\ell_{\mathrm{in}}, \ell_O, \ell_B, n, L)$.
\end{lemma}

\begin{proof}
Part~(a) follows from \cref{eq:parseval-Omega,eq:two-var-extraction}, and part~(b) follows from $B_{t,j} = \sum_{i=0}^j A_{t,i}$ and $K_t(1) = I$.
When $O = R O_0 R'$ with $\supp(O_0) \subseteq K$ and $|K| \le k$, we have $O = (R_K O_0 R'_K) \otimes \bigotimes_{v \notin K} R_v R'_v$.
Each local factor $F_r(z)$ or $F_r(w)$ has polynomial degree $1$ in $z$ or $w$ and rational entries cleared by the input denominator of $Q^{(r)}$, so \cref{cor:product-gram-contraction} yields all coefficients of $G_t(z, w; B, O)$ within the stated time and space.
\end{proof}

Both the single-history randomized test below and the deterministic block algorithm in \cref{subsec:cyclic-selection} share the same block-length rule.
Given a parameter $\eta \in (0, 1]$ and dimension $d \ge 1$, where $d = 2^n$ on the full $n$-spin space, choose $1 - \tau$ as a power of two in $(\eta/64, \eta/32]$ so that $\tau \ge 7/8$ and $s = 1 - \tau^2 \in (\eta/64, \eta/16]$, and set
\begin{align}
L &= \left\lceil\frac{64\lceil\log(2d)\rceil}{s\eta}\right\rceil.
\label{eq:L-stopping}
\end{align}
Because $\ln(1/q) = -2\ln\tau \le (1 - \tau^2)/\tau = s/\tau$ implies $\frac{\ln(1/q)}{s} - 1 \le \frac{1 - \tau}{\tau} < \frac{\eta}{16}$, while $\frac{s}{e\ln(1/q)} \ge 1/4$ and $\ln(4d) \le 3\lceil\log(2d)\rceil$, \cref{eq:L-stopping} guarantees $\ln(4d)/(sL) < \eta/16$ and $L = \Theta(\eta^{-2}\log d)$ without any $\ln L$ factor.

\paragraph{Randomized geometric-cutoff estimate.}
For independent draws $Q^{(1)}, \dots, Q^{(L)}$ from $\{q_j\}$ under $p_1, \dots, p_m$, contracting $\mathcal{N}_L = \Tr(\Omega_L)$ via \cref{lem:filter-contraction}(a) estimates $\lambda = E_0(H_+)$ from one filter history without an imaginary-time shift,
\begin{align}
\widehat{\lambda} &= \frac{n\ln 2 - \ln\mathcal{N}_L}{L\ln(1/q)}.
\label{eq:ground-one-history-estimator}
\end{align}
By \cref{eq:ground-step-trace}, $\bbE\mathcal{N}_L \le 2^n(1 - s\lambda)^L \le 2^n e^{-sL\lambda}$, so Markov's inequality gives $\widehat{\lambda} \ge \frac{s}{\ln(1/q)}\lambda - \frac{\ln 16}{L\ln(1/q)}$ except with probability at most $1/16$.
Conversely, applying \cref{eq:ground-terminal-trace} and Hoeffding's inequality on a ground state $|u\rangle$ of $H_+$ gives, except with probability at most $1/16$,
\begin{align}
\widehat{\lambda} &\le \lambda + \sqrt{\frac{\ln 16}{2L}} + \frac{n\ln 2 + \ln\bigl(\frac{e\ln(1/q)}{s}\bigr)}{L\ln(1/q)}.
\label{eq:ground-random-upper}
\end{align}
Under \cref{eq:L-stopping} at $d = 2^n$ and $\eta = \varepsilon/4$, dyadic index sampling and logarithm rounding as in \cref{prop:random-filter-energy} achieve $|M(2\widehat{\lambda} - 1) - E_0(H)| \le \varepsilon M$ with probability at least $27/32 > 2/3$ in $\poly(\ell_{\mathrm{in}}, L)\,2^{O(L/\sqrt{\log L})}$ time and $\poly(\ell_{\mathrm{in}}, L)$ space.

\subsection{Deterministic ground-state brackets}
\label{subsec:cyclic-selection}

Replacing random filter draws in $\Omega_t$ by deterministic price updates produces a certified bracket around $E_0(H)$ together with a pure state attaining its upper endpoint.

\begin{theorem}[Deterministic ground-state estimation]
\label{thm:uniform-classical}
Let $\varepsilon \in (0, 1)$, and let $O$ be a $k$-local or product observable.
With $L = \Theta(\varepsilon^{-2}n)$, a deterministic algorithm outputs endpoints $\ell, U$ and a compact description $(B_{t_*, j_*}, y)$ of a normalized pure state $|\phi\rangle = B_{t_*, j_*}|y\rangle/\|B_{t_*, j_*}|y\rangle\|_2$, where $0 \le j_* \le t_* < L$ in \cref{eq:def-Ut} and $y \in \{0, 1\}^n$, satisfying
\begin{align}
\ell &\le E_0(H) \le U = \langle\phi|H|\phi\rangle \le \ell + \frac{1}{8}\varepsilon M.
\label{eq:thm-uniform-bracket}
\end{align}
Constructing this description and evaluating $\langle\phi|O|\phi\rangle$ via \cref{prop:readout-guarantees} take space $\poly(\ell_{\mathrm{in}}, \ell_O, L)$ and time
\begin{align}
\poly(\ell_{\mathrm{in}}, \ell_O, L)\,2^{O(L/\sqrt{\log L})},
\end{align}
and computational-basis sampling at precision $b$ via \cref{prop:readout-guarantees}(b) adds a factor $\poly(b)$.
\end{theorem}

\paragraph{Deterministic block updates.}
Contracting $\Omega_t$ in $2^{O(L/\sqrt{\log L})}$ time restricts each filter sequence to length $L = \Theta(n/\eta^2)$, yet balancing the selection frequencies of $m$ Hamiltonian terms against $p_1, \dots, p_m$ by scalar online regret needs $T = \Omega(m/\eta^2)$ updates when $m \gg n$.
To decouple the regret horizon $T$ from the tensor-network depth $L$, we reset the filter operator $\Omega$ to $I$ at the end of each length-$L$ block while carrying a single rational price vector $x_t \in \mathbb{Q}^m$ continuously across all blocks from $x_0 = 0$.
Specifically, we run
\begin{align}
T &= L\left\lceil\frac{m}{8\eta^2 L}\right\rceil = \Theta(L + m/\eta^2)
\label{eq:price-total-steps}
\end{align}
updates partitioned into $T/L$ complete blocks of length $L$.
At global update $t \in [T]$, corresponding to block step $r = (t - 1)\bmod L \in \{0, \dots, L - 1\}$, let $\sigma^{(t - 1)}$ denote the current within-block normalized state $\sigma_r$ from \cref{eq:def-Omega}, so $\sigma^{(t - 1)} = I/2^n$ whenever $r = 0$, and evaluate $b_{j, t} = \Tr(q_j\sigma^{(t - 1)})$ for all $j \in [m]$.
Select the least index $j_t \in [m]$ maximizing $b_{j, t} - x_{j, t - 1}$ and apply the local penalty $q_{j_t}$ to advance the current block from $\Omega_r$ to $\Omega_{r + 1}$, updating the prices with the standard basis vectors $e_1, \dots, e_m \in \mathbb{R}^m$ via
\begin{align}
x_t &= x_{t-1} + \eta(e_{j_t} - p).
\label{eq:price-update}
\end{align}
Multiplying $x_t$ by the common denominator of $\eta$ and $\eta p$ gives an integer vector, so its bit length grows only logarithmically with $t$.
Write $E_t = p\cdot b_t = \Tr(H_+\sigma^{(t - 1)})$ and $\bar{b} = T^{-1}\sum_{t=1}^T E_t$, and let $s_* \in [T]$ be the first index minimizing $E_t$, which lies at within-block step $t_* = (s_* - 1)\bmod L$.

\begin{proposition}[Deterministic ground-state energy bracket]
\label{prop:energy-estimation}
For $\varepsilon \in (0, 1)$, put $\lambda = E_0(H_+)$ and set $\tau$ and $L$ according to \cref{eq:L-stopping} at $d = 2^n$ and $\eta = \varepsilon/64$.
Running the $T$ updates of \cref{eq:price-total-steps,eq:price-update} yields
\begin{align}
\lambda &\le E_{s_*} \le \bar{b} \le \lambda + 3\eta,
\label{eq:avg-sandwich}
\end{align}
so the endpoints
\begin{align}
\ell &= 2M(\bar{b} - 3\eta) - M, \qquad U_{\mathrm{score}} = 2M E_{s_*} - M,
\label{eq:ground-scalar-endpoints}
\end{align}
enclose $E_0(H)$ and $\Tr(H\sigma^{(s_*-1)})$ within width $6M\eta < \varepsilon M/8$.
In addition, any single completed length-$L$ block with term-selection counts $c \in \mathbb{N}^m$ and terminal trace $\mathcal{N}_L$ satisfies the posterior lower bound
\begin{align}
\ell_{\mathrm{mass}} &= \frac{\ln\bigl(\frac{s}{e\ln(1/q)}\bigr) - \ln\mathcal{N}_L}{L\ln(1/q)} - \frac{1}{2}\left\|\frac{c}{L} - p\right\|_1 \le \lambda,
\label{eq:posterior-mass-lower}
\end{align}
which certifies $E_0(H) \ge M(2\ell_{\mathrm{mass}} - 1)$.
\end{proposition}

\begin{proof}
Fix a ground state $|u\rangle$ of $H_+$ and set $v_j = \langle u|q_j|u\rangle \in [0, 1]$, so $p\cdot v = \lambda$.
Because $g_t = e_{j_t} - p$ has coordinate sum zero, $g_t\cdot v = g_t\cdot v'$ for the centered vector $v'_j = v_j - 1/2 \in [-1/2, 1/2]$.
Maximality of $j_t$ gives $g_t\cdot(b_t - x_{t - 1}) \ge 0$ and therefore $E_t - \lambda \le b_{j_t, t} - v_{j_t} + g_t\cdot(v' - x_{t - 1})$.
The squared norm $\|x_{t - 1} + \eta g_t - v'\|_2^2$ telescopes across $t = 1, \dots, T$ from $x_0 = 0$, and $\|v'\|_2^2 \le m/4$ together with $\|g_t\|_2^2 \le 2$ gives
\begin{align}
\frac{1}{T}\sum_{t=1}^T g_t\cdot(v' - x_{t-1}) &\le \frac{\|v'\|_2^2}{2\eta T} + \eta \le \frac{m}{8\eta T} + \eta \le 2\eta.
\end{align}
On each complete block of length $L$, \cref{eq:row-ineq,eq:L-stopping} bound the block average of $b_{j_t, t} - v_{j_t}$ by $(\frac{\ln(1/q)}{s} - 1) + \frac{\ln(4\cdot 2^n)}{sL} < \eta/16 + \eta/16 < \eta$.
The average over all $T/L$ blocks therefore satisfies \cref{eq:avg-sandwich,eq:ground-scalar-endpoints}.

On any single completed block, \cref{eq:ground-terminal-trace} gives $\ln\mathcal{N}_L \ge \ln(\frac{s}{e\ln(1/q)}) - \ln(1/q)\sum_{j=1}^m c_j v_j$.
Because $v_j \in [0, 1]$ can be shifted by $1/2$ against the zero-sum vector $c/L - p$, we have $L^{-1}\sum_{j=1}^m c_j v_j - p\cdot v \le \tfrac{1}{2}\|c/L - p\|_1$, which proves \cref{eq:posterior-mass-lower}.
\end{proof}

At within-block step $t_* = (s_* - 1)\bmod L$ of the block containing $s_*$, \cref{eq:parseval-Omega} expresses $\sigma^{(s_* - 1)}$ as a convex mixture of the normalized cutoff states $B_{t_*, j} B_{t_*, j}^\dagger/\Tr(B_{t_*, j} B_{t_*, j}^\dagger)$ for $0 \le j \le t_*$, where $B_{t_*, t_*} = I$.
At least one cutoff component therefore has mean energy at most $U_{\mathrm{score}}$, and column selection extracts a pure state from it without increasing the energy.

\begin{proposition}[Extracting a low-energy pure state]
\label{prop:state-selection}
Let $B_{t_*, j}$ for $0 \le j \le t_*$ be the cumulative cutoff operators from the block containing step $s_*$ of \cref{prop:energy-estimation} at within-block step $t_* = (s_* - 1)\bmod L$.
Selecting a positive-weight cutoff $j_* \in \{0, \dots, t_*\}$ minimizing $\Tr(H B_{t_*, j} B_{t_*, j}^\dagger)/\Tr(B_{t_*, j} B_{t_*, j}^\dagger)$ and running \cref{prop:readout-guarantees}(c) deterministically finds $y \in \{0, 1\}^n$ such that $|\phi\rangle = B_{t_*, j_*}|y\rangle/\|B_{t_*, j_*}|y\rangle\|_2$ has energy $U = \langle\phi|H|\phi\rangle$ satisfying
\begin{align}
\ell &\le E_0(H) \le U \le U_{\mathrm{score}}, \qquad U - \ell \le \frac{\varepsilon M}{8}.
\label{eq:certified-bracket}
\end{align}
\end{proposition}

\begin{proof}
By \cref{eq:parseval-Omega}, $\Tr(H\sigma^{(s_* - 1)}) = U_{\mathrm{score}}$ is a convex average of the cutoff energies $\Tr(H B_{t_*, j} B_{t_*, j}^\dagger)/\Tr(B_{t_*, j} B_{t_*, j}^\dagger)$ over all $0 \le j \le t_*$ with $\Tr(B_{t_*, j} B_{t_*, j}^\dagger) > 0$.
The minimizing cutoff $j_*$ therefore has mean energy at most $U_{\mathrm{score}}$, and \cref{prop:readout-guarantees}(c) uses $(n + 1)(m + 1)$ Gram traces to find $y \in \{0, 1\}^n$ obeying $E_0(H) \le U \le \Tr(H B_{t_*, j_*} B_{t_*, j_*}^\dagger)/\Tr(B_{t_*, j_*} B_{t_*, j_*}^\dagger) \le U_{\mathrm{score}}$, which gives \cref{eq:certified-bracket} by \cref{prop:energy-estimation}.
\end{proof}

\begin{proof}[Proof of \cref{thm:uniform-classical}]
\Cref{prop:energy-estimation,prop:state-selection} establish \cref{eq:thm-uniform-bracket}.
Each of the $T = O(L + m/\varepsilon^2)$ updates contracts at most $m + 1$ filter traces of length at most $L$.
Cutoff selection reads off the coefficients of $G_{t_*}(z, w; I, h_j)$ and $G_{t_*}(z, w; I, I)$, while column selection makes $(n + 1)(m + 1)$ calls to $G_{t_*}(z, w; \Pi_u, O)$.
Since $L \ge n$, sequential evaluation via \cref{lem:filter-contraction} gives the claimed time and space bounds, including observable expectations and precision-$b$ sampling via \cref{prop:readout-guarantees}.
\end{proof}

\begin{corollary}[Refuting quantum GAP-ETH~\cite{BGLGST25}]
\label{cor:quantum-gap-eth}
For fixed locality $k$ and fixed $\varepsilon > 0$, approximating $E_0(H)$ within $\varepsilon M$ runs in deterministic time $\poly(\ell_{\mathrm{in}}, n)\,2^{O(n/\sqrt{\log n})}$ and space $\poly(\ell_{\mathrm{in}}, n)$.
At $k = 3$ and polynomial input bit length, this refutes the quantum gap exponential-time hypothesis.
\end{corollary}

\begin{proof}
At fixed $k$ and $\varepsilon \in (0, 1)$, \cref{thm:uniform-classical} sets $L = \Theta(n)$ and runs in deterministic time $\poly(\ell_{\mathrm{in}}, n)\,2^{O(n/\sqrt{\log n})}$ and $\poly(\ell_{\mathrm{in}}, n)$ space, and since $M < 3\sum_j\|h_j\|$ running at accuracy $\varepsilon/3$ resolves any fixed promise gap $\varepsilon\sum_j\|h_j\|$.
When $k = 3$ and $\ell_{\mathrm{in}} = \poly(n)$, reversible execution yields the same $2^{o(n)}$ upper bound on a quantum computer, refuting the $2^{\Omega(n)}$ conjecture of ref.~\cite{BGLGST25}.
\end{proof}

\subsection{Randomized free-energy estimation}
\label{subsec:random-free-energy}

To estimate the scalar free energy $F_\beta(H)$ alone without constructing a variational state, a single random filter sequence suffices at every temperature without spin replication.
We use the Poisson product of \cref{subsec:gibbs-product} when $\beta\varepsilon M$ is small and switch to the shared-shift exponential product of \cref{subsec:single-trace-ground} at lower temperatures, capping $\beta$ once the maximum entropy contribution $n\ln 2/\beta$ drops well below $\varepsilon M$.

\begin{proposition}[Randomized free-energy estimation]
\label{prop:scalar-free-energy}
Let $\beta > 0$ with $\varepsilon \in (0, 1)$ and $\delta \in (0, 1/2)$.
A randomized algorithm using product length $L = O(\varepsilon^{-2} + \varepsilon^{-1}\min\{\beta M, n/\varepsilon\})$ estimates $F_\beta(H)$ within $\varepsilon M$ with probability at least $1 - \delta$ in space $\poly(\ell_{\mathrm{in}}, n, \varepsilon^{-1}, \log(1/\delta))$ and time
\begin{align}
\poly(\ell_{\mathrm{in}}, n, \varepsilon^{-1}, \log(1/\delta))\,2^{O(L/\sqrt{\log L})}.
\end{align}
For fixed $k$ and $\varepsilon$ on polynomial-size inputs with $\log(1/\delta) = \poly(n)$, this runtime is $2^{O(n/\sqrt{\log n})}$ in polynomial space uniformly across all $\beta > 0$.
\end{proposition}

\begin{proof}
Put $\varepsilon_0 = \varepsilon/16$ and $\beta_c = \min\{\beta, 128n/(\varepsilon M)\}$, with $a = \beta_c M$.
If $\beta_c < \beta$, \cref{eq:shared-thermo-gibbs} gives $0 \le F_\beta(H) - F_{\beta_c}(H) \le n\ln 2/\beta_c < \varepsilon_0 M/8$, so estimating $F_{\beta_c}(H)$ within $\varepsilon_0 M$ suffices.

When $0 < \varepsilon_0 a < 64$, set $z = \varepsilon_0 a/256 \in (0, 1/4)$ and integer mean length $L = \lceil 64(a/z)^2\rceil = \Theta(\varepsilon^{-2})$.
For the Poisson product $W$ of mean $L$ at $\gamma = a/2$ in \cref{subsec:gibbs-product}, \cref{eq:proof-second-moment} bounds $\bbE\|W - A_{\beta_c}\|_F^2 \le (e^{a^2/(4L)} - 1)Z_{\beta_c} \le (z^2/32)Z_{\beta_c}$.
By Markov's inequality and \cref{lem:amp-to-gibbs}, $|\ln(\|W\|_F^2/Z_{\beta_c})| \le -2\ln(1 - z) < 3z < \varepsilon_0 a/64$ holds except with probability at most $1/32$.
One truncated product $\widetilde{W}$ of length $O(L)$ drawn from \cref{eq:thinned-poisson} at $u = 1/64$ couples $\widetilde{W} = W$ except with probability at most $3/64$, returning $0$ when $\widetilde{W} = 0$.
On a nonzero draw, contracting $\|\widetilde{W}\|_F^2$ via \cref{cor:product-gram-contraction} and rounding its logarithm within $\varepsilon_0 a/8$~\cite{Brent76} estimates $F_{\beta_c}(H)$ within $\varepsilon_0 M/4$ with probability above $3/4$.

When $\varepsilon_0 a \ge 64$, the affine shift $H = M(2 H_+ - I)$ gives $Z_{\beta_c}(H) = e^a Z_b$ at $b = 2a$.
Choose $L = 2^{\lceil\log(128 a/\varepsilon_0)\rceil} = \Theta(a/\varepsilon_0)$ and $\eta = a/L \le \varepsilon_0/128$, so $2\eta L = b$.
By \cref{lem:single-trace-moments}(a), $\bbE|\ln Y - \ln Z_b| \le 4a^2/L + 2\ln 2 < \varepsilon_0 a/16$, so $|\ln Y - \ln Z_b| \le \varepsilon_0 a/2$ holds except with probability below $1/8$.
Discretizing $\widetilde{W}$ and contracting $\widetilde{Y} = \|\widetilde{W}\|_F^2$ as in \cref{prop:random-filter-energy}(a), then rounding $\ln\widetilde{Y}$ within $1/16$~\cite{Brent76}, adds failure probability at most $1/16$ and log error below $1/8$, which places $-(\ln\widetilde{Y} + a)/\beta_c$ within $3\varepsilon_0 M/4$ of $F_{\beta_c}(H)$ with probability above $3/4$.
The median of $O(\log(1/\delta))$ independent trials boosts the success probability to $1 - \delta$.
\end{proof}

\subsection{Deterministic free energy via spin replication}
\label{subsec:spin-replication}\label{subsec:variational-state}

At low temperatures where $\beta M/n \ge 8/\varepsilon$, the entropy term $\beta^{-1}S(\sigma) \le n\ln 2/\beta$ in $F_\beta(H) = \min_\sigma[\Tr(H\sigma) - \beta^{-1}S(\sigma)]$ is already smaller than $\varepsilon M/8$, so the deterministic pure state of \cref{thm:uniform-classical} certifies $F_\beta(H)$ directly.
At moderate temperatures $0 < \beta M/n < 8/\varepsilon$, thermal entropy contributes at leading order and cannot be discarded.
On an arbitrary interaction graph, large interaction weight can concentrate on a few hub spins and force a direct Trotter step down to $O(1/m)$.

To restore bounded incident weight per spin without losing extensive entropy, we replicate heavy spins.
Replacing a cluster $\mathcal{B}$ of heavily coupled spins by $m_{\mathcal{B}}$ identical copies and dividing its interactions equally across the copies lowers the incident weight per replica spin below a threshold $D_0$, while choosing $D_0$ large enough ensures that the total number $n_{\mathrm{add}}$ of added replica spins satisfies $n_{\mathrm{add}}\ln 2/\beta \ll \varepsilon M$.
Replicating a single hub in isolation would sever its correlations with equally heavy neighbors, so we first partition spins by incident weight into comparable-weight dyadic bands separated by thin deleted weight gaps.
An analytical stopping-time Pauli measurement argument on light neighbors shows that decoupling each heavy band from lighter spins changes the free energy by $O(\varepsilon M)$.
This measurement argument is purely existential and is never executed by the algorithm.
Deterministic sparsification of the replicated Hamiltonian via \cref{lem:reference-tests}(b) followed by a constant-step second-order Suzuki product then produces a certified free-energy bracket and variational state.

\begin{theorem}[Deterministic free-energy and variational-state bounds]
\label{thm:deterministic-equilibrium}
Let $\varepsilon \in (0, 1]$ and $\beta > 0$.
A deterministic algorithm outputs a classical description of a variational state $\sigma$ on the $n$ spins together with endpoints $\ell, U$ satisfying
\begin{align}
\ell &\le F_\beta(H) \le \Tr(H\sigma) - \beta^{-1}S(\sigma) \le U, \qquad U - \ell \le \varepsilon M,
\label{eq:deterministic-equilibrium-bracket}
\end{align}
so $D(\sigma\,\|\,\rho_\beta) = \beta(\Tr(H\sigma) - F_\beta(H)) - S(\sigma) \le \beta\varepsilon M$, as well as the operator-norm certificate
\begin{align}
\ln\|\sigma\| &\le \beta(U - E_0(H)).
\label{eq:deterministic-equilibrium-norm}
\end{align}
For any product operator $O$, or any operator $O = R O_0 R'$ with Pauli strings $R, R'$ and $k$-local $O_0$, constructing $\sigma$ and evaluating $\Tr(O\sigma)$ take polynomial space and time
\begin{align}
\poly(\ell_{\mathrm{in}}, \ell_O, n)\,2^{O(n/\sqrt{\log n})}
\end{align}
at fixed $k$ and $\varepsilon$, uniformly across all $\beta > 0$.
\end{theorem}

The norm bound \cref{eq:deterministic-equilibrium-norm} implies min-entropy $-\ln\|\sigma\| \ge \beta(E_0(H) - U)$, providing the high-entropy variational states required for spectral counting in \cref{sec:entropic-window-proof}.

To map a thermal state on the replicated register back to the physical $n$-spin system, we first bound how a quantum channel $\mathcal{E}$, meaning a completely positive trace-preserving linear map with Hilbert--Schmidt adjoint $\mathcal{E}^\dagger$, changes free energy and maximum eigenvalue.

\begin{lemma}[Gibbs states under quantum channels]
\label{lem:decoder-certificate}
Let $\mathcal{E}$ be a quantum channel from a $d$-dimensional space to $n$ spins satisfying $0 \prec \mathcal{E}(I) \preceq e^\ell I$ for some $\ell \ge 0$.
Every input density matrix $\omega$ obeys $S(\mathcal{E}(\omega)) \ge S(\omega) - \ell$.
If $H$ is a Hamiltonian on $n$ spins and $K$ is a Hermitian operator on the input space with $\|K - \mathcal{E}^\dagger(H)\| \le \zeta$, then for every $\beta > 0$ the output state $\sigma = \mathcal{E}(\rho_\beta(K))$ satisfies
\begin{align}
F_\beta(H) \le \Tr(H\sigma) - \beta^{-1}S(\sigma) &\le F_\beta(K) + \zeta + \frac{\ell}{\beta}, \nonumber\\
\ln\|\sigma\| &\le \ell + \beta(F_\beta(K) + \zeta - E_0(H)).
\label{eq:decoder-certificate}
\end{align}
\end{lemma}

\begin{proof}
For the maximally mixed input $\tau = I/d$, we have $0 \prec \mathcal{E}(\tau) \preceq (e^\ell/d)I$, so $\ln\mathcal{E}(\tau) \preceq (\ell - \ln d)I$ by \cref{lem:shared-matrix-ineq}(b).
Data processing for relative entropy gives, for every input state $\omega$,
\begin{align}
\ln d - S(\mathcal{E}(\omega)) - \ell &\le D(\mathcal{E}(\omega)\,\|\,\mathcal{E}(\tau)) \le D(\omega\,\|\,\tau) = \ln d - S(\omega),
\end{align}
hence $S(\mathcal{E}(\omega)) \ge S(\omega) - \ell$.
For $\rho = \rho_\beta(K)$ and $\sigma = \mathcal{E}(\rho)$, we have $F_\beta(K) = \Tr(K\rho) - \beta^{-1}S(\rho)$ and $|\Tr(H\sigma) - \Tr(K\rho)| = |\Tr((\mathcal{E}^\dagger(H) - K)\rho)| \le \zeta$, which together with $S(\sigma) \ge S(\rho) - \ell$ and \cref{lem:shared-thermo}(a) prove the first line of \cref{eq:decoder-certificate}.
Because $\mathcal{E}^\dagger$ is positive and unital, $H \succeq E_0(H)I$ gives $\mathcal{E}^\dagger(H) \succeq E_0(H)I$ and $E_0(K) \ge E_0(H) - \zeta$.
Finally, $\rho \preceq \|\rho\| I$ implies $\sigma \preceq \|\rho\|\mathcal{E}(I) \preceq e^\ell\|\rho\| I$, and $\|\rho\| = e^{\beta(F_\beta(K) - E_0(K))}$ gives the second line.
\end{proof}

\paragraph{Low-temperature reduction and dyadic weight bands.}
Rescale to $H' = n\bar{H}$ and $\beta' = \beta M/n$ with tolerance unit $\zeta = \varepsilon/16$, so $F_\beta(H) = (M/n) F_{\beta'}(H')$.
It suffices to construct $\sigma$ and $[\ell', U']$ of width at most $\varepsilon n$ enclosing $F_{\beta'}(H')$ and $\Tr(H'\sigma) - (\beta')^{-1}S(\sigma)$ with $\ln\|\sigma\| \le \beta'(U' - E_0(H'))$.
If $\beta' \ge 8/\varepsilon$, running \cref{thm:uniform-classical} on $H'$ at accuracy $\varepsilon/4$ returns a pure state $|\phi\rangle$ and bracket $[\ell_0, U_0]$ of width at most $\varepsilon n/4$.
By \cref{eq:shared-thermo-gibbs}, $\sigma = |\phi\rangle\langle\phi|$ and $[\ell', U'] = [\ell_0 - n/\beta', U_0]$ then have width at most $3\varepsilon n/8 < \varepsilon n$ and $\ln\|\sigma\| = 0 \le \beta'(U' - E_0(H'))$.

We assume $0 < \beta' < 8/\varepsilon$ throughout the rest of this subsection.
Each spin $v \in [n]$ carries normalized incident weight $w_v = \sum_{j : v \in V_j} p_j \in [0, 1]$ with $\sum_{v=1}^n w_v \le k$, placing every positive $w_v$ in a dyadic bucket $(2^{-q - 1}, 2^{-q}]$ for an integer $q \ge 0$.
To isolate spins of comparable weight, we delete $g$ consecutive gap buckets out of every period of $r_0$ buckets so that weights vary by at most $\kappa = 2^{r_0}$ inside each surviving band and drop by at least $2^g$ across each deleted gap, and we cap per-spin weight after replication at $D_0$.
Using $a$ auxiliary crossing draws per heavy spin in the decoupling analysis below, fix the parameters
\begin{align}
a &= \left\lceil\frac{32 k^2\cdot 9^k}{\zeta^2}\right\rceil, \qquad g = \left\lceil\log\frac{8k^2 a}{\zeta}\right\rceil, \qquad r_0 = \left\lceil\frac{2kg}{\zeta}\right\rceil + g, \nonumber\\
\kappa &= 2^{r_0}, \qquad D_0 = \frac{16(1 + ka)\kappa k}{\zeta\beta'}.
\label{eq:replication-params}
\end{align}
Deterministically select the $g$ consecutive bucket residues modulo $r_0$ minimizing total spin weight and delete all terms touching spins in those gap buckets to form $H_{\mathrm{cut}}$.
The surviving bucket intervals partition the remaining active spins into bands.
We call a band $\mathcal{B}$ \emph{heavy} if $n w_v > D_0$ for at least one $v \in \mathcal{B}$, and \emph{light} otherwise.

\begin{lemma}[Existential heavy-band decoupling]
\label{lem:band-decoupling}
Under \cref{eq:replication-params} for $0 < \beta' < 8/\varepsilon$, the pruned Hamiltonian obeys $\|H' - H_{\mathrm{cut}}\| \le \zeta n$, and spin weights vary by at most $\kappa$ within each band and drop by at least $2^g$ across every gap.
Furthermore, there exists a density matrix factored across every heavy band and the remaining spins that achieves variational free energy at most $F_{\beta'}(H_{\mathrm{cut}}) + 2\zeta n$ for $H_{\mathrm{cut}}$.
\end{lemma}

\begin{proof}
Averaging over the $r_0$ cyclic shifts of $g$ consecutive residues modulo $r_0$ covers each positive-weight spin with fraction $g/r_0$, so the minimizing shift deletes spin weight at most $k g/r_0 < \zeta$ and gives $\|H' - H_{\mathrm{cut}}\| \le \zeta n$.
Each band spans at most $r_0 - g$ buckets and each gap spans $g$ buckets, establishing the intra-band ratio $\kappa$ and inter-band ratio $2^g$.
Consequently every spin in a heavy band satisfies $n w_v > D_0/\kappa$, so all heavy bands together contain fewer than $\kappa k n/D_0$ spins.

To prove the existence of a low-free-energy product state across the heavy bands, we start from $\rho_{\beta'}(H_{\mathrm{cut}})$ and decouple the heavy bands one by one from heaviest downward.
Before decoupling the current heavy band $\mathcal{B}$, all heavier bands are already tensor factors in a state $\sigma_{\mathrm{heavy}} \otimes \tau$, where $\tau$ acts on $\mathcal{B}$ and the set $V_{<\mathcal{B}}$ of lighter bands and uncoupled spins.
Taking the partial trace of $H_{\mathrm{cut}}$ against $\sigma_{\mathrm{heavy}}$ defines an effective Hamiltonian on $\mathcal{B} \cup V_{<\mathcal{B}}$ whose terms inherit the weights $p_j$ and norms at most $p_j n$.
Let $W_{\mathcal{B}} \le \sum_{v \in \mathcal{B}} w_v$ be the sum of $p_j$ over terms crossing between $\mathcal{B}$ and $V_{<\mathcal{B}}$.
If $W_{\mathcal{B}} = 0$, replacing $\tau$ by $\tau_{\mathcal{B}} \otimes \tau_{V_{<\mathcal{B}}}$ preserves expected energy and cannot decrease entropy by subadditivity.

If $W_{\mathcal{B}} > 0$, draw $a|\mathcal{B}|$ crossing terms independently with probabilities $p_j/W_{\mathcal{B}}$ and draw $t \in \{0, \dots, a|\mathcal{B}| - 1\}$ uniformly.
On $\tau$, measure every light spin in the union $S_t \subseteq V_{<\mathcal{B}}$ of the first $t$ drawn supports once using the six-outcome Pauli POVM of \cref{lem:pauli-dual-frame}, and replace each conditional post-measurement state by the product of its marginals on $\mathcal{B}$ and $V_{<\mathcal{B}}$.
Write $Y_v$ for the six-outcome variable on $v \in V_{<\mathcal{B}}$ and $Y_J = (Y_v)_{v \in J}$.
For any fixed sequence of $a|\mathcal{B}|$ crossing terms, the chain rule for mutual information gives $\sum_{i=1}^{a|\mathcal{B}|} I(\mathcal{B} : Y_{S_i \setminus S_{i-1}} \mid Y_{S_{i-1}}) \le S(\tau_{\mathcal{B}}) \le |\mathcal{B}|\ln 2$.
When the $(t + 1)$st drawn crossing term $j$ has light support $J = V_j \cap V_{<\mathcal{B}}$ disjoint from $S_t$, combining dual reconstruction on $J$ in \cref{lem:pauli-dual-frame} with Pinsker's inequality and concavity of the square root bounds the expected trace-norm decoupling error on $\mathcal{B} \cup J$ given $Y_{S_t}$ by $3^{|J|}\sqrt{2 I(\mathcal{B} : Y_J \mid Y_{S_t})} \le 3^k\sqrt{2 I(\mathcal{B} : Y_{S_{t+1} \setminus S_t} \mid Y_{S_t})}$.
Averaging over $t$ and the independent $(t + 1)$st draw bounds the expected energy shift across unmeasured crossing terms by $n W_{\mathcal{B}} 3^k\sqrt{2\ln 2/a}$.
Each of the at most $k a|\mathcal{B}|$ measured spins in $S_t$ lies below a $g$-bucket gap of total weight at most $2^{-g}\min_{v \in \mathcal{B}} w_v$, shifting expected energy by at most $2n\cdot 2^{-g}\min_{v \in \mathcal{B}} w_v$.
Conditioning on $|S_t| \le k a|\mathcal{B}|$ projective Pauli outcomes reduces expected entropy by at most $k a|\mathcal{B}|\ln 2$.
Choosing an outcome whose free-energy increase does not exceed this expectation decouples $\mathcal{B}$ at free-energy cost at most $n W_{\mathcal{B}} 3^k\sqrt{2\ln 2/a} + 2n k a|\mathcal{B}|\,2^{-g}\min_{v \in \mathcal{B}} w_v + (\beta')^{-1} k a|\mathcal{B}|\ln 2$.
Summing these free-energy increments across all heavy bands bounds the total increase by $(k 3^k\sqrt{2\ln 2/a} + 2 k^2 a 2^{-g})n + k^2 a\kappa n\ln 2/(\beta' D_0) < \zeta n + \zeta n = 2\zeta n$, giving variational free energy at most $F_{\beta'}(H_{\mathrm{cut}}) + 2\zeta n$.
\end{proof}

Now replicate each heavy band $\mathcal{B}$ deterministically into $m_{\mathcal{B}} = \lceil n\max_{v \in \mathcal{B}} w_v/D_0\rceil$ identical copies while leaving all other spins uncopied.
This adds $n_{\mathrm{add}} = \sum_{\mathcal{B}\text{ heavy}} |\mathcal{B}|(m_{\mathcal{B}} - 1)$ replica spins for a total register size $n_{\mathrm{rep}} = n + n_{\mathrm{add}}$.
Define the replica-selection channel $\mathcal{D}$ from $n_{\mathrm{rep}}$ spins to $n$ spins that picks one copy of each heavy band uniformly and independently and traces out the other $n_{\mathrm{add}}$ spins, and put $H_{\mathrm{rep}} = \mathcal{D}^\dagger(H_{\mathrm{cut}})$.

\begin{lemma}[Free-energy change under spin replication]
\label{lem:replication-comparison}
Under \cref{eq:replication-params} for $0 < \beta' < 8/\varepsilon$, the replicated Hamiltonian $H_{\mathrm{rep}}$ has polynomial description size at fixed $k$ and $\varepsilon$, acts on $n_{\mathrm{rep}} = n + n_{\mathrm{add}} = O(n)$ spins with incident weight at most $D_0$ per spin and satisfies
\begin{align}
n_{\mathrm{add}} &= \sum_{\mathcal{B}\text{ heavy}} |\mathcal{B}|(m_{\mathcal{B}} - 1) \le \frac{\kappa k n}{D_0} \le \frac{\zeta\beta' n}{16},
\label{eq:replica-entropy-budget}\\
F_{\beta'}(H_{\mathrm{cut}}) - \zeta n &\le F_{\beta'}(H_{\mathrm{rep}}) \le F_{\beta'}(H_{\mathrm{cut}}) + 2\zeta n.
\label{eq:replica-free-energy-comparison}
\end{align}
\end{lemma}

\begin{proof}
Dividing interactions uniformly across $m_{\mathcal{B}}$ copies caps each heavy replica's incident weight at $n w_v/m_{\mathcal{B}} \le D_0$, while $m_{\mathcal{B}} - 1 < \kappa n\min_{v \in \mathcal{B}} w_v/D_0$ sums to \cref{eq:replica-entropy-budget} and $m_{\mathcal{B}} \le n$ expands each $k$-local term into at most $n^k$ replicated terms.
Because $H_{\mathrm{rep}} = \mathcal{D}^\dagger(H_{\mathrm{cut}})$ and $\mathcal{D}(I) = 2^{n_{\mathrm{add}}} I$, \cref{lem:decoder-certificate} with $\ell = n_{\mathrm{add}}\ln 2$, $K = H_{\mathrm{rep}}$ and $\zeta = 0$ gives the lower bound in \cref{eq:replica-free-energy-comparison}.
Conversely, independent copies of each heavy-band factor of the product state from \cref{lem:band-decoupling} placed onto all $m_{\mathcal{B}}$ replicas give a state on $n_{\mathrm{rep}}$ spins of the same expected energy under $H_{\mathrm{rep}}$ and at least as much entropy, proving the upper bound.
\end{proof}

\paragraph{Sparsification and effective Boltzmann operator.}
Every spin of $H_{\mathrm{rep}}$ now has incident weight at most $D_0 = O(1/\beta')$, so deterministic sparsification in \cref{lem:reference-tests}(b) reduces $H_{\mathrm{rep}}$ to $O(n)$ local terms with $\beta' d_c J_a = O(1)$.

\begin{lemma}[Sparsification after spin replication]
\label{lem:short-list-rep}
For $H_{\mathrm{rep}}$ above with surviving weight sum $M_{\mathrm{cut}} \in [(1 - \zeta)n, n]$, set $L = \Theta(n_{\mathrm{rep}}/\zeta^2)$ and $J_a = M_{\mathrm{cut}}/L$.
A deterministic algorithm running in $\poly(\ell_{\mathrm{in}}, n)\,2^{O(L/\sqrt{\log L})}$ time and polynomial space constructs a sum $K = \sum_{v=1}^N a_v$ of $1 \le N \le L$ Hermitian $k$-local terms on the $n_{\mathrm{rep}}$ spins with $\|a_v\| \le J_a$, $\sum_{v=1}^N \|a_v\| \le n$ and maximum support-overlap degree $d_c$ satisfying
\begin{align}
\|H_{\mathrm{rep}} - K\| &\le 2\zeta n, \qquad d_c J_a = O(1/\beta'),
\label{eq:pruned-list-degree}
\end{align}
where the constant in $O(1/\beta')$ depends on $k$ and $\varepsilon$ through $\kappa = 2^{r_0}$ and is independent of $n$ and $\beta'$.
\end{lemma}

\begin{proof}
Write $H_{\mathrm{rep}} = M_{\mathrm{cut}}\sum_j p'_j b_j$ with normalized weights $p'_j$ and $k$-local terms $\|b_j\| \le 1$ supported on $S_j \subseteq [n_{\mathrm{rep}}]$.
For the overlap indicator $\chi(i, j) = \mathbf{1}_{S_i \cap S_j \ne \varnothing}$, the per-spin cap $D_0$ implies $\sum_{i : S_i \cap S_j \ne \varnothing} p'_i \le k D_0/M_{\mathrm{cut}}$.
Applying \cref{lem:reference-tests}(b) to $M_{\mathrm{cut}}^{-1} H_{\mathrm{rep}}$ on $n_{\mathrm{rep}}$ spins at tolerance $2\zeta$ with $u_{\max} = k D_0/M_{\mathrm{cut}}$ and multiplying by $M_{\mathrm{cut}}$ produces $K$ with $\|H_{\mathrm{rep}} - K\| \le 2\zeta M_{\mathrm{cut}} \le 2\zeta n$ and $d_c \le \lceil 2 k D_0/J_a\rceil + \lceil\log(4/\zeta)\rceil$, so $d_c J_a \le 2 k D_0 + O(\zeta^2\log(1/\zeta)) = O(1/\beta')$ on $0 < \beta' < 8/\varepsilon$.
\end{proof}

Disjoint terms commute, so each term of $K$ fails to commute with at most $d_c$ others.
For any sparse local Hamiltonian with bounded noncommuting degree, \cref{lem:slice-remainders} converts a rounded symmetric Suzuki product directly into the exact Boltzmann operator of a nearby effective Hamiltonian.

\begin{lemma}[Effective Boltzmann operator of a sparse Hamiltonian]
\label{lem:effective-gibbs-product}
Let $K = \sum_{v=1}^N a_v$ be a sum of $1 \le N \le L$ Hermitian $k$-local terms on $n_{\mathrm{sp}}$ spins with $\|a_v\| \le J_a$ and $\sum_{v=1}^N \|a_v\| \le M_K$, in which each term fails to commute with at most $d_c$ other terms of $K$.
Given an integer $p \ge 1$ together with inverse temperature $\beta' > 0$ and tolerance $\zeta_0 \in (0, 1]$, suppose all rational inputs have bit length at most $r_0$.
In deterministic time and space $\poly(r_0, n_{\mathrm{sp}}, M_K, L, 3^p, \beta', \zeta_0^{-1})$, one constructs an integer
\begin{align}
1 \le r &\le 1 + 12\beta'\,3^{p - 1} d_c J_a\,\zeta_0^{-1/(2p)}
\label{eq:effective-slice-count}
\end{align}
with $r = 1$ when $d_c = 0$, together with a product $\widetilde{W}_p(t)$ of $N\mu_p$ rational $k$-local gates at $t = \beta'/(2r)$, each of bit length $\poly(r_0, M_K, 3^p, \beta', \zeta_0^{-1}, \log L)$, such that $T(t) = \widetilde{W}_p(t)^\dagger \widetilde{W}_p(t) \succ 0$ and $H_{\mathrm{eff}} = -(2t)^{-1}\ln T(t)$ satisfy
\begin{align}
\|H_{\mathrm{eff}} - K\| &\le \zeta_0 M_K, \qquad \frac{T(t)^r}{\Tr(T(t)^r)} = \rho_{\beta'}(H_{\mathrm{eff}}).
\label{eq:degree-explicit-effective-word}
\end{align}
\end{lemma}

\begin{proof}
If $M_K = 0$ or $J_a = 0$, every $a_v = 0$ and setting $r = 1$ with identity gates $\widetilde{W}_p(t) = I$ satisfies \cref{eq:degree-explicit-effective-word}, so assume $M_K > 0$ and $J_a > 0$.
Since $K$ has $N$ terms of norm sum at most $M_K$, the hypotheses and \cref{eq:effective-slice-count} continue to hold with $d_c < N$ and $J_a \le M_K$.
Set $r = 1$ when $d_c = 0$, so $W_p(t) = e^{-tK}$.
For $d_c \ge 1$, put $R = [8\Lambda_p d_c J_a]^{-1}$ from \cref{lem:slice-remainders} and choose the least integer $r \ge 1$ such that $t = \beta'/(2r) \le R$ satisfies $\frac{2(1 + \Lambda_p)}{2p + 1}(t/R)^{2p} \le \zeta_0/4$.
Since $\Lambda_p \le 3^{p - 1}$ and $\frac{8(1 + 3^{p - 1})}{2p + 1} < 9^p$, this $r$ obeys \cref{eq:effective-slice-count}.
For the order-$2p$ Suzuki product $W_p(t)$ of \cref{eq:sh-def}, \cref{eq:slice-suzuki-majorant} gives $\|A(t)^{\pm 1}\| \le e^{\zeta_0 M_K t/4}$ for $A(t) = W_p(t)^{-1} e^{-tK}$.
Because $W_p(t)$ and $e^{-tK}$ are Hermitian, $W_p(t)^\dagger W_p(t) = e^{-tK} A(t)^{-1}(A(t)^{-1})^\dagger e^{-tK}$ satisfies
\begin{align}
e^{-\zeta_0 M_K t/2} e^{-2tK} &\preceq W_p(t)^\dagger W_p(t) \preceq e^{\zeta_0 M_K t/2} e^{-2tK}.
\end{align}
Take the largest power of two $u_0 \le \zeta_0 M_K t/6$ not exceeding $1/4$, and set $\xi_0 = 2^{-\lceil\log(2 N\mu_p/u_0)\rceil - \lceil 3\Lambda_p M_K t\rceil}$.
Rounding each Suzuki stage weight~\cite{Brent76} and truncating the Taylor series of each $k$-local exponential within $\xi_0/2$ produces $\widetilde{W}_p(t) = (I + E)W_p(t)$ with $\|E\| \le N\mu_p\xi_0 e^{2\Lambda_p M_K t + N\mu_p\xi_0} \le u_0$.
Then $(1 - u_0)^2 \ge e^{-\zeta_0 M_K t/2}$ and $(1 + u_0)^2 \le e^{\zeta_0 M_K t/2}$ yield $e^{-\zeta_0 M_K t} e^{-2tK} \preceq T(t) \preceq e^{\zeta_0 M_K t} e^{-2tK}$, and \cref{lem:shared-matrix-ineq}(b) gives $\|H_{\mathrm{eff}} - K\| \le \zeta_0 M_K/2 < \zeta_0 M_K$ with $T(t)^r = e^{-\beta' H_{\mathrm{eff}}}$.
\end{proof}

\begin{proof}[Completion of the proof of \cref{thm:deterministic-equilibrium}]
Apply \cref{lem:effective-gibbs-product} to $K$ from \cref{lem:short-list-rep} on $n_{\mathrm{sp}} = n_{\mathrm{rep}}$ spins with $M_K = n$, $p = 1$ and $\zeta_0 = \zeta$.
Because $d_c J_a = O(1/\beta')$, this gives $r = O(1)$ steps uniformly across $0 < \beta' < 8/\varepsilon$ and prepares $\rho_{\mathrm{rep}} = T(t)^r/\Tr(T(t)^r) = \rho_{\beta'}(H_{\mathrm{eff}})$ with $\|H_{\mathrm{eff}} - K\| \le \zeta n$.
By \cref{cor:product-gram-contraction}, $\Tr(T(t)^r)$ contracts on $O(n)$ binary wires in $\poly(\ell_{\mathrm{in}}, n)\,2^{O(n/\sqrt{\log n})}$ time and polynomial space at fixed $k$ and $\varepsilon$, and approximating $-(\beta')^{-1}\ln\Tr(T(t)^r)$ within $\zeta n$~\cite{Brent76} gives $\widehat{F}_{\mathrm{eff}}$ within $\zeta n$ of $F_{\beta'}(H_{\mathrm{eff}})$.
From \cref{lem:band-decoupling,lem:replication-comparison,lem:short-list-rep,lem:effective-gibbs-product} we have $\|H_{\mathrm{eff}} - \mathcal{D}^\dagger(H')\| \le 4\zeta n$ and $F_{\beta'}(H_{\mathrm{eff}}) - 6\zeta n \le F_{\beta'}(H')$.
Since $\mathcal{D}(I) = 2^{n_{\mathrm{add}}} I$ with $n_{\mathrm{add}}\ln 2 \le \beta'\zeta n$, \cref{lem:decoder-certificate} applied to $\sigma = \mathcal{D}(\rho_{\mathrm{rep}})$ shows that $[\ell', U'] = [\widehat{F}_{\mathrm{eff}} - 8\zeta n, \widehat{F}_{\mathrm{eff}} + 8\zeta n]$ has width $16\zeta n = \varepsilon n$ and satisfies \crefrange{eq:deterministic-equilibrium-bracket}{eq:deterministic-equilibrium-norm} after rescaling by $M/n$.
For any product observable $O = \bigotimes_{v=1}^n O_v$, linking the $m_{\mathcal{B}}$ replicas of each heavy band $\mathcal{B}$ by a monotone $0$-to-$1$ selector chain and fanning its local transition bit across the spins of $\mathcal{B}$ through degree-$3$ equality tensors picks one active replica uniformly and evaluates $\Tr(\mathcal{D}^\dagger(O)\rho_{\mathrm{rep}})$ with $O(n_{\mathrm{rep}})$ extra binary wires and maximum degree $O(k)$.
Operators $O = R O_0 R'$ with $k$-local $O_0$ decompose into at most $4^k$ product operators, while the low-temperature branch uses \cref{lem:filter-contraction}(b).
\end{proof}

When the interactions commute or have small noncommuting weight $C$, sparsifying directly on the original $n$ spins avoids spin replication and removes the band-ratio constant $\kappa = 2^{r_0}$ of \cref{eq:replication-params}.

\begin{proposition}[Deterministic free energy without spin replication]
\label{prop:replica-free-variational}
Let $\varepsilon \in (0, 1]$ and $\beta > 0$, and let $O$ be an observable permitted in \cref{thm:deterministic-equilibrium}.
A deterministic algorithm computes $\sigma$ and $[\ell, U]$ obeying \crefrange{eq:deterministic-equilibrium-bracket}{eq:deterministic-equilibrium-norm} together with $\Tr(O\sigma)$ on the original $n$ spins in polynomial space and time $\poly(\ell_{\mathrm{in}}, \ell_O, n, \varepsilon^{-1})\,2^{O(S/\sqrt{\log S})}$ uniformly in $\beta$, where
\begin{enumerate}
\item[(a)] $S = O(n\varepsilon^{-2})$ when the terms of $H$ commute pairwise, and
\item[(b)] for maximum noncommuting weight $C$ from \cref{eq:noncommuting-weight},
\begin{align}
S &= O\bigl(n\varepsilon^{-2}(1 + C\min\{\beta M/n,\, \varepsilon^{-1}\})\,2^{c\sqrt{\log(1/\varepsilon)}}\bigr)
\end{align}
where the constant $c > 0$ depends only on $k$.
\end{enumerate}
\end{proposition}

\begin{proof}
Set $\zeta_0 = \varepsilon/16$, $H' = n\bar{H}$ and $\beta' = \beta M/n$, and assume $0 < \beta' < 8/\varepsilon$ since $\beta' \ge 8/\varepsilon$ uses \cref{thm:uniform-classical} at length $O(n\varepsilon^{-2})$.
In part~(a), \cref{lem:reference-tests}(a) gives $K = (n/L)\sum_{v=1}^L \bar{h}_{j_v}$ with $\|K - H'\| \le \zeta_0 n$ and $L = O(n\varepsilon^{-2})$, and \cref{lem:effective-gibbs-product} at $d_c = 0$ and $p = 1$ gives $r = 1$ and $S = O(n\varepsilon^{-2})$.
In part~(b), \cref{lem:reference-tests}(b) with $\chi(i, j) = \mathbf{1}_{[h_i, h_j] \ne 0}$ and $u_{\max} = C/n$ at dyadic tolerance below $\zeta_0$ gives $K$ of at most $L = O(n\varepsilon^{-2})$ terms with $\|K - H'\| \le \zeta_0 n$ and $d_c J_a \le 2C + O(\zeta_0^2\log(1/\zeta_0))$.
At $p = \lceil\sqrt{\log(1/\zeta_0)}\rceil$, \cref{lem:effective-gibbs-product} gives $r\mu_p = O((1 + \beta' C) 2^{c\sqrt{\log(1/\varepsilon)}})$ and $S = O(n + r L\mu_p)$.
In both parts, $\|H_{\mathrm{eff}} - H'\| \le 2\zeta_0 n$.
We contract $\Tr(T(t)^r)$ and $\Tr(O T(t)^r)$ via \cref{cor:product-gram-contraction}, round $-(\beta')^{-1}\ln\Tr(T(t)^r)$ within $\zeta_0 n$ to $\widehat{F}_{\mathrm{eff}}$~\cite{Brent76} and apply \cref{lem:shared-thermo}(b) to obtain $[\ell', U'] = [\widehat{F}_{\mathrm{eff}} - 4\zeta_0 n, \widehat{F}_{\mathrm{eff}} + 4\zeta_0 n]$ of width $8\zeta_0 n < \varepsilon n$.
\end{proof}

\section{Many-body spectrum and density of states}
\label{sec:spectral-proof}

For any real interval $J$, let $\mathbf{1}_J(H)$ project onto the eigenspaces of $H$ with eigenvalues in $J$, and let $N_H(J) = \Tr(\mathbf{1}_J(H))$ count its eigenvalues with multiplicity.
Given a closed bounded interval $\mathcal{I} = [E_-, E_+]$ and $r \ge 0$, write $\mathcal{I}^{+r} = [E_- - r, E_+ + r]$ and $\mathcal{I}_\Delta = \mathcal{I}^{+\Delta M}$ at window tolerance $\Delta$.

Resolving all $2^n$ ordered eigenvalues requires opposite accuracy regimes in the spectral tails and in the bulk.
An additive estimate of the normalized density of states misses exponentially small tail counts, while a purely multiplicative estimate of a bulk count near $2^{n - 1}$ leaves exponentially many ranks undetermined.
\Cref{thm:entropic-window} resolves both regimes deterministically by combining high-entropy variational states concentrated in widened windows $\mathcal{I}_\Delta$ in \cref{sec:entropic-window-proof} with local depolarizing estimates of cumulative level counts in \cref{sec:ordered-window-proof}.

\begin{theorem}[Many-body spectral resolution]
\label{thm:entropic-window}
Fix $\Delta \in (0, 1]$.
\begin{enumerate}
\item[(a)] In deterministic time $\poly(\ell_{\mathrm{in}}, n)\,2^{O(n/\sqrt{\log n})}$ and space $\poly(\ell_{\mathrm{in}}, n)$ at fixed $k$ and $\Delta$, an algorithm outputs $O(1/\Delta)$ energies with nonnegative integer multiplicities summing to $2^n$ whose ordered expansion $\widehat{E}_0 \le \widehat{E}_1 \le \dots \le \widehat{E}_{2^n - 1}$ satisfies
\begin{align}
\max_{0 \le j < 2^n} |\widehat{E}_j - E_j(H)| &\le \Delta M.
\label{eq:ordered-energy-resolution}
\end{align}
Running once at half tolerance $\Delta/2$ determines an integer $\widehat{N}_H(\mathcal{I})$ for every closed bounded interval $\mathcal{I} = [E_-, E_+]$ obeying
\begin{align}
N_H(\mathcal{I}) &\le \widehat{N}_H(\mathcal{I}) \le N_H(\mathcal{I}_\Delta).
\label{eq:entropic-window-count}
\end{align}
\item[(b)] Given a closed bounded interval $\mathcal{I}$ and $\varepsilon \in (0, 1/4]$, put $d_w = \log(1/\varepsilon)$.
When $N_H(\mathcal{I}_\Delta) = 0$, the algorithm outputs zero and no state.
When $N_H(\mathcal{I}) > 0$, it outputs a classical description of a density matrix $\rho$ on the $n$ spins satisfying
\begin{align}
\|\rho\| &\le \frac{1 + \varepsilon}{N_H(\mathcal{I})}, \qquad \Tr(\rho\,\mathbf{1}_{\mathcal{I}_\Delta}(H)) \ge 1 - \varepsilon,
\label{eq:window-flat-state}
\end{align}
so its min-entropy and every R\'enyi entropy are at least $\ln N_H(\mathcal{I}) - \ln(1 + \varepsilon)$, while for $N_H(\mathcal{I}) = 0 < N_H(\mathcal{I}_\Delta)$ any returned state still obeys $\Tr(\rho\,\mathbf{1}_{\mathcal{I}_\Delta}(H)) \ge 1 - \varepsilon$.
For any $k$-local or product observable $O$, including $\Pi_w$ for $w \in \{0, 1\}^r$ with $1 \le r \le n$, constructing $\rho$ and evaluating $\Tr(O\rho)$ take space $\poly(\ell_{\mathrm{in}}, \ell_O, n, d_w)$ and time
\begin{align}
\poly(\ell_{\mathrm{in}}, \ell_O, n, d_w)\,2^{O(n/\sqrt{\log n} + \min\{d_w, n\}\log(e\max\{d_w/n,\, n/d_w\}))}
\label{eq:window-flat-state-time}
\end{align}
at fixed $k$ and $\Delta$, whose exponential factor remains $2^{O(n/\sqrt{\log n})}$ through $d_w = O(n/(\sqrt{\log n}\log\log n))$ and $2^{o(n)}$ for all $d_w = o(n)$.
\end{enumerate}
\end{theorem}

\subsection{Energy-window states and rough window counts}
\label{sec:entropic-window-proof}

We first construct polynomial passband and step filters on $[-1, 1]$ by truncating the Chebyshev series of a piecewise-linear ramp at degree $O(1/r)$ and amplifying its plateau and stopband through an odd majority polynomial at degree $O(r^{-1}\log(1/\xi))$.

\begin{lemma}[Polynomial ramp and window filters]
\label{lem:window-filter}
Let $r \in (0, 1]$ and $\xi \in (0, 1/4]$ be rational parameters.
\begin{enumerate}
\item[(a)] Let $f : [-1, 1] \to [0, 1]$ be continuous and piecewise polynomial on at most five intervals of degree at most $2$ with rational coefficients and breakpoints.
If $F(\theta) = f(\cos\theta)$ satisfies $|F'| \le 1/r$ almost everywhere and $F'$ has total variation at most $8/r$ on $[0, \pi]$, a deterministic algorithm running in time and space polynomial in $1/r$ and the input bit length constructs a rational polynomial $p$ of degree $O(1/r)$ satisfying $|p(x) - f(x)| \le 1/32$ on $[-1, 1]$.
\item[(b)] For any nonempty closed interval $J_0 \subseteq [-1, 1]$ with rational endpoints, a deterministic algorithm running in time and space polynomial in $1/r + \log(1/\xi)$ and the input bit length constructs a rational polynomial $w(x) = \sum_{j=0}^d c_j x^j$ of degree $d = O(r^{-1}\log(1/\xi))$ satisfying $0 \le w \le 1$ on $[-1, 1]$, $w \ge 1 - \xi$ on $J_0$, $w \le \xi$ on $[-1, 1] \setminus J_0^{+r}$ and $\sum_{j=0}^d |c_j| \le 3^{3d}$.
The choice $J_0 = [-1, c]$ gives a step filter with $w \ge 1 - \xi$ on $[-1, c]$ and $w \le \xi$ on $[c + r, 1]$.
\end{enumerate}
\end{lemma}

\begin{proof}
By induction on $T_{j + 1}(x) = 2x T_j(x) - T_{j - 1}(x)$, the Chebyshev polynomials $T_j(\cos\theta) = \cos(j\theta)$ have monomial $\ell_1$-norm at most $3^j$.
In part~(a), $F'(\theta) = -f'(\cos\theta)\sin\theta$ vanishes at $0$ and $\pi$, and two integrations by parts bound the Chebyshev coefficients $c_0 = \pi^{-1}\int_0^\pi F(\theta)\,d\theta$ and $c_j = (2/\pi)\int_0^\pi F(\theta)\cos(j\theta)\,d\theta$ for $j \ge 1$ by $|c_j| \le 16/(\pi r j^2) < 6/(r j^2)$.
A cutoff $d_0 = \Theta(1/r)$ keeps $\sum_{j > d_0} |c_j| < 1/64$.
Midpoint quadrature across $\Theta(d_0^2)$ equal subintervals of $[0, \pi]$ with cosines rounded to $O(\log(d_0/r))$ bits~\cite{Brent76} approximates each $c_j$ for $0 \le j \le d_0$ within $1/[64(d_0 + 1)]$ and forms $p(x) = \sum_{j=0}^{d_0} \widehat{c}_j T_j(x)$ within $1/32$ of $f$ on $[-1, 1]$ with $|\widehat{c}_j| < 3$.

In part~(b), define $f(x)$ to equal $1 - \operatorname{dist}(x, J_0)/r$ on $J_0^{+r} \cap [-1, 1]$ and $0$ elsewhere on $[-1, 1]$, which has at most five linear pieces and obeys $|F'| \le 1/r$ with total variation at most $8/r$.
Part~(a) supplies $p$ within $1/32$ of $f$, and $q_0 = (32 p + 1)/34$ maps $[-1, 1]$ into $[0, 1]$ with $q_0 \ge 7/8$ on $J_0$ and $q_0 \le 1/8$ outside $J_0^{+r}$.
For $m = 2\lceil\log(1/\xi)\rceil + 1$ and $B_m(y) = \sum_{j=(m+1)/2}^m \binom{m}{j} y^j(1 - y)^{m - j}$, \cref{eq:majority-tail} gives $B_m(y) < \xi$ on $[0, 1/8]$ and $B_m(y) > 1 - \xi$ on $[7/8, 1]$, so $w = B_m \circ q_0$ has degree $d = d_0 m$ and monomial $\ell_1$-norm at most $3^{3d}$.
\end{proof}

Preparing a state inside a sparse window $J \subseteq [-1, 1]$ by free-energy minimization faces a barrier when the entropy deficit $d = -\ln\mathrm{tr}_n(\mathbf{1}_J(\bar{H}))$ grows linearly with $n$, leaving no room for an $O(\varepsilon n)$ variational free-energy error.
Weak single-spin depolarization perturbs a $k$-local Hamiltonian by $O(k(1 - \theta))$ and leaves at least half of $J$'s weight inside $J_1 = J^{+r} \cap [-1, 1]$, while hypercontractivity forces $J_1$ to have strictly smaller entropy deficit $(1 - \kappa)d + \ln 4$.
That entropy gain absorbs the variational error of \cref{thm:deterministic-equilibrium}.

\begin{lemma}[Level-count growth under window widening]
\label{lem:window-entropy-gain}
For any nonempty closed interval $J \subseteq [-1, 1]$ and $r \in (0, 1]$, set $J_1 = J^{+r} \cap [-1, 1]$ with spectral projectors $P = \mathbf{1}_J(\bar{H})$ and $P_1 = \mathbf{1}_{J_1}(\bar{H})$.
Put $\theta = 1 - r/(4k) \in [3/4, 1)$ and $\kappa = (1 - \theta^2)/(1 + \theta^2)$, and let $\mathcal{E}_{\mathrm{dep}}$ apply independent single-spin depolarization keeping each spin unchanged with probability $\theta$ and applying a uniform Pauli operator otherwise.
Then
\begin{align}
\frac{1}{2}\mathrm{tr}_n(P) &\le \mathrm{tr}_n(P_1 \mathcal{E}_{\mathrm{dep}}(P)) \le \mathrm{tr}_n(P_1)^{1/2} \mathrm{tr}_n(P)^{1/(1 + \theta^2)}.
\label{eq:window-local-disturbance}
\end{align}
Whenever $\mathrm{tr}_n(P) > 0$, the entropy deficits $d = -\ln\mathrm{tr}_n(P)$ and $d_1 = -\ln\mathrm{tr}_n(P_1)$ satisfy
\begin{align}
d_1 &\le (1 - \kappa)d + \ln 4.
\label{eq:window-scarcity-gain}
\end{align}
\end{lemma}

\begin{proof}
Represent $\mathcal{E}_{\mathrm{dep}}(A) = \bbE[U A U^\dagger]$ over a product $U$ of independent single-spin Pauli draws.
Each spin receives a nonidentity Pauli operator with probability $3(1 - \theta)/4$, so each $k$-local term fails to commute with $U$ with probability at most $3k(1 - \theta)/4$ and $\bbE\|[\bar{H}, U]\| \le 3k(1 - \theta)/2 = 3r/8 < r/2$.
For any unit eigenstate $|\psi\rangle$ of $\bar{H}$ with eigenvalue $E \in J$, all levels outside $J_1$ lie at distance at least $r$ from $E$, and $\|(I - P_1)U|\psi\rangle\|_2 \le 1$ gives
\begin{align}
\|(I - P_1)U|\psi\rangle\|_2^2 &\le \|(I - P_1)U|\psi\rangle\|_2 \le \frac{\|(\bar{H} - E I)U|\psi\rangle\|_2}{r} = \frac{\|[\bar{H}, U]|\psi\rangle\|_2}{r} \le \frac{\|[\bar{H}, U]\|}{r}.
\end{align}
Taking expectations bounds $\langle\psi|\mathcal{E}_{\mathrm{dep}}(I - P_1)|\psi\rangle \le 1/2$, and summing over an eigenbasis of $P$ proves the left half of \cref{eq:window-local-disturbance}.
Depolarizing hypercontractivity~\cite[Theorem~8.4]{MontanaroOsborne10}, \cite[Corollary~2]{King14} bounds $\mathrm{tr}_n(\mathcal{E}_{\mathrm{dep}}(P)^2)^{1/2} \le \mathrm{tr}_n(P^{1 + \theta^2})^{1/(1 + \theta^2)} = \mathrm{tr}_n(P)^{1/(1 + \theta^2)}$, so Cauchy--Schwarz with $P_1^2 = P_1$ proves the right half, and taking negative logarithms yields \cref{eq:window-scarcity-gain} because $2\theta^2/(1 + \theta^2) = 1 - \kappa$.
\end{proof}

\begin{proposition}[Window states and multiplicative rough counts]
\label{prop:window-state-count}
Fix $\Delta \in (0, 1]$, a closed bounded interval $\mathcal{I}$ and $\varepsilon \in (0, 1/4]$, with $d_w = \log(1/\varepsilon)$.
Within the time and space bounds of \cref{eq:window-flat-state-time} at fixed $k$ and $\Delta$, a deterministic algorithm outputs a nonnegative rational estimate $\widetilde{N}_H(\mathcal{I})$ satisfying
\begin{align}
N_H(\mathcal{I}) &\le \widetilde{N}_H(\mathcal{I}) \le (1 + \varepsilon) N_H(\mathcal{I}_\Delta),
\label{eq:rough-window-count}
\end{align}
and, whenever $\widetilde{N}_H(\mathcal{I}) > 0$, a classical description of a state $\rho$ satisfying \cref{eq:window-flat-state}, which proves \cref{thm:entropic-window}(b).
\end{proposition}

\begin{proof}
Set $J = (\mathcal{I}/M) \cap [-1, 1]$, and return $\widetilde{N}_H(\mathcal{I}) = 0$ with no state if $J = \varnothing$.
Otherwise put $r = \Delta/9$ and $J_i = J^{+ir} \cap [-1, 1]$ for $i \in \{1, 2, 3\}$, so $M J_3 \subseteq \mathcal{I}_\Delta$.
Take $\kappa$ from \cref{lem:window-entropy-gain} at gap $r$, and set $\varepsilon_0 = \varepsilon/4$, $v = \kappa^2/128$, $d_* = \lceil 8/\kappa\rceil$, $a = 4^{-d_*}$ and $\zeta_w = \varepsilon_0 a/4$.

By \cref{lem:window-filter}(b), construct $p_{\mathrm{pen}}(x)$ on passband $J_1$ with gap $r$ and tolerance $v$ of degree $d_{\mathrm{pen}} = O(\Delta^{-1}\log(k/\Delta))$, and construct $w(x)$ on passband $J_2$ with gap $r$ and tolerance $\zeta_w$ of degree $d_0 = O(\Delta^{-1}(k/\Delta + d_w))$.
Define $H_{\mathrm{pen}} = I - p_{\mathrm{pen}}(\bar{H})$ and $W_{\mathrm{win}} = w(\bar{H})$, both lying between $0$ and $I$.
Then $H_{\mathrm{pen}} \preceq v I$ on $J_1$ and $H_{\mathrm{pen}} \succeq (1 - v)I$ outside $J_2$, while $W_{\mathrm{win}} \succeq (1 - \zeta_w)I$ on $J_2$ and $W_{\mathrm{win}} \preceq \zeta_w I$ outside $J_3$.
In the Pauli basis, \cref{prop:pauli-recursion} writes $H_{\mathrm{pen}}$ as a Hamiltonian of locality $k d_{\mathrm{pen}}$ and rational norm bound $B_{\mathrm{pen}} = 1 + 2^{k d_{\mathrm{pen}}} 3^{3 d_{\mathrm{pen}}}$.
At fixed $k$ and $\Delta$, both the locality $k d_{\mathrm{pen}}$ and the fractional accuracy $v/(3 B_{\mathrm{pen}})$ are positive constants independent of $n$ and $\varepsilon$.

Form a candidate list consisting of $\sigma_0 = I/2^n$ together with, whenever $H_{\mathrm{pen}}$ is nonscalar, the variational states $\sigma_s$ and upper bounds $U_s$ returned by \cref{thm:deterministic-equilibrium} on $H_{\mathrm{pen}}$ at inverse temperatures $\lambda_s = 8s/\kappa$ and fractional accuracy $v/(3 B_{\mathrm{pen}})$ for every power of two $s$ from $1$ up to the least power of two at least $n$.
Because $E_0(H_{\mathrm{pen}}) \ge 0$, each $\sigma_s$ satisfies $\|\sigma_s\| \le e^{\lambda_s U_s}$ by \cref{eq:deterministic-equilibrium-norm} and
\begin{align}
n\ln 2 - S(\sigma_s) + \lambda_s \Tr(H_{\mathrm{pen}}\sigma_s) &\le n\ln 2 + \lambda_s U_s \le n\ln 2 + \lambda_s(F_{\lambda_s}(H_{\mathrm{pen}}) + v).
\label{eq:window-variational-deficit}
\end{align}
Each candidate $\sigma$ has a fixed polynomial-bit common denominator independent of the Pauli pair, so streaming pairs of Pauli strings of weight at most $k d_0$ via \cref{prop:pauli-recursion} evaluates $t = \Tr(W_{\mathrm{win}}^2\sigma)$ in polynomial space, and we accept $\sigma$ if $t \ge a$.
Compute $B_0 = 1/(2^n t_0)$ when $\sigma_0$ is accepted and rational $B_s \in [e^{\lambda_s U_s}/t_s, 2 e^{\lambda_s U_s}/t_s]$~\cite{Brent76} for each accepted $\sigma_s$.
If no candidate is accepted, output $\widetilde{N}_H(\mathcal{I}) = 0$ and no state.
Otherwise pick an accepted candidate minimizing $B_s$, output $\rho = W_{\mathrm{win}}\sigma_s W_{\mathrm{win}}/t_s$ and set $\widetilde{N}_H(\mathcal{I}) = (1 + \varepsilon_0)/B_s$.

Every accepted state satisfies $\|\rho\| \le \|\sigma_s\|/t_s \le B_s$ and $\Tr(\rho\,\mathbf{1}_{\mathcal{I}_\Delta}(H)) \ge 1 - \zeta_w^2/t_s > 1 - \varepsilon_0$, which implies $(1 - \varepsilon_0) \le \Tr(\rho\,\mathbf{1}_{\mathcal{I}_\Delta}(H)) \le B_s N_H(\mathcal{I}_\Delta)$ and hence $\widetilde{N}_H(\mathcal{I}) \le \frac{1 + \varepsilon_0}{1 - \varepsilon_0} N_H(\mathcal{I}_\Delta) \le (1 + \varepsilon) N_H(\mathcal{I}_\Delta)$.
If $N_H(\mathcal{I}_\Delta) = 0$, every candidate has $t \le \zeta_w^2 < a$ and is rejected, giving $\widetilde{N}_H(\mathcal{I}) = 0$.
Conversely, suppose $N_H(\mathcal{I}) > 0$ with $d = -\ln(2^{-n} N_H(\mathcal{I})) \le n\ln 2$.
If $H_{\mathrm{pen}}$ is scalar, evaluating it on an eigenstate in $J \subseteq J_1$ bounds its scalar value by $v < 1 - v$, so $\bar{H}$ has no eigenvalues outside $J_2$ and $t_0 \ge (1 - \zeta_w)^2 > a$ with $N_H(\mathcal{I}) B_0 \le 2^n B_0 \le (1 - \zeta_w)^{-2} < 1 + \varepsilon_0$.
Likewise, if $d < d_*$, then $t_0 \ge (1 - \zeta_w)^2 e^{-d} > a$, so $\sigma_0$ is accepted with $N_H(\mathcal{I}) B_0 = e^{-d}/t_0 \le (1 - \zeta_w)^{-2} < 1 + \varepsilon_0$.
If $H_{\mathrm{pen}}$ is nonscalar and $d \ge d_*$, some tested power of two $s \in [d, 2d)$ obeys $8d/\kappa \le \lambda_s < 16d/\kappa$.
Evaluating $F_{\lambda_s}(H_{\mathrm{pen}})$ against $P_1/\Tr(P_1)$ with $2\lambda_s v < \kappa d/4$ and $\ln 4 < \kappa d/4$ combines \cref{eq:window-variational-deficit,eq:window-scarcity-gain} into
\begin{align}
n\ln 2 + \lambda_s U_s &\le d_1 + 2\lambda_s v \le (1 - \kappa)d + \ln 4 + 2\lambda_s v \le (1 - \kappa/2)d.
\end{align}
Since $S(\sigma_s) \le n\ln 2$, \cref{eq:window-variational-deficit} implies $\lambda_s\Tr(H_{\mathrm{pen}}\sigma_s) < d$, so $\sigma_s$ puts weight at most $d/[\lambda_s(1 - v)] \le \kappa/4$ outside $J_2$ and is accepted with $t_s \ge (1 - \zeta_w)^2(1 - \kappa/4) > 1/2 > a$ and $N_H(\mathcal{I}) B_s \le (2/t_s)\exp(n\ln 2 + \lambda_s U_s - d) < 4 e^{-4} < 1$.
In both cases the minimum $B_s$ satisfies $B_s \le (1 + \varepsilon_0)/N_H(\mathcal{I})$, proving \cref{eq:window-flat-state,eq:rough-window-count}.
The $O(\log n)$ calls to \cref{thm:deterministic-equilibrium} are independent of $\varepsilon$ and take $\poly(\ell_{\mathrm{in}}, n)\,2^{O(n/\sqrt{\log n})}$ time at fixed $k$ and $\Delta$, while streaming Pauli pairs of $W_{\mathrm{win}}$ of degree $d_0 = O(d_w)$ via \cref{prop:pauli-recursion} evaluates $t_s$ and $\Tr(O\rho)$ within \cref{eq:window-flat-state-time}.
\end{proof}

\subsection{Smoothed cumulative level counts}
\label{sec:ordered-window-proof}

For $c \in [-1, 1]$, write $p(c) = 2^{-n}N_H((-\infty, Mc])$ for the cumulative density of states of $\bar{H}$.
Approximating a step function directly by a degree-$d$ polynomial leaves a transition band of width $\Omega(1/d)$ around an interior jump, while uniform polynomial accuracy outside that band still shifts the unnormalized trace by a fraction of $2^n$ and fails to certify sparse tail cells or empty gaps.
To make the cumulative counting error proportional instead to the actual level density near the threshold $c$, we smooth the step on scale $g$ and depolarize all weakly coupled spins sequentially.
Depolarizing those weakly coupled spins keeps the total spectral weight in the transition band proportional to the level density near $c$, reducing $p(c)$ to the eigenvalue count of a constant-size matrix on the strongly coupled spins.

\begin{lemma}[Smoothed cumulative density of states]
\label{lem:smoothed-cdf}
Fix $c \in [-1, 1]$ and $g \in (0, 1]$ of polynomial input bit length, and set $\mu_c = \mathrm{tr}_n(\mathbf{1}_{[c - g, c + g]}(\bar{H}))$.
At fixed $k$ and $g$, a deterministic algorithm running in $\poly(\ell_{\mathrm{in}}, n)$ time and space computes $\widehat{p}(c)$ satisfying
\begin{align}
|\widehat{p}(c) - p(c)| &\le \left(3 + \frac{16k}{g}\right)\mu_c.
\label{eq:ordered-reference}
\end{align}
\end{lemma}

\begin{proof}
Let $\phi(y)$ equal $1 - |y|$ on $[-1, 1]$ and $0$ outside $[-1, 1]$, and define $f(x) = \int_{(x - c)/g}^{\infty} \phi(y)\,dy$ and $S = f(\bar{H})$, so $0 \preceq S \preceq I$ and $S(I - S) \preceq \tfrac{1}{4}\mathbf{1}_{[c - g, c + g]}(\bar{H})$.

\smallskip\noindent\textit{Isolating strongly coupled spins.}
Each spin $v$ has incident weight $w_v = \sum_{j : v \in V_j} p_j$ with $\sum_{v=1}^n w_v \le k$, so any single-spin unitary $U$ on $v$ satisfies $\|\bar{H} - U\bar{H} U^\dagger\| \le 2 w_v$.
Because $\widehat{\phi}(t) = \int_{\mathbb{R}} \phi(y) e^{-ity}\,dy = (\sin(t/2)/(t/2))^2 \ge 0$ has integral $2\pi$, Fourier inversion for $f'(x) = -g^{-1}\phi((x - c)/g)$ and Duhamel's formula give
\begin{align}
\|S - U S U^\dagger\| &\le \frac{\|\bar{H} - U\bar{H} U^\dagger\|}{2\pi g}\int_{\mathbb{R}}|\widehat{\phi}(t)|\,dt \le \frac{2 w_v}{g}.
\end{align}
Put $m_A = \lceil 16 k^2/g^2\rceil$, taking $A = [n]$ if $n \le m_A$ and letting $A \subset [n]$ collect $m_A$ spins of largest weight $w_v$ otherwise.
When $A \ne [n]$ and $t = \max_{v \notin A} w_v$, the sum $\sum_{v \notin A} w_v \le k - m_A t$ implies
\begin{align}
\sum_{v \notin A} w_v^2 &\le t(k - m_A t) \le \frac{k^2}{4 m_A} \le \frac{g^2}{64}.
\end{align}

\smallskip\noindent\textit{Depolarizing weakly coupled spins.}
Average over the spins $v \notin A$ sequentially.
At spin $v$, let $\mathcal{E}_v$ be uniform Pauli averaging on $v$ and put $\mathcal{E}_{v, u}(T) = (1 - u)T + u\mathcal{E}_v(T)$ for $u \in [0, 1]$.
Let $\Phi_u$ compose $\mathcal{E}_{v, u}$ with all completed spin averages, with $W = \Phi_u(S)$, $W_0 = \Phi_0(S)$ and $W' = dW/du$.
Completed averages commute with unitaries on $v$ and contract operator norm, so any two spin-$v$ unitary conjugates of $W_0$ differ by at most $2 w_v/g$ and $\mathcal{E}_{v, u}(W_0^2) - (\mathcal{E}_{v, u} W_0)^2 \preceq (2 w_v/g)^2 I$.
Telescoping $W - W^2 - \Phi_u(S(I - S)) = \Phi_u(S^2) - \Phi_u(S)^2$ across prior spins and up to $u$ yields
\begin{align}
W - W^2 - \Phi_u(S(I - S)) &\preceq \frac{4}{g^2}\sum_{v \notin A} w_v^2 I \preceq \frac{1}{16} I.
\end{align}
On the spectral subspace $P_{\mathrm{mid}} = \mathbf{1}_{[1/4, 3/4]}(W)$, we have $W - W^2 \succeq \tfrac{3}{16}I$, so compressing by $P_{\mathrm{mid}}$ bounds $\tfrac{1}{8}\mathrm{tr}_n(P_{\mathrm{mid}}) \le \mathrm{tr}_n(S(I - S)) \le \tfrac{1}{4}\mu_c$ and keeps $\mathrm{tr}_n(P_{\mathrm{mid}}) \le 2\mu_c$ throughout the path.

Pick a smooth nondecreasing function $h : [0, 1] \to [0, 1]$ equal to $0$ on $[0, 1/4]$ and $1$ on $[3/4, 1]$ with $0 \le h' \le 4$.
Since $0 \preceq h'(W) \preceq 4 P_{\mathrm{mid}}$ and $\|W'\| \le 2 w_v/g$, we have $|(d/du)\mathrm{tr}_n(h(W))| = |\mathrm{tr}_n(h'(W) W')| \le 16\mu_c w_v/g$.
At the end of the path, $W = W_A \otimes I_{A^c}$ acts nontrivially only on $A$, and integrating across all $v \notin A$ bounds $|2^{-|A|}\Tr_A(h(W_A)) - \mathrm{tr}_n(h(S))| \le (16k/g)\mu_c$.

\smallskip\noindent\textit{Polynomial approximation and matrix inertia.}
For $F(\theta) = f(\cos\theta)$, we have $|F'| \le 1/g$ and total variation at most $(2 + \pi)/g < 8/g$ on $[0, \pi]$.
\Cref{lem:window-filter}(a) constructs a polynomial $p_0$ of degree $d_f = O(1/g)$ within $1/32$ of $f$ on $[-1, 1]$.
Evaluating the $4^{|A|}$ Pauli coefficients of $p_0(\bar{H})$ supported within $A$ via \cref{prop:pauli-recursion} in space $\poly(\ell_{\mathrm{in}}, n, g^{-1}, 2^{|A|})$ and time $\poly(\ell_{\mathrm{in}}, n, g^{-1})\,2^{O(|A| + d_f\log(e n/d_f))}$ forms the $2^{|A|} \times 2^{|A|}$ matrix $\widetilde{W}_A$ obeying $\|\widetilde{W}_A - W_A\| \le 1/32 < 1/16$.
Exact Hermitian Gaussian elimination on $\widetilde{W}_A - I/2$ counts the fraction $\widehat{p}(c)$ of eigenvalues of $\widetilde{W}_A$ at least $1/2$.
By \cref{lem:shared-matrix-ineq}(a), eigenvalues of $\widetilde{W}_A$ and $W_A$ differ by less than $1/16$, giving $|\widehat{p}(c) - 2^{-|A|}\Tr_A(h(W_A))| \le 2\mu_c$, and $|\mathrm{tr}_n(h(S)) - p(c)| \le \mu_c$ establishes \cref{eq:ordered-reference}.
\end{proof}

\begin{proof}[Proof of \cref{thm:entropic-window}(a)]
On any energy cell $[t_-, t_+] \subseteq [-1, 1]$ of width $0 < t_+ - t_- \le 1$, place two disjoint probe subintervals $J(c_i) = [c_i - g, c_i + g]$ at centers $c_i = t_- + i(t_+ - t_-)/3$ for $i \in \{1, 2\}$ with half-width $g = (t_+ - t_-)/12$.
Running \cref{prop:window-state-count} on $M J(c_1)$ and $M J(c_2)$ at relative tolerance $\varepsilon = 1/4$ and window tolerance $g$ and dividing $\widetilde{N}_H(M J(c_i))$ by $2^n$ produces rational numbers $u_1, u_2$ satisfying
\begin{align}
\mu_{c_i} &\le u_i \le 2\mathrm{tr}_n(\mathbf{1}_{J(c_i)^{+g}}(\bar{H})).
\label{eq:two-probe-interface}
\end{align}
Set $c_{\mathrm{sm}} = 3 + 16k/g$.
Let $v = u_i$ be the smaller of $u_1$ and $u_2$ with $j = 3 - i$.
If $v = 0$, then $\mu_{c_i} = 0$ and \cref{lem:smoothed-cdf} gives $q_{\mathrm{cell}} = \widehat{p}(c_i) = p(c_i) \in [p(t_-), p(t_+)]$.
Otherwise take $\kappa$ from \cref{lem:window-entropy-gain} at width $g$ and choose $v_0 = 2^{-m_0}$ for the least integer $m_0 \ge 1$ with $2^{m_0\kappa} \ge 16 c_{\mathrm{sm}}$, so $\tfrac{1}{4}(v_0/2)^{1 - \kappa} \ge 2 c_{\mathrm{sm}} v_0$ and $\log(1/v_0) = O((k/g)\log(k/g))$.

When $0 < v \le v_0$, the other probe $J(c_j)^{+g}$ has normalized level count at least $v/2$, so \cref{lem:window-entropy-gain} forces $\mathrm{tr}_n(\mathbf{1}_{J(c_j)^{+2g}}(\bar{H})) \ge \tfrac{1}{4}(v/2)^{1 - \kappa} \ge 2 c_{\mathrm{sm}} v$.
For $i = 1$, $J(c_2)^{+2g} \subset (c_1, t_+]$ implies $p(t_+) - p(c_1) \ge 2 c_{\mathrm{sm}} v$ and places $q_{\mathrm{cell}} = \widehat{p}(c_1) + c_{\mathrm{sm}} v$ inside $[p(t_-), p(t_+)]$.
Symmetrically, $i = 2$ places $q_{\mathrm{cell}} = \widehat{p}(c_2) - c_{\mathrm{sm}} v$ inside $[p(t_-), p(t_+)]$.
When $v > v_0$, the subinterval $J(c_2)^{+g} \subset [c_1 + g, t_+]$ has normalized trace at least $v_0/2$.
In that case we build a step polynomial $s_{\mathrm{step}}(x)$ via \cref{lem:window-filter}(b) on $[-1, t_-]$ with gap $5g$ and tolerance $\xi = v_0/8$ of degree $d_{\mathrm{step}} = O(k g^{-2}\log(k/g))$, and evaluate $q_{\mathrm{cell}} = \mathrm{tr}_n(s_{\mathrm{step}}(\bar{H})) + \xi$ via \cref{prop:pauli-recursion} to obtain $q_{\mathrm{cell}} \in [p(t_-), p(t_+)]$ in $\poly(\ell_{\mathrm{in}}, n, d_{\mathrm{step}})\,2^{O(d_{\mathrm{step}}\log(e n/d_{\mathrm{step}}))}$ time.

Partition $[-1, 1]$ into $n_t = \lceil 6/\Delta\rceil$ equal cells $[t_i, t_{i+1}]$ at $t_i = -1 + 2i/n_t$, compute $q_i \in [p(t_i), p(t_{i+1})]$ on each cell $0 \le i < n_t$ and set $b_i = \lfloor 2^n q_i\rfloor$ with $b_{-1} = 0$ and $b_{n_t} = 2^n$.
Because $2^n p(t_i)$ is an integer, $N_H((-\infty, M t_i]) \le b_i \le N_H((-\infty, M t_{i+1}])$ is nondecreasing, and assigning multiplicity $b_i - b_{i-1}$ to energy $M t_i$ bounds $|\widehat{E}_j - E_j(H)| \le 2M/n_t \le \Delta M/3$, which proves \cref{eq:ordered-energy-resolution} in $\poly(\ell_{\mathrm{in}}, n)\,2^{O(n/\sqrt{\log n})}$ time and $\poly(\ell_{\mathrm{in}}, n)$ space at fixed $k$ and $\Delta$.
One run at $n_t = \lceil 12/\Delta\rceil$ bounds every level error by $\Delta M/6$, so counting $\widehat{E}_j \in \mathcal{I}^{+\Delta M/6}$ gives \cref{eq:entropic-window-count} for every closed bounded interval $\mathcal{I}$.
\end{proof}

\subsection{Subconstant window width and relative counting}
\label{sec:relative-window-proof}

In \cref{thm:entropic-window}, the passband penalty $H_{\mathrm{pen}}$ has locality $O(k\Delta^{-1}\log(k/\Delta))$, which restricts deterministic variational counting on general graphs to fixed $\Delta$.
We overcome this locality growth as $\Delta \to 0$ in two ways.
First, when the terms of $H$ commute pairwise, deterministic sparsification combined with an exact eigenvalue-bin generating polynomial resolves all $2^n$ levels in subexponential time through $\Delta^{-1} = o((\log n)^{1/4})$.
Second, on arbitrary noncommuting graphs, tiling the energy axis with translates of a lifted Fej\'er kernel and averaging short Poisson stages conditionally over frequency gives multiplicative single-window counts and all-rank ordered levels throughout the same $\Delta^{-1} = o((\log n)^{1/4})$ regime.

\begin{proposition}[Deterministic spectral counting for commuting Hamiltonians]
\label{prop:commuting-histogram}
Suppose the terms of $H$ commute pairwise, and let $\Delta \in (0, 1]$ and $\varepsilon \in (0, 1/4]$.
For any $k$-local or product observable $O$, including $\Pi_w$ for $w \in \{0, 1\}^r$ with $1 \le r \le n$, a deterministic algorithm computes the ordered energies, simultaneous window counts and energy-window state of \cref{thm:entropic-window} in polynomial space and time
\begin{align}
\poly(\ell_{\mathrm{in}}, \ell_O, n, \Delta^{-1}, \log(1/\varepsilon))\,2^{O((n/\Delta^2)/\sqrt{\log(n/\Delta^2)})},
\label{eq:commuting-histogram-time}
\end{align}
which is $2^{o(n)}$ on polynomial-size inputs whenever $\Delta^{-1} = o((\log n)^{1/4})$ and $\log(1/\varepsilon) = 2^{o(n)}$.
\end{proposition}

\begin{proof}
Set $\omega = \Delta/3$.
At tolerance $\omega/4$, \cref{lem:reference-tests}(a) selects $L = \Theta(n/\Delta^2)$ normalized terms $\bar{h}_{j_v}$ whose average lies within $\omega/4$ of $\bar{H}$.
Round each local eigenvalue to the nearest tick $a/D_0$ with $D_0 = \lceil 4/\omega\rceil$ and $|a| \le D_0$, rounding half-integers upward.
Letting $\Pi_{v, a}$ project onto bin $a$ of term $v$, the discretized sum $\Gamma = (L D_0)^{-1}\sum_{v, a} a\Pi_{v, a}$ commutes with $\bar{H}$ and obeys $\|\Gamma - \bar{H}\| \le \omega/2$, so $S = \mathbf{1}_{J^{+\omega/2}}(\Gamma)$ satisfies $\mathbf{1}_J(\bar{H}) \preceq S \preceq \mathbf{1}_{J^{+\omega}}(\bar{H})$ for $J = (\mathcal{I}/M) \cap [-1, 1]$.

In the generating polynomial $C(z) = \prod_{v=1}^L \sum_a z^{a + D_0}\Pi_{v, a}$, the coefficient $[z^b] C(z)$ projects onto eigenvalue $(b - L D_0)/(L D_0)$ of $\Gamma$.
Take the largest power of two $\zeta_0 \le \varepsilon 2^{-n - 6}$.
On the square-free part of each degree-$2^k$ local characteristic polynomial, Sturm root isolation assigns every distinct eigenvalue of $\bar{h}_{j_v}$ to its exact bin.
Summing the Lagrange interpolation polynomials of the eigenvalues in bin $a$ expresses $\Pi_{v, a}$ as a polynomial in $\bar{h}_{j_v}$, which we evaluate within dyadic operator error $\zeta_0/[4 L 2^k(2 L D_0 + 1)]$ in polynomial time so that the rounded bin operators continue to commute pairwise.
Because the ideal factors are unitary on $|z| = 1$, telescoping and Cauchy's estimate show that summing the at most $2 L D_0 + 1$ in-window coefficients of the rounded product $\widetilde{C}(z)$ produces an operator $\widetilde{S}$ within $\zeta_0$ of $S$.

By \cref{cor:product-gram-contraction}, $\Tr(\widetilde{C}(z))$ contracts across $O(n + L)$ wires, and rounding $\Real\Tr([z^b]\widetilde{C}(z))$ to the nearest integer recovers every exact bin multiplicity of $\Gamma$ since $2^n\zeta_0 < 1/2$.
Grouping these bin multiplicities into $\lceil 2/\omega\rceil + 1 = O(1/\Delta)$ grid ticks of spacing $\omega M$ adds at most $\omega M/2$ to $\|\Gamma - \bar{H}\|M \le \omega M/2$, giving $O(1/\Delta)$ ordered levels within $\omega M < \Delta M$ and simultaneous window counts at half tolerance.
For a window $\mathcal{I}$, output zero when $\operatorname{rank} S = 0$.
When $\operatorname{rank} S > 0$, set $t = \|\widetilde{S}\|_F^2 \ge (\operatorname{rank} S)(1 - \zeta_0)^2$ and output $\rho = \widetilde{S}\widetilde{S}^\dagger/t$, which satisfies $\|\rho\| \le (1 + \zeta_0)^2/t \le (1 + \varepsilon)/N_H(\mathcal{I})$ and $\Tr(\rho\,\mathbf{1}_{\mathcal{I}_\Delta}(H)) \ge 1 - 2^n\zeta_0^2/t \ge 1 - \varepsilon$, with $t$ and $\Tr(O\rho)$ evaluated via a second formal variable within \cref{eq:commuting-histogram-time}.
\end{proof}

\begin{proposition}[Multiplicative-error energy-window counting]
\label{cor:relative-window}
Fix a closed bounded interval $\mathcal{I} = [E_-, E_+]$ with tolerances $\Delta, \varepsilon \in (0, 1/4]$ and failure probability $\delta \in (0, 1/2)$, and set $d_w = \log(1/\varepsilon)$ and $S = (n + d_w + \log(1/\Delta))/\Delta$.
\begin{enumerate}
\item[(a)] Without any prior lower bound on $N_H(\mathcal{I})$, a randomized algorithm outputs $\widehat{N}_H^{\mathrm{rel}}(\mathcal{I})$ satisfying
\begin{align}
(1 - \varepsilon) N_H(\mathcal{I}) &\le \widehat{N}_H^{\mathrm{rel}}(\mathcal{I}) \le (1 + \varepsilon) N_H(\mathcal{I}_\Delta)
\label{eq:thm-relative-count}
\end{align}
with probability at least $1 - \delta$, in space $\poly(\ell_{\mathrm{in}}, n, \Delta^{-1}, d_w, \log(1/\delta))$ and time
\begin{align}
\poly(\ell_{\mathrm{in}}, n, \Delta^{-1}, d_w, \log(1/\delta))\,2^{O(S/(\log S)^{1/4} + d_w)}.
\label{eq:thm-periodic-count-time}
\end{align}
If $\varepsilon < 2^{-n - 2}$, running count estimation at tolerance $2^{-n - 2}$ and rounding to the nearest integer places the count in $[N_H(\mathcal{I}), N_H(\mathcal{I}_\Delta)]$ while capping $d_w$ at $n + 2$ in \cref{eq:thm-periodic-count-time}.
\item[(b)] When $N_H(\mathcal{I}) \ge 1$, the algorithm also outputs a compact description of a density matrix $\widetilde{\rho}_{\mathcal{I}}$ on the same success event satisfying
\begin{align}
\frac{1}{2}\left\|\widetilde{\rho}_{\mathcal{I}} - \frac{\mathbf{1}_{\mathcal{I}}(H)}{N_H(\mathcal{I})}\right\|_1 &= O\left(\varepsilon + \frac{N_H(\mathcal{I}_\Delta) - N_H(\mathcal{I})}{N_H(\mathcal{I})}\right),
\end{align}
whose expectations $\Tr(O\widetilde{\rho}_{\mathcal{I}})$ for any $k$-local or product observable $O$ evaluate within \cref{eq:thm-periodic-count-time} up to a $\poly(\ell_O)$ factor.
\end{enumerate}
\end{proposition}

For inverse-polynomial $\varepsilon$ and $\log(1/\delta) = \poly(n)$ on polynomial-size inputs, \cref{eq:thm-periodic-count-time} runs in $2^{o(n)}$ time throughout $\Delta^{-1} = o((\log n)^{1/4})$.
By contrast, applying \cref{eq:proof-second-moment} to a Gaussian filter $e^{-\alpha(\bar{H} - tI)^2}$ requires $\alpha = \Theta((n + d_w)/\Delta^2)$ and loses subexponential scaling at $\Delta^{-1} = \Theta((\log n)^{1/8})$.

\begin{proof}[Proof of \cref{cor:relative-window}]
Set $J = (\mathcal{I}/M) \cap [-1, 1]$, returning zero if $J = \varnothing$, and put $w_0 = \Delta/3 \le 1/12$, $\varepsilon_0 = c\varepsilon$ for a small absolute constant $c > 0$ and $\zeta_0 = 2^{-n}\varepsilon/16$.

\smallskip\noindent\textit{Periodic partition of unity.}
Let $m_f = \Theta(1/\Delta)$ be the least power of two at least $32/w_0$, and define the lifted Fej\'er kernel
\begin{align}
F(x) &= \left|\frac{1}{m_f}\sum_{j=0}^{m_f - 1} e^{ijx}\right|^2, \qquad f(x) = \frac{1 + F(x)}{2} = \bbE_\omega[e^{i\omega x}],
\end{align}
where $\omega = 0$ with probability $1/2$ and $\omega = i_1 - i_2$ otherwise for independent uniform $i_1, i_2 \in \{0, \dots, m_f - 1\}$.
Then $1/2 \le f(x) \le 1$ everywhere, and $|\sin(x/2)| \ge |x|/\pi$ on $w_0/4 \le |x| \le \pi$ gives $F(x) \le (4\pi/(m_f w_0))^2 < 1/4$ and $f(x) \le 5/8$.
Double the even integer $s = 2r \ge 2$ until $Q(5/8)^s \le \zeta_0/2$ for $Q = s(m_f - 1) + 1$, so $s = O(n + \log(m_f/\varepsilon))$.

Because $Q$ exceeds the top Fourier frequency $Q - 1$ of $f^s$, the uniform grid $t_j \in [-\pi, \pi)$ representing $2\pi j/Q \bmod 2\pi$ for $0 \le j < Q$ satisfies $\sum_{j=0}^{Q - 1} f(x - t_j)^s = Q c_0 \ge 1$, where the constant mode $c_0$ of $f^s$ is computed exactly by $s$-fold integer convolution.
Round each $t_j$ to a dyadic rational $t'_j$ within $\varepsilon_0/(8 s m_f) < w_0/16$~\cite{Brent76} and keep only centers with $\mathrm{dist}(t'_j, J) \le w_0/2$.
Then $F_{\mathrm{per}} = (Q c_0)^{-1}\sum_{j\text{ kept}} f(\bar{H} - t_j I)^s$ satisfies $0 \preceq F_{\mathrm{per}} \preceq I$ and $(1 - \zeta_0)N_H(\mathcal{I}) \le \Tr(F_{\mathrm{per}}) \le N_H(\mathcal{I}_\Delta) + 2^n\zeta_0$.
Setting $A_j = f(\bar{H} - t'_j I)^r$ and $R = (Q c_0)^{-1}\sum_{j\text{ kept}} A_j^2$, the derivative bound $|(\ln f^s)'| \le 2 s m_f$ implies $\|R - F_{\mathrm{per}}\|_1 = O(\varepsilon_0)\Tr(F_{\mathrm{per}})$.

\smallskip\noindent\textit{Conditional frequency averaging per stage.}
Put $d = \lfloor(\log(r m_f))^{1/4}\rfloor \ge 1$ and $L_0 = m_f d$.
At a kept center $t' = t'_j$, set $\gamma = 1 + |t'| < 3$ and write $H_{t'} = \bar{H} - t' I$ as $\gamma$ times one random term drawn from $\bar{h}_w$ with probability $p_w/\gamma$ and the empty-support term $\bar{h}_0 = -\sgn(t')I$ with probability $|t'|/\gamma$.
In each stage $\ell \in [r]$, draw $T_\ell \sim \mathrm{Poi}(L_0)$ and independent labels $w_1, \dots, w_{T_\ell}$, and average analytically over $\omega$ conditional on the drawn sequence,
\begin{align}
W_\ell(\omega) &= \prod_{v=1}^{T_\ell}\left(I + \frac{i\omega\gamma}{L_0}\bar{h}_{w_v}\right), \qquad G_\ell = \bbE_\omega[W_\ell(\omega)], \qquad G = G_r\cdots G_1,
\end{align}
so $\bbE[G_\ell] = f(H_{t'})$ and $\bbE[G] = A_j$.
At fixed $\omega$, each step factor has squared norm at most $1 + 9 m_f^2/L_0^2$, bounding $\bbE_{T_\ell, w}[W_\ell(\omega)^\dagger W_\ell(\omega)]$ and $\bbE_{T_\ell, w}[W_\ell(\omega) W_\ell(\omega)^\dagger]$ by $e^{9 m_f^2/L_0} I$.
Because $e^{i\omega H_{t'}}$ is unitary and $I \preceq 4 f(H_{t'})^2$, operator Jensen on $W_\ell(\omega) - e^{i\omega H_{t'}}$ gives
\begin{align}
\bbE[G_\ell^\dagger G_\ell] &\preceq f(H_{t'})^2 + \bbE_\omega\bbE_{T_\ell, w}[(W_\ell(\omega) - e^{i\omega H_{t'}})^\dagger(W_\ell(\omega) - e^{i\omega H_{t'}})] \nonumber\\
&\preceq f(H_{t'})^2 + (e^{9 m_f^2/L_0} - 1)I \preceq e^{36 m_f^2/L_0} f(H_{t'})^2,
\end{align}
with the same bound on $\bbE[G_\ell G_\ell^\dagger]$, so \cref{lem:product-trace-moment} yields $\bbE\|G\|_F^2 \le V\|A_j\|_F^2$ for $V = 2^{\lceil 64 r m_f/d\rceil}$.

To contract $G_\ell$ without summing over $\omega$ outside the network, attach a selector bit $b_v \in \{0, 1\}$ to each factor choosing $I$ at $b_v = 0$ and $(\gamma/L_0)\bar{h}_{w_v}$ at $b_v = 1$, sum $j = \sum_{v=1}^{T_\ell} b_v$ through a balanced tree of constant-degree binary adders across $O(T_\ell)$ wires and weight the root of degree $O(\log T_\ell)$ by $\bbE_\omega[(i\omega)^j] \in (2 m_f^2)^{-1}\mathbb{Z}$.
Discretizing the joint stage lengths via \cref{eq:thinned-poisson} at mean $r L_0$ and tolerance $u_0 = 2^{\lfloor\log(\varepsilon_0^2/(256 V))\rfloor}$ gives networks of $O(r m_f d)$ wires whose variance and crossing exponents $\log V$ and $(r m_f d)/\sqrt{\log(r m_f d)}$ are both $O(S/(\log S)^{1/4})$, with $\log N = \log V + 2 d_w + O(1)$ and cleared trace numerators of polynomial bit length.

\smallskip\noindent\textit{Counts and mixed state.}
At each kept center, \cref{lem:finite-amplitude-estimator} at failure budget $\delta/Q$ constructs $\widetilde{A}_j$ obeying $\|\widetilde{A}_j - A_j\|_F \le \varepsilon_0\|A_j\|_F$ simultaneously across all kept centers with probability at least $1 - \delta$.
Then $\widetilde{R} = (Q c_0)^{-1}\sum_{j\text{ kept}} \widetilde{A}_j \widetilde{A}_j^\dagger$ obeys $\|\widetilde{R} - F_{\mathrm{per}}\|_1 = O(\varepsilon_0)\Tr(F_{\mathrm{per}})$, so $\widehat{T} = \Tr(\widetilde{R})$ approximates $\Tr(F_{\mathrm{per}})$ within $\varepsilon\Tr(F_{\mathrm{per}})/4$ for small $c$.
Because $2^n\zeta_0 = \varepsilon/16$ separates $N_H(\mathcal{I}_\Delta) = 0$ from $N_H(\mathcal{I}) \ge 1$, setting $\widehat{N}_H^{\mathrm{rel}}(\mathcal{I}) = 0$ when $\widehat{T} < 1/2$ and $\widehat{T}$ otherwise proves \cref{eq:thm-relative-count}, while direct pair medians of $O(V^2\varepsilon^{-2}\log(Q/\delta))$ contractions per center suffice when only the count in part~(a) is needed.
When $N_H(\mathcal{I}) \ge 1$, the normalized state $\widetilde{\rho}_{\mathcal{I}} = \widetilde{R}/\Tr(\widetilde{R})$ satisfies
\begin{align}
\frac{1}{2}\left\|\widetilde{\rho}_{\mathcal{I}} - \frac{\mathbf{1}_{\mathcal{I}}(H)}{N_H(\mathcal{I})}\right\|_1 &\le \frac{\|\widetilde{R} - F_{\mathrm{per}}\|_1 + \|F_{\mathrm{per}} - \mathbf{1}_{\mathcal{I}}(H)\|_1}{N_H(\mathcal{I})} = O\left(\varepsilon + \frac{N_H(\mathcal{I}_\Delta) - N_H(\mathcal{I})}{N_H(\mathcal{I})}\right),
\end{align}
which establishes part~(b).
\end{proof}

Combining the relative window counts of \cref{cor:relative-window}(a) with the two-probe cell test of \cref{eq:two-probe-interface} extends all-rank ordered spectral resolution to shrinking $\Delta$.

\begin{theorem}[Ordered energy levels at subconstant resolution]
\label{thm:shrinking-all-ranks}
Let $H$ be a $k$-local Hamiltonian on $n$ spins, let $\Delta \in (0, 1]$ satisfy $\Delta^{-1} = o((\log n)^{1/4})$ and let $\delta \in (0, 1/2)$.
With probability at least $1 - \delta$, a randomized algorithm outputs $O(1/\Delta)$ energies with integer multiplicities summing to $2^n$ satisfying \cref{eq:ordered-energy-resolution}, and at half tolerance satisfies \cref{eq:entropic-window-count} simultaneously for all closed bounded intervals, in polynomial space and time
\begin{align}
\poly(\ell_{\mathrm{in}}, n, \Delta^{-1}, \log(1/\delta))\,2^{O(n/(\Delta(\log n)^{1/4}))},
\label{eq:shrinking-all-ranks-time}
\end{align}
which is $2^{o(n)}$ on polynomial-size inputs whenever $\log(1/\delta) = 2^{o(n)}$.
\end{theorem}

The same guarantee holds for Hermitian $k$-mode fermionic Hamiltonians on the full $2^n$-dimensional Fock space, as proved in \cref{cor:fermion-shrinking-ranks} once the Majorana sign network is introduced in \cref{sec:fermion-sign-proof}.

\begin{proof}
Partition $[-1, 1]$ into $n_t = \lceil 6/\Delta\rceil$ equal cells and set probe half-width $r_t = 1/(6 n_t)$.
Run \cref{cor:relative-window}(a) on both probe subintervals $M J(c_i)$ of each cell at relative tolerance $1/4$, window tolerance $r_t$ and failure budget $\delta/(2 n_t)$.
With probability at least $1 - \delta$, all $2 n_t$ rescaled counts $u_i = 4\widehat{N}_H^{\mathrm{rel}}(M J(c_i))/(3\cdot 2^n)$ satisfy \cref{eq:two-probe-interface} simultaneously.
On this event, the cumulative integers $b_i = \lfloor 2^n q_i\rfloor$ from \cref{sec:ordered-window-proof} are nondecreasing in $[0, 2^n]$, and we default to $2^n$ copies of $0$ if monotonicity ever fails.
Because $|A| = O(k^2/r_t^2) = o(\sqrt{\log n})$ gives $2^{|A|} = n^{o(1)}$ and the dense-cell step degree $d_{\mathrm{step}} = O(k r_t^{-2}\log(k/r_t))$ obeys $d_{\mathrm{step}}\log(e n/d_{\mathrm{step}}) = o(n/(\Delta(\log n)^{1/4}))$, the $2 n_t$ calls to \cref{cor:relative-window}(a) dominate and give \cref{eq:shrinking-all-ranks-time}.
\end{proof}

\section{Bounded-degree Hamiltonians, lattices and response curves}\label{sec:thermal-proof}

When every spin participates in at most $d_{\max}$ interactions of norm at most $J_{\mathrm{loc}}$, symmetric higher-order Suzuki products act directly on the original $n$ spins without either spin replication or Hamiltonian sparsification.
Skipping sparsification already removes the $\varepsilon^{-2}$ gate-count overhead of \cref{sec:uniform-classical} because each term fails to commute with at most $k(d_{\max} - 1)$ others.
Grouping disjoint supports further into $g \le 1 + k(d_{\max} - 1)$ commuting layers sharpens the commutator growth constant of \cref{eq:sh-def} and supplies explicit step counts for the field-response calculations in \cref{subsec:response-proof,sec:numerical-examples}.
At step size $t = \beta/(2r)$, a rounded order-$2p$ step $\widetilde{W}_p(t)$ forms the positive operator $T(t) = \widetilde{W}_p(t)^\dagger \widetilde{W}_p(t)$ and effective Hamiltonian $H_{\mathrm{eff}} = -(2t)^{-1}\ln T(t)$ satisfying $T(t)^r = e^{-\beta H_{\mathrm{eff}}}$, controlling intensive free and ground-state energies directly through $\|H_{\mathrm{eff}} - H\|$.

\subsection{Layered Suzuki products and effective Hamiltonians}\label{subsec:implementation-cost}\label{subsec:rational-synthesis}

\begin{definition}[Bounded-degree Hamiltonian]
\label{def:bounded-degree-ham}
On $n$ spins, the Hermitian terms of $H = \sum_{j=1}^m h_j$ have supports $V_j$ of size $1 \le |V_j| \le k$, norms $\|h_j\| \le J_{\mathrm{loc}}$ and maximum degree $d_{\max} = \max_v |\{j \in [m] : v \in V_j\}|$ for fixed constants $d_{\max}$ and $J_{\mathrm{loc}} > 0$.
In a parameterized family, an individual term $h_j$ may vanish at isolated parameter values while keeping its norm bound and layer assignment, and multiple terms on the same support each count toward $d_{\max}$.
\end{definition}

A count of spin-term incidences gives $m \le d_{\max} n$.
Fix rational upper bounds $w_j \in [\|h_j\|, 3 J_{\mathrm{loc}})$, either from \cref{subsec:thermal-scope} or uniformly across a parameter scan, and set $M_0 = \sum_{j=1}^m w_j \le 3 d_{\max} J_{\mathrm{loc}} n$.
Because each support $V_j$ intersects at most $k(d_{\max} - 1)$ other supports, greedy coloring partitions $[m]$ into $1 \le g \le 1 + k(d_{\max} - 1)$ nonempty classes $\mathcal{C}_1, \dots, \mathcal{C}_g$ of pairwise disjoint supports, or uses a supplied coloring obeying the same bound.
Each layer sum $H_\gamma = \sum_{j \in \mathcal{C}_\gamma} h_j$ satisfies $e^{-\alpha H_\gamma} = \prod_{j \in \mathcal{C}_\gamma} e^{-\alpha h_j}$ for all $\alpha \in \mathbb{R}$ and has per-term norm cap $J_\gamma = \max_{j \in \mathcal{C}_\gamma} w_j$.

On the $g$ layer operators $H_1, \dots, H_g$, the symmetric Suzuki recursion \cref{eq:sh-def} at order $2p$ for $p \ge 1$ forms a palindrome $W_p(t) = S_{g\mu_p}(t)\cdots S_1(t)$ of $g\mu_p$ layer exponentials $S_\ell(t) = e^{-a_\ell t H_{\gamma(\ell)}}$ with $\mu_p = 2\cdot 5^{p - 1}$, $|a_\ell| \le 1/2$ and $N = m\mu_p$ local gates $U_i = e^{-a_i t h_{j(i)}}$.
With $\Lambda_p = (5/3)^p p^{O(1)}$ from \cref{eq:suzuki-lambda-def}, set
\begin{align}
J_{\mathrm{lay}} &= \sum_{\gamma=1}^g J_\gamma < 3g J_{\mathrm{loc}}, \qquad B_p = 2k\Lambda_p J_{\mathrm{lay}}, \qquad c_p = \frac{2(1 + \Lambda_p) B_p^{2p}}{2p + 1}.
\end{align}
Then $\sum_{\ell' > \ell} |a_{\ell'}| J_{\gamma(\ell')} \le \Lambda_p J_{\mathrm{lay}}$ on every suffix of $W_p(t)$.
Conjugating a $k$-local term through disjoint layers expands its support by at most $k - 1$ spins per commutator, canceling $q!$ against the combinatorial branch count to yield an $n$-independent analyticity radius.

\begin{lemma}[Norm growth of layer-conjugated local operators]
\label{lem:cone-derivative}
Fix $d \ge 1$ with $u_1, \dots, u_d \ge 0$, and let $O_0$ act on at most $k$ spins.
For each $1 \le \ell \le d$, let $G_\ell$ sum operators on pairwise disjoint supports of size at most $k$ with norms at most $u_\ell$.
For $W(z) = e^{z G_d}\cdots e^{z G_1}$ and $u = \sum_{\ell=1}^d u_\ell$, the expansion $W(z) O_0 W(z)^{-1} = \sum_{q=0}^\infty z^q T_q$ satisfies
\begin{align}
\|T_q\| &\le \|O_0\|(2ku)^q \quad (q \ge 0), \qquad \|W(z) O_0 W(z)^{-1}\| \le \frac{\|O_0\|}{1 - 2ku|z|} \quad (2ku|z| < 1).
\label{eq:cone-deriv-bound}
\end{align}
\end{lemma}

\begin{proof}
With $\operatorname{ad}_G(A) = [G, A]$, composing $e^{zG} A e^{-zG} = \sum_{j \ge 0} (z^j/j!)\operatorname{ad}_G^j(A)$ across $\ell = 1, \dots, d$ writes
\begin{align}
T_q &= \sum_{q_1 + \dots + q_d = q} \frac{1}{q_1!\cdots q_d!}\operatorname{ad}_{G_d}^{q_d}\cdots \operatorname{ad}_{G_1}^{q_1}(O_0).
\end{align}
Expanding each $G_\ell$ into its disjoint local summands, any surviving commutator branch after $j < q$ steps acts on a support of size at most $k + j(k - 1) \le k(j + 1)$ and therefore meets at most $k(j + 1)$ summands of the next layer, each multiplying the norm by at most $2 u_{\ell(j)}$.
This leaves at most $\prod_{j=0}^{q - 1} k(j + 1) = k^q q!$ nonzero branches, and summing over compositions $(q_1, \dots, q_d)$ by the multinomial theorem cancels $q!$ to give \cref{eq:cone-deriv-bound}.
\end{proof}

\begin{proposition}[Effective Hamiltonian and rational synthesis of layered Suzuki products]
\label{prop:heff}\label{lem:exact-word-relative}\label{lem:geometric-synthesis}
Let $H$ satisfy \cref{def:bounded-degree-ham} with $g$-layer order-$2p$ Suzuki step $W_p(t) = U_N\cdots U_1$ of $N = m\mu_p$ gates at $0 < t \le (2 B_p)^{-1}$, and fix $\xi > 0$ and $\xi_0 > 0$ obeying $8 N\xi_0 \le \min\{1, t\xi\}$.
\begin{enumerate}
\item[(a)] For any local gates $\widetilde{U}_i$ on $V_{j(i)}$ satisfying $\|\widetilde{U}_i - U_i\| \le \xi_0$ for $i \in [N]$, the rounded step $\widetilde{W}_p(t) = \widetilde{U}_N\cdots\widetilde{U}_1$ is invertible, $T(t) = \widetilde{W}_p(t)^\dagger \widetilde{W}_p(t) \succ 0$ and $\zeta = c_p M_0 t^{2p} + \xi$ satisfies
\begin{align}
e^{-2t\zeta} e^{-2t H} &\preceq T(t) \preceq e^{2t\zeta} e^{-2t H}.
\label{eq:loewner-sandwich}
\end{align}
Consequently $H_{\mathrm{eff}} = -(2t)^{-1}\ln T(t)$ obeys, for every integer $r \ge 1$ and $\beta = 2rt$,
\begin{align}
\|H_{\mathrm{eff}} - H\| &\le \zeta, \qquad T(t)^r = e^{-\beta H_{\mathrm{eff}}}.
\label{eq:heff-error}
\end{align}
\item[(b)] For rational $t$ and any gate index $i \in [N]$, a deterministic algorithm constructs a Hermitian gate $\widetilde{U}_i$ on $V_{j(i)}$ of bit length $\poly(\ell_{\mathrm{in}}, p, \log(1/\xi_0))$ obeying $\|\widetilde{U}_i - U_i\| \le \xi_0$ in $\poly(\ell_{\mathrm{in}}, p, \log(1/\xi_0))$ time and space.
For even $r \ge 2$, $A = T(t)^{r/2}$, any product input $B$ and any $k$-local or product observable $O$, \cref{cor:product-gram-contraction} evaluates $G(A, B; O)$ and $\langle x|A|y\rangle$ for $x, y \in \{0, 1\}^n$ in space $\poly(\ell_{\mathrm{in}}, \ell_B, \ell_O, n, r m\mu_p, \log(1/\beta))$ and time
\begin{align}
\poly(\ell_{\mathrm{in}}, \ell_B, \ell_O, n, r m\mu_p, \log(1/\beta))\,2^{O((n + r m\mu_p)/\sqrt{\log(n + r m\mu_p)})},
\label{eq:pair-eval-cost}
\end{align}
where the polynomial degrees and exponent constant are independent of $p$.
\end{enumerate}
\end{proposition}

\begin{proof}
Set $C(t) = W_p(t) e^{tH}$.
Because $W_s(-t) = W_s(t)^{-1}$ and $4 z_s^{2s - 1} + b_s^{2s - 1} = 0$ in \cref{eq:sh-def}, induction on $s$ gives $\ln W_p(t) = -tH + O(t^{2p + 1})$~\cite{ChildsEtAl21} and $C(t) = I + O(t^{2p + 1})$.
With $W_{>\ell}(t) = S_{g\mu_p}(t)\cdots S_{\ell + 1}(t)$, we have $C'(t) C(t)^{-1} = -\sum_{\ell=1}^{g\mu_p} a_\ell W_{>\ell}(t) H_{\gamma(\ell)} W_{>\ell}(t)^{-1} + W_p(t) H W_p(t)^{-1} = \sum_{q \ge 2p} t^q D_q$.
By \cref{lem:cone-derivative} applied to each term $h_j$, $\|D_q\| \le M_0(1 + \Lambda_p) B_p^q$, so summing $q \ge 2p$ on $0 < t \le (2 B_p)^{-1}$ bounds $\|C'(t)C(t)^{-1}\| \le (2p + 1) c_p M_0 t^{2p}$ and integrating $|\frac{d}{dt}\ln\|C(t)x\|_2|$ gives $e^{-c_p M_0 t^{2p + 1}}\|x\|_2 \le \|C(t)x\|_2 \le e^{c_p M_0 t^{2p + 1}}\|x\|_2$ for every vector $x$.

Next put $E_i = (\widetilde{U}_i - U_i) U_i^{-1}$ and $V_{> i} = U_N\cdots U_{i + 1}$ with $V_{> N} = I$, so
\begin{align}
\widetilde{W}_p(t) W_p(t)^{-1} &= \prod_{i = N}^{1} \left(I + V_{>i} E_i V_{>i}^{-1}\right).
\label{eq:exact-suffix-prod}
\end{align}
Since $t \le (2 B_p)^{-1} \le (4 J_{\gamma(i)})^{-1}$ and $|a_i| \le 1/2$, we have $\|U_i^{-1}\| \le e^{1/8}$ and $\|E_i\| \le e^{1/8}\xi_0$.
Remaining gates in layer $\gamma(i)$ commute with $E_i$ and cancel in $V_{>i} E_i V_{>i}^{-1}$, so \cref{lem:cone-derivative} across the later layers bounds $\|V_{> i} E_i V_{> i}^{-1}\| \le e^{1/8}\xi_0/(1 - B_p t) < 4\xi_0 \le 1/2$.
From $e^{-2x} \le 1 - x \le 1 + x \le e^{2x}$ on $[0, 1/2]$, every singular value of \cref{eq:exact-suffix-prod} lies in $[e^{-8 N\xi_0}, e^{8 N\xi_0}] \subseteq [e^{-t\xi}, e^{t\xi}]$.
Combined with the bound on $\|C(t) e^{-tH} y\|_2$, this proves \cref{eq:loewner-sandwich}, and \cref{lem:shared-matrix-ineq}(b) gives \cref{eq:heff-error}.

In part~(b), $a_i = 1/2$ is exact at $p = 1$, while for $p \ge 2$ bisecting each root $4^{1/(2s - 1)} \in [1, 5/3]$ within $\xi_0/(4p)$ approximates $a_i$ by $\widetilde{a}_i \in [-1/2, 1/2]$ within $\xi_0/4 \le \xi_0/(4 J_{\mathrm{lay}} t)$ since $J_{\mathrm{lay}} t \le 1/4$.
A Taylor truncation of $e^{-\widetilde{a}_i t h_{j(i)}}$ at degree $O(\log(1/\xi_0))$ gives a Hermitian gate $\widetilde{U}_i$ within $\xi_0$ of $U_i$, and placing the $2 r m\mu_p$ gates of $A$ and $A^\dagger$ into \cref{cor:product-gram-contraction} proves \cref{eq:pair-eval-cost}.
\end{proof}

\paragraph{Step-count threshold and order selection.}
Given $\beta > 0$ and $\varepsilon \in (0, 1]$, set $\xi = \varepsilon n/16$.
Approximating $4^{1/(2s - 1)}$ upward to $O(p)$ bits bounds $B_p$ and $c_p$ upward within a constant factor, and binary search selects an even integer $r \ge 2$ within a constant factor of the threshold
\begin{align}
r &\ge \beta B_p, \qquad r^{2p} \ge \left(\frac{\beta}{2}\right)^{2p}\frac{16 M_0 c_p}{\varepsilon n}, \qquad t = \frac{\beta}{2r},
\label{eq:r-choice}
\end{align}
together with the largest power of two $\xi_0 \le \min\{1, t\varepsilon n/16\}/(8 m\mu_p)$.
By \cref{prop:heff}(a), these parameters guarantee $\|H_{\mathrm{eff}} - H\| \le \varepsilon n/8$.
At fixed order $p$, we have $r = O(\varepsilon^{-1/(2p)})$ for fixed $\beta > 0$ and $r = O(\varepsilon^{-1 - 1/(2p)})$ at $\beta = 4/\varepsilon$.
Across varying $p$, combining $\mu_p = 2\cdot 5^{p - 1}$ with $\Lambda_p = (5/3)^p p^{O(1)}$ gives $r\mu_p = O(5^p + \beta(25/3)^p p^{O(1)}\varepsilon^{-1/(2p)})$.
The least integer $p \ge 1$ with $(25/3)^{2p^2}\varepsilon \ge 1$ balances $(25/3)^p$ against $\varepsilon^{-1/(2p)}$ at $\exp(\sqrt{2\ln(25/3)\ln(1/\varepsilon)} + O(\log\log(1/\varepsilon))) = e^{O(\sqrt{\log(1/\varepsilon)})}$, dominating $5^p$ and giving
\begin{align}
n + r m\mu_p &=
\begin{cases}
O(n e^{O(\sqrt{\log(1/\varepsilon)})}) & \text{for fixed }\beta > 0,\\
O(n\varepsilon^{-1} e^{O(\sqrt{\log(1/\varepsilon)})}) & \text{for }\beta = 4/\varepsilon.
\end{cases}
\label{eq:optimized-network-lengths}
\end{align}

\subsection{Equilibrium energies and treewidth at bounded degree}\label{subsec:equilibrium-energies}\label{subsec:finite-temp}\label{subsec:zero-temp}\label{subsec:treewidth-lattices}

For $A = T(t)^{r/2}$ with $\|H_{\mathrm{eff}} - H\| \le \varepsilon n/8$, put $\rho = T(t)^r/\Tr(T(t)^r) = \rho_\beta(H_{\mathrm{eff}})$ and $F = F_\beta(H_{\mathrm{eff}}) = -\beta^{-1}\ln\Tr(T(t)^r)$, and approximate $F$ within $\varepsilon n/16$ by $\widehat{F}$~\cite{Brent76}.

\begin{theorem}[Free energy and ground-state energy at bounded degree]
\label{thm:bounded-degree}
Let $H$ satisfy \cref{def:bounded-degree-ham}, let $\varepsilon \in (0, 1]$ and let $O$ be a $k$-local observable.
Write $\Phi_p(\varepsilon) = \varepsilon^{-1/(2p)}$ at fixed order $p \ge 1$ and $\Phi_*(\varepsilon) = e^{O(\sqrt{\log(1/\varepsilon)})}$ under the order rule $(25/3)^{2p^2}\varepsilon \ge 1$.
\begin{enumerate}
\item[(a)] At fixed $\beta > 0$, a deterministic algorithm outputs $\widehat{F}$ obeying $|\widehat{F} - F_\beta(H)| \le \varepsilon n$ and a full-rank state $\rho$ satisfying
\begin{align}
\Tr(H\rho) - \beta^{-1} S(\rho) &\le F_\beta(H) + \frac{\varepsilon n}{4}, \qquad \frac{D(\rho\,\|\,\rho_\beta(H))}{n} \le \frac{\beta\varepsilon}{4},
\label{eq:thm-free-energy-var}
\end{align}
in space $\poly(\ell_{\mathrm{in}}, n, 1/\varepsilon)$ and time
\begin{align}
\poly(\ell_{\mathrm{in}}, n, 1/\varepsilon)\,2^{O(n\Phi/\sqrt{\log(n\Phi)})} \qquad \text{for } \Phi \in \{\Phi_p(\varepsilon),\, \Phi_*(\varepsilon)\}.
\label{eq:thermal-optimized-cost}
\end{align}
\item[(b)] At zero temperature, setting $\beta = 4/\varepsilon$, a deterministic algorithm outputs endpoints $\ell, U$ and a pure state $|\phi\rangle = A|y\rangle/\|A|y\rangle\|_2$ for some $y \in \{0, 1\}^n$ with $A|y\rangle \ne 0$ satisfying
\begin{align}
\ell &\le E_0(H) \le U = \langle\phi|H|\phi\rangle, \qquad U - \ell \le \frac{5\varepsilon n}{8}, \qquad U \le E_0(H) + \frac{\varepsilon n}{2},
\end{align}
in space $\poly(\ell_{\mathrm{in}}, n, 1/\varepsilon)$ and time
\begin{align}
\poly(\ell_{\mathrm{in}}, n, 1/\varepsilon)\,2^{O(n\varepsilon^{-1}\Phi/\sqrt{\log(n/\varepsilon)})} \qquad \text{for } \Phi \in \{\Phi_p(\varepsilon),\, \Phi_*(\varepsilon)\}.
\label{eq:ground-optimized-cost}
\end{align}
\end{enumerate}
In both parts, evaluating expectations of $O$ and precision-$b$ sampling via \cref{prop:readout-guarantees} add polynomial overhead in $\ell_O$ and $b$.
\end{theorem}

On polynomial-size inputs, order selection keeps \cref{eq:thermal-optimized-cost} subexponential for $\ln(1/\varepsilon) \le c(\ln\ln n)^2$ with $c < 1/(8\ln(25/3))$ and keeps \cref{eq:ground-optimized-cost} subexponential for $\varepsilon^{-1} \le \sqrt{\ln n}\,e^{-a\sqrt{\ln\ln n}}$ with $a > \sqrt{\ln(25/3)}$.
At fixed $\varepsilon$, bounding the relative-entropy density $D(\rho\,\|\,\rho_\beta(H))/n$ in \cref{eq:thm-free-energy-var} certifies intensive free energy without bounding global trace distance as $n$ grows.

\begin{proof}
Because $\|H_{\mathrm{eff}} - H\| \le \varepsilon n/8$, \cref{lem:shared-thermo}(b) gives $|F - F_\beta(H)| \le \varepsilon n/8$ and $\Tr(H\rho) - \beta^{-1}S(\rho) \le F + \varepsilon n/8 \le F_\beta(H) + \varepsilon n/4$, so $|\widehat{F} - F_\beta(H)| \le 3\varepsilon n/16 < \varepsilon n$ and \cref{lem:shared-thermo}(a) gives \cref{eq:thm-free-energy-var}.
In part~(b), $\beta = 4/\varepsilon$ obeys $(n\ln 2)/\beta \le \varepsilon n/4$.
By \cref{eq:sector-cooling-bound} at $P = I$ on $H_{\mathrm{eff}}$, $\Tr(H\rho) \le E_0(H) + \varepsilon n/4 + (n\ln 2)/\beta \le E_0(H) + \varepsilon n/2$, and \cref{prop:readout-guarantees}(c) selects $y \in \{0, 1\}^n$ with $U = \langle\phi|H|\phi\rangle \le \Tr(H\rho)$ in $(n + 1)(m + 1)$ contractions.
The lower endpoint $\ell = \widehat{F} - 3\varepsilon n/16$ obeys $\ell \le F - \varepsilon n/8 \le F_\beta(H) \le E_0(H)$ and $U - \ell \le (n\ln 2)/\beta + 3\varepsilon n/8 \le 5\varepsilon n/8$, with unrounded $F$ giving the endpoint $F - 3\varepsilon n/16$ used in \cref{sec:numerical-examples}.
Combining $r m\mu_p = O(n\Phi)$ in part~(a) and $r m\mu_p = O(n\varepsilon^{-1}\Phi)$ in part~(b) with \cref{eq:pair-eval-cost} gives \crefrange{eq:thermal-optimized-cost}{eq:ground-optimized-cost}.
\end{proof}

\paragraph{Treewidth contraction without tensor crossing.}
Because every gate of $T(t)^r$ acts on an original support $V_j$ without replica wires, the network preserves the interaction graph $G_{\mathrm{int}}$ on every slice and can be contracted directly along a tree decomposition without signed tensor crossing.

\begin{corollary}[Treewidth contraction without tensor crossing~\cite{MS08,BDDFLP16}]
\label{cor:treewidth}
For $H$ satisfying \cref{def:bounded-degree-ham}, let $G_{\mathrm{int}}$ on $[n]$ join two spins whenever they share a support $V_j$, and let $w = \operatorname{tw}(G_{\mathrm{int}})$ be its treewidth, which need not be supplied as input.
For $\varepsilon \in (0, 1]$ and any $k$-local observable $O$, variable elimination along an approximate tree decomposition achieves the guarantees of \cref{thm:bounded-degree} deterministically in time and space
\begin{align}
\poly(\ell_{\mathrm{in}}, n, 1/\varepsilon)\,2^{O(w e^{O(\sqrt{\log(1/\varepsilon)})})} &\quad \text{for fixed }\beta > 0, \nonumber\\
\poly(\ell_{\mathrm{in}}, n, 1/\varepsilon)\,2^{O(w \varepsilon^{-1} e^{O(\sqrt{\log(1/\varepsilon)})})} &\quad \text{at zero temperature}.
\label{eq:cor-treewidth-resources}
\end{align}
Recursive balanced-separator elimination reduces working space to $\poly(\ell_{\mathrm{in}}, n, 1/\varepsilon)$ while multiplying the time exponent by $\log n$.
On a given bounded-aspect-ratio box of volume $O(n)$ in $\mathbb{Z}^\nu$ for $\nu \ge 2$ whose interactions have coordinate diameter $O(1)$, longest-side bisection avoids the $\log n$ factor and runs in $\poly(\ell_{\mathrm{in}}, n, 1/\varepsilon)\,2^{O(r\mu_p d_{\max} n^{1 - 1/\nu})}$ time and polynomial space.
\end{corollary}

At fixed $\varepsilon$ and polynomial input size, \cref{eq:cor-treewidth-resources} runs in deterministic polynomial time and space whenever $w = O(\log n)$, and in $\poly(n)\,2^{O(n^{1 - 1/\nu})}$ time and space on bounded-range boxes in $\mathbb{Z}^\nu$ for $\nu \ge 2$.

\begin{proof}
When $w = 0$, every interaction is $1$-local and multiplying the $O(r\mu_p)$ single-spin gates per spin into one $2 \times 2$ matrix evaluates all traces in $\poly(\ell_{\mathrm{in}}, \ell_O, n, 1/\varepsilon)$ time and space.
For $w \ge 1$, testing target widths $1, 2, \dots$ via the $5$-approximation algorithm of ref.~\cite{BDDFLP16} constructs a tree decomposition $(\mathcal{T}, \{B_v\})$ of $G_{\mathrm{int}}$ with $|B_v| \le 5w + 5$ and $|V(\mathcal{T})| = O(n)$ in $2^{O(w)} n^{O(1)}$ time and space.
In \cref{prop:heff}(b), each spin timeline carries $O(r\mu_p)$ binary wires.
Placing all timeline wires of $B_v \cup \supp(O)$ into bag $v$ covers every gate with $O(w r\mu_p)$ binary indices per bag, so leaf-to-root elimination~\cite{MS08} proves \cref{eq:cor-treewidth-resources}.
For polynomial space, fixing the $O(r\mu_p)$ wires on $\supp(O)$ and searching subsets by size finds a balanced separator of size at most $w + 1$ on each component in $2^{O(w\log n)}$ steps across $O(\log n)$ recursion levels.
On a volume-$O(n)$ bounded-aspect-ratio box in $\mathbb{Z}^\nu$ with $O(1)$-diameter interactions, bisecting the longest side cuts $O(v^{1 - 1/\nu})$ spins within interaction range of the midplane at volume $v$, which sums geometrically to $O(n^{1 - 1/\nu})$.
\end{proof}

\subsection{Equilibrium response curves}\label{subsec:response-proof}

Differentiating noisy energy estimates of an affine family $H(x) = H_0 + x O$ directly across step $\Delta x$ amplifies energy-density error by $2/\Delta x$, and zero-temperature level crossings create jump discontinuities where the derivative fails to exist.
Because the intensive equilibrium energy $f(x)$ is concave, its flanking secants on neighboring grid cells enclose every equilibrium supergradient across each cell without differentiation, while the bounded total slope drop across $[x_-, x_+]$ limits the measure of cells where the enclosure widens.

\begin{definition}[Bounded-degree linear response family]
\label{def:response-grid}
Let $H(x) = H_0 + x O = \sum_j h_j(x)$ be an $n$-spin affine Hamiltonian family on $[x_-, x_+]$ with $x_- < x_+$, specified by the local terms of $H_0$ and $O$ or by a polynomial-time evaluator at grid points, satisfying \cref{def:bounded-degree-ham} uniformly on $[x_-, x_+]$ with known intensive slope bound $\|O\|/n \le a$ for some $a > 0$.
Given target enclosure width $\eta \in (0, 2a)$ and exceptional-length budget $\ell_{\mathrm{exc}} \in (0, x_+ - x_-]$, define the uniform grid $x_i = x_- + i\Delta x$ for $0 \le i \le n_x$ and energy-density tolerance $\varepsilon_f$ by
\begin{align}
n_x &= \left\lceil\frac{8a(x_+ - x_-)}{\eta\ell_{\mathrm{exc}}}\right\rceil, \qquad \Delta x = \frac{x_+ - x_-}{n_x}, \qquad \varepsilon_f = \min\left\{1, \frac{\eta\Delta x}{16}\right\}.
\end{align}
\end{definition}

\begin{theorem}[Enclosures for equilibrium response curves]
\label{thm:response-curve}
For a family $H(x)$ and grid parameters $n_x$, $\Delta x$ and $\varepsilon_f$ as in \cref{def:response-grid}, where $1/\varepsilon_f = \Theta(1 + a/(\eta^2\ell_{\mathrm{exc}}))$, write $f(x) = F_\beta(H(x))/n$ at fixed $\beta > 0$ or $f(x) = E_0(H(x))/n$ at zero temperature.
A deterministic algorithm approximates $f(x_i)$ within $\varepsilon_f$ at every grid node and outputs an interval $J_i = [s_i^-, s_i^+]$ of width $|J_i| = s_i^+ - s_i^-$ on each cell $[x_i, x_{i+1}]$ together with the union $\mathcal{U}$ of wide cells obeying $|J_i| > \eta$.
\begin{enumerate}
\item[(a)] At fixed $\beta > 0$, $n^{-1}\Tr(O\rho_\beta(H(x))) \in J_i$ for all $x \in [x_i, x_{i+1}]$, while at zero temperature $n^{-1}\Tr(O\sigma) \in J_i$ for every ground state $\sigma$ of $H(x)$ and all $x \in [x_i, x_{i+1}]$.
\item[(b)] The wide set obeys $|\mathcal{U}| \le \ell_{\mathrm{exc}}$, and every cell outside $\mathcal{U}$ satisfies $|J_i| \le \eta$.
\end{enumerate}
Sequential streaming across grid cells uses $\poly(\ell_{\mathrm{in}}, n, 1/\varepsilon_f)$ space and time
\begin{align}
\poly(\ell_{\mathrm{in}}, n, n_x, 1/\varepsilon_f)\,2^{O(n e^{O(\sqrt{\log(1/\varepsilon_f)})}/\sqrt{\log n})} &\quad \text{for fixed }\beta > 0, \label{eq:response-resources} \\
\poly(\ell_{\mathrm{in}}, n, n_x, 1/\varepsilon_f)\,2^{O(n\varepsilon_f^{-1} e^{O(\sqrt{\log(1/\varepsilon_f)})}/\sqrt{\log(n/\varepsilon_f)})} &\quad \text{at zero temperature}. \label{eq:response-ground-resources}
\end{align}
\end{theorem}

On graphs of treewidth at most $w$, \cref{cor:treewidth} replaces the per-node evaluation cost in \crefrange{eq:response-resources}{eq:response-ground-resources} by \cref{eq:cor-treewidth-resources} at $\varepsilon = \varepsilon_f$ while keeping the $n_x$ grid-streaming factor, with balanced-separator recursion keeping polynomial space at the cost of a $\log n$ factor in the time exponent.
These subexponential guarantees address extensive observables $\|O\| = \Theta(n)$ at intensive resolution $\eta$ independent of $n$.
Isolating a single-spin expectation such as $\langle Z_1\rangle_\sigma$ would require $\eta = \Theta(1/n)$ even at $a = 1/n$ and force $1/\varepsilon_f = \Theta(n)$.

\begin{proof}
Both $f(x) = F_\beta(H(x))/n$ and $f(x) = E_0(H(x))/n$ are concave and $a$-Lipschitz on $\mathbb{R}$.
By Duhamel's formula for $\beta > 0$ and the variational inequality $E_0(H(y)) \le \Tr(H(y)\sigma) = E_0(H(x)) + (y - x)\Tr(O\sigma)$ at zero temperature, every equilibrium response $n^{-1}\Tr(O\sigma) \in [-a, a]$ is a supergradient of $f$ at $x$, regardless of noncommutation $[H_0, O] \ne 0$ or ground-state degeneracy.

Evaluate $\widehat{f}_i$ within $\varepsilon_f$ of $f(x_i)$ at each node $0 \le i \le n_x$ via \cref{thm:bounded-degree}.
Put $s_i = (f(x_{i+1}) - f(x_i))/\Delta x$ and $\widehat{s}_i = (\widehat{f}_{i+1} - \widehat{f}_i)/\Delta x$ for $0 \le i < n_x$, with boundary slopes $s_{-1} = \widehat{s}_{-1} = a$ and $s_{n_x} = \widehat{s}_{n_x} = -a$.
Then $|\widehat{s}_i - s_i| \le 2\varepsilon_f/\Delta x = q \le \eta/8$.
Concavity gives $a = s_{-1} \ge s_0 \ge \dots \ge s_{n_x} = -a$ and places every supergradient of $f$ on $[x_i, x_{i+1}]$ inside $[s_{i+1}, s_{i-1}]$~\cite{Shashiashvili05}, so $J_i = [\max\{-a, \widehat{s}_{i+1} - q\}, \min\{a, \widehat{s}_{i-1} + q\}]$ satisfies part~(a).
Each cell width obeys $|J_i| \le s_{i-1} - s_{i+1} + 4q \le s_{i-1} - s_{i+1} + \eta/2$, and telescoping yields $\sum_{i=0}^{n_x - 1} (s_{i-1} - s_{i+1}) = (s_{-1} + s_0) - (s_{n_x - 1} + s_{n_x}) \le 4a$.
Every wide cell with $|J_i| > \eta$ therefore satisfies $s_{i-1} - s_{i+1} > \eta/2$, so fewer than $8a/\eta$ cells are wide and $|\mathcal{U}| < (8a/\eta)\Delta x \le \ell_{\mathrm{exc}}$.
Sequential evaluation across consecutive grid points stores at most four node values at any step.
\end{proof}

\paragraph{Adaptive bisection and thermal smoothness.}
When $H(x)$ can be evaluated at arbitrary points of $[x_-, x_+]$, starting from $\lceil 8a/\eta\rceil$ equal cells and bisecting only wide cells reaches exceptional length $\ell_{\mathrm{exc}}$ in $O((a/\eta)\log((x_+ - x_-)/\ell_{\mathrm{exc}}))$ energy evaluations, because at each refinement scale $h$ the two-step secant drops across active cells still sum to at most $4a$ at node accuracy $\min\{1, \eta h/16\}$.
At fixed $\beta > 0$, Duhamel's formula also bounds $-f''(x) \le \beta\|O\|^2/n$, so under any known curvature bound $-f'' \le b_0$ the same-cell intervals $[\widehat{s}_i - b_0\Delta x/2 - q, \widehat{s}_i + b_0\Delta x/2 + q]$ enclose $f'$ across every cell without exceptional cells once $b_0 \Delta x/2 + 2\varepsilon_f/\Delta x \le \eta/2$.

\subsection{Shifted block decoupling on \texorpdfstring{$\mathbb{Z}^\nu$}{Z\^nu} lattices}

When spin coordinates in $\mathbb{Z}^\nu$ are given, partitioning the lattice into shifted cubes of side $s$ cuts at most a fraction $\nu R_0/s$ of the total interaction weight~\cite{BansalBravyiTerhal09,Bergamaschi22} and decouples the remaining Hamiltonian into independent blocks of at most $s^\nu$ spins without assuming bounded vertex degree or using Suzuki products.
For high-precision energy-window states, refining the cube volume directly with $1/\varepsilon$ would scale as $2^{O((R_0/(\Delta\sqrt{\varepsilon}))^\nu)}$.
Instead, filtering a coarse-block spectral projector by a window polynomial $w(\bar{H})$ and evaluating traces via a connected-cluster cumulant expansion keeps the block volume independent of $\varepsilon$.

\begin{theorem}[Equilibrium and spectral algorithms on \texorpdfstring{$\mathbb{Z}^\nu$}{Z\^nu} lattices]
\label{thm:lattice-poly}
Suppose the $n$ spins occupy distinct given coordinates in $\mathbb{Z}^\nu$ for fixed $\nu \ge 1$ and every support $V_j$ has coordinate diameter at most $R_0 \ge 1$, and let $O$ be a $k$-local observable.
\begin{enumerate}
\item[(a)] For $\varepsilon \in (0, 1]$ and $\beta > 0$, a deterministic algorithm outputs a pure block-product state with a ground-state energy bracket of width at most $\varepsilon M$, together with a block-product variational state obeying \crefrange{eq:deterministic-equilibrium-bracket}{eq:deterministic-equilibrium-norm} and $\Tr(O\sigma)$, in time and space $\poly(\ell_{\mathrm{in}}, \ell_O, n, \varepsilon^{-1})\,2^{O((R_0/\varepsilon)^\nu)}$.
\item[(b)] For $\Delta \in (0, 1]$, a deterministic algorithm outputs $O(1/\Delta)$ energies with integer multiplicities satisfying \cref{eq:ordered-energy-resolution}, and at half tolerance satisfies \cref{eq:entropic-window-count} simultaneously, in time and space $\poly(\ell_{\mathrm{in}}, n, \Delta^{-1})\,2^{O((R_0/\Delta)^\nu)}$.
Given an interval $\mathcal{I}$ and $\varepsilon \in (0, 1/4]$ with $d_w = \log(1/\varepsilon)$, set $b_0 = (R_0/\Delta)^\nu$, $b_\varepsilon = (R_0/(\Delta\sqrt{\varepsilon}))^\nu$ and $D = (d_w + \Delta^{-1})/\Delta$.
The algorithm outputs zero if $N_H(\mathcal{I}_\Delta) = 0$ and a window state satisfying \cref{eq:window-flat-state} whenever $N_H(\mathcal{I}) > 0$, evaluating expectations of $O$ and $\Pi_w$ for $w \in \{0, 1\}^r$ with $1 \le r \le n$ in time
\begin{align}
\poly(\ell_{\mathrm{in}}, \ell_O, n, \Delta^{-1}, d_w)\,2^{O(\min\{b_\varepsilon,\, b_0 + D\log(e b_0)\})}
\label{eq:lattice-window-poly-eta}
\end{align}
and space $\poly(\ell_{\mathrm{in}}, \ell_O, n, \Delta^{-1}, d_w)\,2^{O(\min\{b_\varepsilon,\, b_0 + D\log(e b_0)\})}$, which uses $\poly(\ell_{\mathrm{in}}, \ell_O, n, \Delta^{-1}, d_w)\,2^{O(b_0)}$ space whenever $b_0 + D\log(e b_0) \le b_\varepsilon$.
\end{enumerate}
\end{theorem}

At fixed interaction range $R_0$ on polynomial-size inputs, part~(a) and the ordered spectrum in part~(b) run in deterministic polynomial time whenever the inverse tolerance is $O((\log n)^{1/\nu})$, and the window state runs in polynomial time whenever $1/(\Delta\sqrt{\varepsilon}) = O((\log n)^{1/\nu})$ or at fixed $\Delta$ for any inverse-polynomial $\varepsilon$.

\begin{lemma}[Connected-cluster moment evaluation on lattices]
\label{lem:lattice-connected-readout}
Under the assumptions of \cref{thm:lattice-poly}, partition $\mathbb{Z}^\nu$ into cubes of integer side $s \ge \lceil R_0\rceil$, forming $h \le n$ occupied blocks $C$ of at most $b = s^\nu$ spins each.
Let $\Sigma = \bigotimes_C \Sigma_C \succ 0$ be a block-product operator whose factors $\Sigma_C$ have rational entries of bit length $\poly(\ell_{\mathrm{in}}, n, s, 2^b)$, and let $w(x) = \sum_{i=0}^D c_i x^i$ have degree $D \ge 1$ and coefficient bit length $\poly(\ell_{\mathrm{in}}, n, D)$.
For any $k$-local observable $O$, or $\Pi_u$ for $u \in \{0, 1\}^r$ with $1 \le r \le n$, a deterministic algorithm computes $\Tr(O w(\bar{H}) \Sigma w(\bar{H}))$ in space $\poly(\ell_{\mathrm{in}}, \ell_O, n, s, D)\,2^{O(b)}$ and time
\begin{align}
\poly(\ell_{\mathrm{in}}, \ell_O, n, s, D)\,2^{O(b + D\log(e b))}.
\label{eq:lattice-connected-time}
\end{align}
\end{lemma}

\begin{proof}
Expanding a $k$-local $O$ in the positive single-spin basis $\{(I \pm Z)/2, (I + X)/2, (I + Y)/2\}$, or taking $O' = \Pi_u$ directly, reduces the trace to at most $4^k$ product operators $O' = \bigotimes_v O'_v$ with nonzero $O'_v \succeq 0$ and $\Tr(O'\Sigma) = \prod_C \Tr_C(O'_C \Sigma_C) > 0$.
Assign each interaction of $\bar{H}$ to one occupied block it intersects.
Because $s \ge R_0$, the set $B(C)$ of occupied blocks touched by terms assigned to $C$ lies within the $3^\nu$ grid neighbors of $C$, so connecting $C_1$ and $C_2$ whenever $B(C_1) \cap B(C_2) \ne \varnothing$ defines a dependency graph of maximum degree below $5^\nu$.
For any block subset $T$, let $\bar{H}_T$ sum the terms assigned to blocks in $T$, and define the bivariate series truncated at total degree $2D$,
\begin{align}
Z_T(x, y) &= \frac{\Tr(O' e^{x\bar{H}_T}\Sigma e^{y\bar{H}_T})}{\Tr(O'\Sigma)} \equiv \sum_{i + j \le 2D} \frac{x^i y^j}{i!\,j!}\frac{\Tr(O'\bar{H}_T^i \Sigma \bar{H}_T^j)}{\Tr(O'\Sigma)} \pmod{(x, y)^{2D + 1}},
\end{align}
writing $Z(x, y)$ when $T$ is the set of all occupied blocks.

Since $Z_T(0, 0) = 1$, the truncated formal logarithm $\ln Z_T = \sum_{r=1}^{2D} ((-1)^{r - 1}/r)(Z_T - 1)^r \pmod{(x, y)^{2D + 1}}$ defines the cluster cumulants $\phi_U = \sum_{T \subseteq U}(-1)^{|U| - |T|}\ln Z_T \pmod{(x, y)^{2D + 1}}$ for nonempty $U$.
If $U = U_1 \sqcup U_2$ is disconnected in the dependency graph, $\bar{H}_{T_1}$ and $\bar{H}_{T_2}$ act on disjoint block sets and $Z_{T_1 \cup T_2} = Z_{T_1} Z_{T_2}$, making $\ln Z_{T_1 \cup T_2} = \ln Z_{T_1} + \ln Z_{T_2}$ and forcing $\phi_U \equiv 0$.
Tagging terms assigned to $C$ by a formal variable $\alpha_C$ shows that every surviving monomial of $\phi_U$ is divisible by $\prod_{C \in U}\alpha_C$, so $\phi_U \equiv 0$ whenever $|U| > 2D$ as well.
Thus $\ln Z \equiv \sum_{U\text{ connected},\, 1 \le |U| \le 2D} \phi_U \pmod{(x, y)^{2D + 1}}$, and formal exponentiation recovers $[x^i y^j]Z(x, y)$ for all $i + j \le 2D$.

Depth-first enumeration visits the at most $h(e 5^\nu)^{2D} = n\,2^{O(D)}$ connected clusters $U$ of size at most $2D$ and their at most $4^D$ subsets $T$, maintaining one $O(D^2)$-entry series table in memory.
For a fixed $T$ of size $|T| \le 2D$, the operator $\bar{H}_T$ acts on $N_T \le 2\cdot 3^\nu D b$ spins across $B(T) = \bigcup_{C \in T} B(C)$.
In $\bar{H}_T^i$ for $i \le 2D$, only Pauli strings $P$ on $B(T)$ of weight $w = \operatorname{wt}(P) \le 2kD$ can have nonzero coefficients $[P]\bar{H}_T^i$.
The number of such strings obeys $\sum_{w=0}^{2kD} 3^w\binom{N_T}{w} \le (2kD + 1)\,3^{2kD}\binom{2(3^\nu b + k)D}{2kD} = 2^{O(D\log(eb))}$ because the factor $D$ in $N_T = O(Db)$ cancels in the binomial ratio, and \cref{prop:pauli-recursion} evaluates each coefficient $[P]\bar{H}_T^i$ on demand in $2^{O(D\log(eb))}$ time and polynomial space.
Moreover, for each pair $(P, Q)$ of such Pauli strings, $O'$, $P$, $\Sigma$ and $Q$ all factor across blocks, so
\begin{align}
\frac{\Tr(O' P \Sigma Q)}{\Tr(O'\Sigma)} &= \prod_{C \in B(T)} \frac{\Tr_C(O'_C P_C \Sigma_C Q_C)}{\Tr_C(O'_C \Sigma_C)}
\end{align}
multiplies at most $2\cdot 3^\nu D$ independent $2^b \times 2^b$ single-block traces in $O(D)\,2^{O(b)}$ time and $2^{O(b)}$ space without ever forming a $2^{N_T} \times 2^{N_T}$ matrix.
The identity $\Tr(O' w(\bar{H})\Sigma w(\bar{H})) = \sum_{i, j \le D} i!\,j!\,\Tr(O'\Sigma) c_i c_j [x^i y^j]Z(x, y)$ then gives \cref{eq:lattice-connected-time}.
\end{proof}

\begin{proof}[Proof of \cref{thm:lattice-poly}]
Given any target operator error $0 < \zeta_* \le M$, partition $\mathbb{Z}^\nu$ into cubes of side $s = \lceil 3\nu R_0 M/\zeta_*\rceil \ge \lceil R_0\rceil$.
Averaging over all $s^\nu$ grid shifts cuts each support $V_j$ with probability at most $\nu R_0/s$, so selecting the shift minimizing $\sum_{j\text{ cut}} p_j M$ leaves cut weight at most $\zeta_*/3$.
Let $h \le n$ be the number of occupied blocks $C$, each of size at most $b = s^\nu$, and put $\tau = \zeta_*/(3h)$.
On each block sum $H_C$, we apply $O(4^b(b + \log(M/\tau)))$ max-pivot Jacobi plane rotations approximated by stereographic rational points on $S^3 \subset SU(2)$ to reduce the off-diagonal Frobenius norm below $\tau/2$ in $\poly(\ell_{\mathrm{in}}, n, s, 2^b)$ time and space.
Rounding the resulting diagonal entries to $\tau\mathbb{Z}$ gives an exact rational unitary $V_C$ and diagonal matrix $D_C$ with entries in $\tau\mathbb{Z}$ such that $\widetilde{H}_C = V_C D_C V_C^\dagger$ obeys $\|\widetilde{H}_C - H_C\| < 2\tau$ and $\widetilde{H} = \sum_C \widetilde{H}_C$ obeys $\|\widetilde{H} - H\| < \zeta_*$.

\smallskip\noindent\textit{Part~(a) and ordered levels.}
In part~(a), set $\zeta_* = \varepsilon M/16$.
Tensoring a ground vector of each $\widetilde{H}_C$ forms a block-product pure state $|\phi\rangle$ of energy $U = \langle\phi|H|\phi\rangle$ and ground bracket $[E_0(\widetilde{H}) - \zeta_*, U]$ of width at most $2\zeta_*$.
Compute rational $u_0 \in [n\ln 2/\beta, n\ln 2/\beta + \zeta_*/4]$~\cite{Brent76}.
If $u_0 \le 5\zeta_*/4$, subtracting $u_0$ from the lower endpoint brackets $F_\beta(H)$ within $4\zeta_* < \varepsilon M$ by \cref{lem:shared-thermo}(a), with $|\phi\rangle\langle\phi|$ satisfying \cref{eq:deterministic-equilibrium-norm}.
If $u_0 > 5\zeta_*/4$, rounding each shifted block Boltzmann weight $e^{-\beta(D_{C, i} - E_0(\widetilde{H}_C))}$ within $e^{\pm\beta\zeta_*/(2h)}$~\cite{Brent76} prepares the exact block-product Gibbs state of an effective Hamiltonian within $3\zeta_*/2$ of $H$, and rounding its free energy within $\zeta_*/2$~\cite{Brent76} satisfies \crefrange{eq:deterministic-equilibrium-bracket}{eq:deterministic-equilibrium-norm} by \cref{lem:shared-thermo}(b).
For ordered levels in part~(b), setting $\zeta_* = \Delta M/4$ and convolving the block tick histograms across $O(h M/\zeta_*)$ ticks determines all $2^n$ ordered levels of $\widetilde{H}$ exactly and hence those of $H$ within $\Delta M/4$ by \cref{lem:shared-matrix-ineq}(a), with coarsening to $\Delta M/6$ giving $O(1/\Delta)$ distinct levels and simultaneous counts at half tolerance.

\smallskip\noindent\textit{Energy-window states.}
Set $J = (\mathcal{I}/M) \cap [-1, 1]$, returning zero if $J = \varnothing$.
If $b_\varepsilon < b_0 + D\log(e b_0)$, construct $\widetilde{H}$ at the largest power of two $\zeta_* \le \Delta M\sqrt{\varepsilon}/4$ and return zero when $R = N_{\widetilde{H}}(\mathcal{I}^{+\zeta_*}) = 0$.
When $R > 0$, every eigenstate of $\widetilde{H}$ in $\mathcal{I}^{+\zeta_*}$ has residual norm at most $\zeta_*$ under $H - \widetilde{H}$ and leaks weight at most $\zeta_*^2/(\Delta M - \zeta_*)^2 \le \varepsilon$ outside $\mathcal{I}_\Delta$, so the uniform mixture over those $R \ge N_H(\mathcal{I})$ block-product eigenstates satisfies \cref{eq:window-flat-state} in $\poly(\ell_{\mathrm{in}}, \ell_O, n, \Delta^{-1}, d_w)\,2^{O(b_\varepsilon)}$ time and space.

Otherwise $b_0 + D\log(e b_0) \le b_\varepsilon$, and we construct $\widetilde{H}$ on coarse blocks at $\zeta_* = \Delta M/32$, so $\|\bar{H} - \widetilde{H}/M\| \le \Delta/32$.
Let $\widetilde{P} = \mathbf{1}_{M J^{+\Delta/4}}(\widetilde{H})$ have rank $R$.
Each block tick $m_{C, j} = (D_{C, j} - E_0(\widetilde{H}_C))/\tau \ge 0$ is at most $2\|H_C\|/\tau + 4$, and $\sum_C \|H_C\| \le M$ bounds the degree of $\Sigma(z) = \bigotimes_C V_C\mathrm{diag}(z^{m_{C, j}})V_C^\dagger$ by $2M/\tau + 4h = O(n/\Delta)$.
Interpolating $\Tr(O w(\bar{H})\Sigma(z) w(\bar{H}))$ across $O(n/\Delta)$ integer nodes via \cref{lem:lattice-connected-readout} and summing the coefficients whose total energy $\sum_C E_0(\widetilde{H}_C) + \tau v$ lies in $M J^{+\Delta/4}$ evaluates $\Tr(O w(\bar{H})\widetilde{P} w(\bar{H}))$ alongside $\Tr(O w(\bar{H})^2)$ at $\Sigma = I$.
Take $\kappa$ from \cref{lem:window-entropy-gain} at $r = \Delta/8$, put $a = 2^{-\lceil 3/\kappa\rceil}$ and build $0 \le w \le 1$ of degree $\Theta(D)$ via \cref{lem:window-filter}(b) on passband $J_0 = J^{+\Delta/2} \cap [-1, 1]$ with gap $\Delta/2$ and stopband error $\xi \le \varepsilon a/8$.
Test each $Q \in \{I, \widetilde{P}\}$ of positive rank against $t_Q = \Tr(w(\bar{H}) Q w(\bar{H}))/\operatorname{rank} Q \ge a/2$ and choose an accepted state $\rho_Q = w(\bar{H}) Q w(\bar{H})/((\operatorname{rank} Q) t_Q)$ minimizing $1/((\operatorname{rank} Q) t_Q)$.
This test rejects both candidates when $N_H(\mathcal{I}_\Delta) = 0$.
When $N_H(\mathcal{I}) > 0$, it satisfies \cref{eq:window-flat-state} via $Q = I$ if $N_H(\mathcal{I})/2^n > a$, and via $Q = \widetilde{P}$ if $0 < N_H(\mathcal{I})/2^n \le a$, where \cref{lem:window-entropy-gain} gives $R \ge 2 N_H(\mathcal{I})$ and Chebyshev leakage bounds $1 - t_{\widetilde{P}} \le 1/64 + 2\xi$.
\end{proof}

\section{Fermionic systems and conserved symmetry sectors}\label{sec:fermions-sectors}

Fermionic exchange signs and conserved symmetry projectors modify different parts of a Gram trace, and neither requires bounded vertex degree or spatial locality.
In \cref{sec:fermion-sign-proof}, fermionic anticommutation attaches a minus sign whenever two distinct Majorana operators cross, which we track in $O(\ell)$ binary wires on a two-dimensional inversion grid independently of mode ordering.
In \cref{sec:symmetry-sector-proof}, restricting to a conserved symmetry sector replaces the input $B$ by $PBP$ for the sector projector $P$, which we expand into product operators via fugacity or group interpolation so that untouched spins or modes still factor out as scalars.

\subsection{Fermionic Hamiltonians}
\label{sec:fermion-sign-proof}

Under a direct Jordan--Wigner mapping on $n$ ordered modes, a single hopping gate between modes $1$ and $n$ carries a Pauli-$Z$ string across all $n - 2$ intervening modes, turning a product of $\ell$ local gates into a network of $\Omega(n\ell)$ wires.
To eliminate these long strings, we expand a product of $\ell$ gates of locality at most $k$ into at most $2k\ell$ Majorana slots and sort the active slots stably by mode index.
Arrange the original slot positions into $\lceil\sqrt{2k\ell}\rceil$ time rows from top to bottom and their mode-sorted ranks into $\lceil\sqrt{2k\ell}\rceil$ mode columns from left to right.
Whenever a gate in row $r$ activates a mode column $c$, its exchange sign against all earlier gates on higher-numbered modes counts the active slots lying strictly above row $r$ and strictly to the right of column $c$.
Passing one binary parity wire per column downward from row to row accumulates all such upper-right occupations with $O(\ell)$ binary wires and maximum vertex degree $O(\sqrt{\ell})$, independently of $n$ and of how the modes are numbered.

For mode $j \in [n]$, let $a_j$ and $a_j^\dagger$ be the fermionic annihilation and creation operators, and define the number operator $\mathsf{N} = \sum_{j=1}^n a_j^\dagger a_j$ and fermion-parity operator $\mathcal{P} = (-1)^{\mathsf{N}}$.
An operator is called \emph{parity-even} if it commutes with $\mathcal{P}$.
Define the Hermitian Majorana operators $\gamma_{2j - 1} = a_j + a_j^\dagger$ and $\gamma_{2j} = -i(a_j - a_j^\dagger)$, which satisfy $\gamma_\mu^2 = I$, $\gamma_\mu\gamma_\nu = -\gamma_\nu\gamma_\mu$ for $\mu \ne \nu$ and $\gamma_{2j - 1}\gamma_{2j} = i(I - 2 a_j^\dagger a_j)$.

\begin{theorem}[Linear-size tensor networks for fermionic operator products]
\label{thm:fermions}
Fix $\ell \ge 1$ and let $B = \bigotimes_{j=1}^n B_j$ be an occupation-basis product operator on $n$ ordered fermionic modes.
\begin{enumerate}
\item[(a)] For any product $W = A_1\cdots A_\ell$ of $\ell$ operators each acting on at most $k$ modes without parity restriction, $\Tr(B W)$ admits a bipartite Boolean tensor network of $O(\ell)$ edges and maximum degree $O(\sqrt{\ell})$ that contracts via \cref{prop:arith-exact} in deterministic time $\poly(\ell_{\mathrm{in}}, \ell_B, n, \ell)\,2^{O(\ell/\sqrt{\log \ell})}$ and space $\poly(\ell_{\mathrm{in}}, \ell_B, n, \ell)$.
\item[(b)] Let $W_1$ and $W_2$ be products of at most $\ell$ local operators of mode locality at most $k$, and let $O$ be either an arbitrary $k$-mode observable or an occupation-basis product operator $\bigotimes_{j=1}^n O_j$.
Then $\Tr(O W_1 B W_2^\dagger)$ contracts deterministically in $\poly(\ell_{\mathrm{in}}, \ell_B, \ell_O, n, \ell)\,2^{O(\ell/\sqrt{\log \ell})}$ time and $\poly(\ell_{\mathrm{in}}, \ell_B, \ell_O, n, \ell)$ space, and the same bounds hold for computing all coefficients when the local gates are polynomials of polynomial degree in $O(1)$ variables.
\end{enumerate}
All bounds are independent of mode ordering.
\end{theorem}

\begin{proof}
In part~(a), let $V_t \subseteq [n]$ of size $1 \le |V_t| \le k$ be the mode support of $A_t$, after absorbing any scalar factor into an adjacent gate.
On $V_t$, the ordered Majorana monomials $M_y = \prod_{j \in V_t}\gamma_{2j - 1}^{y_{2j - 1}}\gamma_{2j}^{y_{2j}}$ for $y \in \{0, 1\}^{2|V_t|}$ satisfy $\Tr_{V_t}(M_y^\dagger M_{y'}) = 2^{|V_t|}\delta_{y, y'}$ and write $A_t = \sum_y g_t(y) M_y$ with $g_t(y) = 2^{-|V_t|}\Tr_{V_t}(M_y^\dagger A_t)$.
Concatenating these local bit strings across $t = 1, \dots, \ell$ forms $N = 2\sum_{t=1}^\ell |V_t| \le 2k\ell$ Majorana slots with mode indices $\mu_1, \dots, \mu_N \in [2n]$ and binary activation string $x \in \{0, 1\}^N$.
Sort the slots stably by $(\mu_j, j)$ and write $\pi_j \in [N]$ for the sorted rank of slot $j$.
Equal Majorana indices preserve their relative order and cancel in pairs via $\gamma_\mu^2 = I$, while each inverted pair $j < j'$ with $\pi_j > \pi_{j'}$ exchanges distinct Majoranas and contributes a minus sign.
With $\oplus$ denoting addition modulo $2$ and $p_\mu = \bigoplus_{j : \mu_j = \mu} x_j$,
\begin{align}
\prod_{j=1}^{N}\gamma_{\mu_j}^{x_j} &= (-1)^{Q(x)}\prod_{\mu=1}^{2n}\gamma_\mu^{p_\mu}, \qquad
Q(x) = \sum_{\substack{1 \le j < j' \le N \\ \pi_j > \pi_{j'}}} x_j x_{j'} \pmod{2}.
\end{align}

\smallskip\noindent\textit{Two-dimensional inversion grid.}
Put $w = \lceil\sqrt{N}\rceil$ and assign slot $j \in [N]$ to row $r(j) = \lfloor(j - 1)/w\rfloor$ and column $c(j) = \lfloor(\pi_j - 1)/w\rfloor$.
Every inverted pair $(j, j')$ lies either in the same row, in the same column across distinct rows or in distinct rows and columns with $r(j) < r(j')$ and $c(j) > c(j')$.
Let $Q_r^{\mathrm{row}}(x)$ sum within-row inversions in row $r$ modulo $2$ and let $Q_c^{\mathrm{col}}(x)$ sum within-column cross-row inversions in column $c$ modulo $2$, with upper-right carry bits $b_{r, c} = \bigoplus_{j : r(j) < r,\, c(j) > c} x_j$ initialized at $b_{0, c} = 0$ and updated by $b_{r + 1, c} = b_{r, c} \oplus \bigoplus_{j : r(j) = r,\, c(j) > c} x_j$.
Then
\begin{align}
Q(x) &\equiv \sum_{r=0}^{w - 1}\left(Q_r^{\mathrm{row}}(x) + \sum_{j : r(j) = r} x_j b_{r, c(j)}\right) + \sum_{c=0}^{w - 1} Q_c^{\mathrm{col}}(x) \pmod{2}.
\end{align}
The $w(w + 1)$ binary wires $b_{r, c}$ factor $(-1)^{Q(x)}$ into $w$ row tensors of degree at most $3w$ that enforce the carry update and emit $(-1)^{Q_r^{\mathrm{row}}(x) + \sum_{j : r(j) = r} x_j b_{r, c(j)}}$, together with $w$ column tensors of degree at most $w$ emitting $(-1)^{Q_c^{\mathrm{col}}(x)}$.
Binary parity trees for the occupations $p_\mu$ bring the total wire count to $O(N + w^2) = O(\ell)$ at maximum degree $O(\sqrt{\ell})$.

\smallskip\noindent\textit{Mode factorization and two-sided traces.}
Let $S \subseteq [n]$ of size $|S| \le k\ell$ collect all modes touched by $W$.
In the Jordan--Wigner representation on $[n]$, all Pauli-$Z$ strings from modes $j' > j$ combine into a single running parity $t_j$,
\begin{align}
\prod_{\mu=1}^{2n} \gamma_\mu^{p_\mu} &= \bigotimes_{j=1}^n X_j^{p_{2j - 1}} Y_j^{p_{2j}} Z_j^{t_j}, \qquad t_j = \bigoplus_{j' > j}(p_{2j' - 1} \oplus p_{2j'}).
\end{align}
A right-to-left parity chain of $O(|S|)$ wires tracks $t_j$ across $S$, while each maximal untouched interval $R \subseteq [n] \setminus S$ shares one constant parity $t_j = t \in \{0, 1\}$ and contributes the precomputed scalar $\prod_{j \in R}\Tr(B_j Z^t)$.
One edge subdivision satisfies \cref{eq:btn-access-bounds} at scale $s = \Theta(\ell)$ because $\sqrt{\ell} = O(\ell^{9/10})$, and \cref{prop:arith-exact} proves part~(a).

In part~(b), if $O$ acts on at most $k$ modes, $W_2^\dagger O W_1$ is a single product of at most $2\ell + 1$ local operators, so $\Tr(B W_2^\dagger O W_1)$ reduces directly to part~(a).
If $O = \bigotimes_{j=1}^n O_j$ is an occupation-basis product, attach separate inversion grids and running-parity chains to $W_1$ and $W_2^\dagger$ across the union $S$ of their touched modes, where $|S| \le 2k\ell$.
Each touched mode $j \in S$ contracts its two local Jordan--Wigner operators $L_j^{(1)}$ and $L_j^{(2)}$ into $\Tr(O_j L_j^{(1)} B_j L_j^{(2)})$, while each untouched interval $R \subseteq [n] \setminus S$ contributes $\prod_{j \in R}\Tr(O_j Z^{t_1} B_j Z^{t_2})$ conditioned on the two constant parities $t_1, t_2 \in \{0, 1\}$, keeping $O(\ell)$ edges and degree $O(\sqrt{\ell})$ for \cref{prop:arith-exact}.
\end{proof}

\begin{corollary}[Equilibrium algorithms for parity-conserving fermions]
\label{cor:fermions-equilibrium}
Let $H = \sum_{j=1}^m h_j$ be a parity-conserving Hermitian fermionic Hamiltonian on $n$ ordered modes obeying $[H, \mathcal{P}] = 0$, allowing pairing interactions, where each $h_j$ acts on at most $k$ modes under the normalization of \cref{eq:norm-proxy}.
Let $B = \bigotimes_{j=1}^n B_j$ be an occupation-basis product input, and let $O$ be an arbitrary $k$-mode observable or an occupation-basis product operator.
\begin{enumerate}
\item[(a)] For $\beta > 0$ and $\varepsilon, \delta \in (0, 1/2)$, a randomized algorithm computes $\widetilde{A}_\beta$ and $\widehat{Z}$ satisfying \cref{eq:thm-gibbs-accuracy}, together with expectations of $O$ and precision-$b$ occupation-basis samples, within the resource bounds of \cref{eq:thm-gibbs-resources}.
\item[(b)] For $\varepsilon \in (0, 1)$, a deterministic algorithm computes the ground-state bracket and occupation-column pure state of \cref{thm:uniform-classical}, including expectations of $O$ and precision-$b$ sampling, within the same asymptotic resources, as do the randomized ground-state and free-energy estimators of \cref{prop:random-filter-energy,prop:scalar-free-energy}.
\end{enumerate}
In all cases, the thermal state at $B = I$ and every occupation-column pure state commute with $\mathcal{P}$, and all bounds are independent of mode ordering.
\end{corollary}

\begin{proof}
Because $[H, \mathcal{P}] = 0$ and factors of $\mathcal{P}$ outside $V_j$ cancel in $\mathcal{P} h_j \mathcal{P}$, replacing each $h_j$ by its parity-even part $\widetilde{h}_j = \tfrac{1}{2}(h_j + \mathcal{P}_{V_j} h_j \mathcal{P}_{V_j})$ on $V_j$ preserves $\sum_{j=1}^m \widetilde{h}_j = H$ with $\|\widetilde{h}_j\| \le \|h_j\|$.
Every product $W$ formed in \cref{thm:gibbs-readout,thm:uniform-classical,prop:random-filter-energy,prop:scalar-free-energy} then consists of parity-even $k$-mode gates, so the resulting thermal and column states commute with $\mathcal{P}$, and \cref{thm:fermions}(b) evaluates all required rational and bivariate-polynomial Gram traces in \cref{prop:readout-guarantees,lem:filter-contraction}.
\end{proof}

Combining the Majorana sign network with Clifford hypercontractivity also completes the fermionic Fock-space statement announced in \cref{thm:shrinking-all-ranks}.

\begin{corollary}[Ordered spectrum on full fermionic Fock space]
\label{cor:fermion-shrinking-ranks}
Let $H = \sum_{j=1}^m h_j$ be an arbitrary Hermitian $k$-mode fermionic Hamiltonian on $n$ modes under \cref{eq:norm-proxy}, let $\Delta \in (0, 1]$ satisfy $\Delta^{-1} = o((\log n)^{1/4})$ and let $\delta \in (0, 1/2)$.
With probability at least $1 - \delta$, a randomized algorithm resolves all $2^n$ ordered eigenvalues on Fock space within \cref{eq:ordered-energy-resolution}, and at half tolerance satisfies \cref{eq:entropic-window-count} simultaneously for all closed bounded intervals, within the time and space bounds of \cref{eq:shrinking-all-ranks-time}.
\end{corollary}

\begin{proof}
Conjugation by the unitary $\mathcal{P}\gamma_\mu$ flips $\gamma_\mu \mapsto -\gamma_\mu$ while leaving every $\gamma_\nu$ with $\nu \ne \mu$ fixed, so the $2n$ Majorana flip maps commute.
Independent flips applied with probability $(1 - \theta)/2$ scale degree-$d$ Majorana monomials by $\theta^d$ and perturb a $k$-mode term with probability at most $k(1 - \theta)$.
At $\theta = 1 - r/(4k)$ we have $\bbE\|[\bar{H}, U]\| \le r/2$, and Clifford hypercontractivity~\cite[Theorem~4]{CarlenLieb93} establishes \cref{eq:window-local-disturbance,eq:window-scarcity-gain} on Fock space.
In \cref{lem:smoothed-cdf}, averaging the four sign actions on each light mode $v \notin A$ projects onto the Clifford subalgebra $\mathrm{Cl}_{2|A|}(\mathbb{C}) \cong M_{2^{|A|}}(\mathbb{C})$ with multiplicity $2^{n - |A|}$, where balanced recursion over Majorana monomials of degree at most $2k d_f$ builds $\widetilde{W}_A$ and Gaussian elimination extracts $\widehat{p}(c)$.
Finally, in each stage factor $I + (i\omega\gamma/L_0)\bar{h}_{w_v}$ of \cref{cor:relative-window}, the selector bit $b_v \in \{0, 1\}$ gates all $2|V_{w_v}|$ Majorana slot bits of step $v$ to $0$ whenever $b_v = 0$ and feeds $b_v$ into the binary adder tree for $\bbE_\omega[(i\omega)^j]$, forming a single network of $O(r m_f d)$ wires and degree $O(\sqrt{r m_f d})$ contracted by \cref{thm:fermions} within \cref{eq:shrinking-all-ranks-time}.
\end{proof}

\paragraph{Bounded-degree and high-temperature fermionic extensions.}
Parity-even operators on disjoint mode sets commute, and nested commutators of parity-even operators remain parity-even on the union of their supports.
Using \cref{thm:fermions}(b) in place of \cref{cor:product-gram-contraction} therefore extends \cref{thm:bounded-degree,thm:response-curve} directly to parity-conserving $k$-mode Hamiltonians without any spatial treewidth or mode-ordering constraint, while balanced recursion over ordered Majorana monomials of degree at most $2k d_T$ evaluates $\widehat{Z}$ and pairwise Gram traces $G(\widetilde{A}_\beta, B; O)$ to extend \cref{thm:deterministic-gibbs}(b) to general $k$-mode Hamiltonians.

\subsection{Conserved symmetry sectors}\label{sec:symmetry-sector-proof}

Restricting from the full $2^n$-dimensional space to a conserved symmetry sector inserts a global projector $P$ of rank $d_P$ across all $n$ spins or modes.
Encoding $P$ as a dense tensor would couple all $n$ wires and prevent polynomial runtime in low-occupation or high-spin sectors where $d_P = \poly(n)$ and filter lengths satisfy $L = O(\log n) \ll n$.
Local Haar twirling on each support $V_j$ makes every interaction term commute individually with $P$, while representing $P$ as an integral or polynomial over single-site unitaries keeps untouched spins or modes factored into scalars at each interpolation node.

\paragraph{Local symmetry twirls.}
Suppose $H = \sum_{j=1}^m h_j$ commutes with a tensor-product unitary representation $U(g) = \bigotimes_{v=1}^n u_v(g)$ of a compact group $\mathsf{G}$ with normalized Haar measure $dg$.
With $U_S(g) = \bigotimes_{v \in S} u_v(g)$, factors outside $V_j$ cancel in $U(g) h_j U(g)^\dagger$, so the local twirls $\widetilde{h}_j = \int_{\mathsf{G}} U_{V_j}(g) h_j U_{V_j}(g)^\dagger\,dg$ act within $V_j$ and satisfy
\begin{align}
\sum_{j=1}^m \widetilde{h}_j &= H, \qquad \|\widetilde{h}_j\| \le \|h_j\|, \qquad [\widetilde{h}_j, U(g)] = 0 \quad \text{for all } g \in \mathsf{G}.
\label{eq:shared-twirl-sum}
\end{align}
For fermion parity with $\mathsf{G} = \{\pm 1\}$, we have $\widetilde{h}_j = \tfrac{1}{2}(h_j + \mathcal{P}_{V_j} h_j \mathcal{P}_{V_j})$, while for $U(1)$ charge rotations $e^{i\theta\mathsf{N}}$ the twirl $\widetilde{h}_j$ zeros out off-diagonal charge blocks on $V_j$.
For global $SU(2)$ rotations $u^{\otimes n}$ on $n$ spins, parameterizing $SU(2)$ by the unit $3$-sphere $S^3 = \{x \in \mathbb{R}^4 : \sum_{i=1}^4 x_i^2 = 1\}$ via $u(x) = x_1 I + i(x_2 X + x_3 Y + x_4 Z)$ under normalized measure $d\mu_{S^3}(x)$ gives zero on monomials with any odd exponent and, for integers $r_1, r_2, r_3, r_4 \ge 0$ with $r_0 = \sum_{i=1}^4 r_i$ and $(-1)!! = 1$,
\begin{align}
\int_{S^3} \prod_{i=1}^4 x_i^{2r_i}\,d\mu_{S^3}(x) &= \frac{\prod_{i=1}^4 (2r_i - 1)!!}{2^{r_0}(r_0 + 1)!},
\label{eq:s3-haar-moments}
\end{align}
so each $SU(2)$ local twirl is computed exactly in polynomial time from monomials of degree at most $2k$.

\begin{definition}[Symmetry-sector projectors]
\label{def:sector-projectors}
Write $\mathsf{N} = \sum_{i=1}^n (I - Z_i)/2$ on $n$ spins and $\mathsf{N} = \sum_{i=1}^n a_i^\dagger a_i$ on $n$ fermionic modes.
\begin{itemize}
\item For parity-conserving fermions, $P_\pm = \tfrac{1}{2}(I \pm \mathcal{P})$ projects onto even or odd fermion parity, of rank $d_{P_\pm} = 2^{n - 1}$.
\item For spins or number-conserving fermions and $0 \le q \le n$, $P_q$ projects onto $\mathsf{N} = q$, of rank $d_{P_q} = \binom{n}{q}$.
\item For global $SU(2)$ on $n$ spins and total spin $J \in \{0, \tfrac{1}{2}, \dots, n/2\}$ with $n - 2J \in 2\mathbb{Z}$, $S_J$ projects onto total spin $J$, of rank $d_{S_J} = \frac{(2J + 1)^2}{n/2 + J + 1}\binom{n}{n/2 - J}$.
\end{itemize}
\end{definition}

\begin{theorem}[Ground states and Gibbs states in conserved symmetry sectors]
\label{thm:symmetry-sectors}
Let $H = \sum_{j=1}^m h_j$ be a $k$-local Hamiltonian on $n$ spins or ordered fermionic modes with total interaction strength $M$ as in \cref{subsec:thermal-scope}, commuting with the symmetry representation of a sector projector $P \in \{P_\pm, P_q, S_J\}$ of rank $d_P \ge 1$, and write $E_{0, P}(H)$ for the smallest eigenvalue of $H$ on the range of $P$.
Let $B = \bigotimes_{i=1}^n B_i$ be a product input and $O$ a $k$-local or product observable, taken in the occupation basis for fermionic products.
\begin{enumerate}
\item[(a)] For $\varepsilon \in (0, 1)$, a deterministic algorithm using filter length $L = \Theta(\varepsilon^{-2}\log(2 d_P))$ outputs endpoints $\ell, U$, a cutoff operator $B_{t_*, j_*}$ with $0 \le j_* \le t_* < L$ and a string $y \in \{0, 1\}^n$ with $B_{t_*, j_*} P|y\rangle \ne 0$ such that $|\phi\rangle = B_{t_*, j_*} P|y\rangle/\|B_{t_*, j_*} P|y\rangle\|_2$ satisfies $P|\phi\rangle = |\phi\rangle$ and
\begin{align}
\ell &\le E_{0, P}(H) \le U = \langle\phi|H|\phi\rangle \le \ell + \frac{1}{8}\varepsilon M
\end{align}
in $\poly(\ell_{\mathrm{in}}, n, L)\,2^{O(L/\sqrt{\log L})}$ time and $\poly(\ell_{\mathrm{in}}, n, L)$ space.
\item[(b)] For $\beta > 0$ and $\varepsilon, \delta \in (0, 1/2)$, a randomized algorithm outputs a compact description of $\widetilde{A}_\beta$ and $\widehat{Z}_P = \|\widetilde{A}_\beta P\|_F^2 > 0$ within the resource bounds of \cref{eq:thm-gibbs-resources} such that, with probability at least $1 - \delta$, $|\widehat{Z}_P/Z_P - 1| \le \varepsilon$ for $Z_P = \Tr(P e^{-\beta H})$ and $\widetilde{\rho}_{\beta, P} = \widetilde{A}_\beta P \widetilde{A}_\beta^\dagger/\widehat{Z}_P$ lies within trace distance $\varepsilon/4$ of $\rho_{\beta, P} = P e^{-\beta H}/Z_P$.
\end{enumerate}
In both parts, evaluating $G(AP, B; O)$ for the constructed $A$ adds $\poly(\ell_B, \ell_O)$ overhead, and precision-$b$ sampling via \cref{prop:readout-guarantees}(b) adds $\poly(b)$ overhead whenever $B \succeq 0$ and $G(AP, B; I) > 0$.
All fermionic bounds for $P_\pm$ and $P_q$ are independent of mode ordering.
\end{theorem}

Because $\Tr(P) = d_P$, the ground-state filter depth scales with $\log d_P$ in place of $n$, running in deterministic polynomial time at fixed $\varepsilon$ and polynomial input size whenever $\log d_P = O(\log n\sqrt{\log\log n})$.
Cooling in part~(b) and the randomized estimators of \cref{prop:random-filter-energy,prop:scalar-free-energy} likewise replace $n\ln 2$ by $\ln d_P$ via \cref{lem:shared-thermo}(c).

\paragraph{Two-sided sector interpolation.}
For a general product input $B$, such as $\Pi_u$ during column selection or sampling, readout in sector $P$ requires $\Tr(O W_1 P B P W_2^\dagger)$, where the two projectors cannot be merged when $[B, P] \ne 0$ and $[W_2^\dagger O W_1, P] \ne 0$.
Already for the two-spin singlet projector $P = S_0$ and $O = B = |0\rangle\langle 0| \otimes I$, one has $\Tr(BPBP) = 1/4 \ne \Tr(BPB) = 1/2$.
Assigning independent fugacity or group variables to the two copies of $P$ turns both insertions into product operators at each grid point.

\begin{proposition}[Gram traces in conserved symmetry sectors]
\label{prop:sector-boundary-interp}
Fix $r \ge 1$ and $P \in \{P_\pm, P_q, S_J\}$, and let $W_1, W_2$ be products of at most $r$ operators of locality at most $k$, taken parity-even on fermions.
For any product input $B = \bigotimes_{i=1}^n B_i$ and any $k$-local or product observable $O$, taken in the occupation basis for fermionic products, the sector trace
\begin{align}
\Tr(O W_1 P B P W_2^\dagger)
\label{eq:sector-gram-primitive}
\end{align}
is computable deterministically in $\poly(\ell_{\mathrm{in}}, \ell_O, \ell_B, n, r)\,2^{O(r/\sqrt{\log r})}$ time and $\poly(\ell_{\mathrm{in}}, \ell_O, \ell_B, n, r)$ space.
For $k$-local penalties commuting with $P$, taken parity-even on fermions, and $0 \le j \le t < L$, the projected filter traces $G(B_{t, j} P, B; O)$ and $\Tr(O \Omega_{t, P})$ for $\Omega_{t, P} = \sum_{j=0}^{t - 1} s q^j B_{t, j} P B_{t, j}^\dagger + q^t P$ evaluate within the same bounds with $L$ replacing $r$.
\end{proposition}

\begin{proof}
Let $S \subseteq [n]$ of size $a = |S| = O(r)$ collect the supports of all local gates in $W_1$ and $W_2$, together with $\supp(O)$ when $O$ is $k$-local.
Whenever $[B, P] = 0$ or $[W_2^\dagger O W_1, P] = 0$, cyclicity and $P^2 = P$ merge the two projectors into $\Tr(P W_2^\dagger O W_1 B)$.
For $P \in \{P_\pm, P_q\}$ on fermions, $\mathcal{P} P = \pm P$ implies $\mathcal{P} P B P \mathcal{P} = P B P$, so replacing a $k$-mode $O$ by $\tfrac{1}{2}(O + \mathcal{P} O \mathcal{P})$ leaves \cref{eq:sector-gram-primitive} unchanged.

\smallskip\noindent\textit{Parity and charge sectors.}
Expanding both copies of $P_\pm = \tfrac{1}{2}(I \pm \mathcal{P})$ reduces \cref{eq:sector-gram-primitive} to at most four traces $\Tr(O W_1 \mathcal{P}^{c_1} B \mathcal{P}^{c_2} W_2^\dagger)$ with $c_1, c_2 \in \{0, 1\}$, each contracted directly by \cref{thm:fermions}(b) because $\mathcal{P} = Z^{\otimes n}$ is an occupation-basis product.
For $P_q$, setting $D(\xi) = \mathrm{diag}(1, \xi)$ writes $D(\xi)^{\otimes n} = \sum_{q'=0}^n \xi^{q'} P_{q'}$, so \cref{eq:sector-gram-primitive} is the $\xi^q (\xi')^q$ coefficient of $\Tr(O W_1 D(\xi)^{\otimes n} B D(\xi')^{\otimes n} W_2^\dagger)$, or the $\xi^q$ coefficient when merged.
On spins, \cref{eq:proof-active-trace} factors out $\prod_{v \notin S}\Tr(O_v D(\xi) B_v D(\xi'))$ and interpolates the degree-$a$ active trace on $\{0, \dots, a\}^2$ via \cref{cor:product-gram-contraction}.
On fermions, \cref{thm:fermions}(b) interpolates on $\{0, \dots, n\}^2$ in general, and on $\{0, \dots, a\}$ when the projectors merge and $B$ and $O$ are occupation-diagonal so that running parities vanish on $[n] \setminus S$.

\smallskip\noindent\textit{Total-spin sector.}
With $u(x) = x_1 I + i(x_2 X + x_3 Y + x_4 Z)$ on $S^3$ and the Chebyshev character $U_{2J}(x_1) = \sum_{h=0}^{\lfloor J\rfloor}(-1)^h\binom{2J - h}{h}(2 x_1)^{2J - 2h}$, character orthogonality on $SU(2)$ gives
\begin{align}
S_J &= (2J + 1)\int_{S^3} U_{2J}(x_1)\,u(x)^{\otimes n}\,d\mu_{S^3}(x).
\label{eq:sector-su2-char}
\end{align}
Once $\prod_{v \notin S}\Tr(O_v u(x) B_v u(x'))$ is factored out, the active trace is separately homogeneous of degree $a$ in $x$ and $x'$ and is recovered at $x_1 = x'_1 = 1$ from $(a + 1)^6$ contractions on $\{0, \dots, a\}^6$ via \cref{cor:product-gram-contraction}.
Multiplying by the untouched-spin polynomial and $(2J + 1)^2 U_{2J}(x_1) U_{2J}(x'_1)$ and integrating analytically via \cref{eq:s3-haar-moments} evaluates \cref{eq:sector-gram-primitive}.
When the projectors merge and $A = W_2^\dagger O W_1 B$ commutes with $SU(2)$, Schur's lemma writes $A$ as $I_{2J' + 1} \otimes A_{J'}$ on each spin-$J'$ isotypic subspace, where every spin-$J'$ multiplet contributes multiplicity $1$ to $P_q$ whenever $J' \ge n/2 - q$, so subtracting weight $q - 1$ from $q = n/2 - J$ reduces the trace to $a + 1$ single-fugacity contractions via
\begin{align}
\Tr(S_J A) &= (2J + 1)\Tr((P_q - P_{q - 1}) A), \qquad P_{-1} = 0.
\label{eq:su2-weyl-diff}
\end{align}
For $B_{t, j} P$ and $\Omega_{t, P}$, interpolating $(z, w) \in \{0, \dots, t\}^2$ in \cref{eq:two-var-extraction} alongside the sector variables gives the same complexity at scale $L$.
\end{proof}

\begin{proof}[Proof of \cref{thm:symmetry-sectors}]
Replace each $h_j$ by its local twirl $\widetilde{h}_j$ from \cref{eq:shared-twirl-sum}, which preserves $\sum_{j=1}^m \widetilde{h}_j = H$ and $\|\widetilde{h}_j\| \le p_j M$ while guaranteeing $[\widetilde{h}_j, P] = 0$.
In part~(a), every penalty $q_j = (I + \widetilde{h}_j/(p_j M))/2$ commutes with $P$ and maps the $d_P$-dimensional range of $P$ into itself.
On the range of $P$, the filter operators of \cref{subsec:phase-filters} become $\Omega_{t, P} = P\Omega_t P$ initialized at $\Omega_{0, P} = P$ of trace $\mathcal{N}_{0, P} = d_P$.
\Cref{lem:row-ineq} on this $d_P$-dimensional Hilbert space replaces $n\ln 2$ by $\ln d_P$ in \cref{eq:row-ineq}, so setting $d = d_P$ and $\eta = \varepsilon/64$ in \cref{eq:L-stopping} gives $L = \Theta(\varepsilon^{-2}\log(2 d_P))$.
With $\Tr(q_j\Omega_{r, P})$ evaluated via \cref{prop:sector-boundary-interp}, the $T$ price updates of \cref{prop:energy-estimation} bracket $E_{0, P}(H)$ within $\varepsilon M/8$, after which cutoff minimization and \cref{prop:readout-guarantees}(c) applied to $A = B_{t_*, j_*} P$ extract $y \in \{0, 1\}^n$ and $|\phi\rangle$ in the range of $P$.

In part~(b), form $C_j = I - (\gamma/L)\widetilde{h}_j/(p_j M)$ at $\gamma = \beta M/2$ under \cref{eq:gibbs-params}.
Since $[C_j, P] = 0$, the Poisson product $W$ satisfies $\bbE[WP] = A_\beta P = e^{-\beta H/2} P$ and $\bbE\|WP\|_F^2 \le e^{\gamma^2/L}\|A_\beta P\|_F^2 \le V\|A_\beta P\|_F^2$ by \cref{lem:product-trace-moment} restricted to the range of $P$.
Because $P_q$, $2 P_\pm$ and $2^n(n + 1)!\,S_J$ have integer entries by \cref{eq:s3-haar-moments} and $\|C_j\| \le 2$, the inner products of $\widetilde{W}P$ have polynomial-bit common denominator and cleared numerators.
By \cref{lem:finite-amplitude-estimator} applied to $WP$ and $\widetilde{W}P$ with inner products $\Real\Tr(P \widetilde{W}_1^\dagger \widetilde{W}_2 P)$ evaluated by \cref{prop:sector-boundary-interp}, the selected seed defines an unprojected batch average $\widetilde{A}$ obeying $\|\widetilde{A} P - A_\beta P\|_F \le (\varepsilon/4)\|A_\beta P\|_F$ and $\widetilde{A} P \ne 0$ with probability at least $1 - \delta$.
Setting $\widetilde{A}_\beta = \widetilde{A}$ when $\widetilde{A} P \ne 0$ and $\widetilde{A}_\beta = I$ otherwise gives both accuracy bounds via \cref{lem:amp-to-gibbs}.
\end{proof}

\paragraph{Higher-rank symmetries and lattice sectors.}
These sector projections extend directly beyond single charges and $SU(2)$.
For fixed-rank $U(1)^d$ symmetries with polynomial single-site charge spans $Q_0$, assigning one fugacity per conserved charge evaluates two-sided spin traces on $O((Q_0 a)^{2d})$ grid points, or $O((Q_0 a)^d)$ when merged.
For a compact connected semisimple Lie group of fixed rank, the Weyl character formula expresses each irreducible-sector trace of an invariant operator as the irreducible dimension times a signed sum of weight-sector traces generalizing \cref{eq:su2-weyl-diff}.
On $\mathbb{Z}^\nu$ lattices as in \cref{thm:lattice-poly}, applying the local twirl \cref{eq:shared-twirl-sum} before shifted block cutting preserves all supports and norm bounds.
Diagonalizing within each block's charge or parity sector and combining compatible block sectors by dynamic programming across total charge or parity supplies a block-product pure state at zero temperature and a mixture across compatible block tuples at positive temperature.
This extends both the equilibrium bounds and the ordered-level and fine-block window-state guarantees of \cref{thm:lattice-poly} with polynomial overhead.
For global $SU(2)$ on $\mathbb{Z}^\nu$, diagonalizing each block in an $SU(2)$-adapted basis keeps every spin multiplet at a single rounded energy tick, so convolving weight-space histograms gives the weight-$q$ counts $N_q$ at each tick and $(2J + 1)(N_q - N_{q - 1})$ at $q = n/2 - J$ with $N_{-1} = 0$ recovers the spin-$J$ multiplicities via \cref{eq:su2-weyl-diff}.

\section{Comparison and discussion}
\label{sec:methods-comparisons}

\subsection{Equilibrium and spectral algorithms}
\label{subsec:equilibrium-comparisons}

Relative error in the partition function $Z$ and additive error in the free energy $F_\beta$ probe distinct computational regimes.
An additive free-energy tolerance $\varepsilon n$, as in \cref{thm:bounded-degree}(a), allows a multiplicative factor $e^{\pm\beta\varepsilon n}$ in $Z$, while a relative error $\varepsilon \le 1/2$ in $Z$ fixes $F_\beta$ within $-\beta^{-1}\ln(1 - \varepsilon)$ independently of $n$.
Comparisons across equilibrium algorithms also depend on whether additive energy error is measured against the total interaction scale $M$ or the spin count $n$, and on any geometric or coupling assumptions.

\paragraph{Thermal equilibrium.}
On arbitrary spin graphs at $\beta M = O(n)$, both relative partition-function estimation and constant-error single-spin Gibbs expectations are \QMA{}-hard, as shown in \cref{subsec:complexity-implications}.
Matching this barrier, our polynomial-time thermal bounds in \cref{thm:gibbs-readout,thm:deterministic-gibbs} scale with $\beta M$ and require $\beta \to 0$ when $M = \Theta(n)$ without structural restrictions.
Previous imaginary-time sampling schemes that draw terms proportionally to interaction weight~\cite{PocrnicEtAl23,MartynEtAl26} analyze operator-approximation error or quantum sample complexity without bounding worst-case classical runtime and space for relative-$Z$ estimation on arbitrary graphs.
Under graph structure, additive free-energy estimation admits polynomial time at fixed $\beta$.
Bravyi et~al.~\cite{BCGW22} obtain polynomial time on dense two-local graphs, and Bergamaschi~\cite{Bergamaschi22} obtains randomized polynomial time uniformly in $\beta$ on bounded-degree two-local graphs excluding a fixed minor.
Shifted lattice cuts~\cite{BansalBravyiTerhal09,Bergamaschi22} underlie our deterministic $\mathbb{Z}^\nu$ schemes in \cref{thm:lattice-poly}, while matrix-product operators approximate one-dimensional finite-range Gibbs states to inverse-polynomial trace distance in $n^{1 + o(1)}$ time at fixed $\beta$~\cite{KuwaharaAlhambraAnshu21}.

Known general-purpose polynomial-time schemes for relative partition-function accuracy rely on tree structure, coupling decay or cluster convergence.
Deterministic cluster-expansion schemes give relative-$Z$ approximation on bounded-degree graphs at sufficiently high temperature~\cite{MannHelmuth21}, for weak stable perturbations of classical Peierls models on finite regions of $\mathbb{Z}^\nu$ with $\nu \ge 2$ under ground-state boundary conditions at low temperature~\cite{HelmuthMann23} and for bounded-degree hypergraphs with single-spin fields under exponentially small multi-spin perturbations in $\beta$~\cite{MannWaite26}.
On redundancy-free Pauli Hamiltonians of anticommutation degree $d$ at small dimensionless coupling, Hastings and Schmidhuber~\cite{HS26} estimate $\ln(Z/2^n)$ within additive error $\varepsilon$ in quasipolynomial or polynomial time depending on $\log d$.
High-temperature Pauli Gibbs states themselves are approximated in polynomial time by product-state mixtures on bounded-degree graphs~\cite{BakshiEtAl24} and on long-range models of bounded per-spin strength~\cite{PuttermanZlokapaCotler26}.
For fermions, polynomial-time thermal schemes use Gaussian mixtures at high temperature on bounded-degree Majorana graphs~\cite{RamkumarEtAl26} or under sufficiently weak even perturbations of finite-range quadratic lattice models at fixed temperature~\cite{HanZhaoLiu26}, alongside cumulant series for extensive $\ln Z$ accuracy under weak-coupling summability~\cite{ChenEtAl25}.
\Cref{cor:fermions-equilibrium} instead applies across the full extensive regime $\beta M = O(n)$ on arbitrary parity-conserving $k$-mode graphs without weak-coupling or geometric restrictions.

\paragraph{Ground-state energy.}
On general $k$-local graphs at additive error $\varepsilon M$, \cref{thm:uniform-classical} improves the $2^{O(n)}$ polynomial-space bound of Le Gall~\cite{LeGall25} and the $\poly(n)\,2^{cn}$ ($c < 1$) bound of Buhrman et~al.~\cite{BGLGST25} to $2^{O(n/\sqrt{\log n})}$ (\cref{tab:comparison}).
\Cref{thm:bounded-degree}(b) gives the bounded-degree counterpart at error $\varepsilon n$, and ref.~\cite{GLMT26} analyzes quantum ground-state energy estimation and low-energy state preparation.
On bounded-strength nearest-neighbor chains with a constant spectral gap, a polynomial-time algorithm approximates the unique ground state itself in overlap~\cite{LVV15}, while \cref{cor:treewidth} needs no spectral gap to certify the ground-energy density and a low-energy pure state on any bounded-degree, bounded-strength graph of treewidth $O(\log n)$.
For fermionic ground states, randomized estimators run in time polynomial in system size and coupling magnitude without a gap for restricted sign-structured conjugate hopping and attractive pair models~\cite{YangEtAl26}, and site-product states provide graph-dependent variational bounds on two-site models~\cite{KZE24}.
By contrast, \cref{cor:fermions-equilibrium}(b) covers general parity-conserving $k$-mode Hamiltonians in deterministic subexponential time.
Direct minimax Chebyshev filtering of $\bar{H}$ across an edge stopband of width $\Theta(\varepsilon)$ would instead require polynomial degree $\Theta(n/\sqrt{\varepsilon})$ to reach $e^{-\Theta(n)}$ suppression, and expanding all $m = \Theta(n)$ terms per multiplication would build networks of $\Theta(n^2/\sqrt{\varepsilon})$ wires where \cref{prop:arith-exact} no longer gives a subexponential bound at fixed $\varepsilon$.

On the $d$-regular expander model $H_G(h)$ of \cref{eq:main-expander}, splitting the transverse field equally across incident edges gives bond terms of norm $1 + \sqrt{1 + 4(h/d)^2} \ge 2$, attaining $2$ on the two-spin singlet at $h = 0$, and total bond norm between $dn$ and $(d + |h|)n$.
Product-state approximations~\cite{BH14} carry an $O(d^{-1/3})$ relative error bound that becomes vacuous at small fixed degree $d$, while partitioning an expander of edge expansion $\phi_E > 0$ into blocks of size at most $n/2$ necessarily severs at least $\phi_E n/2$ edges.
Conversely, when $M$ grows superlinearly in $n$, additive accuracy $\varepsilon M$ does not resolve $O(1)$ energy per spin, as seen in the all-to-all antiferromagnetic Ising model $\sum_{i < j} Z_i Z_j$ on even $n$, where $M = n(n - 1)/2$ while $|E_0| = n/2$.

\paragraph{Spectral counting and equilibrium response.}
Exact eigenstate counting at inverse-polynomial window width is \sharpP{}-hard~\cite{BFS11}.
Gaussian spectral filters are standard in quantum and tensor-network density-of-states methods~\cite{LuBanulsCirac21,YangCiracBanuls22}, and Bravyi et~al.~\cite{BCGW22} gave polynomial-time reductions between single-window counting and partition-function estimation.
In contrast to depolarizing a single low-energy density matrix~\cite{GLMT26}, \cref{lem:window-entropy-gain} widens an entire spectral projector so that \cref{thm:entropic-window} certifies integer counts across all thresholds simultaneously, resolving both spectral tails on arbitrary graphs beyond bulk-concentration bounds~\cite{Abrahamsen23}.
For bounded-degree classical Ising and fixed-alphabet Potts models with integer couplings of total magnitude $E_{\max}$, Bhattacharjee~\cite{Bhattacharjee26} computes exact level multiplicities in deterministic $2^{o(n)}\poly(n, E_{\max})$ time, while \cref{cor:relative-window,thm:shrinking-all-ranks} apply to arbitrary noncommuting quantum spin and fermionic Hamiltonians.
For equilibrium expectations and response, secant bounds apply to any concave intensive energy~\cite{Shashiashvili05}.
Alternative approaches rely on convex-program hierarchies without subexponential finite-$n$ rates~\cite{FawziFawziScalet25}, lattice Markov entropy decompositions under exponential correlation decay~\cite{ScaletEtAl25} or continuation along short gapped paths from local reference marginals~\cite{LiuPreskillHuang26}.

\subsection{Quantum circuit amplitudes and sampling}

Unlike Hamiltonian equilibrium problems, quantum circuit simulation takes an explicit gate sequence as input.
Recent tensor-crossing circuit results compute exact amplitudes of Clifford+$T$ circuits in the two-qubit gate count~\cite{Tulsyan26}, sample linear-size circuits over fixed algebraic gate sets~\cite{GheorghiuGupte26} and evaluate exact amplitudes over fixed finite gate alphabets~\cite{MeichanetzidisEtAl26}.
Related classical algorithms evaluate weighted sums over Boolean assignments~\cite{Bhattacharjee26,GoenkaJhanwar26}.
Answering a question of Meichanetzidis et~al.~\cite{MeichanetzidisEtAl26}, \cref{prop:arith-exact,prop:readout-guarantees} extend subexponential amplitude estimation and basis sampling to circuits over growing families of bounded-arity gates with polynomial-time bit-computable entries and unlimited polynomially many single-qubit gates.

\begin{corollary}[Amplitudes and sampling for bounded-arity quantum circuits]
\label{cor:arbitrary-gate-amplitudes}
Let $U$ be an $n$-qubit circuit composed of $N_g$ unitary gates of arity at most $k$ together with wire permutations, and let $|\phi\rangle = \bigotimes_{i=1}^n |\phi_i\rangle$ and $|\psi\rangle = \bigotimes_{i=1}^n |\psi_i\rangle$ be product states with normalized single-qubit factors.
Assume that a deterministic evaluator computes the real and imaginary parts of every gate entry and boundary amplitude within $2^{-q}$ in $\poly(\ell_{\mathrm{in}}, q)$ time and space for any integer $q \ge 1$, and let $s_{\max} \ge 0$ denote the maximum number of multi-qubit gates in any connected wire component once wire permutations and single-qubit gate chains are absorbed.
For any integer $b \ge 1$, a deterministic algorithm approximates $\langle\psi|U|\phi\rangle$ within additive error $2^{-b}$ in space $\poly(\ell_{\mathrm{in}}, n, N_g, b)$ and time
\begin{align}
\poly(\ell_{\mathrm{in}}, n, N_g, b)\,2^{O(s_{\max}/\sqrt{\log(s_{\max} + 2)})}.
\end{align}
Furthermore, \cref{prop:readout-guarantees}(a) evaluates expectations of $k$-local or product observables $O$ in the rounded output state with $\poly(\ell_O)$ overhead, and \cref{prop:readout-guarantees}(b) samples the output computational-basis distribution within total variation distance $2^{-b}$.
For polynomial $\ell_{\mathrm{in}}, b, N_g$, this runtime is subexponential whenever $s_{\max} = o(n\sqrt{\log n})$ and polynomial whenever $s_{\max} = O(\log n\sqrt{\log\log n})$, regardless of the number of single-qubit gates.
\end{corollary}

\begin{proof}
Track wire permutations by relabeling qubit indices, absorb any global phase into one single-qubit factor and set $q = b + \lceil\log(N_g + 2n)\rceil + k + 4$.
Approximate every real and imaginary entry of each gate and boundary ket within $2^{-(q + 1)}$ and round to $2^{-q}\mathbb{Z}$.
The resulting operator-norm errors $\zeta_j$ sum across all gates and boundary factors to at most $2^{-b}/4$, so the amplitude error stays below $\prod_j(1 + \zeta_j) - 1 \le 2^{-b}$ and the output ket error stays below $2^{-b}/2$.
Maximal chains of single-qubit gates contract into an adjacent multi-qubit gate or input ket in $\poly(N_g, q)$ time and bit length, leaving any trailing single-qubit gate after the last multi-qubit gate on a wire separate during observable and marginal evaluation so that $O$ and $\Pi_u$ act on the output wires.
Expanding a $k$-local $O$ into at most $4^k$ Pauli products, both $\langle\psi|U|\phi\rangle$ and product or marginal traces $\langle\phi|U^\dagger O' U|\phi\rangle$ factor across connected wire components, where untouched single-qubit wires contribute $2 \times 2$ factors and each multi-qubit component forms a network of $O(s_{\max})$ binary wires contracted by \cref{prop:arith-exact}.
For sampling, rounding at precision $b + 1$ bounds the output ket error by $2^{-(b + 2)}$ and total variation shift by $2^{-(b + 1)}$, so \cref{prop:readout-guarantees}(b) at precision $b + 1$ keeps total variation error within $2^{-b}$.
\end{proof}

For a \textsc{QCMA} verifier on $n$ qubits whose circuit of $N_g = \poly(n)$ bounded-arity gates is generated from an input and classical witness, \cref{cor:arbitrary-gate-amplitudes} and \cref{prop:readout-guarantees}(a) evaluate the single-qubit acceptance probability within one eighth of an inverse-polynomial promise gap in deterministic polynomial time whenever $s_{\max} = O(\log n\sqrt{\log\log n})$.
This places such \textsc{QCMA} decision problems in \NP{}, and evaluates the acceptance probability of any fixed witness in deterministic $2^{O(n/\sqrt{\log n})}$ time and polynomial space whenever $s_{\max} = O(n)$.

\subsection{Complexity-theoretic implications}
\label{subsec:complexity-implications}

\paragraph{Thermal hardness at extensive interaction strength.}
Supplementary Lemma~8 of Bravyi et~al.~\cite{BCGW22} reduces \QMA{} and quantum approximate counting to relative partition-function estimation for $2$-local Hamiltonians at polynomial $\beta$ and polynomial term weights.
Given an $n$-spin instance $(H, \beta)$ and inverse-polynomial $\varepsilon \in (0, 1/2)$, adding $r = n + \lceil\beta M\rceil$ decoupled ancilla spins via $K = \beta H + \sum_{i=1}^r |1\rangle\langle 1|_i$ at inverse temperature $1$ gives total interaction strength $\Theta(n + r)$ and $Z_1(K) = (1 + e^{-1})^r Z_\beta(H)$.
Taking $q = \lceil 8/\varepsilon\rceil$ disjoint copies of $K$ raises the partition function to $Z_1(K)^q$ while scaling both spin count and total interaction strength linearly to $N = q(n + r)$, so $q$th-root extraction makes even constant-factor relative approximation of $Z$ at $\beta M = \Theta(N)$ \QMA{}-hard under polynomial-time Turing reductions.

Constant-error estimation of a single-spin Gibbs expectation at $\beta M = \Theta(N)$ is also \QMA{}-hard under polynomial-time many-one reductions.
Given a $2$-local Hamiltonian $H_0$ on $n_0$ spins of polynomial total interaction strength $M_{H_0}$ with \QMA{}-complete promise $E_0(H_0) \le a$ versus $E_0(H_0) \ge b$ separated by $b - a \ge n_0^{-c}$~\cite{BiamonteLove08}, attach a flag spin via $K_0 = |1\rangle\langle 1|_{\mathrm{flag}} \otimes \alpha(H_0 - \tfrac{1}{2}(a + b)I)$ with $\alpha = 2(n_0 + 4)/(b - a)$ at $\beta = 1$.
The flag-zero block contributes $2^{n_0}$ to $Z_1(K_0)$, while the flag-one block contributes at least $e^{n_0 + 4} > e^4 2^{n_0}$ when $E_0(H_0) \le a$ and at most $2^{n_0} e^{-(n_0 + 4)}$ when $E_0(H_0) \ge b$.
With $M_0$ denoting the total interaction strength of $K_0$, adding $n_0 + \lceil M_0\rceil$ unit-field ancilla spins produces a $3$-local Hamiltonian on $N = \poly(n_0)$ spins of total interaction strength $\Theta(N)$ whose flag occupation $\Tr(|1\rangle\langle 1|_{\mathrm{flag}}\,\rho_1)$ exceeds $3/4$ on yes instances and lies below $1/4$ on no instances.
Solving both tasks in $2^{O(N/(\log N)^{1/4})}$ time via \cref{thm:gibbs-readout} demonstrates that \QMA{}-hardness under polynomial padding does not force $2^{\Omega(N)}$ runtime in the output spin count $N$.

\paragraph{Signed counting versus nonnegative series.}
Although signed tensor crossing counts $3$-SAT assignments in subexponential time~\cite{OpenAI26,Crossing26}, polynomial-time contraction of general Gram traces would collapse \textsc{PP} to \textsc{P}, so $\text{\textsc{P}} = \text{\NP}$ is not known to suffice.
When every local tensor entry is nonnegative, as in truncated Taylor series of $\beta(M I - H)$ for stoquastic Hamiltonians at $\beta M = \poly(n)$, relative trace approximation reduces to approximate \sharpP{} counting and would run in polynomial time under $\text{\textsc{P}} = \text{\NP}$.
General Gram traces $G(W, I; I) = \Tr(W W^\dagger)$ are nonnegative globally while canceling signs internally.
Every reversible Toffoli circuit decomposes over controlled-$X$ and controlled-$\sqrt{X}^{\pm 1}$ two-qubit gates.
Adding single-qubit $Z$ together with controlled-$Z$ and the Hadamard pair $H \otimes H$ keeps every gate entry in $\tfrac{1}{2}\mathbb{Z}[i]$.
Computing any polynomial-time predicate $f(x) \in \{0, 1\}$ reversibly into one ancilla, applying $Z$ to that ancilla and uncomputing realizes $U_f|x\rangle|0^{m_{\mathrm{anc}}}\rangle = (-1)^{f(x)}|x\rangle|0^{m_{\mathrm{anc}}}\rangle$ on $n$ input qubits and $m_{\mathrm{anc}} = \poly(n)$ clean ancillas, so setting $\Pi_{\mathrm{in}} = |+\rangle\langle +|^{\otimes n} \otimes |0\rangle\langle 0|^{\otimes m_{\mathrm{anc}}}$ and $W = \Pi_{\mathrm{in}} U_f \Pi_{\mathrm{in}}$ gives
\begin{align}
G(W, I; I) &= 4^{-n}\left(\sum_{x \in \{0, 1\}^n} (-1)^{f(x)}\right)^2.
\label{eq:gapp-gram-square}
\end{align}
Deciding $G(W, I; I) > 0$ is \textsc{coC}$_{=}$\textsc{P}-complete.
Replacing $Z$ by controlled-$Z$ from an extra $|+\rangle$ branch qubit shifts the normalized sum into $[0, 2]$, so deciding $G(W, I; I) > 1/4$ is \textsc{PP}-complete.
Preparing $2n + 2$ branch qubits via $H \otimes H$ forms $16^{-n}(\sum_x(-1)^{f(x)} - t)^2$ for any integer $t \in [-2^n, 2^n]$.
Comparing squared distances to interval endpoints across $O(n)$ adaptive steps makes constant-factor multiplicative approximation of $G(W, I; I)$ \sharpP{}-hard under Turing reductions, so polynomial-time evaluation of \cref{prop:arith-exact} would imply $\text{\textsc{P}} = \text{\textsc{PP}}$.

\paragraph{Conditional derandomization and contraction exponents.}
In \cref{thm:gibbs-readout} at $\beta M = O(n)$ and inverse-polynomial $\varepsilon$, \cref{lem:finite-amplitude-estimator} generates every candidate batch $\widetilde{A}_b$ from $O(s + \log N) = \poly(n)$ seed bits.
Under $\text{\textsc{P}} = \text{\NP}$, approximate seed counting of neighbours $b'$ obeying the Gram-trace test $\|\widetilde{A}_b - \widetilde{A}_{b'}\|_F \le (\varepsilon/4)\|\widetilde{A}_b\|_F$ derandomizes relative-$Z$ and Gibbs-state estimation to deterministic $2^{O(n/(\log n)^{1/4})}$ time.
If, independently, $O(s)$-wire Boolean networks obeying \cref{eq:btn-access-bounds} contract deterministically in $2^{O(s^\gamma)}$ time and polynomial space for some $0 < \gamma < 1$~\cite{WuWang26}, the exponential factor improves to $2^{O((n/\varepsilon^2)^\gamma)}$ in \cref{thm:uniform-classical} and to $2^{O(n^\gamma)}$ uniformly in $\beta$ at fixed $k$ and $\varepsilon$ in \cref{thm:deterministic-equilibrium}.
Rebalancing $L = \Theta((\beta M)^{2/(1 + \gamma)})$ likewise improves \cref{thm:gibbs-readout} to $2^{O((\beta M)^{2\gamma/(1 + \gamma)})}$, which remains subexponential throughout $\beta M = O(n)$ for every $\gamma < 1$.

\paragraph{Shrinking promise gaps, succinct states and quantum PCP blowup.}
On polynomial-size inputs, deciding $E_0(H) \le a$ versus $E_0(H) \ge b$ remains in deterministic $2^{o(n)}$ time and polynomial space whenever $(b - a)/M = \omega((\log n)^{-1/4})$ on arbitrary graphs via \cref{thm:uniform-classical}, and down to $(b - a)/n \ge (\ln n)^{-1/2} e^{a_0\sqrt{\ln\ln n}}$ for any fixed $a_0 > \sqrt{\ln(25/3)}$ at bounded degree via \cref{thm:bounded-degree}(b).
Although \cref{thm:uniform-classical} specifies a pure state $|\phi\rangle = B_{t_*, j_*}|y\rangle/\|B_{t_*, j_*}|y\rangle\|_2$ of energy at most $E_0(H) + \varepsilon M$ in $O(L\log(m + 1) + n)$ classical bits, this witness neither supplies a shallow quantum circuit nor places constant-gap $k$-local Hamiltonians in \NP{} or \textsc{QCMA}.
Postselecting $B_{t_*, j_*}|y\rangle$ can have exponentially small success probability, as already $B_{n, 0} = |+\rangle\langle +|^{\otimes n}$ at $Q^{(i)} = |-\rangle\langle -|_i$ has $\|B_{n, 0}|y\rangle\|_2^2 = 2^{-n}$, and evaluating $\langle\phi|H|\phi\rangle$ classically takes $2^{O(n/\sqrt{\log n})}$ time.

Finally, suppose deciding $E_0(H_0) \le a_0$ versus $E_0(H_0) \ge b_0$ for $k_0$-local Hamiltonians on $n_0$ spins with $O(n_0)$ unit-bounded polynomial-bit terms and inverse-polynomial gap $b_0 - a_0 \ge n_0^{-c}$ requires $2^{\Omega(n_0)}$ deterministic time, or $2^{\Omega(n_0)}$ bounded-error quantum time when considering quantum reductions.
Composing any polynomial-time promise-preserving deterministic or quantum reduction to $N$-spin $k$-local Hamiltonians of additive promise gap $b - a \ge \varepsilon_0 M$ for fixed $\varepsilon_0 > 0$~\cite{QPCP13} with \cref{thm:uniform-classical}, executed reversibly in the quantum case, solves the source instance in $\poly(n_0)\,2^{O(N/\sqrt{\log N})}$ time.
Under the corresponding $2^{\Omega(n_0)}$ hypothesis, this rules out any such reduction with $N = o(n_0\sqrt{\log n_0})$, including any linear-size quantum PCP reduction $N = O(n_0)$, while leaving superlinear reductions $N = \Omega(n_0\sqrt{\log n_0})$ open.
Recent size-preserving reductions~\cite{ChiaEtAl26}, based on SETH and QSETH hypotheses since refuted in ref.~\cite{OpenAI26}, instead target $3$-local Hamiltonians with polynomial term weights at constant absolute gap or relative-$Z$ estimation at unbounded $\beta M$, outside both parameter regimes studied here.

\section{Numerical experiments}
\label{sec:numerical-examples}

\subsection{Random cubic graphs}
\label{subsec:numerical-graphs}

The numerical benchmarks for $H_G(h)$ in \cref{eq:main-expander} use one $3$-regular graph $G_n$ at each system size $n$.
For each $n$, we sampled random pairings of $3n$ half-edges and took the first simple connected graph of girth at least five whose adjacency spectrum $3 = \lambda_1 > \lambda_2 \ge \dots \ge \lambda_n$ obeys the Ramanujan bound $\max(\lambda_2, |\lambda_n|) \le 2\sqrt{2}$.
The bound on $|\lambda_n|$ certifies nonbipartiteness, while $\lambda_2 \le 2\sqrt{2}$ certifies edge expansion at least $(3 - \lambda_2)/2$ on all vertex subsets of size at most $n/2$.
The graph $G_{10}$ is the Petersen graph, which has $\lambda_2 = 1.000$ and exact edge expansion $1$.
Every larger graph $G_n$ for $n \ge 12$ has a Hamiltonian cycle, and numbering the vertices $0, \dots, n - 1$ along that cycle joins each vertex $i$ to $i \pm 1 \bmod n$ and to $i + c_i \bmod n$, with spectral parameters and chord offsets $c_0, \dots, c_{n-1}$ recorded in Supplementary~\cref{tab:cubic-graphs}.

\begin{table*}[!htbp]
\centering
\fontsize{7.8}{9.6}\selectfont
\setlength{\tabcolsep}{4pt}
\caption{\textbf{Random cubic Ramanujan graphs $G_n$ for $n \ge 12$ used in the numerical benchmarks.}
Vertices $0, \dots, n - 1$ lie along a Hamiltonian cycle with chords $(i,\, i + c_i \bmod n)$, $\lambda_2$ is the second adjacency eigenvalue and exact edge expansions for $n = 12, 14, 16$ are $1, 5/7, 5/7$.}
\label{tab:cubic-graphs}
\begin{tabularx}{\textwidth}{@{}ll>{\raggedright\arraybackslash}X@{}}
\toprule
Graph & $\lambda_2$ & Chord offsets $(c_0, \dots, c_{n-1})$ \\
\midrule
$G_{12}$ & $1.532$ & $5$, $6$, $-5$, $-4$, $4$, $-5$, $4$, $6$, $-4$, $5$, $-4$, $4$ \\
$G_{14}$ & $1.864$ & $-4$, $6$, $-4$, $5$, $-5$, $4$, $5$, $-6$, $-5$, $-4$, $4$, $-5$, $4$, $5$ \\
$G_{16}$ & $2.051$ & $-7$, $-4$, $5$, $8$, $4$, $7$, $-7$, $-5$, $-4$, $7$, $4$, $8$, $-7$, $4$, $-4$, $7$ \\
$G_{24}$ & $2.378$ & $9$, $4$, $-8$, $4$, $-7$, $-4$, $8$, $-4$, $9$, $-9$, $12$, $5$, $8$, $10$, $-8$, $4$, $-5$, $-9$, $8$, $-4$, $-8$, $7$, $12$, $-10$ \\
$G_{32}$ & $\le 2.733$ & $9$, $-5$, $14$, $5$, $-5$, $13$, $4$, $-14$, $-5$, $-9$, $-4$, $6$, $8$, $-15$, $13$, $8$, $-14$, $-6$, $-13$, $5$, $-8$, $8$, $4$, $-8$, $-5$, $14$, $-4$, $-13$, $5$, $-8$, $15$, $5$ \\
$G_{40}$ & $\le 2.733$ & $-7$, $5$, $11$, $-19$, $18$, $11$, $-5$, $-8$, $-17$, $-15$, $10$, $-15$, $13$, $-11$, $9$, $11$, $-11$, $13$, $14$, $18$, $-10$, $7$, $-18$, $-9$, $19$, $-13$, $-11$, $11$, $-7$, $6$, $-13$, $17$, $-14$, $7$, $15$, $-6$, $15$, $-18$, $-11$, $8$ \\
$G_{48}$ & $\le 2.733$ & $13$, $7$, $17$, $6$, $-12$, $-11$, $-19$, $24$, $-7$, $-6$, $8$, $-12$, $20$, $-13$, $-16$, $11$, $14$, $6$, $-8$, $-17$, $23$, $16$, $11$, $-6$, $4$, $20$, $-11$, $11$, $-4$, $15$, $-14$, $24$, $-20$, $-11$, $5$, $19$, $5$, $-16$, $-11$, $-5$, $12$, $-5$, $11$, $-23$, $-15$, $-20$, $16$, $12$ \\
$G_{64}$ & $\le 2.733$ & $29$, $-22$, $-28$, $13$, $-23$, $26$, $14$, $6$, $22$, $-14$, $7$, $-13$, $10$, $-6$, $-15$, $18$, $-13$, $-7$, $-28$, $18$, $-14$, $27$, $-10$, $-30$, $26$, $19$, $-29$, $12$, $30$, $-29$, $-22$, $-26$, $24$, $-18$, $21$, $11$, $17$, $-18$, $28$, $-12$, $12$, $6$, $7$, $22$, $-19$, $23$, $-11$, $-6$, $-27$, $-7$, $-26$, $9$, $-12$, $-17$, $28$, $-21$, $-24$, $30$, $-30$, $14$, $-9$, $29$, $13$, $15$ \\
$G_{80}$ & $\le 2.733$ & $-36$, $5$, $-4$, $29$, $-27$, $-18$, $-5$, $-18$, $31$, $8$, $-25$, $-20$, $35$, $-39$, $26$, $35$, $40$, $-8$, $18$, $-23$, $23$, $-38$, $36$, $23$, $-31$, $9$, $11$, $-28$, $-31$, $33$, $12$, $39$, $-29$, $16$, $-9$, $31$, $-18$, $-11$, $34$, $-31$, $-26$, $11$, $-12$, $-23$, $36$, $10$, $-23$, $-35$, $26$, $-16$, $-35$, $17$, $-11$, $8$, $39$, $-10$, $40$, $27$, $-36$, $5$, $15$, $-8$, $-33$, $38$, $-5$, $25$, $-31$, $18$, $-17$, $18$, $-39$, $20$, $-34$, $31$, $-26$, $-15$, $23$, $31$, $4$, $28$ \\
$G_{96}$ & $2.733$ & $36$, $5$, $47$, $-34$, $22$, $-43$, $-5$, $5$, $-24$, $9$, $44$, $45$, $-5$, $-42$, $14$, $23$, $-19$, $25$, $-9$, $-39$, $-29$, $29$, $-26$, $-34$, $42$, $4$, $-22$, $6$, $-14$, $-4$, $-38$, $-36$, $46$, $-6$, $17$, $46$, $-36$, $40$, $-23$, $25$, $20$, $48$, $-25$, $27$, $18$, $41$, $7$, $25$, $11$, $-47$, $-29$, $-17$, $22$, $-7$, $-44$, $14$, $-45$, $11$, $43$, $-11$, $-20$, $34$, $-18$, $21$, $-25$, $34$, $-42$, $42$, $-11$, $-14$, $-27$, $12$, $-25$, $21$, $-22$, $7$, $39$, $-40$, $-46$, $11$, $24$, $-46$, $-7$, $-12$, $-21$, $34$, $-41$, $29$, $38$, $48$, $-11$, $36$, $26$, $19$, $-21$, $-34$ \\
\bottomrule
\end{tabularx}
\end{table*}

\subsection{Full-matrix tests of randomized estimators}
\label{subsec:numerical-randomized}

Panels~a to~c of \cref{fig:randomized-estimators} in the main text test the randomized ground-state and Gibbs estimators on $H_G(h)$ in \cref{eq:main-expander} at $h = 0.7$ on the graphs $G_n$ of \cref{subsec:numerical-graphs}.
The local terms are $X_u X_v + Z_u Z_v$ on each edge and $-h X_u$ on each vertex, whose exact rational norms $\|h_j\|$ sum to $M = 3.7\,n$.

\paragraph{Single-history ground-state estimates.}
Panel~a evaluates the geometric-cutoff estimator \cref{eq:ground-one-history-estimator} on $n \in \{10, 12, 14, 16\}$ spins with exact weights $p_j = \|h_j\|/M$ and $\tau = 31/32$, where $q = \tau^2$ and $s = 1 - q$ give $s/[e\ln(1/q)] \approx 0.3564$.
Products act on full double-precision state vectors against exact diagonalization.
At each $n$, we draw eight independent histories of $2{,}048\,n$ filters and read off shorter lengths $L$ by truncation.
We evaluate $\mathcal{N}_t = \Tr(\Omega_t)$ by $18$-point Gauss--Legendre quadrature on the Poisson-kernel M\"obius chart.
At $n = 10$, increasing the quadrature order to $36$ or $72$ changes the first history's $\widehat{E}_0/M$ by at most $6.4\times 10^{-5}$ at $L/n = 8$ and below $10^{-10}$ for $L/n \ge 1{,}024$.
Each quadrature node uses eight random sign vectors for the trace at $n = 10, 12$ and four at $n = 14, 16$.
Exact traces shift one $n = 10$ history by at most $1.4\times 10^{-3}\,M$, and resampling sign vectors shifts two $n = 14$ histories by at most $3.0\times 10^{-3}\,M$.
For $n = 10, 12, 14, 16$, exact ground-state energies per spin are $-1.36582$, $-1.45102$, $-1.48597$ and $-1.46735$.
At $L/n = 108, 430, 1{,}024, 2{,}048$, the median errors in units of $M$ are $0.136, 0.038, 0.014, 0.0031$ at $n = 10$ and $0.145, 0.042, 0.016, 0.0056$ at $n = 16$.

\paragraph{Two-sided bounds on one filter history.}
For any $\tau \in (0, 1)$ and $L \ge 1$, the trace bounds of \cref{subsec:phase-filters} sandwich $\widehat{\lambda} - \lambda$ on both sides with the constant $\ln[e\ln(1/q)/s]$ replacing a $\ln(L + 1)$ phase-averaging loss.
Each of the two inequalities
\begin{align}
-\left(1 - \frac{s}{\ln(1/q)}\right)\lambda - \frac{\ln 16}{L\ln(1/q)}
&\le \widehat{\lambda} - \lambda
\le \sqrt{\frac{\ln 16}{2L}} + \frac{n\ln 2 + \ln\bigl(\frac{e\ln(1/q)}{s}\bigr)}{L\ln(1/q)}
\label{eq:one-history-limits}
\end{align}
fails with probability at most $1/16$ for the exact trace $\mathcal{N}_L$, the upper bound repeating \cref{eq:ground-random-upper}.
Because $H$ is traceless, $\lambda \le 1/2$, which fixes outward-rounded limits on $(\widehat{E}_0 - E_0)/M = 2(\widehat{\lambda} - \lambda)$ prior to the run at $[-0.036, 0.029]$ for $n = 10$ and $[-0.034, 0.025]$ for $n = 16$ when $L = 2{,}048\,n$.
Empirically, the eight estimates span $[-0.0001, 0.0056]$ at $n = 10$, with the single negative value becoming positive under an exact trace, and $[0.0039, 0.0071]$ at $n = 16$.
No estimate exceeds $0.60$ of the dotted upper limit in panel~a and no median exceeds $0.57$.

\paragraph{Thermal averages and spin correlations.}
Panels~b and~c test $G_{14}$ at $\beta = 1$, where $\gamma = \beta M/2 = 25.9$ and $\ln Z = 22.993$, multiplying full $2^n \times 2^n$ double-precision matrices sampled from \cref{subsec:gibbs-product} with exact $p_j$ and uncapped Poisson lengths $L = 671$ with $\gamma^2/L = 1.00$ and $L = 2{,}683$ with $\gamma^2/L = 0.25$.
Across $400$ products at each length, empirical means of $\|W\|_F^2/Z$ are $1.63 \pm 0.07$ and $1.14 \pm 0.02$, well below the rounded theoretical bounds $e^{\gamma^2/L} \approx 2.72$ and $1.28$ of \cref{eq:proof-second-moment}, which set the dashed root-mean-square curves $\sqrt{(e^{\gamma^2/L} - 1)/N}$ in panel~b across $400/N$ disjoint batches.
The average of all $400$ products at $L = 2{,}683$ gives $\widehat{Z}/Z - 1 = 0.0079$, $\|\widetilde{A}_\beta - A_\beta\|_F/\|A_\beta\|_F = 0.0146$, trace distance $0.0114$ from $\rho_\beta$, maximum deviation $0.0068$ across all $182$ two-spin correlations in panel~c and energy per spin $-1.33987$ against the exact $-1.33943$.
To guarantee subexponential worst-case complexity, \cref{thm:gibbs-readout} trades longer products for larger batches, setting $L = 54$ with $\gamma^2/L = 12.4$ and $N = \lceil 256 V/\varepsilon_0^2\rceil = 214{,}748{,}364{,}800 \approx 2^{37.6}$ at $\varepsilon = 0.1$, where $\varepsilon_0 = 0.025$ and $V = 2^{19}$.

\subsection{Gibbs estimation by tensor-network contraction}
\label{subsec:numerical-contraction}

Panels~d to~f of \cref{fig:randomized-estimators} contract the paired product networks of \cref{subsec:gibbs-product} directly on $G_{24}$ through $G_{96}$ at $h = 0.7$ and $\beta = 0.12$, where $\gamma = 0.222\,n$ and full matrices cannot be stored.
Each bond gate $C_j = I - (\gamma/2L)(X_u X_v + Z_u Z_v)$ splits into three single-spin product terms while vertex gates $I + (\gamma/L)X_u$ and observables $O \in \{Z_i Z_j, X_i X_j\}$ absorb into adjacent bond tensors.
This writes $\Tr(O\,W_1 W_2^\dagger)$ as a closed network of bond dimension $3$ contracted along the best of up to $64$ randomized greedy elimination orders, agreeing with full-matrix traces at $n = 10$ to $16$ within $9 \times 10^{-16}$.
Reference values up to $n = 96$ come from a ten-spin connected linked-cluster series whose final order shifts $\ln Z$ by at most $1.3 \times 10^{-6}$ and correlations by at most $7 \times 10^{-7}$, matching exact diagonalization at $n = 14, 16$ within $6.1 \times 10^{-9}$ in $\ln Z$ and $3.1 \times 10^{-8}$ in correlations.
Rounded to four decimal places for $n \ge 24$, reference bond correlations lie in $[-0.1170, -0.1165]$ for $Z_i Z_j$ and $[-0.1129, -0.1124]$ for $X_i X_j$.

\paragraph{Independent-pair correlations up to 96 spins.}
Panel~d uses the theorem's length schedule $L = d_L\lceil 1 + \gamma\rceil$ at $d_L = 2$, which gives $L = 14, 18, 24, 32, 38, 46$ at $n = 24, 32, 48, 64, 80, 96$, with $\gamma^2/L$ ranging from $2.0$ to $9.9$.
Because the reusable-state batch size at $\varepsilon = 0.1$ ranges from $N = 6{,}553{,}600 \approx 2^{22.6}$ to $13{,}421{,}772{,}800 \approx 2^{33.6}$, we average $262{,}144$ independent pairs $(W_{2k-1}, W_{2k})$ per size as in \cref{prop:direct-pair-readout}, reading out the trace without $O$ and $16$ bond correlations per contraction.
Relative error in $Z$ stays within $2.7 \times 10^{-3}$, or $1.7$ standard errors, and all $16$ correlations stay within $9 \times 10^{-4}$ of the cluster series at every $n$.
Empirical pair second moments grow gently from $1.10\,Z^2$ to $1.67\,Z^2$ against $e^{2\gamma^2/L}Z^2 \le 3.8 \times 10^8\,Z^2$, using a median of $2^{13.4}$ and at most $2^{22.3}$ multiplications and under $1.2$~MiB of RAM versus expected counts of about $2^{54}$ to $2^{200}$ scalar multiplications for dense matrices.
At $\beta = 0.25$ on $48$ spins, where $L = 48$ and $\gamma^2/L = 10.3$, $262{,}144$ pairs give $\widehat{Z}/Z - 1 = (-5.0 \pm 3.5) \times 10^{-3}$ and correlations within $1.7 \times 10^{-3}$ of an eleven-spin cluster series.
We also tested the reusable state of \cref{thm:gibbs-readout} directly by contracting all $N(N + 1)/2$ pairs of $N = 4{,}096$ products at $n = 24, 32, 48$ and $L = 14, 25, 57 \approx \gamma^2/2$, finding $\widehat{Z}/Z - 1 = 0.0085, 0.0070, 0.0005$, correlations within $0.0070, 0.0073, 0.0034$ and empirical $\|W\|_F^2/Z$ equal to $3.40 \pm 0.05$, $3.33 \pm 0.04$ and $3.25 \pm 0.03$ against $e^{\gamma^2/L} = 7.6, 7.5, 7.3$.

\paragraph{Greedy contraction cost and one-level crossing check.}
Panels~e and~f report greedy multiplication counts over $24$ pairs per point, executing contractions below $2^{31}$ multiplications.
Under $L = 2\lceil 1 + \gamma\rceil$, or about $6\beta$ bond gates per spin, median cost at $\beta = 0.12$ stays flat between $2^{9.9}$ and $2^{11.4}$ from $24$ to $96$ spins.
At $n = 48$, the median cost grows from $2^{10.6}$ at $\beta = 0.12$ and $2^{13.4}$ at $\beta = 0.25$ to $2^{22.5}$ at $\beta = 0.5$, $2^{33}$ at $\beta = 0.7$ with $7$ of $24$ pairs below $2^{31}$ and a predicted $2^{47}$ at $\beta = 1$ with none below $2^{31}$, compared with expected dense-matrix counts of $2^{103}$ to $2^{105}$.
Under $L = \gamma^2/2$, median cost at $\beta = 0.12$ grows from $2^{9.9}$ at $n = 24$ to $2^{21.1}$ at $n = 64$ and $2^{49}$ at $n = 96$, while the longer panel~b lengths $L = 671$ and $2{,}683$ on $G_{14}$ at $\beta = 1$ reach predicted costs of $2^{49}$ to $2^{55}$.
Because the asymptotic recursion of ref.~\cite{OpenAI26} behind \cref{thm:wuwang-contraction} branches only once $\lceil\log s\rceil \ge 131{,}072$, we separately validated one level of the two-wire packet interpolation identity of ref.~\cite{OpenAI26} specialized to $t = \pm 1$ and $a = u = 1$ on the first $n = 24$ pair of panel~d, which has $72$ bipartite Boolean wires and $18$ bond tensors split into four groups across six cut wires.
Summing $2 \times 217 \times 2^6$ products of child networks of at most $40$ wires at $4{,}942$-bit precision in a degree-$8$ binary extension ring recovered the exact $270$-bit integer within $2 \times 10^{-16}$.

\subsection{Single-history ground-state filtering on eight spins}
\label{subsec:numerical-eight-spin}

\begin{figure}[!htbp]
\centering
\includegraphics[width=0.8\linewidth]{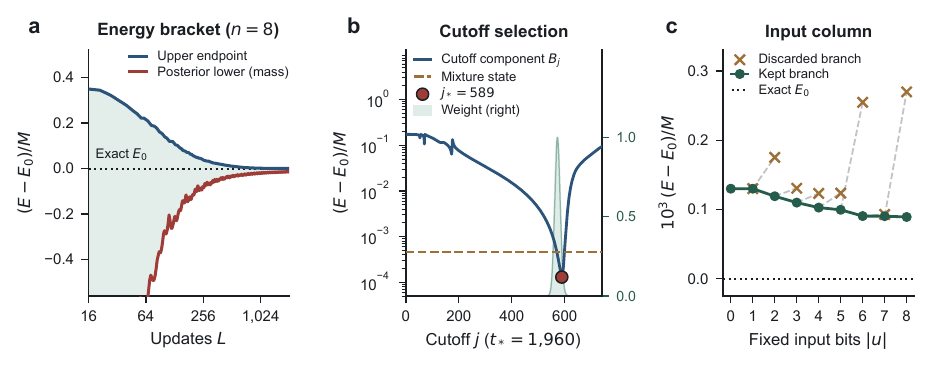}
\caption{\textbf{Energy bracket and pure-state extraction on eight spins.}
Energies are measured from the exact ground-state energy $E_0$ in units of $M$.
\textbf{a}, Bracket on $E_0$ against the number of updates $L$.
The upper endpoint is the lowest mixture energy among the first $L$ updates, and the lower endpoint is the posterior bound $M(2\ell_{\mathrm{mass}} - 1)$ from the terminal trace and the term counts.
\textbf{b}, Energies of the cumulative cutoff components $B_{t_*,j}$ at the selected block length $t_* = 1{,}960$, with their weights in $\Omega_{t_*}$ relative to the largest shown by shading on the right axis.
The dashed line marks the mixture state and the circle the selected cutoff $j_* = 589$.
\textbf{c}, Sequential selection of the bits of the input string $y$ for this cutoff, with circles for the kept branches and crosses for the discarded ones.}
\label{fig:algorithmic-examples}
\end{figure}

Supplementary \cref{fig:algorithmic-examples} demonstrates deterministic single-history price updates and pure-state extraction on eight spins.

\paragraph{Eight-spin Hamiltonian and price updates.}
The interaction graph is $3$-regular on $12$ oriented edges $(0,1)$, $(1,2)$, $(0,2)$, $(3,4)$, $(4,5)$, $(3,5)$, $(0,6)$, $(3,6)$, $(6,7)$, $(1,7)$, $(4,7)$ and $(2,5)$ joining two triangles, with complex Dzyaloshinskii--Moriya couplings
\begin{align}
H &= \sum_{(u,v)\in E}\bigl[X_u X_v + Z_u Z_v + 0.55(X_u Y_v - Y_u X_v)\bigr] - 0.6 \sum_{u=0}^7 X_u.
\end{align}
Each bond has norm $1 + \sqrt{2.21} \approx 2.4866$ and each field has norm $0.6$, so $\sum_j \|h_j\| \approx 34.639$, $E_0(H) = -13.940$ and $E_0/n = -1.7425$.
Rational upper bounds $2487/1000$ on the $12$ bonds and $3/5$ on the $8$ fields give $M = 34.644$, tighter than the power-of-two bound $56$ of \cref{subsec:thermal-scope}, and penalties $q_j = (I + \bar{h}_j)/2$.
We run one block of $T = 2{,}048$ updates in double precision at $\tau = 7/8$ and price step $\eta = 1/4$, where $q = 49/64$ and $s = 15/64$ give $\ln(1/q) \approx 0.26706$, $\kappa_0 = \ln(1/q)/s \approx 1.1395$ and $s/[e\ln(1/q)] \approx 0.3229$.
On the M\"obius chart, $20$-point Gauss--Legendre quadrature matches the mixture energy from exact cumulative summation of $\Omega_{t_*}$ at the selected step $t_* = 1{,}960$ to $1.8 \times 10^{-12}\,M$, and ties in $b_{j, t} - x_{j, t - 1}$ are broken toward the least index within $\xi = 2 \times 10^{-11}$.

\paragraph{Energy brackets and pure-state extraction.}
Every block length $1 \le L \le 2{,}048$ gives valid upper and lower bounds on $E_0(H)$.
Since $\min_{1 \le t \le L} E_t \le E_1 = 1/2$, dividing \cref{eq:row-ineq} by $\kappa_0 = \ln(1/q)/s$ and telescoping $\|x_t/\kappa_0 - v'\|_2^2$ at step $\eta$ and tie margin $\xi$ bounds the single-block price width by $M\bigl(1 - 1/\kappa_0 + 2\ln(2^n e\ln(1/q)/s)/[L\ln(1/q)] + m\kappa_0/(4\eta L) + \eta\max_j\|e_j - p\|_2^2/\kappa_0 + 2\xi/\kappa_0\bigr)$.
Meanwhile $M(2\ell_{\mathrm{mass}} - 1)$ from \cref{eq:posterior-mass-lower} supplies a tighter posterior lower endpoint from $\mathcal{N}_L$ and $\|c_L - Lp\|_1$, evaluated here in double precision instead of outward-rounded interval arithmetic.
At $L = 256, 512, 1{,}024, 2{,}048$, mixture upper excesses in units of $M$ are $0.0376, 0.0105, 0.00161, 0.000463$ and posterior lower offsets are $-0.0809, -0.0362, -0.0193, -0.0141$.
The posterior bracket width narrows from $0.118\,M$ to $0.0146\,M$, enclosing $E_0 = -13.940$ inside $[-14.43, -13.92]$, compared with price-only widths $0.472, 0.358, 0.312, 0.295\,M$ and a priori bounds $0.633, 0.490, 0.419, 0.384\,M$ floored by $M(1 - 1/\kappa_0) \approx 0.122\,M$.

Across $\Omega_0, \dots, \Omega_{2047}$, the mixture energy is minimized at update $s_* = 1{,}961$, corresponding to block step $t_* = 1{,}960$, at $E_0 + 0.000463\,M$.
Cutoff minimization selects $j_* = 589$ at $E_0 + 0.000130\,M$, carrying $1.08\%$ of total trace weight or $27.6\%$ of the mode at $j = 572$, and sequential bit selection fixes $y = 01101010$ to isolate $|\phi\rangle = B_{t_*, j_*}|y\rangle/\|B_{t_*, j_*}|y\rangle\|_2$ with energy per spin $-1.74211$, or $0.000089\,M$ above $E_0$, and ground-state overlap $|\langle\psi_0|\phi\rangle| = 0.99969$.
The state $|\phi\rangle$ is genuinely complex with $\min_\theta \|\Imag(e^{i\theta}|\phi\rangle)\|_2 = 0.67$, and entrywise conjugation composed with $\prod_u X_u$ commutes with $H$ and every $q_j$, producing an exact first-bit tie broken to $0$.

\subsection{Single-spin secant response}
\label{subsec:numerical-single-spin}

\begin{figure}[!htbp]
\centering
\includegraphics[width=0.8\linewidth]{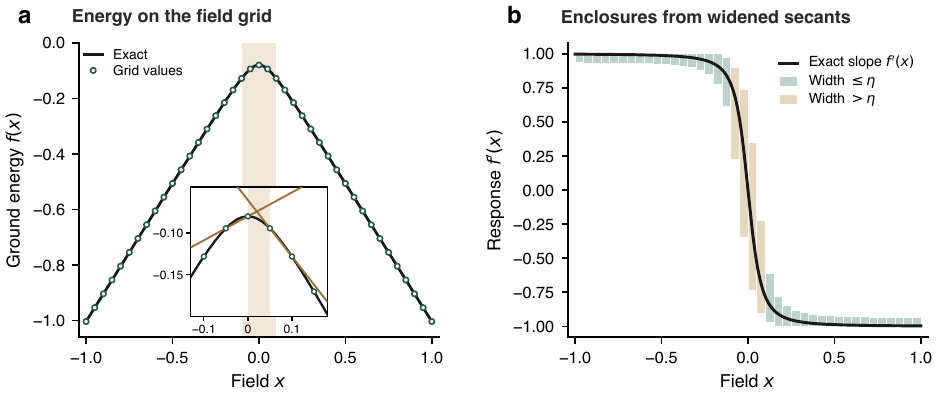}
\caption{\textbf{Secant bracketing of the response of a single spin.}
\textbf{a}, Exact ground-state energy $f(x) = -\sqrt{x^2 + 0.08^2}$ of $H(x) = 0.08 Z + x X$ on $[-1, 1]$ as a solid curve and its values at the $41$ grid fields rounded to $20$ fractional binary digits as circles.
The inset shows the cell $[0, 1/20]$ with the secants over its two neighboring cells.
By concavity, their slopes bound every slope of $f$ inside the cell.
\textbf{b}, Exact slope $f'(x) = -x/\sqrt{x^2 + 0.08^2}$ and its enclosure on each of the $40$ cells, obtained from the neighboring secants widened by $q = 1/16$.
Shading in \textbf{a} marks the four cells whose enclosures in \textbf{b} are wider than $\eta = 1/2$.
Their total length is $1/5$.
The example illustrates the bracketing step alone and involves no many-body computation.}
\label{fig:single-spin-secants}
\end{figure}

Supplementary \cref{fig:single-spin-secants} illustrates secant response bracketing on the single-spin family $H(x) = 0.08 Z + x X$ across $[x_-, x_+] = [-1, 1]$ with slope bound $a = 1$, width tolerance $\eta = 1/2$ and exceptional-length budget $\ell_{\mathrm{exc}} = 4/5$.
\Cref{def:response-grid} sets $n_x = \lceil 8 a (x_+ - x_-) / (\eta \ell_{\mathrm{exc}}) \rceil = 40$ cells of width $\Delta x = 1/20$, node tolerance $\varepsilon_f = \min\{1, \eta \Delta x / 16\} = 1/640$ and secant margin $q = 2\varepsilon_f / \Delta x = 1/16$.
Rounding $f(x) = -\sqrt{x^2 + 0.08^2}$ to $20$ fractional bits, with error at most $2^{-21} < \varepsilon_f$, leaves four wide cells near the avoided crossing of total length $4 \Delta x = 1/5 \le \ell_{\mathrm{exc}}$.

\subsection{Fourteen-spin response on a frustrated cubic graph}
\label{subsec:numerical-response}

\Cref{fig:validation} in the main text evaluates $H_G(h)$ in \cref{eq:main-expander} on the $14$-spin Ramanujan graph $G_{14}$ of Supplementary~\cref{tab:cubic-graphs}, whose nontrivial adjacency eigenvalues lie in $[-2.48429, 1.864]$ and whose seven five-cycles frustrate the antiferromagnetic bonds.
Exact diagonalization enters only as the reference curve, with all algorithmic parameters fixed beforehand by \cref{thm:bounded-degree,thm:response-curve}.

\paragraph{Field grid and Suzuki product.}
For $O = -\sum_i X_i$, the intensive slope bound is $a = 1$ and the magnetization enclosures are $[-s_i^+, -s_i^-]$ from $J_i = [s_i^-, s_i^+]$ in \cref{thm:response-curve}.
Across $[x_-, x_+] = [-5/2, 5/2]$ at $\eta = 1/20$ and $\ell_{\mathrm{exc}} = 1$, \cref{def:response-grid} sets $n_x = 800$ cells of width $\Delta x = 1/160$, energy-density tolerance $\varepsilon_f = 1/51{,}200$ and secant margin $q = 2\varepsilon_f/\Delta x = 1/160$, fine enough to resolve the zero-temperature crossings where $m_x$ jumps by $0.040$ to $0.063$.
With all $14$ field terms kept across the scan, the Hamiltonian has $21$ bonds $X_i X_j + Z_i Z_j$ of norm $2$ and $14$ fields $-h X_i$ of norm $|h| \le 5/2$, so $k = 2$, $d_{\max} = 4$ and $m = 35$.
A four-layer coloring of $G_{14}$ into two alternating matchings of seven cycle edges, a third matching of seven chords and a fourth layer of single-spin fields gives $g = 4$, uniform bounds $w_j = 2$ on bonds and $5/2$ on fields, $J_{\mathrm{lay}} = 17/2$ and $M_0 = 77$.
At $\varepsilon = \varepsilon_f$, the order rule $(25/3)^{2p^2}\varepsilon \ge 1$ selects $p = 2$ with $\Lambda_2 = (4 + 4^{1/3})/(4 - 4^{1/3}) \approx 2.3159$, for which \cref{eq:r-choice} sets $r = 2{,}920$ and $t = 3/11{,}680$ at $\beta = 3/2$ and $r = 398{,}664{,}858$ and $t = 102{,}400/398{,}664{,}858$ at $\beta = 4/\varepsilon = 204{,}800$, with $g\mu_2 = 40$ layers and $m\mu_2 = 350$ local gates per step $W_2(t)$ in \cref{eq:sh-def}.

\paragraph{Numerical evaluation and energy accuracy.}
In \cref{prop:heff}, the gate-error budget $\xi_0 = 2^{-40} \approx 9.1\times 10^{-13}$ lies below $t\varepsilon_f n/(128 m\mu_2) \approx 1.57\times 10^{-12}$, while double-precision matrix exponentials are accurate to $8\times 10^{-15}$.
To check these products across all $801$ grid fields, we evaluate traces by dense arithmetic inside the two $8{,}192$-dimensional $\prod_i X_i$ parity sectors, mapping $h$ to $-h$ via $\prod_i Z_i$.
Repeated squaring or leading sector eigenvalues compute $Z = \Tr(T(t)^r)$ and $F = -\beta^{-1}\ln Z$, where the top four eigenvalues per sector suffice at $\beta = 204{,}800$ with remaining Boltzmann weights below $e^{-10^4}$ of the leader.
Panel~a of \cref{fig:validation} plots $F/n$ at both temperatures, and panel~c uses $\widehat{f}_i = \ell/n$ with $\ell = F - 3\varepsilon n/16$ from \cref{thm:bounded-degree}.
At $\beta = 3/2$ and $r = 2{,}920$, the four checked fields satisfy $|F - F_\beta(H)|/n \le 3.6\times 10^{-12}$ against $\varepsilon/8 = 2.4\times 10^{-6}$.
At $\beta = 204{,}800$ and $r = 398{,}664{,}858$, an $11$-field check on $[0, 5/2]$ gives $|F - E_0|/n \le 1.8\times 10^{-12}$ against $\varepsilon/8 + \ln 2/\beta = 5.83\times 10^{-6}$.
Column extraction via \cref{prop:readout-guarantees}(c) on $A = T(t)^{r/2}$ at every tenth node, treating ratios within $10^{-12}$ as ties and pruning branches below $10^{-20}$ of total weight, gives $|U - E_0|/n \le 1.3 \times 10^{-15}$ and $(U - \ell)/n \le 3.7 \times 10^{-6}$ against $5\varepsilon/8 = 1.2 \times 10^{-5}$.

\paragraph{Response enclosures and empirical step counts.}
In panel~b at $\beta = 3/2$, all interior cells have width at most $0.0150$ with median $0.0143$, leaving only the two boundary cells capped at $a$ in $\mathcal{U}$ of total length $|\mathcal{U}| = 2\Delta x = 1/80$.
In panel~c at zero temperature, exact diagonalization at spacing $1/1280$ locates six level crossings between the two $\prod_i X_i$ sectors at $h = \pm 0.0797, \pm 1.6864, \pm 2.3407$ with magnetization jumps $0.063, 0.055, 0.040$.
Here $\mathcal{U}$ comprises the two boundary cells of width $0.631$ and six crossing cells together with four neighboring interior cells, of widths $0.055$ to $0.078$, totaling $12\Delta x = 3/40 < \ell_{\mathrm{exc}} = 1$, well below $8a/\eta = 160$ cells, while all remaining cells have width at most $0.035$.
Every thermal and zero-temperature enclosure contains the exact response across the cell, including every crossing jump interval, and extended-precision checks at $h = 3/4$ verify floating-point rounding below $10^{-11}$ per spin.
A scan over $r$ at the four fields $h \in \{0, 3/4, 3/2, 9/4\}$ in the right inset of \cref{fig:validation}a shows that at those fields $W_2$ already drops below $\varepsilon_f$ between $r = 8$ at error $4.9\times 10^{-5}$ and $r = 12$ at error $9.3\times 10^{-6}$ when $\beta = 3/2$, and between $r = 2^{20}$ at error $6.3\times 10^{-5}$ and $r = 2^{21}$ at error $3.7\times 10^{-6}$ at zero temperature.

\begin{figure}[!htbp]
\centering
\includegraphics[width=0.38\linewidth]{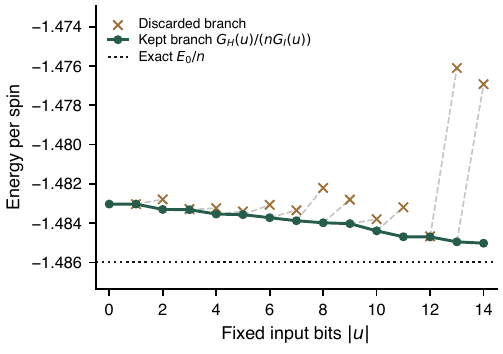}
\caption{\textbf{Bit-by-bit choice of one input column on the graph $G_{14}$.}
Energy per spin of the state conditioned on the fixed input bits, for $H_G(h)$ in \cref{eq:main-expander} at $h = 0.7$ and $A = W(1/8)^{32}$.
Each step keeps the child branch with the lower conditional energy per spin $G_H(u)/(n G_I(u))$, which never exceeds the value of its parent.
Crosses show the discarded branches and the dotted line shows the exact $E_0/n$.}
\label{fig:state-selection}
\end{figure}

\paragraph{Pure-state extraction on a shorter product.}
Because $AA^\dagger/\Tr(AA^\dagger)$ at $\beta = 4/\varepsilon$ is already numerically pure, Supplementary \cref{fig:state-selection} illustrates \cref{prop:readout-guarantees}(c) at $h = 0.7$ on the shorter second-order product $A = W(1/8)^{32}$ with $\beta = 8$ and $r = 32$, where $W(t) = e^{-t H_{ZZ}/2} e^{-t(H_{XX} - h \sum_i X_i)} e^{-t H_{ZZ}/2}$.
Fixing the $14$ bits in cyclic order from vertex $4$ by choosing the smaller conditional energy ratio $G_H(u)/G_I(u)$ lowers the energy per spin from $-1.48303$ to $\langle\phi|H|\phi\rangle/n = -1.48502$, near $E_0/n = -1.48597$.

\end{document}